%% file: main_short_v06.tex
\documentclass[journal]{IEEEtran}
\usepackage{amsmath,amssymb,amsfonts,amsthm,bm}
\usepackage{graphicx}
\usepackage[dvipsnames]{xcolor}
\usepackage{cite}
\usepackage{algorithm}
\usepackage[noend]{algpseudocode}
\usepackage{booktabs,multirow,array,makecell}
\usepackage{tikz}
\usepackage{pgfplots}
\usepackage{pgfplotstable}
\usepackage{balance}
\usepackage{url}
\pgfplotsset{compat=1.18}
\usepackage{tabularx}
\usepackage{enumitem}
\usepackage{stfloats}

\usepackage{scalerel}
\usetikzlibrary{svg.path}

\usepackage[
  colorlinks=true,
  linkcolor=blue,
  citecolor=blue,
  urlcolor=blue
]{hyperref}

\definecolor{orcidlogocol}{HTML}{A6CE39}

\tikzset{
  orcidlogo/.pic={
    \fill[orcidlogocol] svg{
      M256,128c0,70.7-57.3,128-128,128
      C57.3,256,0,198.7,0,128
      C0,57.3,57.3,0,128,0
      C198.7,0,256,57.3,256,128z
    };
    \fill[white]
      svg{
        M86.3,186.2H70.9V79.1h15.4v48.4V186.2z
      }
      svg{
        M108.9,79.1h41.6c39.6,0,57,28.3,57,53.6
        c0,27.5-21.5,53.6-56.8,53.6h-41.8V79.1z
        M124.3,172.4h24.5c34.9,0,42.9-26.5,42.9-39.7
        c0-21.5-13.7-39.7-43.7-39.7h-23.7V172.4z
      }
      svg{
        M88.7,56.8c0,5.5-4.5,10.1-10.1,10.1
        c-5.6,0-10.1-4.6-10.1-10.1
        c0-5.6,4.5-10.1,10.1-10.1
        C84.2,46.7,88.7,51.3,88.7,56.8z
      };
  }
}

\newcommand{\orcidicon}[1]{%
  \href{https://orcid.org/#1}{%
    \mbox{%
      \scalerel*{%
        \begin{tikzpicture}[yscale=-1,transform shape]
          \pic{orcidlogo};
        \end{tikzpicture}%
      }{|}%
    }%
  }%
}

\pgfplotsset{
  res/.style={width=\columnwidth, height=0.72\columnwidth, grid=both, grid style={gray!20},
    minor grid style={gray!8}, tick label style={font=\scriptsize}, label style={font=\footnotesize},
    legend style={font=\tiny, cells={anchor=west}, row sep=-2pt, inner sep=1.5pt, fill opacity=0.9, text opacity=1},
    every axis plot/.append style={line width=0.9pt, mark size=1.8pt}},
  s-proposed/.style={red!85!black, mark=*, line width=1.3pt},
  s-msgr/.style={black, dashed, mark=o, mark options={solid}},
  s-chernoff/.style={orange!90!black, dashdotted, mark=triangle, mark options={solid}},
  s-l2o/.style={violet, mark=diamond},
  s-l2oraw/.style={violet!50, densely dotted, mark=diamond*, mark options={solid}},
  s-reg/.style={brown!80!black, mark=square*, mark size=1.4pt},
  s-random/.style={gray, densely dotted, mark=x, mark options={solid}},
  s-phsfull/.style={blue!80!black, mark=square},
  s-static/.style={teal!80!black, mark=pentagon},
  s-cluster/.style={olive!80!black, mark=star},
  s-pass/.style={cyan!60!black, mark=+},
  s-khalili/.style={magenta!80!black, mark=asterisk},
  s-nominal/.style={red!50, densely dashed, mark=*, mark options={solid, fill=white}},
  s-grvflow/.style={red!55!white, densely dashed, mark=o, mark options={solid}},
  s-rgrv/.style={gray!60!black, densely dashdotted, mark=diamond*, mark options={solid}, mark size=1.6pt},
}
\usetikzlibrary{arrows.meta,positioning,calc,shapes,fit,backgrounds,decorations.pathmorphing,patterns}
\usetikzlibrary{decorations.pathreplacing,decorations.markings,shadows,3d,matrix,trees,mindmap}
\usepgfplotslibrary{colormaps,groupplots}
\newif\ifextended

\theoremstyle{remark}

\algrenewcommand\algorithmicrequire{\textbf{Input:}}
\algrenewcommand\algorithmicensure{\textbf{Output:}}

\input{figures/styles}

\newif\ifusetikzsources
\usetikzsourcesfalse

\newcommand{\figref}[1]{Fig.~\ref{#1}}
\newcommand{\secref}[1]{Section~\ref{#1}}
\newcommand{\tabref}[1]{Table~\ref{#1}}

\newcommand{\revtwo}[1]{\textcolor{black}{#1}}

\begin{document}

\title{\huge From Reconfigurable Intelligent Surfaces to Reconfigurable Holographic Surfaces: A Comprehensive Survey for Future Wireless Networks} 

\author{%
Jalal~Jalali\textsuperscript{\orcidicon{0000-0002-3609-6775}},
~\IEEEmembership{Member,~IEEE},
Mostafa~Darabi\textsuperscript{\orcidicon{0000-0003-4194-3307}},
~\IEEEmembership{Member,~IEEE},
Rodrigo~C.~de~Lamare%
\textsuperscript{\orcidicon{0000-0003-2322-6451}},
~\IEEEmembership{Fellow,~IEEE}
and~Marco~Di~Renzo%
\textsuperscript{\orcidicon{0000-0003-0772-8793}},
~\IEEEmembership{Fellow,~IEEE}
\thanks{%
Jalal Jalali and Rodrigo C. de Lamare are with the Centre for
Telecommunications Studies, Department of Electrical Engineering
(DEE), Pontifical Catholic University of Rio de Janeiro,
Rio de Janeiro 22451900, Brazil
(e-mail: \href{mailto:delamare@puc-rio.br}{\texttt{delamare@puc-rio.br}}).
Jalal Jalali and Mostafa Darabi are with the Wireless Communication Research Group, JuliaSpace LLC, Chicago, IL, USA (e-mail: \{\href{mailto:josh@juliaspace.com}{\texttt{josh}}, \href{mailto:mosi@juliaspace.com}{\texttt{mosi}}\}\texttt{@juliaspace.com}).
Marco Di Renzo is with CNRS and CentraleSup\'elec - Univ. Paris-Saclay, Institute of Electronics and Digital Technologies (IETR), Avenue de la Boulaie, 35576 Cesson-S\'evign\'e, France (e-mail: \href{mailto:marco.direnzo@centralesupelec.fr}{\texttt{marco.direnzo@centralesupelec.fr}}), and with King's College London, Department of Engineering - Centre for Telecommunications Research, WC2R 2LS London, United Kingdom (e-mail: \href{mailto:marco.1.di_renzo@kcl.ac.uk}{\texttt{marco.1.di\_renzo@kcl.ac.uk}}).
(\textit{Corresponding author: Jalal Jalali}.)
}%
}

\markboth{IEEE Communications Surveys \& Tutorials}{Jalali, Darabi, and de Lamare: From Reconfigurable Intelligent Surfaces to Reconfigurable Holographic Surfaces}

\maketitle
\bstctlcite{IEEEexample:BSTcontrol}


\begin{abstract}
Programmable metasurfaces have changed the way in which wireless engineers view the radio channel. Within a few years, reconfigurable intelligent surfaces (RISs) turned the propagation environment from an uncontrollable impairment into a resource that can be optimized. The same metasurface hardware is now moving from the walls of the environment into the transceiver itself. The reconfigurable holographic surface (RHS) is the clearest example of this shift: a thin, low-cost antenna{, typically} with embedded feeds, elements that control how much of a guided reference wave leaks into free space, and beamforming achieved by recording an interference pattern in the same manner as an optical hologram. This paper is a survey and tutorial on the path from RIS to RHS. We first review the physical and historical roots of the field, from Gabor's holography and reflectarrays to coding metasurfaces. We then summarize what the RIS literature has established about signal and path-loss modeling, deployment and mounting, beamforming, channel estimation, prototypes and applications, and outline {how these results led to generalizations of the early concepts}. Next, we organize the many surface forms that emerged from RIS into a unified taxonomy: simultaneously transmitting and reflecting surfaces and intelligent omni-surfaces, active RIS, beyond-diagonal RIS, stacked intelligent metasurfaces, dynamic metasurface antennas, conformal and shape-adaptive surfaces, as well as fluid, movable and pinching antennas. The core of the paper explains the RHS in depth: the holographic principle, the leaky-wave mechanism by which it radiates, hardware, feeding and mounting on different platforms, hybrid digital--holographic beamforming, multi-user and near-field design, channel acquisition, a step-by-step design example that compares a multi-user RHS with a fully digital array and derives a simple element-spacing rule, shape-adaptive RHSs, experimental platforms, and applications in integrated sensing and communication, satellite and aerial networks, wireless power transfer, the Internet of Things and secure communications. For shape-adaptive RHSs, where effective aperture is selected electronically from a shape codebook, we present the radiation patterns of different shapes and an AI-assisted shape selector that recovers 97--99\% of the exhaustive-search rate. We also review standardization and industrial activity and close with a research roadmap toward electromagnetically consistent, shape-adaptive, AI-native and sustainable holographic networks. 
\end{abstract}


\section{Introduction}\label{sec:intro}

\IEEEPARstart{E}{very} generation of mobile networks has been defined by a new way of using the radio resource. For instance, the fifth generation (5G) made massive multiple-input multiple-output (MIMO) and millimeter-wave (mmWave) spectrum practical~\cite{marzetta2010noncooperative}. The sixth generation (6G), framed by the International Telecommunication Union as International Mobile Telecommunications-2030 (IMT-2030)~\cite{itu2023framework}, targets terabit-per-second peak rates, centimeter-level positioning, native sensing, ubiquitous coverage and a sharp reduction of the energy per bit~\cite{saad2020vision}. These targets call for ever larger apertures at ever higher carrier frequencies. A fully digital array needs one radio-frequency (RF) chain per antenna, which makes its cost and power consumption grow linearly with the aperture. Hybrid analog--digital phased arrays need fewer RF chains, but their phase-shifter networks are lossy, energy-intensive and expensive at mmWave and terahertz (THz) frequencies. Apertures with thousands of elements therefore require a lower-cost alternative to both architectures.

Programmable metasurfaces offer such an alternative. A metasurface is a thin, planar arrangement of sub-wavelength scatterers, called meta-atoms, where collective response shapes an impinging or guided electromagnetic (EM) wave~\cite{holloway2012overview,glybovski2016metasurfaces}. When each meta-atom contains a tunable component, the surface becomes software-controlled~\cite{cui2014coding}. Around 2018, the wireless community recognized that such surfaces can be deployed on walls, ceilings and facades to control propagation itself~\cite{liaskos2018new,hu2018beyond,wu2019intelligent}. This idea, first known as the intelligent reflecting surface (IRS) and then more broadly as the reconfigurable intelligent surface (RIS), led to one of the fastest-growing bodies of literature in wireless communications~\cite{huang2019reconfigurable,basar2019wireless,direnzo2020smart,wu2021intelligent}.

{Subsequent research has built on and generalized these early concepts. The path loss of the cascaded link was characterized from the far field to the vicinity of an electrically large surface~\cite{danufane2021path}. Compared with a relay, a nearly passive RIS needs no RF chain, operates in full duplex and does not amplify noise~\cite{direnzo2020reconfigurable}. The acquisition of channel state information (CSI) progressed from efficient estimation~\cite{zheng2022survey,pan2022overview} and two-timescale designs~\cite{zhi2023two} to surfaces that sense and configure themselves ~\cite{albanese2022marisa,chen2025integrated}. New surfaces extended the original concept.} Simultaneously transmitting and reflecting RISs (STAR-RISs) and intelligent omni-surfaces (IOSs) serve both half-spaces~\cite{liu2021star,zhang2022intelligenta}, active RISs add amplifiers~\cite{long2021active,zhang2023active}, beyond-diagonal RISs (BD-RISs) interconnect the elements~\cite{shen2022modeling} and stacked intelligent metasurfaces (SIMs) process the wave layer by layer in the analog domain~\cite{an2023stackeda}.

\begin{figure*}[!t]
\centering
\resizebox{\textwidth}{!}{\ifusetikzsources\input{figures/fig_evolution}\else\includegraphics{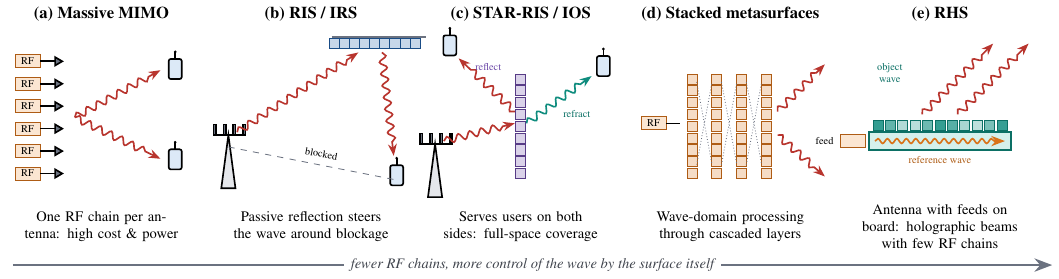}\fi}
\caption{Evolution of large-aperture wireless hardware. (a) Massive MIMO uses one RF chain per antenna. (b) An RIS steers the wave around blockage by nearly passive reflection. (c) A STAR-RIS or IOS also refracts and serves both half-spaces. (d) Stacked metasurfaces process the wave layer by layer. (e) An RHS integrates the feeds into the surface and synthesizes the radiated wave holographically, achieving a large aperture with few RF chains.}
\label{fig:evolution}
\end{figure*}

A second line of work moved the metasurface into the transceiver. Dynamic metasurface antennas (DMAs)~\cite{shlezinger2021dynamic} and, in particular, reconfigurable holographic surfaces (RHSs)~\cite{deng2021reconfigurable,deng2021reconfigurableb} use the metasurface itself as the radiating aperture. In an RHS, the RF feeds are {typically} integrated into the surface, each feed launches a guided reference wave and each element controls how much of that wave leaks into free space. The radiation amplitudes are computed with the interference principle that Gabor introduced for optical holography~\cite{gabor1948new}. The result is a thin, lightweight and low-power antenna that forms many beams with few RF chains, {and complements the environment-side RIS.} \figref{fig:evolution} summarizes this evolution.

The same progression is reflected in a body of work that ranges from resource allocation for IRS-aided networks~\cite{jalali2024resource,rezaei2022energy,jalali2022power,jalali2023active,jalali2023irs,jalali2023joint,jalali2023toward,jalali2024location,lemic2024location,amat2023real,jalali2025placement,darabi2024resource,darabi2023active,darabi2025efficient} to shape-adaptive holographic surfaces, RHS-enabled energy harvesting and RHS-based anti-jamming sensing and communication~\cite{song2026miniature,jalali2026rhosi,jalali2026reconfigurable,jalali2025shape,jalali2026shape}. This paper reviews the progression for a broad readership, from the origins of the RHS to its present state and future directions.

\begin{figure*}[!t]
\centering
\resizebox{\textwidth}{!}{\ifusetikzsources\input{figures/fig_timeline}\else\includegraphics{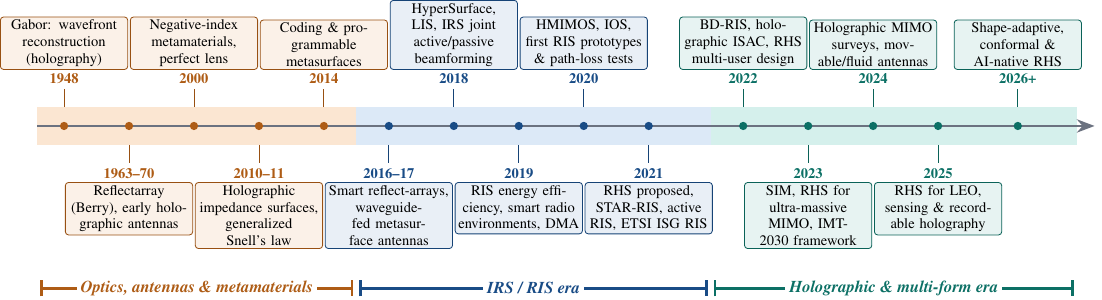}\fi}
\caption{Milestones on the road from optical holography and metamaterials to reconfigurable holographic surfaces.}
\label{fig:timeline}
\end{figure*}

\subsection{Brief History and Terminology}
\figref{fig:timeline} summarizes the milestones that led to today's RHS. The RHS has three roots. The first lies in optics. Gabor introduced holography in 1948~\cite{gabor1948new}, and Leith and Upatnieks made it practical with off-axis reference beams~\cite{leith1962reconstructed} (\secref{sec:holo_principle}). Antenna engineering then adopted the idea. Holographically steered antennas~\cite{farhat1980holographically} and, later, holographic artificial-impedance surfaces~\cite{sievenpiper2005holographic,fong2010scalar} generate a desired beam by modulating the surface impedance seen by a guided wave. In parallel, the reflectarray, introduced in 1963~\cite{berry1963reflectarray}, combined the flat geometry of a printed array with the spatial feeding of a reflector antenna.

The second root is the physics of metamaterials and of their two-dimensional counterparts, metasurfaces. A metasurface can impose an abrupt phase gradient that deflects waves into anomalous directions, as captured by the generalized Snell's law~\cite{yu2011light,asadchy2016perfect}. The decisive step toward communications came in 2014 with coding and programmable metasurfaces, in which a digital controller switches each meta-atom between discrete states~\cite{cui2014coding}. Space-time-coding metasurfaces followed~\cite{zhang2018space}.

The third root is wireless communication theory. The early RIS works~\cite{liaskos2018new,hu2018beyond,wu2019intelligent} soon led to the first prototypes~\cite{dai2020reconfigurable,pei2021ris} and to an Industry Specification Group on RIS at the European Telecommunications Standards Institute (ETSI)~\cite{etsi2023ris001}. The holographic thread re-entered wireless communications in 2020--2021 along two paths. First, the authors of~\cite{huang2020holographic} introduced holographic MIMO surfaces, nearly continuous apertures that can be realized with metasurfaces. Their work built on the observation in~\cite{bjornson2019massive} that holographic and large-surface MIMO is a natural next step after massive MIMO. Second, the RHS was proposed and demonstrated in hardware~\cite{deng2021reconfigurable,deng2021reconfigurableb,deng2022reconfigurable,deng2023reconfigurable}. It has since been extended to multi-user communications, integrated sensing and communication (ISAC), satellite links, wireless power transfer for the Internet of Things (IoT), shape-adaptive designs and aerial platforms such as unmanned aerial vehicles (UAVs), as detailed in Sections~\ref{sec:rhs_principles}--\ref{sec:applications}.

Throughout this paper, \emph{RIS} is the umbrella term for surfaces placed in the environment to shape the channel, and \emph{IRS} denotes the reflective, nearly passive form studied in early work. \emph{RHS} {denotes} a surface that acts as the radiating aperture of a transceiver and is configured by the holographic principle. {Its reference wave is usually guided from embedded feeds, the form treated here, but the feeders can also be wireless, with a nearly passive surface next to the antennas~\cite{fotock2026energy}.} \emph{Holographic MIMO} refers to the broader family of nearly continuous apertures, regardless of their implementation~\cite{huang2020holographic,gong2024holographic}.

\subsection{Related Surveys and Contributions}
Several surveys and tutorials cover parts of this landscape, and \tabref{tab:surveys} compares the most relevant ones with this paper. Early tutorials established the signal models, optimization methods and use cases of reflective surfaces~\cite{direnzo2020smart,wu2021intelligent}. Later surveys addressed channel estimation~\cite{zheng2022survey}, EM-based modeling~\cite{direnzo2022communication}, IOSs~\cite{zhang2022intelligenta} and emerging RIS hardware~\cite{basar2024reconfigurable}. On the holographic side, holographic MIMO was surveyed in~\cite{huang2020holographic,gong2024holographic} and treated in tutorial form in~\cite{an2023tutorial}, whereas the magazine article~\cite{deng2021reconfigurable} described the RHS.

However, no single reference (i) traces the evolution from RIS to RHS and explains why each new surface form appeared, (ii) places all of these forms in one taxonomy, (iii) covers the RHS from first principles to applications and (iv) offers a forward-looking roadmap. This paper fills that gap with the following contributions:
\begin{itemize}[leftmargin=*]
\item A historical and conceptual account from optical holography, reflectarrays and metamaterials to RIS and RHS, with the physics of meta-atoms, coded surfaces and operating modes (Sections~\ref{sec:intro} and~\ref{sec:fundamentals}).
\item A concise review of {RIS research}, including surface mounting architectures, {and of the research directions that generalized its early concepts, namely path-loss modeling, efficient channel acquisition, full-space coverage and wave control beyond a diagonal phase-only response} (\secref{sec:ris_era}).
\item A unified taxonomy of the surfaces beyond conventional RIS, from STAR-RIS/IOS, active RIS, BD-RIS and SIM to DMA, conformal and shape-adaptive surfaces (\secref{sec:variants}).
\item A tutorial on RHS principles, hardware and beamforming, including leaky-wave radiation, platform-dependent feeding and mounting, hybrid digital--holographic design and near-field operation (Sections~\ref{sec:rhs_principles} and~\ref{sec:rhs_design}).
\item A design example for a multi-user RHS base station (BS), including a sum-rate comparison with a fully digital array and an element-spacing rule that keeps holographic twin images invisible (\secref{sec:tutorial}).
\item A treatment of shape-adaptive RHSs, where effective aperture is selected electronically from a shape codebook, covering the radiation patterns of different activation shapes, the joint design of shape and beamforming, the related patents and a case study in which a shape selector based on artificial intelligence (AI) recovers 97--99\% of the exhaustive-search rate with one or two exact evaluations (\secref{sec:shape}).
\item A review of prototypes, applications, standardization and industry activity (Sections~\ref{sec:prototypes}--\ref{sec:standards}) and a research roadmap (\secref{sec:future}).
\end{itemize}

\begin{table*}[!t]
\centering
\caption{Comparison With Representative Surveys and Tutorials ($\checkmark$: covered, $\circ$: partly covered, --: not covered)}
\label{tab:surveys}
\footnotesize
\renewcommand{\arraystretch}{1.1}
\begin{tabular}{@{}lcp{4.2cm}cccccc@{}}
\toprule
\textbf{Ref.} & \textbf{Year} & \textbf{Focus} & \textbf{History} & \textbf{RIS} & \textbf{RIS variants} & \textbf{RHS / holographic} & \textbf{Prototypes} & \textbf{Roadmap} \\
\midrule
\cite{direnzo2020smart} & 2020 & Smart radio environments & $\circ$ & $\checkmark$ & -- & -- & $\circ$ & $\checkmark$ \\
\cite{huang2020holographic} & 2020 & Holographic MIMO surfaces & -- & $\circ$ & -- & $\checkmark$ & $\circ$ & $\checkmark$ \\
\cite{wu2021intelligent} & 2021 & IRS tutorial & $\circ$ & $\checkmark$ & -- & -- & $\circ$ & $\checkmark$ \\
\cite{deng2021reconfigurable} & 2021 & RHS (magazine) & -- & $\circ$ & -- & $\checkmark$ & $\checkmark$ & $\circ$ \\
\cite{zhang2022intelligenta} & 2022 & Intelligent omni-surfaces & $\circ$ & $\circ$ & $\circ$ & -- & $\checkmark$ & $\checkmark$ \\
\cite{zheng2022survey} & 2022 & IRS channel estimation & -- & $\checkmark$ & $\circ$ & -- & $\circ$ & $\circ$ \\
\cite{direnzo2022communication} & 2022 & EM-based RIS models & $\circ$ & $\checkmark$ & $\circ$ & $\circ$ & -- & $\circ$ \\
\cite{gong2024holographic} & 2024 & Holographic MIMO & $\circ$ & $\circ$ & $\circ$ & $\checkmark$ & $\circ$ & $\checkmark$ \\
\cite{basar2024reconfigurable} & 2024 & Emerging RIS hardware & -- & $\checkmark$ & $\checkmark$ & $\circ$ & $\checkmark$ & $\checkmark$ \\
\midrule
\textbf{This paper} & 2026 & RIS $\rightarrow$ RHS evolution & $\checkmark$ & $\checkmark$ & $\checkmark$ & $\checkmark$ & $\checkmark$ & $\checkmark$ \\
\bottomrule
\end{tabular}
\end{table*}

The remaining sections follow the order of these contributions. Each major section ends with a short summary of lessons learned. \secref{sec:conclusion} concludes the paper.

\section{Fundamentals of Programmable Metasurfaces and Holography}\label{sec:fundamentals}

This section reviews the physics shared by all surveyed surfaces and the holographic principle behind the RHS.

\subsection{Meta-Atoms and the Generalized Snell's Law}
\begin{figure}[!t]
\centering
\resizebox{\columnwidth}{!}{\ifusetikzsources\input{figures/fig_metaatom}\else\includegraphics{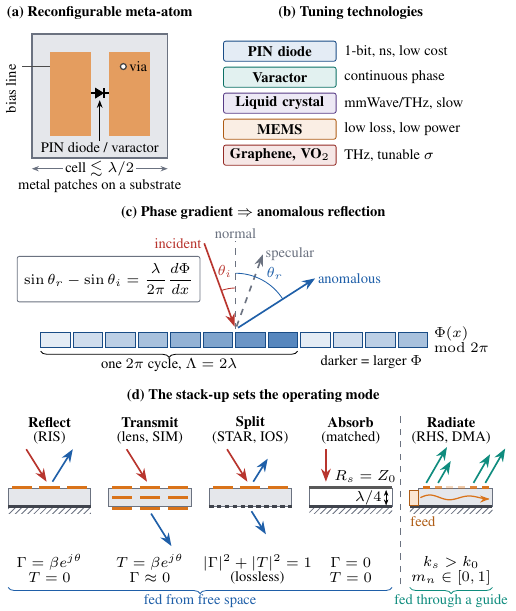}\fi}
\caption{Metasurface building blocks. (a) Reconfigurable meta-atom with two patches joined by a positive-intrinsic-negative (PIN) diode or varactor and biased through a control line. (b) Tuning technologies and their typical trade-offs. (c) A linear phase gradient redirects an incident wave as predicted by~\eqref{eq:snell}. For $\Lambda=2\lambda$, $\theta_i=20^\circ$ gives $\theta_r\approx57^\circ$. (d) The stack-up sets the operating mode: reflection, transmission, power split, absorption or guided-wave radiation, where shading shows the RHS amplitudes $m_n\in[0,1]$.}
\label{fig:metaatom}
\end{figure}

A metasurface is a two-dimensional array of meta-atoms in which size and spacing are smaller than the wavelength $\lambda$, typically between $\lambda/10$ and $\lambda/2$~\cite{holloway2012overview,glybovski2016metasurfaces}. Each meta-atom is usually a printed metal patch or slot on a dielectric substrate, sometimes backed by a ground plane (\figref{fig:metaatom}(a)). Because the meta-atoms are small and densely packed, an effective surface impedance describes the surface macroscopically~\cite{holloway2012overview}. Varying the meta-atom geometry across the surface creates a spatial profile of reflection or transmission coefficients that shapes the outgoing wavefront.

In the simplest case, the phase delay $\Phi(x)=-\angle\Gamma(x)$ added by the local reflection coefficient $\Gamma(x)$ varies linearly along the surface. The reflected wave then leaves at the angle $\theta_r$ given by the generalized Snell's law~\cite{yu2011light},
\begin{equation}
\sin\theta_r-\sin\theta_i=\frac{\lambda}{2\pi}\frac{d\Phi}{dx},
\label{eq:snell}
\end{equation}
where $\theta_i$ is the angle of incidence. By programming the phase gradient, an RIS steers the reflected wave away from the specular direction (\figref{fig:metaatom}(c)). A phase delay that grows by $2\pi$ over each period $\Lambda$ gives $\sin\theta_r=\sin\theta_i+\lambda/\Lambda$. For $\Lambda=2\lambda$ and incidence from the side drawn in \figref{fig:metaatom}(c), the redirected wave becomes evanescent once $\theta_i>30^\circ$. A fixed gradient therefore serves only a limited range of incidence angles. Beyond this range, the power enters other propagating orders (\secref{sec:orders}) or, if the surface supports a bound surface wave of matching wave number, couples into that wave. This coupling is the reverse of the leakage by which an RHS radiates (\secref{sec:leaky_wave}).

\subsection{Equivalent Circuit and Tuning Technologies}\label{sec:circuit}
An equivalent circuit explains most hardware constraints in optimization models. A reflective meta-atom over a ground plane behaves like a parallel resonator in front of a short circuit, with
\begin{equation}
Z_s(\omega)=\Bigl(\frac{1}{R}+j\omega C+\frac{1}{j\omega L}\Bigr)^{-1},\qquad
\Gamma(\omega)=\frac{Z_s(\omega)-Z_0}{Z_s(\omega)+Z_0},
\label{eq:circuit}
\end{equation}
where $Z_s$ is the surface impedance, $L\approx\mu_0h$ is the inductance of the grounded substrate of thickness $h$, $C$ is the capacitance of the gap between neighboring patches plus that of the tuning device, $R$ models metal, substrate and device losses, and $Z_0\approx377\,\Omega$ is the impedance of free space~\cite{holloway2012overview,abeywickrama2020intelligent}. Far from resonance, $|Z_s|$ is small and the element reflects like a metal plate ($\Gamma\approx-1$). At resonance, $Z_s=R$, and a low-loss element ($R\gg Z_0$) behaves like a magnetic wall ($\Gamma\approx+1$). A varactor changes $C$ and shifts the resonance, which sweeps the reflection phase over most of the $360^\circ$ range. A PIN diode instead switches between two values of $C$ or $R$ and yields two phase states.

\begin{figure}[!t]
\centering
\resizebox{\columnwidth}{!}{\ifusetikzsources\input{figures/fig_metaatom_response}\else\includegraphics{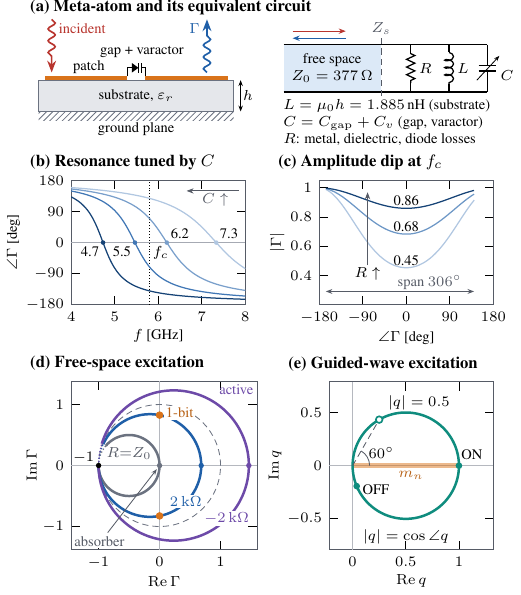}\fi}
\caption{Response~\eqref{eq:circuit} of a varactor-tuned meta-atom ($h=1.5$\,mm, $R=2$\,k$\Omega$). (a) Unit cell and equivalent circuit. (b) Reflection phase for $C=0.25$ to $0.6$\,pF and carrier $f_c=5.8$\,GHz. (c) Amplitude versus phase at $f_c$ for $R=1$, $2$ and $5$\,k$\Omega$. (d) Reflection coefficient at $f_c$ with two 1-bit states, an absorber ($R=Z_0$) and an active element ($R<0$). (e) Weight $q$ of the resonator under guided-wave excitation, with RHS ON, OFF and half-amplitude (open dot) states.}
\label{fig:metaatom_response}
\end{figure}

\figref{fig:metaatom_response} evaluates~\eqref{eq:circuit} for $h=1.5$\,mm, which gives $L=1.885$\,nH. Increasing $C$ shifts the resonance across the carrier from $7.3$ to $4.7$\,GHz (\figref{fig:metaatom_response}(b)). Varactor-tuned reflectarray elements rely on this principle~\cite{hum2014reconfigurable}. At $5.8$\,GHz, tuning $C$ from $0.2$ to $1$\,pF sweeps the phase over about $306^\circ$, whereas a full $360^\circ$ would need an unbounded susceptance. Losses in $R$ matter most near resonance, where the currents are largest. The resulting amplitude dip at phases close to resonance (\figref{fig:metaatom_response}(c)) is the origin of the phase-dependent amplitude model of~\cite{abeywickrama2020intelligent}.

As $C$ varies, the reflection coefficient moves on a circle through $-1$ that crosses the real axis at its resonant value $\Gamma_r=(R-Z_0)/(R+Z_0)$, the amplitude minimum of a passive element (\figref{fig:metaatom_response}(d)). The two states $0.83e^{\pm j90^\circ}$ have equal and opposite susceptances, lie exactly $180^\circ$ apart and form the 1-bit element of coding metasurfaces~\cite{cui2014coding}. With $R=Z_0$, the circle passes through the origin and the element absorbs perfectly at resonance. A negative resistance pushes the circle outside the unit disk ($|\Gamma|>1$), as in an active RIS~\cite{long2021active,zhang2023active}, and the element stays stable only while $|R|>Z_0$. Radiation loads the resonator heavily. Its quality factor without losses is only $Q\approx1/(k_0h)\approx5.5$, where $k_0=2\pi/\lambda$, and its half-power bandwidth is about $1/Q$, or $18\%$. The 1-bit pair, however, stays within $20^\circ$ of antiphase only over a fractional bandwidth of $11\%$.

The identity $\Gamma=-1+(1+\Gamma_r)\,q$, where $q=1/(1+j\xi)$ is a Lorentzian of the normalized detuning $\xi\approx2Q(f-f_r)/f_r$ from the resonance frequency $f_r$, separates the mirror term $-1$ of the ground plane from the resonant re-radiation. A resonator fed by a guided wave has no mirror term, and its radiated weight $q$ lies on the circle $|q|=\cos\angle q$ (\figref{fig:metaatom_response}(e)). This circle, rotated by $90^\circ$, is the origin of the Lorentzian constraint $q_n=(j+e^{j\psi_n})/2=jq$ of DMAs, with tunable $\psi_n$~\cite{smith2017analysis,shlezinger2021dynamic}. An RHS element switches between an ON state, with the resonance on the carrier ($q=1$), and an OFF state detuned to $\xi=5$, where it still radiates $14$\,dB below ON. The two states approximate the ends of the radiation amplitude range $m_n\in[0,1]$ of element $n$, while the reference wave supplies the phase~\cite{deng2021reconfigurable,deng2021reconfigurableb}. An intermediate amplitude set by detuning carries the phase shift $\arccos m_n$ ($60^\circ$ at $m_n=0.5$, \figref{fig:metaatom_response}(e)) and calls for calibration or a phase-aware model.

A metasurface becomes \emph{reconfigurable} when its meta-atoms contain an electronically tunable component (\figref{fig:metaatom}(b))~\cite{hum2014reconfigurable,glybovski2016metasurfaces,basar2024reconfigurable}. PIN diodes are low-cost, fast and robust, which has made them the default choice for RIS and RHS prototypes~\cite{cui2014coding,dai2020reconfigurable,pei2021ris}. Their ON-state bias current sets the static power consumption of the surface~\cite{wang2023static}. Varactors provide quasi-continuous phase tuning at the cost of a more complex bias network and a phase-dependent amplitude. Liquid crystals scale well to mmWave and THz frequencies but respond in milliseconds. Micro-electro-mechanical systems (MEMS) have low loss but limited speed and reliability. Graphene and phase-change materials such as vanadium dioxide offer tunable conductivity at THz frequencies.

\subsection{Scattering Orders, Coding and Space-Time Coding}\label{sec:orders}
\begin{figure}[!t]
\centering
\resizebox{\columnwidth}{!}{\ifusetikzsources\input{figures/fig_scattering_orders}\else\includegraphics{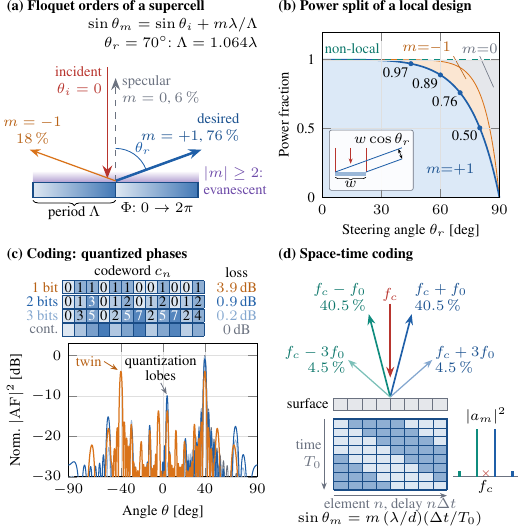}\fi}
\caption{Scattering orders of periodically modulated surfaces. (a) Floquet orders $m$ of a supercell with a $0$ to $2\pi$ phase ramp for $\theta_i=0$ and $\theta_r=70^\circ$. (b) Power per order versus $\theta_r$ for a local reflector with $|\Gamma|=1$ and for a non-local design (dashed)~\cite{asadchy2016perfect,diazrubio2017generalized}. (c) Array factor of a $64$-element, $\lambda/2$-spaced coding surface steered to $40^\circ$ with continuous and $b$-bit phases. (d) Space-time coding matrix, harmonic beams and harmonic power spectrum $|a_m|^2$.}
\label{fig:scattering_orders}
\end{figure}

Because the linear phase of~\eqref{eq:snell} makes the reflection coefficient $e^{-j\Phi}$ periodic with period $\Lambda$, the surface scatters only into the discrete Floquet orders $\sin\theta_m=\sin\theta_i+m\lambda/\Lambda$ with integer $m$~\cite{radi2017metagratings}. The order $m=+1$ is the desired beam, and orders with $|\sin\theta_m|>1$ are evanescent (\figref{fig:scattering_orders}(a)). For $|\theta_r|>|\theta_i|$, a unit-amplitude desired order alone would form a beam narrower than the incident one by the factor $\cos\theta_r/\cos\theta_i$ (inset of \figref{fig:scattering_orders}(b)) and could not carry all the power. Power conservation therefore forces a surface with $|\Gamma|=1$ to excite the other propagating orders as well~\cite{asadchy2016perfect,diazrubio2017generalized}. At normal incidence, the phase-gradient design delivers the fraction $4\cos\theta_r/(1+\cos\theta_r)^2$, or $76\%$ at $70^\circ$, to the desired order. Our Floquet analysis places the rest in the mirror order at $-\theta_r$ and the specular order (\figref{fig:scattering_orders}(b)). Sparse metagratings achieve perfect anomalous reflection by suppressing the parasitic orders~\cite{radi2017metagratings}, whereas a continuous lossless passive surface achieves it only through a non-local response in which power travels along the surface~\cite{asadchy2016perfect,diazrubio2017generalized}.

A meta-atom with a few discrete states can be viewed as a digital bit~\cite{cui2014coding}. The surface then becomes a coding metasurface with a function determined by a binary matrix stored in a field-programmable gate array (FPGA), and beamforming reduces to codeword design. A $b$-bit coding surface rounds the ideal phase ramp to $2^b$ levels, and the periodic rounding error radiates quantization lobes. The desired beam keeps its $N^2$ power scaling for $N$ elements but loses the factor $\mathrm{sinc}^2(2^{-b})$, with $\mathrm{sinc}(x)=\sin(\pi x)/(\pi x)$, that is, $3.9$, $0.9$ and $0.2$\,dB for one, two and three bits (\figref{fig:scattering_orders}(c)), in agreement with~\cite{wu2020beamforming}. Binary states $0$ and $\pi$ give a real-valued modulation, which contains every spatial frequency together with its negative. Under normal incidence, the strongest quantization lobe is therefore a twin at $-\theta_r$ as strong as the desired beam. This twin accounts for $3$\,dB of the $3.9$\,dB loss, explains the beam splitting of 1-bit codes observed in~\cite{cui2014coding} and has the same origin as the holographic twin image (\secref{sec:holo_principle}). For a 1-bit RIS with $\lambda/2$ spacing, the twin or one of its aliases is always visible. The RHS hologram is also real valued, but its slow guided reference wave and dense elements keep its twin invisible (\secref{sec:tutorial}).

Space-time-coding metasurfaces apply the same Fourier principle in time (\figref{fig:scattering_orders}(d)), which enables frequency conversion and, in RIS-based transmitters, direct modulation of information onto the scattered wave~\cite{zhang2018space,tang2020wireless,tang2020mimo}. Toggling an element between $0$ and $\pi$ with a $50\%$ duty-cycle square wave of period $T_0=1/f_0$ suppresses the reflected carrier at $f_c$ and moves the power to the odd harmonics $f_c+mf_0$. Delaying the sequence of element $n$ by $n\Delta t$ steers harmonic $m$ toward $\sin\theta_m=m(\lambda/d)(\Delta t/T_0)$ for element spacing $d$, normal incidence and $f_0\ll f_c$~\cite{zhang2018space}. The real-valued binary sequence sends $f_c-f_0$ to $-\theta_1$ as strongly as $f_c+f_0$ to $\theta_1$, which is the twin in time. In contrast, a complex-valued staircase through $2^b\geq4$ phase levels puts no power into $f_c-f_0$.

\subsection{Operating Modes and Key Electromagnetic Concepts}
The stack-up sets the operating mode (\figref{fig:metaatom}(d)). In reflective RISs, a ground plane forces the transmission coefficient $T$ to zero, whereas transmissive surfaces without one act as tunable lenses~\cite{hum2014reconfigurable}. A single layer of patches cannot transmit all the power with an arbitrary phase (\secref{sec:variants}). Efficient transmissive cells instead stack several metal layers and add the magnetic response of a Huygens' element~\cite{glybovski2016metasurfaces}. Several such surfaces separated by free-space gaps form a SIM~\cite{an2023stackeda}. STAR-RISs, also known as IOSs, split the power between both sides as $|\Gamma|^2+|T|^2=1$ for lossless elements~\cite{liu2021star,zhang2022intelligenta}. An absorber matches the input impedance of a grounded surface to $Z_0$, as in the Salisbury screen, where a resistive sheet with $R_s=Z_0$ lies a quarter wavelength in front of the ground plane~\cite{glybovski2016metasurfaces}. Unlike the resonant meta-atom with $R=Z_0$, which absorbs only near resonance, an air-spaced Salisbury screen keeps $|\Gamma|$ below $-10$\,dB from $0.63$ to $1.37$ times its design frequency.

Finally, \emph{radiating} metasurfaces are fed by a guided wave and act as antennas rather than passive scatterers. Holographic metasurface antennas~\cite{sievenpiper2005holographic,fong2010scalar}, DMAs~\cite{smith2017analysis,shlezinger2021dynamic} and RHSs~\cite{deng2021reconfigurable} belong to this class. Their guided wave is slow (wave number $k_s>k_0$) and would stay bound to the surface, but the pattern written on the elements modulates it such that part of its power leaks into free space as a leaky wave~\cite{jackson2012leaky} (\secref{sec:leaky_wave}). In an RHS, element $n$ radiates $m_n$ times the decaying local wave (\secref{sec:holo_bf}), whereas a DMA element has a Lorentzian-constrained complex weight. The other four modes are fed from free space. At the transceiver, a free-space feed adds depth and spillover (\secref{sec:variants}).

Further EM concepts recur throughout this paper. Large high-frequency surfaces often serve users in the radiating near field~\cite{liu2023near}, within the Rayleigh distance $2D^2/\lambda$ of an aperture with largest dimension $D$. In this region, beams can also be focused in distance~\cite{bjornson2020power}. A large planar aperture of area $A$ supports about $\pi A/\lambda^2$ spatial degrees of freedom, which sub-$\lambda/2$ spacing does not increase~\cite{pizzo2022nyquist}. Mutual coupling between closely spaced elements changes the radiated power, efficiency and effective channel, and it requires multiport models~\cite{gradoni2021end}. Equation~\eqref{eq:circuit} assumes normal incidence on a periodic array, whereas the real response varies with angle and polarization and becomes non-local when neighbors are in different states. Element-wise models such as~\eqref{eq:ris_model} are accurate only for local responses~\cite{asadchy2016perfect,direnzo2022communication}.

\begin{figure*}[!t]
\centering
\resizebox{\textwidth}{!}{\ifusetikzsources\input{figures/fig_holography}\else\includegraphics{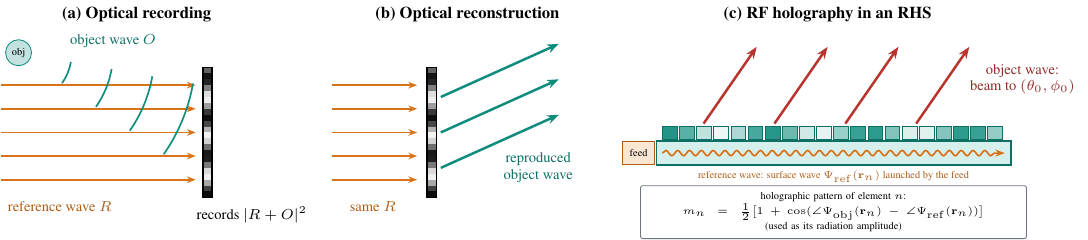}\fi}
\caption{From optical holography to RF holography. (a) A hologram records the interference between a reference wave and an object wave. (b) Illuminating the hologram with the same reference reconstructs the object wave. (c) In an RHS, the reference wave is a surface wave launched by an embedded feed, and the ``hologram'' is the pattern of radiation amplitudes programmed into the elements. The radiated contributions then combine into the desired beam.}
\label{fig:holography}
\end{figure*}

\subsection{The Principle of Holography}\label{sec:holo_principle}
The RHS borrows its name and its design rule from optical holography (\figref{fig:holography}). In the recording step, a coherent reference wave $R$ and an object wave $O$ illuminate a photographic plate, which records the intensity of their superposition,
\begin{equation}
|R+O|^2=|R|^2+|O|^2+R^*O+RO^*,
\label{eq:hologram}
\end{equation}
where cross terms contain the phase of $O$ relative to $R$~\cite{gabor1948new}. Illuminating the developed plate with the same reference wave reconstructs the object wave through the term $|R|^2O$. The remaining terms produce a direct beam and a conjugate (twin) image, which Leith and Upatnieks separated in angle by tilting the reference beam~\cite{leith1962reconstructed}.

In the RF analog of \figref{fig:holography}(c), a reconfigurable metasurface replaces the plate and a feed launches the reference wave as a surface wave. For a target direction, the controller computes the phase difference between the desired object wave and the reference wave at each element and sets the radiation amplitude of the element according to the cosine of that difference~\cite{deng2021reconfigurableb}. As the reference wave propagates, each element leaks a fraction of it into free space, and the leaked contributions interfere constructively in the target direction. Requiring neither phase shifters nor one RF chain per element, this amplitude-only synthesis is the key to the low cost of the RHS (\secref{sec:rhs_principles}).

\textit{Lessons learned:} All programmable surfaces share the tunable meta-atom and differ mainly in how the wave reaches the surface and where it goes afterward. The resonance and the tuning technology set the resolution, amplitude--phase coupling, speed, loss and power consumption, and hence the realism of optimization models. Periodic configurations scatter only into discrete orders, which produce parasitic, quantization and twin lobes. Amplitude-only holography turns a low-cost metasurface with an integrated feed into a high-gain antenna.

\begin{figure}[!h]
\centering
\resizebox{\columnwidth}{!}{\ifusetikzsources\input{figures/fig_ris_system}\else\includegraphics{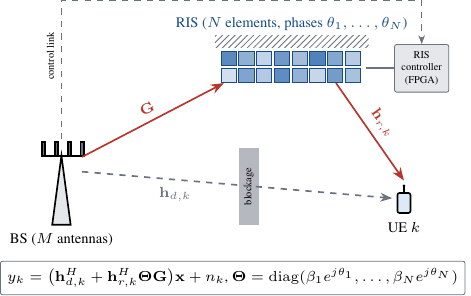}\fi}
\caption{RIS-aided downlink. The BS reaches user $k$ through a (possibly blocked) direct link and through the cascaded BS--RIS--user link. A controller sets the element phases $\theta_n$ through a control link.}
\label{fig:ris_system}
\end{figure}

\section{\texorpdfstring{{Reconfigurable Intelligent Surfaces}}{Reconfigurable Intelligent Surfaces}: Programming the Propagation Environment}\label{sec:ris_era}

\figref{fig:ris_system} shows the scenario of interest: a BS with $M$ antennas serves user $k$ through a direct link $\mathbf h_{d,k}$ and through an $N$-element RIS, with the BS--RIS channel $\mathbf G$ and the RIS--user channel $\mathbf h_{r,k}$. The reflection coefficients $\beta_ne^{j\theta_n}$ of the elements form the diagonal matrix $\boldsymbol\Theta$, and the received signal is
\begin{equation}
y_k=\bigl(\mathbf h_{d,k}^{\mathsf H}+\mathbf h_{r,k}^{\mathsf H}\boldsymbol\Theta\mathbf G\bigr)\mathbf x+n_k ,
\label{eq:ris_model}
\end{equation}
where $\mathbf x$ is the transmitted vector and $n_k$ is the noise~\cite{wu2019intelligent,wu2021intelligent}. The effective channel is linear in $\boldsymbol\Theta$, which makes the surface a controllable beamformer placed in the channel. Ideal hardware models assume unit amplitude and continuous phase. Practical models instead impose discrete phase levels~\cite{wu2020beamforming} or a phase-dependent amplitude~\cite{abeywickrama2020intelligent}, and EM-consistent models add mutual coupling between elements~\cite{gradoni2021end,direnzo2022communication}. With ideal phases and a single-antenna BS, the $N$ reflected paths add coherently, and the received power grows with $N^2$~\cite{wu2019intelligent,basar2019wireless}. {In the far field}, however, this $N^2$ gain is multiplied by the product of two path losses.

\begin{figure}[!t]
\centering
\resizebox{\columnwidth}{!}{\ifusetikzsources\input{figures/fig_ris_pathloss}\else\includegraphics{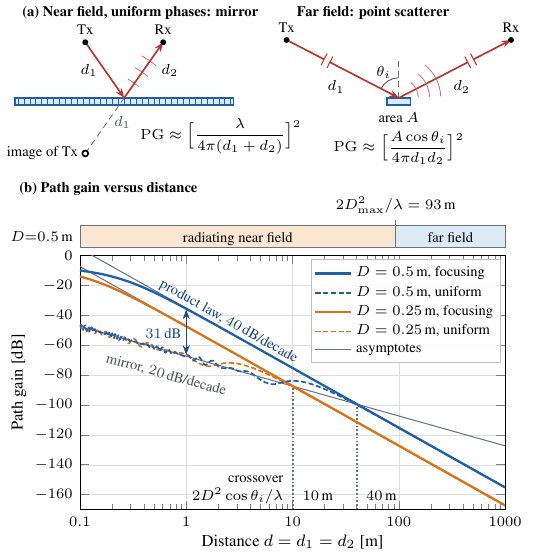}\fi}
\caption{Path loss of an RIS-aided link. (a) {When the terminals are close to an electrically large surface that acts as a uniform (anomalous) mirror}, the receiver (Rx) sees the image of the transmitter (Tx), and the path gain (PG) depends on $d_1+d_2${~\cite{danufane2021path}}. Far away, a point scatterer of area $A$ gives a PG that depends on $d_1d_2$~\cite{ozdogan2020intelligent,ellingson2021path}. (b) PG of uniform and focusing squares of side $D$ versus $d=d_1=d_2$ at $28$\,GHz and $\theta_i=\theta_r=30^\circ$. The top strip shows field regions for $D=0.5$\,m ($D_{\max}=\sqrt{2}D$).}
\label{fig:ris_pathloss}
\end{figure}

A plate-scatterer model~\cite{ozdogan2020intelligent} and measurement-validated path-loss models~\cite{tang2021wireless} quantified this {effect}. The mirror and scatterer regimes of a large surface~\cite{ellingson2021path} follow from the first Fresnel zone~\cite{bucheligarcia2020reconfigurable}. Near a large, uniformly configured surface (\figref{fig:ris_pathloss}(a)), the receiver sees the image of the transmitter, with the free-space path gain over the unfolded path $d_1+d_2$, where $d_1$ and $d_2$ are the surface--terminal distances. {This sum-distance law is asymptotic and holds only under specific conditions~\cite{danufane2021path}. The terminals must be close to an electrically large surface that acts as an anomalous mirror, such that the reflection point lies well inside the surface and the received power does not depend on the surface size. A focusing surface follows a different law, and in general the path loss depends on the surface size and on the distances.} Far away, a surface of area $A$ acts as a point scatterer, and the path gain follows the product law $[A\cos\theta_i/(4\pi d_1d_2)]^2$. For a square of side $D$ and $d_1=d_2=d$, the two laws cross at $d\approx2D^2\cos\theta_i/\lambda$, which is about $10$ and $40$\,m for $D=0.25$ and $0.5$\,m, respectively, at $28$\,GHz and $\theta_i=30^\circ$ (\figref{fig:ris_pathloss}(b)). Many indoor mmWave links thus lie in the mirror regime, where the product law overestimates the path gain of the uniform surface. This gain decays by $20$ instead of $40$\,dB per decade. With a focusing configuration, in which each element cancels the propagation phase of its own path, the path gain follows the product law even in this regime{, as long as the distances exceed the surface size}. At $1$\,m, the focusing $0.5$\,m surface outperforms the uniform one by $31$\,dB~\cite{bucheligarcia2020reconfigurable,bjornson2020power}. {Compared with a relay}, a nearly passive RIS has no RF chain, operates in full duplex and does not amplify noise~\cite{direnzo2020reconfigurable}. {A sufficiently large RIS, with hundreds to thousands of elements depending on the geometry, outperforms a decode-and-forward relay in rate}~\cite{bjornson2020intelligent}.

\subsection{Beamforming, Resource Allocation and CSI Estimation}
The first optimization problem in the field was the joint design of the BS precoder and the RIS phases for minimum transmit power under quality-of-service constraints~\cite{wu2019intelligent}. Because the unit-modulus constraint is non-convex, early solutions used semidefinite relaxation and alternating optimization~\cite{wu2019intelligent}. Later work applied fractional programming~\cite{guo2020weighted}, manifold optimization, successive convex approximation and deep reinforcement learning~\cite{huang2020reconfigurable}. Energy efficiency also emerged as a design objective~\cite{huang2019reconfigurable}. Resource allocation became an active research area because an RIS couples the power, antenna and scheduling decisions of all users. The dissertation in~\cite{jalali2024resource} covered energy-efficient resource allocation with antenna selection in multicell downlinks~\cite{rezaei2022energy}, power-efficient finite-blocklength transmission~\cite{jalali2022power}, energy-efficient admission control for IoT users~\cite{jalali2023irs}, energy-efficient ultra-reliable low-latency communications (URLLC)~\cite{jalali2023toward}, mobile edge computing (MEC)~\cite{jalali2023joint} and the merit of active surfaces at mmWave frequencies~\cite{jalali2023active}. It also studied RIS placement for indoor mmWave virtual reality~\cite{jalali2024location}, location-based real-time configuration for mmWave sensing and communication~\cite{lemic2024location,amat2023real} and optical IRSs in cell-free networks~\cite{jalali2025placement}. It built on earlier work on simultaneous wireless information and power transfer (SWIPT), non-orthogonal multiple access (NOMA), antenna selection and device-to-device links~\cite{jalali2020optimal,jalali2020antenna,jalali2020resource,bayat2021optimal,jalali2023power}. Another dissertation~\cite{darabi2024resource} addressed enhanced mobile broadband (eMBB) and URLLC users with IRS-aided designs, among them an active IRS that assists rate-splitting multiple access (RSMA)~\cite{darabi2023active} and a phase-shift codebook for STAR-RISs~\cite{darabi2025efficient}. These studies show that placement and resource allocation matter as much as the phase configuration.

{All these designs require CSI. Because most RISs do not transmit or receive pilots and their cascaded channels have $MN$ coefficients per user, channel estimation became a research area in its own right~\cite{pan2022overview}.} Channel estimation evolved from ON/OFF element switching and orthogonal reflection patterns to methods that exploit mmWave sparsity or the BS--RIS channel common to all users~\cite{zheng2022survey,iddref,icce}. {Two-timescale designs configure the surface from statistical CSI~\cite{zhi2023two}, and self-configuring surfaces acquire the required information locally, without a control channel from the BS~\cite{albanese2022marisa,chen2025integrated}.} \revtwo{Inspired by optical holography, the self-controlled RIS of~\cite{zhu2025self} records the interference of the BS and user signals with a power detector in each element and steers its beam without a control link.} The entire configuration cycle must fit within the coherence time, which favors codebooks, beam training and geometry-based designs as surfaces grow.

\subsection{Deployment and Mounting Architectures}\label{sec:placement}
The product law favors a surface near one end of the link, where $d_1d_2$ is smallest~\cite{wu2021intelligent}. For a $50$\,m BS--user link, this position yields more than $15$\,dB over the midpoint at a lateral offset of $2$\,m, but only about $3$\,dB at $10$\,m. Close to either end, the far-field law no longer holds, and the gain saturates~\cite{bjornson2020power} (\figref{fig:ris_pathloss}(b)). A uniform configuration or a far-field codebook stays near the mirror level within about $A\cos\theta_i/\lambda$ of the nearer end, $20$\,m for the $0.5$\,m square, and gains little from moving closer.

\begin{figure*}[!t]
\centering
\resizebox{\textwidth}{!}{\ifusetikzsources\input{figures/fig_mounting_ris}\else\includegraphics{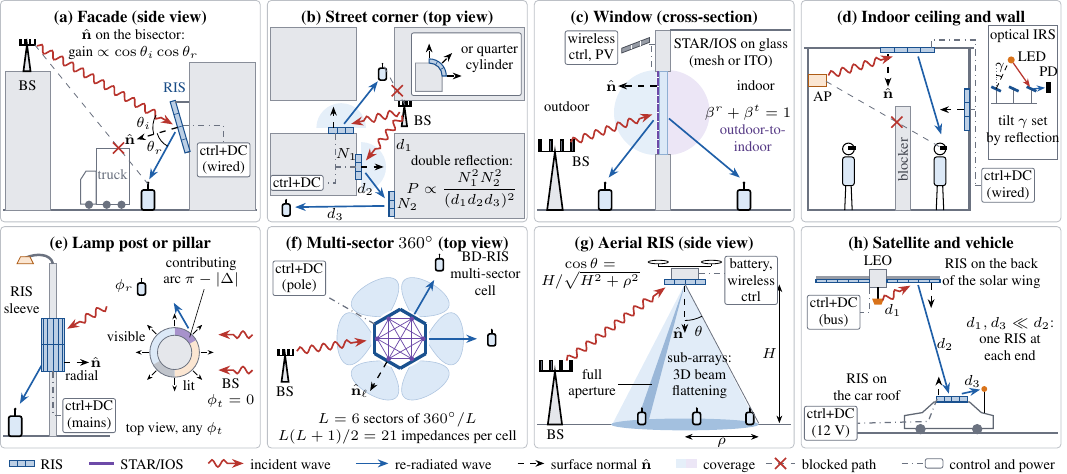}\fi}
\caption{Mounting architectures of environment-side surfaces. (a) Facade RIS with its normal bisects the directions toward the BS and a user behind a truck. (b) Street corner with two facets or a quarter cylinder, and a double-reflection path. (c) Window STAR-RIS or IOS of metal mesh or indium tin oxide (ITO), with a photovoltaic (PV) panel. (d) Indoor ceiling and wall RISs and an optical IRS (inset). (e) Cylindrical sleeve on a lamp post. (f) Multi-sector BD-RIS with $L=6$ faces. (g) Aerial RIS where the sub-arrays flatten the beam. (h) RISs on a satellite and a car roof.}
\label{fig:mounting_ris}
\end{figure*}

In the mounting architectures of \figref{fig:mounting_ris}, a surface fed over the air helps a link only if it sees both ends, directly or through another surface. The far-field power of the reflected link scales as $\cos\theta_i\cos\theta_r$, which peaks when the surface normal bisects the directions toward the BS and the user~\cite{tang2021wireless} (\figref{fig:mounting_ris}(a)). Where no single surface sees both ends, two surfaces of $N_1$ and $N_2$ elements form a double-reflection path (\figref{fig:mounting_ris}(b)), with received power scaling as $N_1^2N_2^2/(d_1d_2d_3)^2$ for hop lengths $d_1$ to $d_3$~\cite{zheng2022intelligent}. A STAR-RIS or IOS in a window reflects part of the wave outdoors and transmits the rest indoors~\cite{liu2021star,zhang2022intelligenta} (\figref{fig:mounting_ris}(c)). In \figref{fig:mounting_ris}(d), a ceiling RIS reaches virtual-reality users hidden from the access point (AP). Optical IRSs often steer light from a light-emitting diode (LED) to a photodetector (PD) by tilting mirrors~\cite{aboagye2023ris}. Because incoherent light adds in power, the received optical power grows as $N$ rather than $N^2$. A cylindrical sleeve on a lamp post trades peak gain for rotation invariance~\cite{pepe2026conformal} (\figref{fig:mounting_ris}(e) and \secref{sec:conformal}). A multi-sector BD-RIS covers $360^\circ$ with $L$ faces at the cost of $L(L+1)/2$ tunable impedances per cell~\cite{li2023beyondb} (\figref{fig:mounting_ris}(f)). Aerial surfaces offer line of sight and mobility, and sub-arrays flatten their beam~\cite{lu2020aerial} (\figref{fig:mounting_ris}(g)). With surfaces on a low-Earth-orbit (LEO) satellite and on a car roof, the link incurs only one long-range path loss~\cite{zheng2022intelligent} (\figref{fig:mounting_ris}(h)).

{The placement problem changes character for an RHS, which is itself the transceiver antenna.} Its design variables are the size, position and orientation of the transceiver, as in the joint design of holographic beamforming and three-dimensional UAV placement~\cite{sheemar2025joint}. Shape-adaptive surfaces add the geometry of the radiating aperture~\cite{jalali2025shape}.

\subsection{Applications and Early Prototypes}
RISs have also been studied for physical-layer security, NOMA, SWIPT, URLLC, MEC, sensing and localization, and for vehicular, UAV, satellite, THz and optical links. Many of these use cases reappear in \secref{sec:applications}. Early hardware ranged from 256-element 1-bit RIS prototypes at sub-6\,GHz and mmWave frequencies~\cite{dai2020reconfigurable} to an 1100-element RIS at $5.8$\,GHz evaluated in field trials~\cite{pei2021ris}. \secref{sec:prototypes} compares these platforms with later IOS, DMA and RHS prototypes.

\textit{Lessons learned:} {RIS research produced a mature toolbox and opened four directions in which the early concepts have since been generalized. Active RISs and surfaces placed inside the transmitter address the path loss of the cascaded link. STAR-RISs, IOSs and multi-sector mounts extend coverage to the full space. BD-RISs and SIMs go beyond the diagonal phase-only response. Sensing surfaces, low-overhead estimation and transceiver-side surfaces such as DMA and RHS reduce the CSI and control overhead.} \secref{sec:variants} reviews these new forms.

\section{Beyond Conventional RIS: A Taxonomy of Programmable Surfaces}\label{sec:variants}

\begin{figure*}[!t]
\centering
\resizebox{\textwidth}{!}{\ifusetikzsources\input{figures/fig_variants}\else\includegraphics{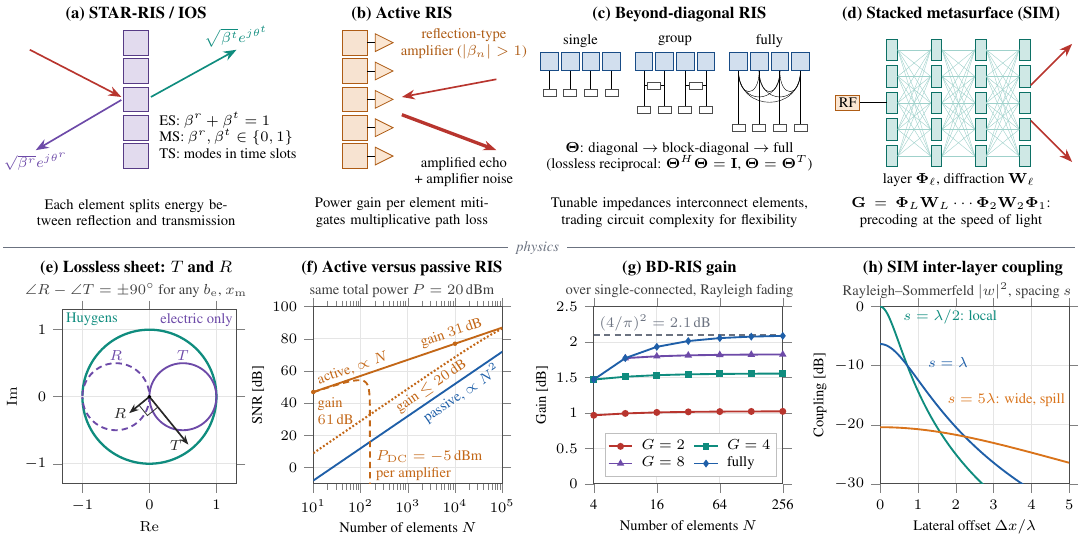}\fi}
\caption{Four RIS variants (top) and their physics (bottom). (a) STAR-RIS/IOS under energy-splitting (ES), mode-switching (MS) or time-switching (TS) protocols. (b) Active RIS with reflection-type amplifiers. (c) BD-RIS with single-, group- or fully connected networks. (d) SIM with cascaded layers. (e) Transmission $T$ (solid) and reflection $R$ (dashed) of lossless electric-only and Huygens' sheets versus susceptance $b_{\mathrm{e}}$ and reactance $x_{\mathrm{m}}$. (f) Signal-to-noise ratio of passive and active RISs with equal total power~\cite{long2021active,zhang2023active}. (g) Gain of BD-RISs (group size $G$) over a single-connected RIS in Rayleigh fading~\cite{shen2022modeling}. (h) Coupling $|w|^2$ between adjacent SIM layers versus lateral offset~\cite{an2023stackeda}.}
\label{fig:variants}
\end{figure*}

{The research directions identified in \secref{sec:ris_era} led to new surface forms.} \emph{Environment-side} surfaces shape the channel between existing transceivers, whereas \emph{transceiver-side} surfaces are themselves the radiating aperture of a transmitter or receiver. \figref{fig:variants} shows four of the most studied RIS variants and their physics, and \tabref{tab:variants} compares all surface families.

\begin{table*}[!t]
\centering
\caption{Qualitative Comparison of Programmable-Surface Families}
\label{tab:variants}
\footnotesize
\renewcommand{\arraystretch}{1.12}
\begin{tabularx}{\textwidth}{@{}p{2.2cm}p{1.9cm}p{1.7cm}p{1.6cm}p{2.0cm}X@{}}
\toprule
\textbf{Family} & \textbf{Role and mode} & \textbf{Power} & \textbf{RF chains} & \textbf{Main benefit} & \textbf{Main challenge} \\
\midrule
RIS~\cite{wu2019intelligent,direnzo2020smart} & Environment, reflect & Near-passive & 0 at surface & Low-cost coverage around blockage & {Cascaded path loss, CSI acquisition}, half-space coverage \\
STAR-RIS/IOS~\cite{liu2021star,zhang2022intelligenta} & Environment, reflect + transmit & Near-passive & 0 & Full-space coverage & Coupled transmission and reflection phases, power split \\
Active RIS~\cite{long2021active,zhang2023active} & Environment, reflect & Active amplifiers & 0 & Counteracts double path loss & Noise and power consumption \\
BD-RIS~\cite{shen2022modeling,li2023beyonda} & Environment, reflect/transmit & Near-passive & 0 & {Non-diagonal response, gains with mutual coupling} & Circuit complexity, optimization \\
SIM~\cite{an2023stackeda} & Environment or transceiver & Near-passive layers & Few & Wave-domain precoding & {Insertion and inter-layer losses,} training \\
Hybrid sensing RIS~\cite{alamzadeh2021reconfigurable} & Environment & Few receive chains & Few & Local CSI acquisition & Extra hardware \\
RIS-based transmitter~\cite{tang2020mimo,tang2020wireless} & Transceiver, space-fed & Low & 1--few & Single-RF MIMO & Spillover, {feed distance} \\
DMA~\cite{shlezinger2021dynamic,smith2017analysis} & Transceiver, guided & Low & Few & Compact, low-cost aperture & Lorentzian weights, guide loss \\
RHS~\cite{deng2021reconfigurable,deng2021reconfigurableb} & Transceiver, guided (leaky) {or wireless feed} & Low & Few & Holographic beams, ultra-thin, scalable & Amplitude-only control, feed coupling \\
Fluid, movable, pinching~\cite{wong2021fluid,zhu2023movable,ding2024flexible} & Transceiver & Varies & Few & Spatial diversity by repositioning & Mechanical or switching speed \\
\bottomrule
\end{tabularx}
\end{table*}

\subsection{STAR-RIS and Intelligent Omni-Surfaces}
{A reflecting RIS serves the half-space in front of it.} The IOS of~\cite{zhang2020beyond,zhang2022intelligenta} serves users on both sides with elements that simultaneously reflect and refract the incident wave. \revtwo{A $640$-element IOS prototype at $3.6$\,GHz served users on both sides of the surface~\cite{zhang2022intelligent}, and a frequency-selective IOS whose sub-bands either reflect or transmit demonstrated full-space links multiplexed in frequency, space and time~\cite{hou2026multi}.} The STAR-RIS was introduced independently in~\cite{liu2021star}, and the work in~\cite{mu2022simultaneously} defined its three operating protocols (\figref{fig:variants}(a)).

The transmitted and reflected phases of a passive lossless element are coupled~\cite{xu2022star} because a thin sheet of electric currents radiates the same field toward both sides~\cite{holloway2012overview}. This field forms the reflected wave on the incident side and adds to the incident wave on the far side, which gives $T=1+R$, with $R$ the reflection coefficient $\Gamma$ of \secref{sec:circuit} (\figref{fig:variants}(e)). Energy conservation then confines $T$ to the circle $|T-1/2|=1/2$, and the transmission phase stays within $\pm90^\circ$. Adding a matched magnetic current cancels the backward field, and the resulting Huygens' element transmits with unit amplitude and any phase~\cite{glybovski2016metasurfaces}. A partially matched element splits the power, but its two phases stay exactly $\pm90^\circ$ apart if it is lossless, reciprocal and symmetric about its plane~\cite{xu2022star}. Independent phases require enough tuning devices together with lossy, active~\cite{xu2022star} or bianisotropic~\cite{asadchy2016perfect} elements. For large STAR-RISs in downlink URLLC, a phase-shift codebook that accounts for this coupling was used to jointly optimize the beamformers and the phase shifts so as to maximize the number of admitted URLLC users, and it outperformed existing designs~\cite{darabi2025efficient}.

\subsection{Active RIS}
To counteract the double path loss, active RISs equip each element with a reflection-type amplifier such that $|\beta_n|>1$ (\figref{fig:variants}(b))~\cite{long2021active,zhang2023active}. These amplifiers, however, add thermal noise and consume power in proportion to their gain. The authors of~\cite{zhang2023active} showed with a model and a prototype that, under the same total power budget, an active RIS can outperform a passive one by a large margin when the direct link is strong. Because the amplifier noise crosses only the second hop, the signal-to-noise ratio (SNR) is limited by the weaker hop instead of the product of the path losses, as in an amplify-and-forward relay. With a fixed amplifier output power, the per-element gain $|\beta_n|^2$ falls as $1/N$, and the SNR grows only linearly with $N$, compared with $N^2$ for a passive surface. In \figref{fig:variants}(f), the active RIS nevertheless leads by about $50$\,dB for $N\le100$. This lead requires per-element gains above $50$\,dB, whereas the prototype element of~\cite{zhang2023active} reached slightly more than $25$\,dB. Under a realistic gain limit, the active RIS acts as a passive one with a fixed extra gain and again {experiences} the double path loss. The static bias power of the amplifiers causes the SNR to peak at a moderate $N$, which favors small active surfaces~\cite{you2021wireless}. At mmWave frequencies, neither active nor passive RIS dominates everywhere, and the outcome depends on the user distribution, the number of elements and the power budget~\cite{jalali2023active}. Active RISs have also been combined with RSMA in downlink URLLC. The common stream of RSMA must be decoded by all users, so its rate is set by the weakest user, and an active RIS can raise this rate at the price of extra power. In a design that minimized the combined power of the BS and the active RIS under URLLC constraints, active-RIS-aided RSMA consumed less power than its space division multiple access (SDMA) counterpart~\cite{darabi2023active}. A dual active--passive design for energy-efficient eMBB transmission was also explored~\cite{darabi2024resource}.

\subsection{Beyond-Diagonal RIS and Stacked Intelligent Metasurfaces}
A conventional RIS connects each element to its own tunable load, which makes the scattering matrix diagonal. The authors of~\cite{shen2022modeling} modeled RISs with multiport network theory and proposed connecting the ports of different elements through a reconfigurable impedance network. The resulting BD-RIS has a block-diagonal (group-connected) or full (fully connected) scattering matrix, which remains unitary and symmetric for a lossless reciprocal network (\figref{fig:variants}(c))~\cite{li2023beyonda}. A single-connected RIS can only co-phase the reflected paths, whereas a network lets one element re-radiate the power captured by another, as in maximum-ratio combining and transmission. Co-phasing collects only $\pi/4$ of the maximum-ratio power in Rayleigh fading, and a single-connected RIS incurs this loss on each hop. In a single-antenna link, a fully connected BD-RIS therefore gains up to $(4/\pi)^2$, about $2.1$\,dB, and groups of four to eight elements obtain most of this gain (\figref{fig:variants} (g))~\cite{shen2022modeling}. {This gain relies on independent Rayleigh fading, which gives unequal element amplitudes and vanishes in line-of-sight channels with equal amplitudes.} {Under physically meaningful channel models, BD-RIS offers performance gains over a conventional RIS only when the mutual coupling between unit cells is taken into account, and the gain grows with the coupling~\cite{li2024beyond}. Without mutual coupling, there is no compelling reason to prefer BD-RIS over conventional architectures. In wave-domain computing, however, BD-RIS is useful for realizing signal transformations with a non-diagonal response, similar to those of a SIM~\cite{nerini2024physically}.}

The SIM of~\cite{an2023stackeda} separates several transmissive layers by short free-space gaps (\figref{fig:variants}(d)). The cascade of layer responses and inter-layer diffraction implements a matrix transformation directly on the wave, which enables precoding and combining with few RF chains. \revtwo{An experimental SIM built from stacked 1-bit transmissive layers demonstrated multi-user ISAC~\cite{wang2024multi}.} {The insertion losses of the layers are, however, a critical consideration. A multiport network model that accounts for them, together with return losses and mutual coupling, was validated by full-wave simulations for cells based on a commercial phase shifter with an insertion loss of about $18$\,dB at $28$\,GHz~\cite{pettanice2026modeling}. As in active RISs, active cells with power gain can compensate for the attenuation between layers, at the cost of additional noise and of a power consumption that grows with the number of active cells~\cite{abrardo2026from}.} In the Rayleigh--Sommerfeld model, the spot each element illuminates on the next layer widens in proportion to the layer spacing $s$ (\figref{fig:variants}(h)). Close spacing therefore needs more layers to mix distant elements, whereas wide spacing costs about $6$\,dB of coupling between facing elements per doubling of $s$. The spacing trades the number of layers against diffraction loss, and for a fixed thickness the fitting accuracy and capacity saturate after a few layers~\cite{an2023stackeda}. SIM and RHS are complementary: a SIM processes an incident wave through many layers, whereas an RHS synthesizes one from a guided reference with a single layer.

\subsection{Sensing Surfaces, Transceiver-Side Apertures and  Antennas}
The hybrid RIS of~\cite{alamzadeh2021reconfigurable} couples a small fraction of the impinging power to receive chains for channel estimation at the surface. The RIS-based transmitters of~\cite{tang2020mimo,tang2020wireless} modulate the carrier reflected by a programmable metasurface next to a feed and thereby realize MIMO transmission with a single RF chain. {These direct precursors of the RHS are not subject to the second path loss. Their free-space feed requires a focal distance, and part of its power spills past the aperture.}

\begin{figure}[!t]
\centering
\resizebox{\columnwidth}{!}{\ifusetikzsources\input{figures/fig_feeding}\else\includegraphics{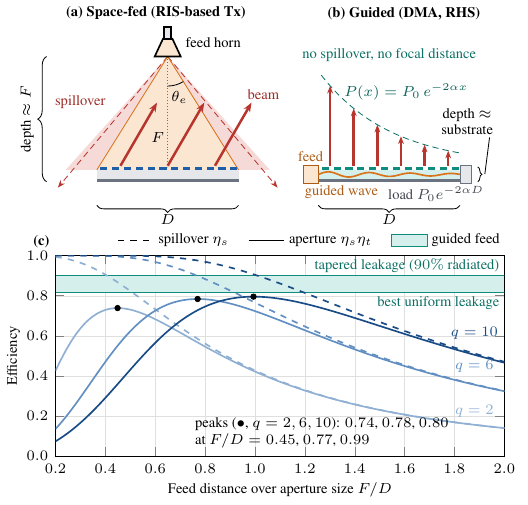}\fi}
\caption{Space-fed versus guided feeding of an aperture of size $D$. (a) RIS-based transmitter: a horn at focal distance $F$ illuminates the surface, and power beyond the edge angle $\theta_e$ spills past it. (b) DMA or RHS: the elements leak the guided wave. (c) Spillover efficiency $\eta_s$ (dashed) and aperture efficiency $\eta_s\eta_t$ (solid, taper efficiency $\eta_t$) versus $F/D$ for feed patterns $\cos^q\theta$~\cite{huang2008reflectarray}. Band: guided feed, uniform to tapered leakage. Lossless model.}
\label{fig:feeding}
\end{figure}

In \figref{fig:feeding}(a), a feed at focal distance $F$ illuminates an aperture of size $D$. A close feed tapers the illumination toward the edges, whereas a distant feed spills more power past them. For feed patterns $\cos^q\theta$ with $q=2$ to $10$, the optimum of this spillover--taper trade-off~\cite{huang2008reflectarray} lets $9\%$ to $13\%$ of the feed power miss the surface and yields an aperture efficiency of $0.74$ to $0.80$ at $F\approx0.45D$ to $1.0D$ (\figref{fig:feeding}(c)). A $D=16\lambda$ transmitter at $28$\,GHz is thus $8$ to $17$\,cm deep.

A guided feed has neither a focal distance nor spillover. The resulting transmitter is as thin as its substrate and, in a lossless guide, loses only the power $P_0e^{-2\alpha D}$ that reaches the end load, for input power $P_0$ and uniform leakage constant $\alpha$ (\figref{fig:feeding}(b)). Uniform leakage trades this residual power against weak illumination far from the feed~\cite{jackson2012leaky}, and its aperture efficiency peaks at $0.81$. A guided surface, however, feeds its elements in series and can therefore leak weakly near the feed and strongly near the end, illuminating the aperture uniformly without discarding power~\cite{fong2010scalar}. An RHS programs this profile electronically, and its tapered hologram (\secref{sec:leaky_wave}) reaches $0.90$. Because losses and quantization lower these values for both feeds, the decisive advantages of the guided feed are structural: no spillover and a depth that does not grow with the aperture, although its guide loss does. {Wireless feeding nevertheless remains attractive. A wireless RHS, fed over the air by nearby antennas, offers large energy-efficiency gains over fully digital beamforming with fewer RF chains, mainly at low to moderate transmit power~\cite{fotock2026energy}.}

A DMA loads microstrips or waveguides with tunable metamaterial elements that each couple part of the guided wave into free space~\cite{smith2017analysis,shlezinger2021dynamic}. Because each element is a resonator, its tunable weight is constrained to a Lorentzian-shaped curve in the complex plane. DMAs can nevertheless approach the performance of fully digital massive MIMO arrays with far fewer RF chains~\cite{shlezinger2021dynamic}. The RHS~\cite{deng2021reconfigurable,deng2021reconfigurableb} belongs to the same transceiver-side class. Its edge feeds launch a reference surface wave into the substrate, and its elements control only the \emph{amplitude} of the leaked radiation according to the holographic principle of \secref{sec:holo_principle}. This design yields a simple element, uses a mature printed-circuit-board process and cleanly separates a small digital beamformer from a large holographic aperture (\secref{sec:rhs_principles}).

Related reconfigurable-antenna paradigms add spatial flexibility by \emph{moving} the radiators instead of \emph{tuning} fixed ones, as in fluid~\cite{wong2021fluid} and movable~\cite{zhu2023movable} antennas. Pinching antennas, which activate radiation points along a dielectric waveguide~\cite{ding2024flexible}, are relevant to the RHS because they also radiate from a guided wave.

\subsection{Conformal, Flexible and Shape-Adaptive Surfaces}\label{sec:conformal}
Deployments on vehicles, UAVs and curved facades call for conformal surfaces. Cylindrical RISs on lamp posts and around UAV fuselages were envisioned in~\cite{pepe2026conformal}, where full-wave simulations showed that even 1-bit elements form directive beams. \revtwo{Space-time coding was extended to cylindrical surfaces, and a segmented X-band prototype steered and shaped beams at several frequencies~\cite{pepe2026space}.} The unknown curvature of an RIS on a column or a facade was learned from sparse power measurements in~\cite{delbari2026flexible}. The bendable programmable metasurface of~\cite{li2025flexible} sensed its deformation and reprogrammed its elements to keep its beam.

\begin{figure*}[!t]
\centering
\resizebox{\textwidth}{!}{\ifusetikzsources\input{figures/fig_conformal}\else\includegraphics{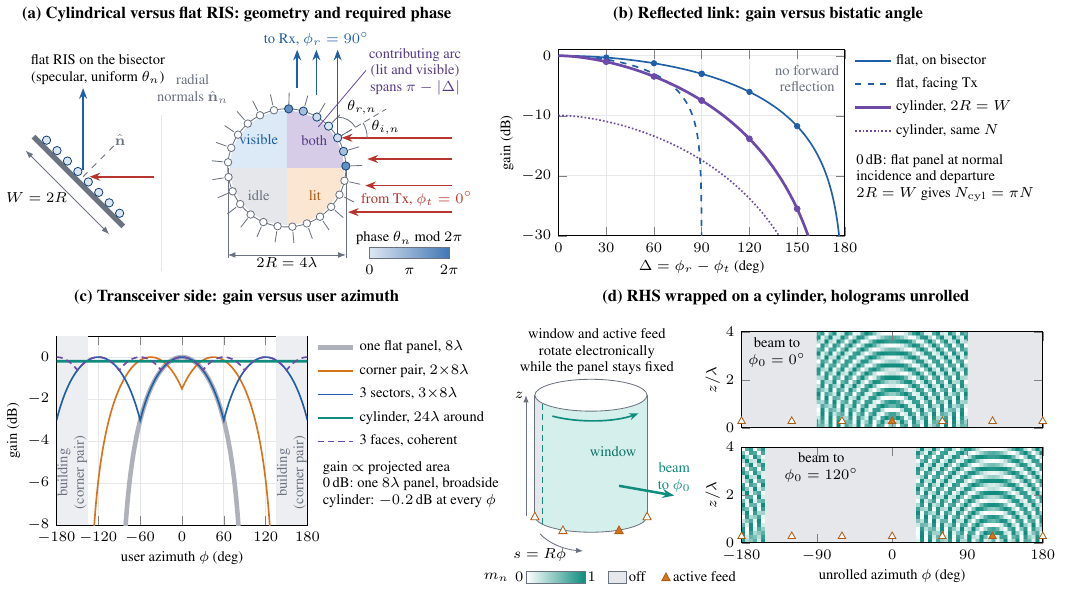}\fi}
\caption{Physics of cylindrical surfaces. (a) A cylindrical RIS (radius $R=2\lambda$, 25 elements) and a flat RIS of width $W=2R$ on the bisector, both redirecting a plane wave from $\phi_t=0^\circ$ toward $\phi_r=90^\circ$. Filled elements, colored by phase $\theta_n$, are lit and visible. (b) Reflected-link gain versus bistatic angle $\Delta$ for flat panels and cylinders. (c) Transceiver-side gain versus user azimuth for one panel, a corner pair, three sectors used independently or coherently and a cylinder. (d) RHS on a cylinder fed by six point feeds, with its pattern $m_n$ unrolled for beams toward $\phi_0=0^\circ$ and $120^\circ$.}
\label{fig:conformal}
\end{figure*}

Curving a reflecting surface has three effects (\figref{fig:conformal}(a)). First, each element sees its own angles of incidence and departure. Second, only the elements that are both lit and visible to the receiver contribute~\cite{pepe2026conformal,lin2025channel}. Their arc spans $\pi-|\Delta|$, where $\Delta=\phi_r-\phi_t$ is the bistatic angle. Only 7 of the 25 elements therefore contribute at $\Delta=90^\circ$. Third, co-phasing these elements at azimuths $\phi_n$ requires $\theta_n=-k_0R[\cos(\phi_n-\phi_t)+\cos(\phi_n-\phi_r)]$ up to a constant, instead of the linear ramp of~\eqref{eq:snell}~\cite{mizmizi2023conformal,pepe2026conformal}. Without this compensation, the cylinder acts as a convex mirror and loses about $6$\,dB at $\Delta=90^\circ$ for $R=2\lambda$.

With a $\cos\theta$ element power pattern~\cite{tang2021wireless}, a flat panel of the same width $W=2R$ turned to the bisector outperforms the cylinder at every $\Delta>0$, by $4.5$\,dB at $\Delta=90^\circ$, because the arc of the cylinder shrinks with $\Delta$ (\figref{fig:conformal}(b)). The panel, however, must be reoriented for each link~\cite{cheng2022ris}, whereas one rotation-invariant sleeve on a pole (\figref{fig:mounting_ris}(e)) serves a BS and users at any azimuth. This invariance requires about $\pi$ times the elements of the flat panel for $2R=W$, and with equal element counts the cylinder is a further $9.9$\,dB ($20\log_{10}\pi$) weaker. Under partial illumination, the cylinder was found preferable for narrow beams and short distances~\cite{cui2023impact}.

On the transceiver side, the gain of an electrically large aperture is proportional to its area projected toward the user (\figref{fig:conformal}(c)). Three independent $120^\circ$ flat sectors lose $3$\,dB at their edges, and two panels on a building corner cover only $270^\circ$. A cylinder of the same total area stays within $0.2$\,dB of the broadside gain of one panel at every azimuth.

A reconfigurable holographic metasurface on a cylinder radiated scanned beams when fed, and it steered, split or diffused an incident wave as a scatterer~\cite{zhang2025conformal}. Wrapping an RHS around a cylinder changes the holographic rule~\eqref{eq:holo_pattern} (\figref{fig:conformal}(d)). A ring of point feeds launches reference waves $\Psi_{\mathrm{ref}}$ along the geodesics of the surface, such that $\angle\Psi_{\mathrm{ref}}=-k_s s_g$ with the geodesic distance $s_g$ from the active feed. The object wave must account for the curvature, and a flat-panel hologram wrapped around the cylinder loses $9.6$\,dB. An electronic window activates only the half facing the user and rotates with the active feed while the panel stays fixed.

Shape-adaptive RHSs, introduced in~\cite{jalali2025shape,jalali2026shape}, follow a different notion of shape. They keep the panel planar, form its \emph{effective} aperture (rectangular, L- or U-shaped, diagonal or striped) electronically by switching which elements radiate and choose this shape jointly with the beamformers. Physical reshaping and electronic shape adaptation are complementary, and \secref{sec:shape} treats the latter in depth.

\textit{Lessons learned:} {Each family generalizes the conventional RIS in one direction.} STAR-RIS/IOS widens coverage, and active RIS counteracts the double path loss. BD-RIS and SIM realize more general wave transformations. Hybrid surfaces ease CSI acquisition, which remains a key task, and the exploitation of channel codes is still limited for most surfaces~\cite{iddref,icce}. Curvature provides uniform azimuthal coverage, not gain. Transceiver-side metasurfaces remove the second path loss, and among them the RHS is distinguished by its amplitude-only holographic design.

\section{Reconfigurable Holographic Surfaces: Principles and Hardware}\label{sec:rhs_principles}

\subsection{From RIS to RHS: Concept and Structure}
{The lessons of \secref{sec:ris_era} also suggest a complementary placement of the metasurface,} where the wave is strongest, namely \emph{at the transmitter}. RIS-based transmitters realized this idea with a nearby feed horn~\cite{tang2020mimo,tang2020wireless}. Holographic metasurface antennas, developed for satellite terminals and radar~\cite{farhat1980holographically,sievenpiper2005holographic,fong2010scalar} and adopted by commercial flat-panel terminals and mmWave beamformers~\cite{kymeta2019metamaterial,pivotal2019holographic}, instead guide the feed wave \emph{inside} the surface and allow the elements to leak it into free space{, which avoids spillover and keeps the transmitter thin (\figref{fig:feeding})}. The RHS brings this technology into the communication-theoretic framework of RIS. Its elements are programmed by a controller, its holographic pattern is co-designed with a digital precoder and it serves multiple users~\cite{deng2021reconfigurable,deng2021reconfigurableb,deng2022reconfigurable}. \revtwo{Space-time holographic metasurface antennas extend the principle to the frequency domain and reconstruct the amplitude, phase and frequency of the radiated wave~\cite{wu2025space}.}

\begin{figure*}[!t]
\centering
\resizebox{\textwidth}{!}{\ifusetikzsources\input{figures/fig_rhs_structure}\else\includegraphics{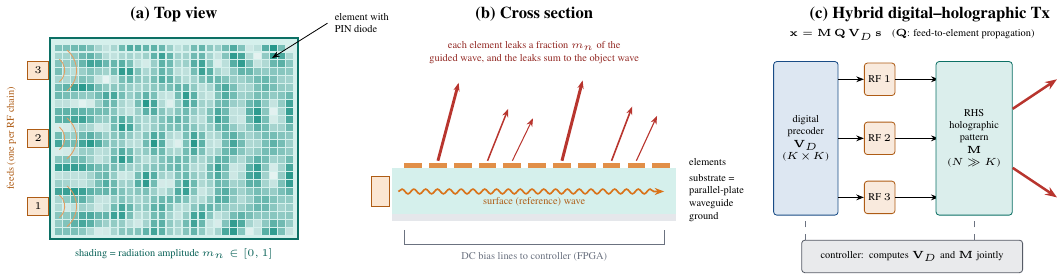}\fi}
\caption{Anatomy of an RHS. (a) Top view: three feeds at the edge launch reference waves, and the shading of each element indicates its radiation amplitude $m_n$ from~\eqref{eq:holo_pattern} for one beam per feed. (b) Cross section: the reference wave travels in the substrate, and each element leaks a programmable fraction into free space. (c) Hybrid digital--holographic transmitter: a $K\times K$ digital precoder feeds $K$ RF chains, and the RHS applies an $N$-element holographic pattern with $N\gg K$.}
\label{fig:rhs_structure}
\end{figure*}

\figref{fig:rhs_structure} shows the three building blocks of an RHS~\cite{deng2021reconfigurable,deng2023reconfigurable}. One or more \emph{feeds}, typically at the edge and each connected to an RF chain, launch a guided surface wave, the \emph{reference wave}, into the substrate. The substrate between the elements and the ground plane forms a parallel-plate or substrate-integrated \emph{waveguide}, in which the reference wave travels with the propagation constant $k_s=\sqrt{\varepsilon_r}\,k_0$, where $\varepsilon_r$ is the effective permittivity. The top layer is a dense array of sub-wavelength \emph{radiation elements}, often $\lambda/4$ to $\lambda/6$ apart, each loaded with one or more PIN diodes. A controller switches the diodes to set how strongly element $n$ couples to the guided wave, that is, its radiation amplitude $m_n\in[0,1]$. The radiated phase is inherited from the reference wave. Because simple diodes and feeds replace phase-shifter networks, the cost and power of an RHS scale much more slowly with the aperture than those of a phased array~\cite{deng2023reconfigurable,deng2023reconfigurableb}.

\subsection{How an RHS Radiates: Guided and Leaky Waves}\label{sec:leaky_wave}
\begin{figure*}[!t]
\centering
\resizebox{\textwidth}{!}{\ifusetikzsources\input{figures/fig_leaky_wave}\else\includegraphics{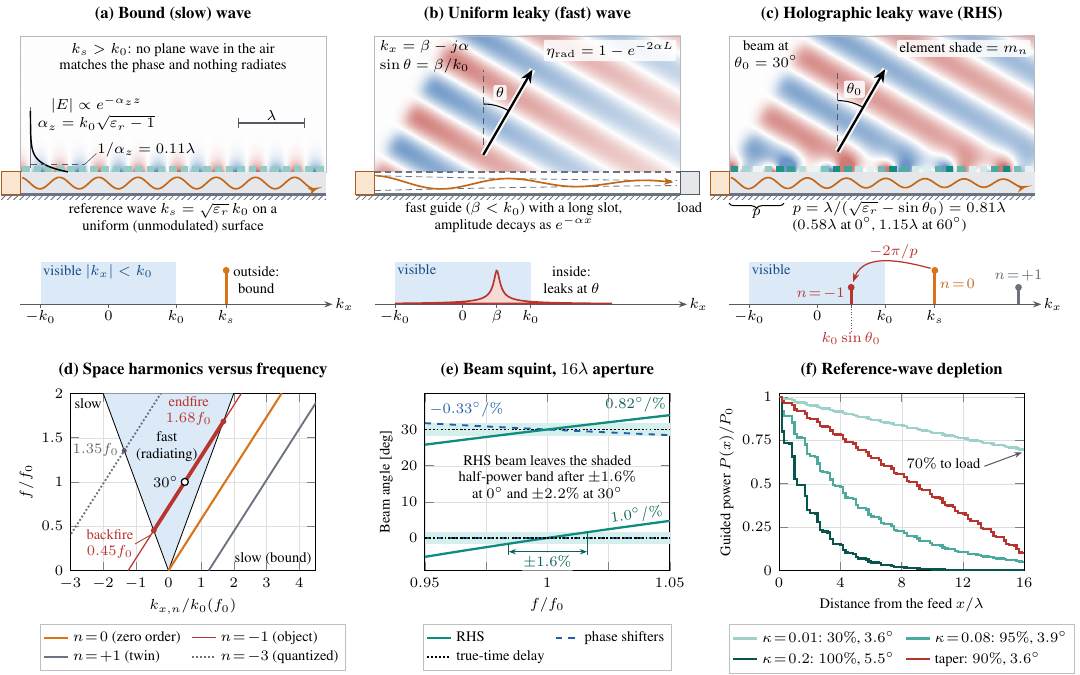}\fi}
\caption{How an RHS radiates ($\varepsilon_r=3$, frequency-independent in (d) and (e)). (a)--(c) Snapshots of $\mathrm{Re}\{E\}$ above strips of their wave-number content (visible range shaded): (a) bound slow reference wave, (b) uniform leaky wave with $\beta<k_0$, (c) RHS with amplitudes $m_n$ of period $p$, where only the $n=-1$ harmonic is visible. (d) Brillouin diagram of a hologram written for $\theta_0=30^\circ$ at $f_0$. (e) Beam squint of a $16\lambda$ aperture steered to $0^\circ$ and $30^\circ$, versus phase shifters and true-time delay. (f) Guided power along a $16\lambda$ RHS for three values of $\kappa$ and a tapered hologram.}
\label{fig:leaky_wave}
\end{figure*}

Leaky-wave theory~\cite{jackson2012leaky} explains why the reference wave crosses the whole surface instead of radiating at the feed, and how amplitude-only elements form a steerable beam (\figref{fig:leaky_wave}). A plane wave that leaves the surface at the angle $\theta$ from broadside varies along it with the wave number $k_x=k_0\sin\theta$. By tangential phase matching, only field components in the \emph{visible range} $|k_x|<k_0$ can radiate. The reference wave, with $k_s>k_0$, is a \emph{slow} wave that stays bound to the surface. Above an open surface, its field falls to $1/e$ within $0.11\lambda$ for $\varepsilon_r=3$ (\figref{fig:leaky_wave}(a)). In a closed guide, the elements inherit the phase $e^{-jk_sx}$, and a spacing below $\lambda/(\sqrt{\varepsilon_r}+1)$ keeps every sampling copy of $k_s$ invisible (\secref{sec:tutorial}). A uniform surface then radiates nothing~\cite{jackson2012leaky} and delivers the reference wave to every element, attenuated only by material and diode losses~\cite{smith2017analysis}.

A \emph{fast} guided wave with phase constant $\beta<k_0$, as in a waveguide with a long slot, instead radiates continuously (\figref{fig:leaky_wave}(b)). This \emph{leaky wave} has the complex wave number $k_x=\beta-j\alpha$~\cite{jackson2012leaky}. Its phase constant sets the beam direction, $\sin\theta\approx\beta/k_0$, and its leakage constant $\alpha$ makes the guided amplitude decay as $e^{-\alpha x}$. A lossless guide of length $L$ thus radiates the fraction $\eta_{\mathrm{rad}}=1-e^{-2\alpha L}$ of its input power.

An RHS keeps its reference wave slow and makes it leak by periodic modulation, an idea that dates back to the sinusoidally modulated reactance surfaces of~\cite{oliner1959guided}. Multiplying $e^{-jk_sx}$ by radiation amplitudes of period $p$, such as the single-beam hologram~\eqref{eq:holo_pattern}, creates \emph{space harmonics} with wave numbers $k_{x,n}=k_s+2\pi n/p$ for integer $n$, just as amplitude modulation of a carrier creates sidebands and a coded RIS creates Floquet orders (\figref{fig:scattering_orders}). To first order, the raised-cosine hologram creates the carrier ($n=0$) and the lower and upper sidebands ($n=-1$ and $+1$), with amplitudes $1/2$, $1/4$ and $1/4$ (\figref{fig:leaky_wave}(c)). Only the lower sideband, the object wave, is shifted into the visible range and radiates toward $\sin\theta_0=k_{x,-1}/k_0$. The beam direction fixes the period, $p=\lambda/(\sqrt{\varepsilon_r}-\sin\theta_0)$, which is $0.81\lambda$ for $\theta_0=30^\circ$ and $\varepsilon_r=3$. An RHS is therefore a periodic leaky-wave antenna with an electronically reconfigurable period. Holographic impedance surfaces~\cite{sievenpiper2005holographic,fong2010scalar} and modulated metasurface antennas for space~\cite{minatti2015modulated} radiate through the same harmonic with a modulation fixed at fabrication, whereas the RHS reprograms it element by element~\cite{deng2021reconfigurableb,deng2023reconfigurable}.

With $p$ fixed while $k_0$ and $k_s$ grow in proportion to frequency, each harmonic is a straight line in the Brillouin diagram of \figref{fig:leaky_wave}(d). The object harmonic of the hologram written for $30^\circ$ at $f_0$ sweeps from backfire at $0.45f_0$ to endfire at $1.68f_0$, although resonant elements and guide dispersion confine a real RHS to a small fraction of this range. The $n=-3$ harmonic of a 1-bit version of this hologram also radiates a spurious beam above $1.35f_0$.

In a link, this frequency dependence causes beam squint (\figref{fig:leaky_wave}(e)). A relative frequency change $\delta$ shifts $\sin\theta$ by about $(\sqrt{\varepsilon_r}-\sin\theta_0)\delta$, compared with $-\sin\theta_0\,\delta$ for phase shifters and zero for true-time delay. Unlike a phased array, an RHS therefore squints even at broadside, by about $1.0^\circ$ per percent of frequency change. The broadside beam of a $16\lambda$ aperture stays within its own half-power beamwidth only over a band of $\pm1.6\%$, about $0.9$\,GHz in total at $28$\,GHz. Wideband designs must account for this squint~\cite{di2021reconfigurable,xu2024near}.

Leakage also sets the aperture efficiency, because the power radiated by one element is taken from the reference wave that the following elements need~\cite{smith2017analysis}. In the depletion model of \figref{fig:leaky_wave}(f), a coupling constant $\kappa$ plays the role of $\alpha$. Weak coupling ($\kappa=0.01$) gives the narrowest beam ($3.6^\circ$), but $70\%$ of the power is absorbed in the terminating load. Strong coupling ($\kappa=0.2$) radiates almost all the power within a few wavelengths, which shrinks the effective aperture and widens the beam to $5.5^\circ$. A tapered hologram, with fringes that couple weakly near the feed and strongly at the far end, radiates $90\%$ of the power with the $3.6^\circ$ beamwidth of an undepleted aperture. Holographic and modulated metasurface antennas control the local leakage through the modulation depth in the same way~\cite{fong2010scalar,minatti2015modulated}.

\subsection{Holographic Beamforming and the Hybrid Architecture}\label{sec:holo_bf}
The beamforming rule follows from the holographic principle of \secref{sec:holo_principle}~\cite{deng2021reconfigurableb}. Let $\Psi_{\mathrm{ref}}(\mathbf r_n)\propto e^{-jk_s\|\mathbf r_n-\mathbf r_f\|}$ be the reference wave at element $n$, located at $\mathbf r_n$, from a feed at $\mathbf r_f$. Let $\Psi_{\mathrm{obj}}(\mathbf r_n)\propto e^{-jk_0\mathbf r_n\cdot\mathbf u(\theta_0,\phi_0)}$ be the object wave, a plane wave toward the target direction $(\theta_0,\phi_0)$ with unit vector $\mathbf u$. Since the elements control only amplitude, the real part of the interference term $\Psi_{\mathrm{obj}}\Psi_{\mathrm{ref}}^{*}$ is shifted and scaled into $[0,1]$:
\begin{equation}
m_n=\frac{1}{2}\Bigl[1+\cos\bigl(\angle\Psi_{\mathrm{obj}}(\mathbf r_n)-\angle\Psi_{\mathrm{ref}}(\mathbf r_n)\bigr)\Bigr].
\label{eq:holo_pattern}
\end{equation}
Element $n$ then radiates $m_n\Psi_{\mathrm{ref}}(\mathbf r_n)$, and expanding the cosine yields three components. A term proportional to $\Psi_{\mathrm{ref}}$ stays guided for $k_s>k_0$, a term proportional to $\Psi_{\mathrm{obj}}$ forms the desired beam and a conjugate term remains invisible when the element spacing satisfies~\eqref{eq:twin_rule}. These components correspond to the direct beam, virtual image and conjugate real image of optical holography and to the carrier and two sidebands of \secref{sec:leaky_wave}. An edge-fed, one-dimensional $16\lambda$ RHS with $\varepsilon_r=3$, $\lambda/5$ spacing and $\theta_0=30^\circ$ forms the same main lobe as an ideal phased array of the same aperture, with comparable sidelobes. Quantizing the amplitudes to ON/OFF (1-bit) preserves the main beam but raises some sidelobes, and a few bits of amplitude resolution usually suffice to approach the continuous-amplitude performance~\cite{hu2022holographic}.

A single holographic pattern forms one beam per feed. To serve $K$ users, the RHS is combined with a $K$-dimensional digital precoder $\mathbf V_D$ in a hybrid architecture (\figref{fig:rhs_structure}(c))~\cite{deng2021reconfigurableb,deng2022reconfigurable}. The radiated signal is $\mathbf x=\mathbf M\mathbf Q\mathbf V_D\mathbf s$, where $\mathbf s$ holds the $K$ data streams, $\mathbf Q$ collects the feed-to-element propagation factors and $\mathbf M=\mathrm{diag}(m_1,\dots,m_N)$ is the amplitude pattern. Compared with the analog stage of a hybrid phased array, this holographic stage is cheaper, lower in power and passive, but restricted to non-negative real amplitudes and to the fixed propagation in $\mathbf Q$. Joint pattern--precoder designs are reviewed in \secref{sec:rhs_design}.

\subsection{Hardware, Mounting and Feeding}
RHS hardware involves several trade-offs~\cite{deng2023reconfigurable,deng2023reconfigurableb,di2024reconfigurable}. A single PIN diode gives ON/OFF control, whereas two or more diodes, or a varactor, give multiple amplitude levels. More feeds allow more independent beams but create mutual coupling and reduce the area available to each reference wave. Dual-polarized holographic apertures double the number of channels per aperture~\cite{yurduseven2017dual}, and tri-polarized holographic MIMO surfaces exploit all three field components in the near field~\cite{wei2023tri}. \revtwo{A dual-polarized 256-element mmWave holographic surface transmitted two streams and was tested in 3GPP-based single-user and multi-user scenarios~\cite{di2025holographic}.} A holographic aperture typically has a lower radiation efficiency than a phased array of the same size.

\begin{figure*}[!t]
\centering
\resizebox{\textwidth}{!}{\ifusetikzsources\input{figures/fig_mounting_rhs}\else\includegraphics{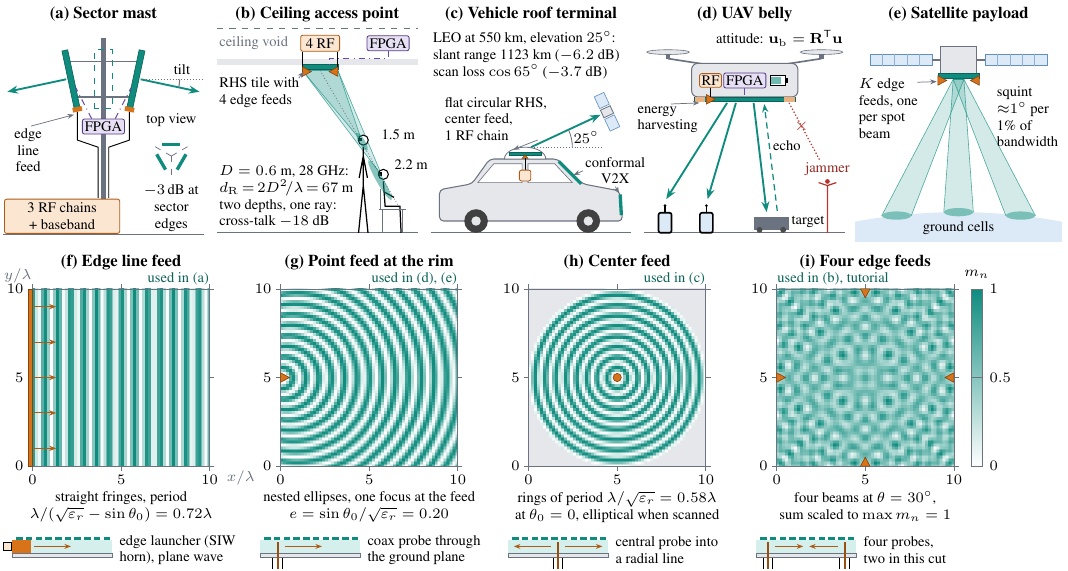}\fi}
\caption{Mounting and feeding an RHS. Top: platforms, feeds in orange. (a) Sector mast with edge-fed downtilted panels. (b) Ceiling access point focusing on two headsets on one ray. (c) Vehicle roof: center-fed circular RHS tracking a satellite, and conformal strips. (d) UAV belly RHS serving users, sensing a target, nulling a jammer and harvesting energy. (e) Satellite payload with one edge feed per spot beam. Bottom: patterns $m_n$ on a $10\lambda\times10\lambda$ aperture ($\lambda/6$ spacing, $\varepsilon_r=3$). (f) Edge line feed and (g) rim probe, both for $\theta_0=20^\circ$. (h) Central probe. (i) Four edge-midpoint probes.}
\label{fig:mounting_rhs}
\end{figure*}

Unlike an RIS, which is illuminated over the air and needs only power and control at its mount (\figref{fig:mounting_ris}), an RHS is the antenna itself. Its platform carries the RF chains, bias lines and power supply, and the RHS is placed for coverage within the weight and power budget of that platform rather than for the two hops of a cascaded link (\secref{sec:placement}). The platform fixes the feeds, which shape the holographic fringes (\figref{fig:mounting_rhs}).

The fringes, where $m_n=1$, are the contours on which the object and reference waves of~\eqref{eq:holo_pattern} are in phase. A line launcher along one edge excites a plane reference wave and writes straight fringes of period $p$ (\figref{fig:mounting_rhs}(f)). A coaxial probe launches a cylindrical wave. With the distance $\rho$, the azimuth $\phi$ and the object phase referred to the feed, the $q$th fringe lies on
\begin{equation}
\rho_q(\phi)=\frac{q\lambda/\sqrt{\varepsilon_r}}{1-e\cos(\phi-\phi_0)},\qquad e=\frac{\sin\theta_0}{\sqrt{\varepsilon_r}},
\label{eq:fringe_conic}
\end{equation}
a conic with one focus at the feed and eccentricity $e$. Because the reference wave is slow, $e<1$ for every beam, and the fringes are nested ellipses spaced more widely toward the beam (\figref{fig:mounting_rhs}(g)). A center feed gives concentric rings for a broadside beam (\figref{fig:mounting_rhs}(h)).

For any feed, the hologram cancels the reference phase, because the radiating term is $\tfrac14|\Psi_{\mathrm{ref}}|e^{j\angle\Psi_{\mathrm{obj}}}$. Every topology therefore radiates the object wavefront, and the feed determines only the fringes and the illumination $|\Psi_{\mathrm{ref}}|$, which shapes the beamwidth, sidelobes and aperture efficiency. The power density of the cylindrical wave of a probe falls as $1/\rho$, which requires weaker leakage near the feed. When several feeds share the aperture (\figref{fig:mounting_rhs}(i)), each still directs its beam to its own user. For a constant-amplitude reference wave, however, the first sidelobes of each beam rise from $-13.3$\,dB, the level of a uniformly illuminated square aperture, to $-9.3$\,dB, because the fringes written for the other users also scatter each reference wave. This beam coupling through one shared, non-negative pattern is the main limitation identified in \secref{sec:tutorial}.

On a sector mast (\figref{fig:mounting_rhs}(a)), a single-port line launcher at the bottom edge of each downtilted panel implies one RF chain and one data stream per panel. Each flat panel steers its beam within the sector and loses $3$\,dB at the sector edges. A ceiling access point (\figref{fig:mounting_rhs}(b)) serves extended-reality headsets directly, unlike the ceiling RIS of \figref{fig:mounting_ris}(d), for which the placement within the room is itself a design variable~\cite{jalali2024location}. The access point focuses spherical object waves on headsets deep inside the Rayleigh distance $d_{\mathrm R}=2D^2/\lambda$ of a tile of side $D$. A range below $d_{\mathrm R}$ is necessary but not sufficient to separate two headsets on one ray, because the focal depth grows roughly as $\lambda(R/D)^2$ with the range $R$. At $28$\,GHz with ideal phase-conjugate focusing, a $0.6$\,m tile ($d_{\mathrm R}=67$\,m) separates headsets at $1.5$ and $2.2$\,m with $-18$\,dB of cross-talk, whereas a $0.3$\,m tile ($d_{\mathrm R}=16.8$\,m) yields $-1.2$\,dB.

On a vehicle roof (\figref{fig:mounting_rhs}(c)), a center-fed circular aperture with one RF chain tracks a satellite at every azimuth with equal aperture efficiency, as flat-panel satellite terminals do with a planar, cylindrically fed aperture~\cite{kymeta2019metamaterial,bily2018dynamic}. RHS-based satellite and non-terrestrial links are reviewed in \secref{sec:app_ntn}. A satellite at $550$\,km altitude and $25^\circ$ elevation is $1123$\,km away, which adds $6.2$\,dB of free-space loss relative to zenith, and a flat roof panel loses another $3.7$\,dB of projected area by scanning to $65^\circ$. The conformal vehicle-to-everything strips of \figref{fig:mounting_rhs}(c) bend physically, like the cylindrical RHS of \figref{fig:conformal}(d), whereas the shape-adaptive RHS of \secref{sec:shape} stays planar and selects its aperture electronically.

On a UAV (\figref{fig:mounting_rhs}(d)), a rim probe on the belly plate writes the ellipses of \figref{fig:mounting_rhs}(g). One RF chain feeds all beams with one waveform, shared by the users through multicast or power-domain NOMA and reused for sensing. The RF chain, controller and bias currents drain the battery, which motivates the energy-harvesting RHSs on small UAVs studied with NOMA power allocation in~\cite{song2026miniature}. UAV-mounted RHS designs for joint beamforming and placement~\cite{sheemar2025joint} and for anti-jamming ISAC~\cite{jalali2026rhosi,jalali2026reconfigurable} are reviewed in \secref{sec:applications}. Since the hologram uses body-frame directions $\mathbf u_{\mathrm b}=\mathbf R^{\mathsf T}\mathbf u$ for the attitude rotation $\mathbf R$, a tilting UAV must rewrite its pattern even for static users.

On a satellite payload (\figref{fig:mounting_rhs}(e)), one edge feed and RF chain per spot beam save mass and power, but the beams squint as in \figref{fig:leaky_wave}(e) and drift over their ground cells across a wide channel unless the squint is compensated~\cite{di2021reconfigurable}.

\subsection{Comparison With Other Architectures}
As summarized in \tabref{tab:rhs_comparison}, the RHS shares its low-cost hardware with the RIS, but it is a transmit or receive \emph{antenna} rather than a scatterer. Hence, {its link involves a single path loss}, and it can measure the channel through its own feeds. Compared with a phased array, it replaces the phase shifters with a guided reference wave and amplitude-only elements. Unlike a DMA, it applies the holographic rule instead of Lorentzian-constrained complex weights and uses a two-dimensional surface waveguide with edge feeds instead of one-dimensional microstrips~\cite{deng2021reconfigurable,shlezinger2021dynamic}.

\begin{table*}[!t]
\centering
\caption{RHS Compared With RIS, Phased Arrays and DMA}
\label{tab:rhs_comparison}
\footnotesize
\renewcommand{\arraystretch}{1.12}
\begin{tabularx}{\textwidth}{@{}p{2.6cm}XXXX@{}}
\toprule
\textbf{Feature} & \textbf{RIS~\cite{wu2021intelligent,direnzo2020smart}} & \textbf{Phased array} & \textbf{DMA~\cite{shlezinger2021dynamic,smith2017analysis}} & \textbf{RHS~\cite{deng2021reconfigurable,deng2023reconfigurable}} \\
\midrule
Role in the link & Environment-side scatterer & Transceiver antenna & Transceiver antenna & Transceiver antenna \\
Wave delivery & Free space from a distant transmitter & Corporate feed network & 1-D waveguides or microstrips & 2-D surface waveguide from edge feeds \\
Element control & Phase (sometimes amplitude) & Phase (and gain) & Lorentzian-constrained complex weight & Radiation amplitude only \\
Element spacing & $\sim\lambda/2$ to $\lambda/4$ & $\sim\lambda/2$ & Sub-wavelength & $\lambda/4$ to $\lambda/6$ \\
RF chains & None at the surface & Many (hybrid) or one per element & One per waveguide & One per feed \\
Path loss & {Regime-dependent}~\cite{danufane2021path} & Single link & Single link & Single link \\
Cost and power at scale & Very low & High & Low & Low \\
{Main challenge} & {Cascaded path loss}, CSI acquisition & Cost, power, heat at mmWave/THz & Lorentzian coupling, guide loss & Amplitude-only control, feed coupling, efficiency \\
\bottomrule
\end{tabularx}
\end{table*}

The set of complex responses that one element can realize is the unit circle for an ideal RIS element~\cite{wu2019intelligent}, a disk for an active one~\cite{long2021active,zhang2023active} and a Lorentzian circle of radius $1/2$ centered at $j/2$ for a DMA~\cite{shlezinger2021dynamic,smith2017analysis}. For an RHS, it is a segment from $0$ to $1$, and its direction is determined by the local phase of the reference wave. The RHS thus has the simplest set, which yields inexpensive hardware but little wave control per element, and it compensates for this with many densely spaced elements. Its box constraint $0\le m_n\le1$ is also convex, unlike the unit-modulus and Lorentzian constraints, although the joint problem with the digital precoder remains non-convex~\cite{deng2022reconfigurable}.

The RHS is also one implementation of holographic MIMO, in which nearly continuous apertures exploit the full spatial degrees of freedom (DoF) of the EM field~\cite{huang2020holographic,gong2024holographic}. These DoF are set by the aperture area in wavelengths (\secref{sec:fundamentals}). An RHS offers a practical, inexpensive way to build a large, densely sampled aperture that can approach these DoF.

\textit{Lessons learned:} An RHS is a metasurface antenna{, typically} with embedded feeds, a guided reference wave and amplitude-only elements set by the holographic rule. It is physically a periodic leaky-wave antenna with an electronically reconfigurable period, and its platform fixes the feeds and hence the fringes. {As a transceiver antenna, it involves a single path loss and needs no phase shifters}, at the cost of lower aperture efficiency, the restriction to non-negative amplitudes, feed coupling and beam squint even at broadside.

\section{RHS-Enabled Communications: Modeling and Design}\label{sec:rhs_design}

\tabref{tab:rhs_design} classifies the literature on RHS modeling and optimization by problem type.

\begin{table*}[!t]
\centering
\caption{Summary of RHS Modeling and Design Literature}
\label{tab:rhs_design}
\footnotesize
\renewcommand{\arraystretch}{1.12}
\begin{tabularx}{\textwidth}{@{}p{3.2cm}p{2.6cm}X@{}}
\toprule
\textbf{Topic} & \textbf{Refs.} & \textbf{Key idea or result} \\
\midrule
Holographic beamforming principle & \cite{deng2021reconfigurable,deng2021reconfigurableb} & Amplitude-only pattern from the interference of reference and object waves, hybrid digital--holographic architecture \\
Multi-user sum rate & \cite{deng2022reconfigurable,deng2022hdma,sheemar2025jointb,gadamsetty2024sum} & Joint digital precoding and amplitude optimization, holographic-pattern division multiple access, scheduling, joint design with an RIS \\
Hardware-aware design & \cite{deng2023reconfigurable,deng2023reconfigurableb,hu2022holographic} & Practical element and feed design, sufficiency of a few amplitude bits \\
Energy efficiency & \cite{li2024energy,fotock2026energy,song2026miniature} & Maximization under impairments and imperfect CSI, UAV energy harvesting \\
Wideband & \cite{di2021reconfigurable,xu2024near} & Beam-squint mitigation, near-field wideband analysis \\
Channel estimation and beam training & \cite{chen2024angular,zhang2024hierarchical,zhang2025holographic} & Angle--distance estimation, hierarchical and multi-user holographic codebooks \\
Near field & \cite{zhang2022beam,li2024performance,jamshed2025reconfigurable} & Beam focusing, cell-free near-field RHS, non-terrestrial links \\
Satellite links & \cite{deng2022holographic} & RHS-aided holographic MIMO for LEO satellite communications \\
ISAC and localization & \cite{zhang2023holographic,hu2023holofed} & Holographic ISAC, multi-band positioning \\
Security and anti-jamming & \cite{sheemar2025secrecy,jalali2026rhosi,jalali2026reconfigurable} & Secrecy-rate maximization, UAV-mounted RHS against jamming in ISAC \\
UAV and SWIPT & \cite{sheemar2025joint,song2026miniature,guo2026reconfigurable} & Three-dimensional placement with holographic beamforming, energy harvesting, SWIPT \\
Shape-adaptive RHS & \cite{jalali2025shape,jalali2026shape} & Aperture shape as a design variable through electronic element activation \\
\bottomrule
\end{tabularx}
\end{table*}

\subsection{Multi-User Holographic Beamforming}
The first RHS designs targeted a single user or a few fixed directions and used the closed-form pattern of~\eqref{eq:holo_pattern}~\cite{deng2021reconfigurableb}. Multi-user designs optimize the digital precoder $\mathbf V_D$ and the amplitude pattern $\mathbf M$ jointly to maximize the sum rate under a power budget and the box constraint $0\le m_n\le1$. The fixed propagation matrix $\mathbf Q$ and the non-negative amplitudes prevent full control of the radiated phase. Most algorithms therefore refine a closed-form holographic initialization by alternating optimization, successive convex approximation or fractional programming. The work in~\cite{deng2022reconfigurable} alternated between a zero-forcing precoder and a multi-beam superposition pattern and achieved near-optimal performance with low complexity. Other works assigned each user a distinct holographic pattern on the same aperture~\cite{deng2022hdma}, scheduled users under quality-of-service guarantees~\cite{sheemar2025jointb} and jointly optimized the digital, holographic and passive beamformers of an RIS-assisted RHS transmitter~\cite{gadamsetty2024sum}.

\subsection{Energy Efficiency, Wideband Operation and EM-Consistent Modeling}
Energy efficiency (EE), a major motivation for RHS, was maximized under hardware impairments and imperfect CSI in~\cite{li2024energy} and through holographic beamforming in~\cite{fotock2026energy}. The work in~\cite{song2026miniature} studied energy harvesting from an RHS carried by a miniature UAV at THz frequencies and jointly optimized the UAV trajectory and NOMA power allocation for EE. This study builds on an earlier THz NOMA UAV relay design with SWIPT~\cite{jalali2024energy}. Power-consumption models measured for diode-based RISs~\cite{wang2023static} apply almost directly to RHS elements. These models show that static power can dominate the consumption of very large surfaces, which motivates amplitude quantization (\secref{sec:holo_bf}) and element activation.

For wideband signals, the frequency dependence of the reference-wave phase causes beam squint (\figref{fig:leaky_wave}(e)). The authors of~\cite{di2021reconfigurable} designed holographic metasurfaces that mitigate it in orthogonal frequency-division multiplexing systems. Near-field wideband extremely large-scale MIMO with holographic metasurface antennas was analyzed in~\cite{xu2024near}.

Most RHS models assume independent elements and an ideal reference wave. In practice, densely spaced elements are mutually coupled, as are the feeds. The elements also attenuate and perturb the reference wave. Multiport network models developed for RIS and BD-RIS~\cite{gradoni2021end,shen2022modeling,nerini2024universal}, coupling-aware degree-of-freedom analyses~\cite{yuan2023effects} and waveguide-fed metasurface models~\cite{smith2017analysis} provide the tools to build EM-consistent RHS models. \revtwo{In holographic ISAC, ignoring the mutual coupling raises the sidelobes of the radiated beams, and a coupling-aware holographic beamformer suppresses them~\cite{zeng2026holographic}.} Such models are needed to predict realistic efficiencies. Building them remains a key open problem (\secref{sec:future}).

\subsection{Channel Acquisition and Near-Field Beamforming}
Unlike a passive RIS, an RHS receives pilots through its RF chains, but each chain observes only a holographic combination of the element signals, not the full $N$-dimensional channel. Model-based estimation exploits the structure of holographic channels, for example through their Fourier plane-wave representation~\cite{an2023tutorial} or the angle--distance parameters of near-field users~\cite{chen2024angular}. Beam training avoids explicit channel estimation by sweeping holographic patterns from a codebook. Hierarchical codebooks with scale-changeable apertures~\cite{zhang2024hierarchical} and multi-user holographic beam training~\cite{zhang2025holographic} cover near- and far-field users. Learning-based beam prediction, studied for 6G mmWave systems~\cite{jalali2024fast}, and learned CSI compression~\cite{song2024variable} can further reduce the training overhead.

Because an RHS is electrically large and often operates at mmWave frequencies, many of its users lie within the Rayleigh distance (\secref{sec:fundamentals}), where the pattern can focus energy on a point~\cite{bjornson2020power}. Beam focusing separates users at the same angle but at different distances. This new multiplexing dimension was first demonstrated for DMAs~\cite{zhang2022beam}. \revtwo{A programmable coding metasurface later realized dual-channel near-field holographic MIMO with orthogonal patterns derived from EM theory~\cite{shao2025dual}.} The holographic rule extends to this regime once the plane object wave in~\eqref{eq:holo_pattern} is replaced by a spherical wave centered on the user. Near-field cell-free RHS networks were studied in~\cite{li2024performance}, and RHS-aided near-field non-terrestrial links in~\cite{jamshed2025reconfigurable}.

\subsection{Shape-Adaptive and Robust Designs}
\emph{Shape-adaptive RHSs} (\secref{sec:shape}) keep their panels planar and treat the geometry of the active aperture as an optimization variable. The controller selects this geometry electronically from a codebook jointly with the beamformers~\cite{jalali2025shape,jalali2026shape}.

\emph{Robust and secure designs} include the RHOSI framework, which mounted an RHS on a UAV and jointly optimized holographic beamforming, UAV placement and resource allocation to maintain ISAC performance under jamming~\cite{jalali2026rhosi,jalali2026reconfigurable}. Related works jointly designed holographic beamforming and three-dimensional UAV placement~\cite{sheemar2025joint} and maximized the secrecy rate of RHS-aided links~\cite{sheemar2025secrecy}.

\textit{Lessons learned:} The holographic rule provides an effective initialization and often a near-optimal solution, which makes low-complexity algorithms feasible even for very large surfaces. In practice, amplitude quantization, feed coupling and guided-wave efficiency constrain the design and call for hardware-aware and EM-consistent models. Channel acquisition remains the main overhead. Structured codebooks and learning-based training are the most promising remedies.

\section{A Step-by-Step Tutorial: Designing a Multi-User RHS Transmitter}\label{sec:tutorial}

This section applies the concepts of Sections~\ref{sec:rhs_principles} and~\ref{sec:rhs_design} in six steps to a BS that serves $K=4$ single-antenna users and compares the design with a fully digital array of the same size. The intentionally simple model, with line-of-sight (LoS) channels, isotropic elements and no losses or mutual coupling, illustrates the design logic, not the performance of a particular product. The far-field users have polar angles uniformly distributed in $[0^\circ,60^\circ]$, and each data point is averaged over 100 random user drops. The reference SNR of one isotropic radiator transmitting the total power is $\rho=-10$\,dB. Python scripts reproducing all results accompany this paper.

\subsection{Step 1: Aperture, Substrate and Element Spacing}
The square aperture of side $L\in[2\lambda,16\lambda]$ sets the gain and the spatial DoF, and the substrate permittivity $\varepsilon_r=3$ sets the wave number $k_s=\sqrt{\varepsilon_r}\,k_0$ of the reference wave. Besides the object wave, the excitation $m_n\Psi_{\mathrm{ref}}$ contains a zero-order term and a conjugate \emph{twin image} (\secref{sec:holo_bf}), the artifact that limited Gabor's in-line holograms~\cite{gabor1948new}. Because $k_s>k_0$, both terms vary faster along a continuous surface than any propagating wave and remain bound.

\begin{figure}[!t]
\centering
\ifusetikzsources\input{figures/fig_twin}\else\includegraphics{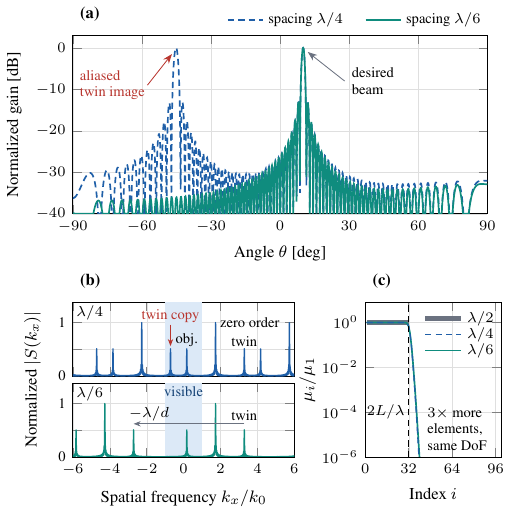}\fi
\caption{Twin image, spectrum and DoF of an amplitude-only holographic aperture ($\varepsilon_r=3$, isotropic, lossless elements). (a) Pattern of an edge-fed one-dimensional $40\lambda$ aperture steered to $10^\circ$. An aliased twin image appears at $-45^\circ$ for $\lambda/4$ but not for $\lambda/6$ spacing. (b) Normalized spectrum $|S(k_x)|$ of the weights of both apertures, with the visible range shaded. (c) Normalized eigenvalues of the radiated-power Gram matrix for $L=16\lambda$ and spacings $\lambda/2$, $\lambda/4$ and $\lambda/6$.}
\label{fig:twin}
\end{figure}

Sampling the surface with spacing $d$ breaks this protection, because the spatial spectrum of the element weights repeats with period $2\pi/d$ (\figref{fig:twin}(b)). For a reference wave traveling in one direction and a beam steered to $\theta_0$, the first copy of the twin image radiates toward
\begin{equation}
\sin\theta_{\mathrm{tw}}=2\sqrt{\varepsilon_r}-\sin\theta_0-\frac{\lambda}{d}
\label{eq:twin}
\end{equation}
whenever the right-hand side lies in $[-1,1]$. This copy stays invisible for all beams with $|\theta_0|\le\theta_{\max}$ if
\begin{equation}
d<\frac{\lambda}{2\sqrt{\varepsilon_r}+1+\sin\theta_{\max}},
\label{eq:twin_rule}
\end{equation}
which gives $d<0.19\lambda$ for $\varepsilon_r=3$ and $\theta_{\max}=60^\circ$, whereas the zero-order term requires only $d<\lambda/(\sqrt{\varepsilon_r}+1)$. In \figref{fig:twin}(a), a one-dimensional $40\lambda$ aperture steered to $10^\circ$ with $\lambda/4$ spacing radiates a twin lobe at $-45^\circ$ as strong as the main beam, as~\eqref{eq:twin} predicts, whereas $\lambda/6$ spacing removes it. The RHS therefore uses $\lambda/6$ spacing ($\lambda/4$ for comparison), and the digital baseline uses $\lambda/2$. For quantized patterns, higher harmonics can also alias, making \eqref{eq:twin_rule} necessary but not sufficient.

Dense spacing protects the hologram but adds no radiating spatial channels. For a one-dimensional aperture of length $L=16\lambda$, spacings of $\lambda/4$ and $\lambda/6$ instead of $\lambda/2$ double and triple the number of elements $N$, respectively. However, only about $2L/\lambda=32$ eigenvalues of the radiated-power Gram matrix $\mathbf C$ of isotropic radiators remain significant (\figref{fig:twin}(c)), where $[\mathbf C]_{nn'}=\mathrm{sinc}(2\|\mathbf r_n-\mathbf r_{n'}\|/\lambda)$. This number equals the count of spatial frequencies, spaced by the aperture resolution $2\pi/L$, that fit into the visible range of width $2k_0$. The two-dimensional count $\pi A/\lambda^2$ of \secref{sec:fundamentals} is likewise fixed~\cite{pizzo2022nyquist}.

\subsection{Steps 2 to 5: Feeds, Object Waves, Pattern and Precoder}
Four feeds at the edge midpoints, each connected to one RF chain, launch reference waves, modeled for feed $k$ at element $n$ as $Q_{n,k}=e^{-jk_s\|\mathbf r_n-\mathbf r_k\|}$. Crossing the aperture in different directions, these waves help the precoder to separate the users. A practical design must also model the decay of each reference wave (\figref{fig:leaky_wave}(f)) and the coupling between feeds~\cite{smith2017analysis,deng2023reconfigurable}.

The object wave of user $k$ is a plane wave with phase $-k_0\mathbf u_k^{\mathsf T}\mathbf r_n$ toward $\mathbf u_k$ or, inside the Rayleigh distance, a spherical wave with phase $k_0\|\mathbf r_n-\mathbf p_k\|$ focused on the user at $\mathbf p_k$. Near-field operation therefore requires only a different object wave. The single-beam patterns~\eqref{eq:holo_pattern} of the $K$ users are added element by element and normalized to $m_n\in[0,1]$~\cite{deng2022reconfigurable}, and each $m_n$ is rounded to the nearest of $2^b$ levels for $b$-bit elements. All feeds share the resulting real, non-negative pattern $\mathbf m$, and this sharing is the main limitation of the design.

With $\mathbf M=\mathrm{diag}(\mathbf m)$ and the LoS channel $\mathbf H\in\mathbb C^{K\times N}$, the users receive $\mathbf y=\mathbf H\mathbf M\mathbf Q\mathbf V_D\mathbf s+\mathbf n$, and zero-forcing (ZF) precoding inverts the $K\times K$ effective channel, $\mathbf V_D\propto(\mathbf H\mathbf M\mathbf Q)^{-1}$. The squared norm $\|\mathbf M\mathbf Q\mathbf V_D\|_F^2$ of the element weights, customarily constrained for $\lambda/2$ arrays, is not the radiated power of a dense surface, because closely spaced elements interact and part of the guided wave never radiates. For a single-beam hologram, the radiated power is about half of this norm with $\lambda/6$ spacing but two thirds with $\lambda/4$ spacing, where the twin copy radiates. We therefore constrain the radiated power $P_{\mathrm{rad}}=\mathrm{tr}(\mathbf V_D^{\mathsf H}\mathbf Q^{\mathsf H}\mathbf M\mathbf C\mathbf M\mathbf Q\mathbf V_D)$ of every aperture. This choice is optimistic for the RHS, because it ignores the absorption of unradiated guided power.

\subsection{Step 6: Results and Insights}
\begin{figure}[!t]
\centering
\ifusetikzsources\input{figures/fig_sumrate}\else\includegraphics{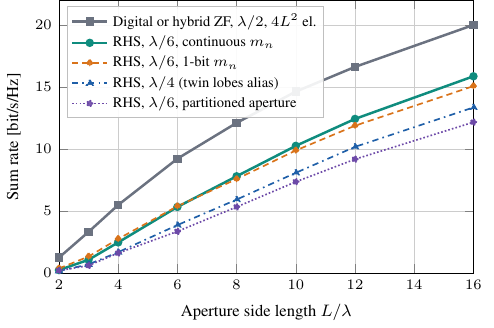}\fi
\caption{Sum rate of four users versus aperture size for the tutorial example. In this LoS model, a hybrid array with four RF chains and $4(L/\lambda)^2$ phase shifters reaches the same ZF rate as the fully digital array. All RHS curves use four RF chains and no phase shifters. The model assumes isotropic elements, no losses or mutual coupling and a total radiated-power constraint.}
\label{fig:sumrate}
\end{figure}

The sum rates in \figref{fig:sumrate} yield five insights.

\emph{1) An RHS with four RF chains recovers most of the digital sum rate.} The RHS achieves $58\%$ of the digital ZF rate at $L=6\lambda$ and $79\%$ at $L=16\lambda$ ($15.9$ versus $20.0$\,bit/s/Hz). At this size, the digital baseline needs $1024$ RF chains, or $4$ RF chains and $1024$ phase shifters in hybrid form, whereas the RHS needs $4$ RF chains and $9216$ amplitude-controlled elements. The better option depends on the cost and power consumption of phase shifters and diode switches at the target frequency~\cite{deng2023reconfigurable,wang2023static}.

\emph{2) One bit of amplitude control is nearly sufficient.} The 1-bit RHS loses only about $5\%$ relative to the continuous-amplitude RHS at $L=16\lambda$, and a 2-bit pattern (not shown) performs similarly, in agreement with the analysis in~\cite{hu2022holographic}.

\emph{3) Element spacing matters.} With $\lambda/4$ spacing, which violates~\eqref{eq:twin_rule}, the sum rate drops by $16\%$ at $L=16\lambda$ because power leaks into aliased twin lobes.

\emph{4) Sharing the aperture is better than splitting it.} Splitting the aperture into four quadrants with central feeds and single-user patterns leaves every beam a quarter of the area and lowers the sum rate for all sizes.

\emph{5) The remaining gap comes from the shared pattern.} As a diagnostic, an idealized RHS that gives every feed its own full-aperture pattern, which one amplitude layer cannot realize, matches the digital rate to within $0.05$\,bit/s/Hz for apertures of $3\lambda$ or more. The single real, non-negative pattern thus couples the beams of different users. Joint pattern--precoder optimization~\cite{deng2022reconfigurable}, holographic-pattern division multiple access~\cite{deng2022hdma} and hybrid architectures with additional layers or interconnections~\cite{an2023stackeda,li2024reconfigurable} aim to recover this lost freedom.

\textit{Lessons learned:} Dense spacing keeps twin images invisible. In this idealized example, an RHS with four RF chains and 1-bit elements delivers most of the sum rate of a fully digital array of the same size. The main remaining freedom lies in decoupling the beams that share one amplitude pattern.

\section{Shape-Adaptive RHS: Architecture, Radiation Patterns and AI-Driven Shape Control}\label{sec:shape}

Every RHS discussed so far uses its whole aperture at all times. The shape of that aperture is fixed during manufacturing and determines the beamwidth, the sidelobes and the angular resolution available to every user. The works in~\cite{jalali2025shape,jalali2026shape} proposed treating this shape as a control variable. In a \emph{shape-adaptive RHS}, the panel stays planar and a low-power switching network decides which elements radiate. The same hardware thus presents different effective apertures to the users, while the inactive elements stay silent or perform other tasks.

\begin{figure*}[!t]
\centering
\resizebox{\textwidth}{!}{\ifusetikzsources\input{figures/fig_shape_concept}\else\includegraphics{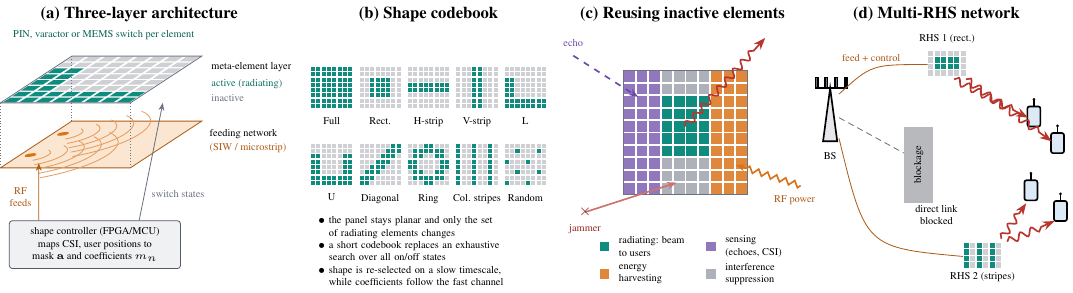}\fi}
\caption{Shape-adaptive RHS, after~\cite{jalali2025shape,jalali2026shape}. (a) Three layers: a feeding network that carries the reference wave, a meta-element layer with elements switched on (teal) or off (gray), and a controller that converts channel and position information into an activation mask and holographic coefficients. (b) A shape codebook. The panel stays planar and only the set of radiating elements changes. (c) Elements outside the active shape can sense, harvest energy or suppress interference. (d) A BS that serves its users through two shape-adaptive RHSs with different shapes around a blockage.}
\label{fig:shape_concept}
\end{figure*}

In the far field, the radiation pattern of a planar aperture is approximately the two-dimensional Fourier transform of its excitation. The beamwidth along a direction is therefore inversely proportional to the extent of the radiating region along that direction. For a fixed number of active elements, spreading them over a larger outline narrows the main lobe at the cost of higher sidelobes. Consequently, the shape of the active region sets a trade-off among peak gain, angular resolution and interference, and the best trade-off depends on the user locations.

Selecting a subset of elements is a long-established idea, from array thinning~\cite{haupt1994thinned} and antenna selection~\cite{molisch2004mimo} to the ON/OFF control of RIS elements~\cite{lee2020deep}. \revtwo{On an RHS, sliding windows of active elements realize a fluid antenna system, which a 384-element prototype at $26.2$\,GHz validated~\cite{zhang2026fluid}, and the same element selection emulates movable antennas~\cite{zhang2026movable}.} Shape-adaptive RHSs bring these ideas to the holographic transceiver, where every element can already be switched at low cost and the guided reference wave reaches all elements regardless of which ones are active. Unlike physical reshaping (\secref{sec:conformal}), electronic shape adaptation cannot change the field of view of a flat panel, but it needs no moving parts, reuses standard RHS hardware and follows the users on the timescale of the control link.

\subsection{Architecture of a Shape-Adaptive RHS}\label{sec:shape_arch}
\figref{fig:shape_concept}(a) shows the three layers of a shape-adaptive RHS~\cite{jalali2026shape}. The \emph{feeding network}, for example a substrate-integrated waveguide or a microstrip line, carries the reference wave across the panel. The \emph{meta-element layer} contains densely packed elements with radiation amplitudes controlled by PIN diodes, varactors, or MEMS switches. An inactive element has zero radiation amplitude. The \emph{controller} maps the channel state, the user positions and possibly a blockage map to an activation mask $\mathbf a\in\{0,1\}^N$ and to the coefficients $m_n$ of the active elements. In~\cite{jalali2026shape}, the element spacing was chosen to satisfy $d\le\lambda_g/4$, where $\lambda_g$ is the guided wavelength, such that the reference-wave phase is sampled with a resolution of about $\pi/2$. For $\varepsilon_r=3$, this condition gives $d\le0.144\lambda$, slightly tighter than the bound $d<0.19\lambda$ of~\eqref{eq:twin_rule} for a $60^\circ$ scan range.

Instead of searching over all $2^N$ ON/OFF states, the controller selects a shape from a short \emph{codebook} (\figref{fig:shape_concept}(b)). The codebook of~\cite{jalali2025shape,jalali2026shape} contains the full aperture and rectangular, L-shaped, U-shaped, diagonal and column-striped patterns. Such a codebook keeps the decision space small, makes the hardware states predictable and lets the shape be signaled with a few bits.

Inactive elements need not remain idle (\figref{fig:shape_concept}(c)). They can \emph{sense} the channel~\cite{alkhateeb2023large} or \emph{harvest energy}~\cite{ntontin2023wireless}. Energy harvesting is attractive for RHSs on small UAVs with tight energy budgets~\cite{song2026miniature}. Finally, the inactive elements can be terminated to \emph{suppress interference} and jamming from unserved directions, which complements the anti-jamming designs of~\cite{jalali2026rhosi,jalali2026reconfigurable}.

At the network level (\figref{fig:shape_concept}(d)), a multi-antenna BS feeds several distributed shape-adaptive RHSs and configures them over a low-rate control link~\cite{jalali2026shape}. When the direct link is blocked, each RHS provides an alternative path with the shape that best serves its users.

\subsection{Shapes and Their Radiation Patterns}
\begin{figure*}[!t]
\centering
\ifusetikzsources\input{figures/fig_shape_patterns}\else\includegraphics{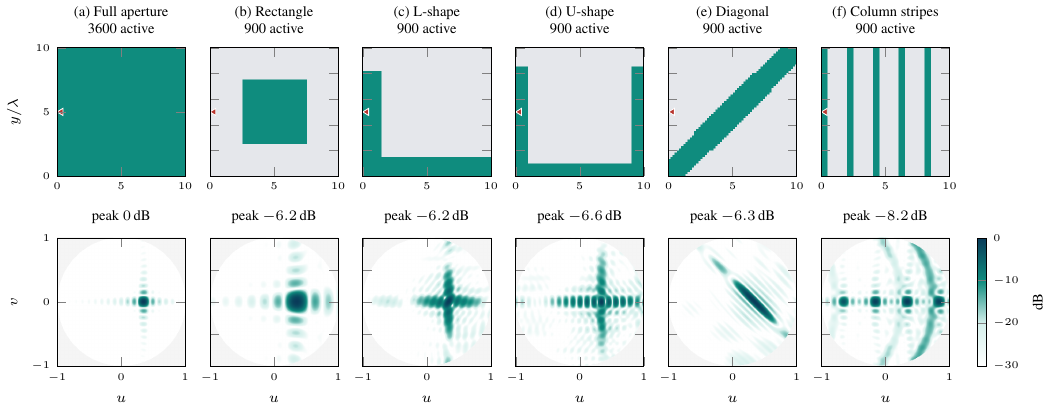}\fi
\caption{Activation masks of a $10\lambda\times10\lambda$ shape-adaptive RHS with $\lambda/6$ spacing (top, teal for active and gray for inactive elements, triangle for the feed) and the resulting radiation patterns over the direction cosines $(u,v)$ for a beam steered to $20^\circ$ in the $x$--$z$ plane (bottom, each normalized to its own peak, with the peak gain relative to the full aperture at equal radiated power above it). (a) Full aperture with 3600 active elements. (b)--(f) Rectangle, L, U, diagonal band and column stripes with 900 active elements each.}
\label{fig:shape_patterns}
\end{figure*}

Consider a $10\lambda\times10\lambda$ RHS with spacing $\lambda/6$ (3600 elements), fed from the middle of its left edge and steering a beam to $20^\circ$ in the $x$--$z$ plane. Every shape other than the full aperture activates 900 elements (25\%). \figref{fig:shape_patterns} compares six activation masks and their patterns over the direction cosines $(u,v)=(\sin\theta\cos\phi,\sin\theta\sin\phi)$ at equal radiated power.

\begin{itemize}[leftmargin=*]
\item \emph{Peak gain follows the number of active elements.} Activating a quarter of the elements costs about $10\log_{10}4\approx6$\,dB of peak gain for every compact or connected shape ($-6.2$ to $-6.6$\,dB). Only the column stripes lose more ($-8.2$\,dB), because part of their power goes into grating lobes.
\item \emph{Beamwidth follows extent.} The compact $5\lambda\times5\lambda$ rectangle has a main lobe twice as wide as that of the full aperture in both directions, whereas the full-height column stripes keep the narrow beam of the full aperture along $v$. The diagonal band forms a beam narrow along one diagonal of the $(u,v)$ plane and wide along the other.
\item \emph{Spread-out shapes trade sidelobes for resolution.} Because their arms span the whole panel, the L and U shapes keep a main lobe as narrow as that of the full aperture. However, each arm also radiates its own fan beam, and the resulting cross-shaped ridges in \figref{fig:shape_patterns}(c) and (d) come within about 4--7\,dB of the main lobe, compared with 13\,dB for the full aperture.
\item \emph{Periodic shapes create grating lobes.} Stripes with a $2\lambda$ period produce extra beams spaced by $\Delta u=0.5$ that are almost as strong as the main beam. These lobes are harmful when they point at unintended users but useful when several directions must be served at once.
\end{itemize}
These trends agree with the qualitative observations of~\cite{jalali2026shape}.

\subsection{Joint Design and AI-Assisted Shape Control}\label{sec:shape_ai}
Let $\mathcal S$ be the shape codebook and $\mathcal A_s$ the set of active elements of shape $s$. With the hybrid model $\mathbf x=\mathbf M\mathbf Q\mathbf V_D\mathbf s$ of \secref{sec:holo_bf}, the shape-adaptive design problem is formulated as
\begin{equation}\label{eq:shape_problem}
\begin{aligned}
\max_{s\in\mathcal S,\,\mathbf V_D,\,\mathbf m}\;& \sum_{k=1}^{K}\log_2\!\bigl(1+\mathrm{SINR}_k(s,\mathbf V_D,\mathbf m)\bigr)\\
\text{s.t.}\;\; & P_{\mathrm{rad}}(\mathbf V_D,\mathbf m)\le P,\quad 0\le m_n\le1\;\;\forall n,\\
& m_n=0\;\;\forall n\notin\mathcal A_s,
\end{aligned}
\end{equation}
where $\mathrm{SINR}_k$ is the signal-to-interference-plus-noise ratio of user $k$, $P_{\mathrm{rad}}$ is the radiated power and $P$ is the power budget. This mixed-integer non-convex program was addressed by alternating optimization (AO), in which the beamformer and the holographic coefficients are optimized for a fixed shape, for instance with fractional programming and a penalty-based rank-one relaxation~\cite{jalali2025shape}, and the shape is updated on a slower timescale after the candidates are pruned~\cite{jalali2026shape}. An exhaustive shape search needs one beamforming design per shape, and $|\mathcal S|^R$ designs when $R$ surfaces choose their shapes jointly, that is, 14\,641 designs per decision for 11 shapes and four surfaces.

\begin{figure*}[!t]
\centering
\ifusetikzsources\input{figures/fig_shape_ai}\else\includegraphics{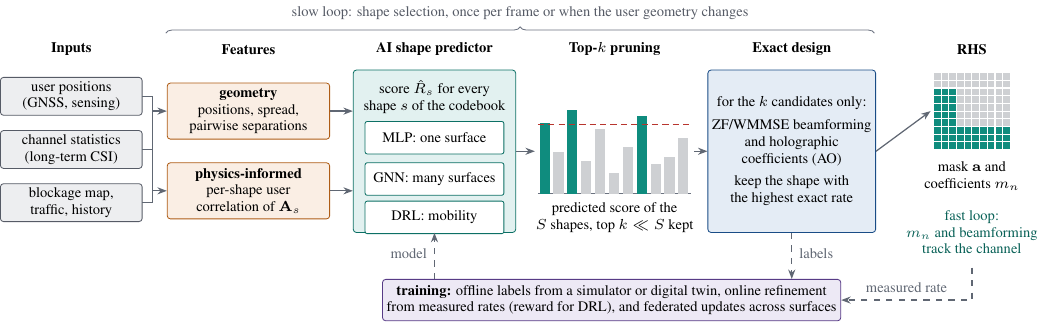}\fi
\caption{AI-assisted shape control. On a slow timescale, an AI model scores every shape of the codebook from low-cost features, and the exact model-based design is run only for the $k$ best candidates. On a fast timescale, the coefficients and beamformers track the channel for the chosen shape. Labels from a simulator or a digital twin~\cite{alkhateeb2023real}, measured rates and federated updates~\cite{hu2023holofed} train the model.}
\label{fig:shape_ai}
\end{figure*}

To reduce this cost, the AI-assisted loop of \figref{fig:shape_ai} uses an AI model that scores every shape from low-cost inputs, such as the user positions, long-term channel statistics or a blockage map. Only the $k$ best-scored shapes are passed to the exact design of~\eqref{eq:shape_problem}, which selects the final shape and sets the coefficients. Because the exact design stays in the loop, a poor prediction costs some rate but never produces an invalid configuration.

\emph{Supervised shape prediction} maps the user configuration to the rate of every shape, thereby moving the combinatorial search offline and reducing the online decision to one forward pass. Location-aided beam prediction~\cite{heng2021machine} illustrates the effectiveness of a learned predictor combined with a short exact check. The work in~\cite{jalali2026shape} identified graph neural networks for many surfaces and deep reinforcement learning for mobile users~\cite{lee2020deep} as natural extensions~\cite{darabi2026label,bucchignani2026interpretability
}.

\emph{Physics-informed features} give the predictor model-based measures of user separation. For shape $s$, let $\mathbf R_s=\frac{1}{|\mathcal A_s|}\sum_{n\in\mathcal A_s}\mathbf a_n\mathbf a_n^{\mathsf H}$, where $\mathbf a_n$ collects the steering phases of the $K$ users at element $n$. The smallest eigenvalue and the log-determinant of $\mathbf R_s$ quantify this separation, on which a ZF precoder relies, and cost far less to compute than a beamforming design.

\subsection{Case Study: AI-Assisted Shape Selection}\label{sec:shape_case}
The open-source script accompanying this paper quantifies these ideas. A $10\lambda\times10\lambda$ RHS ($\lambda/6$ spacing, $N=3600$, $\varepsilon_r=3$) with four feeds at the edge midpoints serves $K=4$ far-field LoS users with ZF precoding over the feeds under a total radiated-power constraint, as in \secref{sec:tutorial}. However, only 900 of its elements may be active. The codebook contains 11 shapes: rectangle, horizontal and vertical strips, L, U, diagonal and anti-diagonal bands, column and row stripes, cross and ring. The users are placed along a line of random orientation, in a hotspot or across the field of view. The best exact sum rate of the 11 shapes for each user drop and SNR is the \emph{exhaustive-search} benchmark. A multilayer perceptron with two hidden layers of 128 units predicts the rates of all 11 shapes from geometry features such as user positions, spread, orientation and pairwise separations. Its physics-informed variant adds the smallest eigenvalue and the log-determinant of $\mathbf R_s$ for every shape. The model is trained on 4000 drops and tested on 1000.

\begin{figure}[!t]
\centering
\ifusetikzsources\input{figures/fig_shape_results}\else\includegraphics{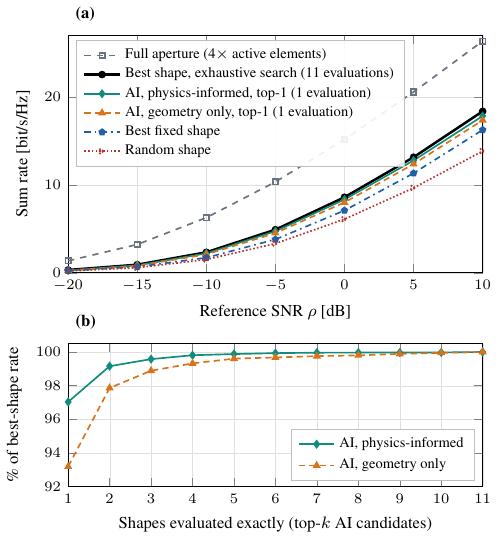}\fi
\caption{AI-assisted shape selection on 1000 test drops. (a) Sum rate versus the reference SNR $\rho$ (the per-user SNR is $\rho$ times the user's ZF gain at unit radiated power). (b) Share of the exhaustive-search rate obtained when the exact design is run only for the $k$ shapes ranked highest by the AI model ($\rho=0$\,dB).}
\label{fig:shape_results}
\end{figure}

\figref{fig:shape_results}(a) shows the sum rate versus the reference SNR $\rho$. At $\rho=0$\,dB, exhaustive search reaches 8.59\,bit/s/Hz, 21\% more than the best fixed shape chosen on the training set (7.09\,bit/s/Hz) and 41\% more than a random shape (6.09\,bit/s/Hz). The gain over the best fixed shape is largest at low SNR (36\% at $-10$\,dB) and shrinks to 13\% at 10\,dB. Choosing the right shape is worth as much as several decibels of transmit power.

No single shape suffices, because the best shape depends on the user geometry. For users along a line, the strip or band aligned with that line performs best in most drops, since it resolves the users along its length. For a hotspot, the ring and the U perform best in 48\% and 33\% of the drops at $\rho=0$\,dB, respectively, because they spread the active elements over the largest outline and give the finest angular resolution. Their high sidelobes matter little when all users lie within a small sector. For spread-out users, the compact rectangle and the strips together perform best in 88\% of the drops. These users are already well separated, and low sidelobes and a stable main lobe matter more than resolution.

The AI model learns this map. With geometry features only, the shape it ranks first achieves 93.2\% of the exhaustive-search rate at $\rho=0$\,dB, with one exact design instead of 11. With the physics-informed features, the first-ranked shape achieves 97.0\%, and checking the two best-ranked shapes recovers 99.2\% (\figref{fig:shape_results}(b)). The model selects the best shape in only 52\% of the drops (37\% with geometry features). Nevertheless, it loses little rate, because its errors occur between shapes with nearly equal rates.

At $\rho=0$\,dB, the full aperture, with four times as many active elements, reaches 15.17\,bit/s/Hz. Shape adaptation is therefore not a means of outperforming a fully active panel but the best way to use the panel when only part of it can radiate, for instance because the other elements serve other tasks or because the power or thermal budget is limited. The simulation ignores switching power, mutual coupling between active and inactive elements and the loading of the guided wave by inactive elements. These effects should be included before quantitative conclusions are drawn for a particular design.

\subsection{Patent Landscape}\label{sec:shape_patents}
\tabref{tab:patents} summarizes patents on holographic and subset-controlled surfaces. The first two listed patents protect the hardware lineage of the RHS~\cite{bily2016surface,bily2018dynamic}, and a Pivotal Commware patent covers the combination of several holographic metasurface antennas into one composite beam~\cite{black2019composite}. Closest to shape adaptation are filings that control \emph{which part} of a surface is active. A Qualcomm application covers activating a subset of the partitions of a multi-partition RIS, chosen by position, shape and supported beam~\cite{yapici2025beam}. Two InterDigital filings cover the selection of the active unit cells of a nearly passive RIS~\cite{haghighat2025method} and CSI reporting for subsets of RIS or RHS elements~\cite{hemadeh2025reconfigurable}. Among the filings we reviewed, none claims a holographic transceiver that selects its effective aperture shape from a codebook jointly with the beamformers, as studied in~\cite{jalali2025shape,jalali2026shape}. This overview is not a legal freedom-to-operate analysis.

\begin{table}[!t]
\centering
\caption{Patents and Patent Applications Related to Holographic and Shape-Adaptive Surfaces}
\label{tab:patents}
\footnotesize
\renewcommand{\arraystretch}{1.12}
\begin{tabularx}{\columnwidth}{@{}>{\raggedright\arraybackslash}p{1.95cm}>{\raggedright\arraybackslash}p{1.5cm}X@{}}
\toprule
\textbf{Patent} & \textbf{Holder} & \textbf{Relevant idea} \\
\midrule
US 9,450,310 B2 (2016)~\cite{bily2016surface} & Invention Science Fund & Waveguide-fed surface-scattering antenna with tunable elements \\
US 9,887,456 B2 (2018)~\cite{bily2018dynamic} & Kymeta & Steerable cylindrically fed holographic antenna \\
US 10,333,217 B1 (2019)~\cite{black2019composite} & Pivotal Commware & Composite beam from several holographic metasurface antennas \\
US 11,728,571 (2023)~\cite{alkhateeb2023large} & Arizona State Univ. & Sparse active sensors on a large intelligent surface \\
US 2025/0038790 A1 (appl., 2025)~\cite{yapici2025beam} & Qualcomm & Activation of a subset of RIS partitions chosen by position and shape \\
US 12,355,509 B2 (2025)~\cite{haghighat2025method} & InterDigital & Nearly passive RIS controlled by selecting active unit cells \\
EP 4562773 A1 (appl., 2025)~\cite{hemadeh2025reconfigurable} & InterDigital & RIS/RHS-based precoding with CSI for element subsets \\
\bottomrule
\end{tabularx}
\end{table}

\subsection{Open Problems}
Inactive elements still load the guided wave and couple to their active neighbors. The pattern of a shape is therefore not simply that of its active elements, and full-wave models and measurements of shape-dependent patterns are needed. It remains unclear which shapes a codebook should contain for a given panel, feed layout and traffic pattern, and whether the codebook itself can be learned~\cite{abdallah2024multi}. The update rate of the shape, its signaling cost and the effect of switching transients are yet to be determined. Joint shape control across many surfaces, the split of one panel between communication, sensing and energy harvesting, near-field shapes and shapes for ISAC are largely unexplored.

\textit{Lessons learned:} For a fixed number of active elements, the peak gain depends only weakly on the shape unless the shape is periodic, whereas the beamwidth along each direction follows the extent of the active region. The best shape depends on the user geometry. With physics-informed features, an AI model ranks the shapes well enough that checking one or two candidates recovers 97--99\% of the exhaustive-search rate. Keeping the exact design in the loop makes AI a safe accelerator.

\section{Prototypes, Experiments and Measurements}\label{sec:prototypes}

Each new surface concept gained credibility once measurements confirmed its model. \tabref{tab:prototypes} lists representative platforms. The first RIS prototypes used 1-bit PIN diode elements controlled by an FPGA~\cite{dai2020reconfigurable,pei2021ris}. Further prototypes verified the reflection--refraction model of the IOS~\cite{zeng2022intelligent}, the capacity gain of an active RIS over a passive surface~\cite{zhang2023active} and the simultaneous reflection and sensing of a hybrid RIS~\cite{alamzadeh2021reconfigurable}. Feed-illuminated metasurface transmitters realized MIMO transmission with a single RF chain~\cite{tang2020mimo}, and stacked digital-coding metasurfaces provided the experimental foundation of SIM~\cite{liu2022programmable}.

Holographic metasurface antennas (\secref{sec:rhs_principles}) have a long experimental history~\cite{sievenpiper2005holographic,fong2010scalar,yurduseven2018dynamically}. The first RHS prototypes used PIN-diode amplitude control, and their measured holographic beams agreed with simulations~\cite{deng2021reconfigurable,deng2021reconfigurableb}. A multi-user prototype then demonstrated amplitude-controlled holographic beamforming~\cite{deng2022reconfigurable}, and a practical design for ultra-massive MIMO followed~\cite{deng2023reconfigurable}. In~\cite{deng2023reconfigurableb}, a real-time point-to-point platform was reported, and full-wave analysis and measurement showed that a compact RHS achieves high directional gain. These platforms established that holographic patterns computed with~\eqref{eq:holo_pattern} produce the predicted beams, that a few RF chains suffice for multi-beam operation and that an RHS on a printed circuit board (PCB) is considerably cheaper than a phased array of comparable aperture.

Published platforms~\cite{deng2023reconfigurable,yurduseven2018dynamically} and our models suggest five guidelines for RHS testbeds. First, measured element responses should replace the ideal values $0$ and $1$ in the pattern computation because OFF elements still radiate weakly and ON states differ between elements. Second, the reference-wave decay and the coupling between feeds should be characterized because they change the effective matrix $\mathbf{Q}$ (\secref{sec:holo_bf}). Third, the element spacing should satisfy the twin-image rule~\eqref{eq:twin_rule} for the intended scan range. Fourth, radiation patterns should be validated in an anechoic chamber or by near-field scanning before over-the-air tests. Finally, the control-path latency should be measured because it limits the user-tracking speed.

\begin{table*}[!t]
\centering
\caption{Representative Prototypes of Programmable Surfaces}
\label{tab:prototypes}
\footnotesize
\renewcommand{\arraystretch}{1.12}
\begin{tabularx}{\textwidth}{@{}p{2.4cm}p{4.2cm}X@{}}
\toprule
\textbf{Ref.} & \textbf{Type} & \textbf{Highlights} \\
\midrule
\cite{dai2020reconfigurable} & RIS, 1-bit PIN & $2.3$ and $28.5$\,GHz, 256 elements, measured beamforming gain \\
\cite{pei2021ris} & RIS, 1-bit PIN & $5.8$\,GHz, 1100 elements, adaptive beamforming in indoor and outdoor field trials \\
\cite{tang2021wireless,tang2022path} & Several RISs & Path-loss model validation at sub-6\,GHz and mmWave frequencies \\
\cite{wang2023static} & RIS & Measured power-consumption model \\
\cite{zeng2022intelligent} & IOS & Reflection--refraction model and full-space coverage \\
\cite{zhang2022intelligent} & \revtwo{IOS} & \revtwo{$3.6$\,GHz, 640 elements, users on both sides of the surface} \\
\cite{zhang2023active} & Active RIS & Reflection amplifiers overcome the double path loss \\
\cite{alamzadeh2021reconfigurable} & Hybrid RIS & Simultaneous reflection and sensing \\
\cite{tang2020mimo} & RIS transmitter & MIMO transmission with a single RF chain \\
\cite{liu2022programmable} & Stacked metasurfaces & Programmable diffractive network, foundation of SIM \\
\cite{wang2024multi} & \revtwo{SIM, 1-bit layers} & \revtwo{$5.8$\,GHz, three stacked transmissive layers, multi-user ISAC} \\
\cite{pepe2026space} & \revtwo{Conformal space-time coding} & \revtwo{X-band segmented cylinder, multifrequency beam steering and shaping} \\
\cite{zhu2025self} & \revtwo{Self-controlled RIS} & \revtwo{Power detector per element, holography-inspired steering without a control link} \\
\cite{shao2025dual} & \revtwo{Coding metasurface, near field} & \revtwo{$4.95$\,GHz, dual-channel near-field holographic MIMO} \\
\cite{sleasman2016waveguide,yurduseven2018dynamically} & Holographic and DMA apertures & Waveguide-fed tunable elements, reconfigurable holographic aperture \\
\cite{deng2021reconfigurable,deng2021reconfigurableb,deng2022reconfigurable} & RHS, amplitude control & First holographic beamforming measurements, amplitude-controlled multi-user beams \\
\cite{deng2023reconfigurable,deng2023reconfigurableb} & RHS for ultra-massive MIMO & Practical design and real-time point-to-point platform \\
\cite{zhang2023holographic} & Holographic ISAC & Joint radar and communication with an RHS \\
\cite{di2025holographic} & \revtwo{Dual-polarized holographic surface} & \revtwo{mmWave, 256 elements, multi-user multi-stream tests in 3GPP-based scenarios} \\
\cite{zhang2026fluid} & \revtwo{RHS fluid antenna} & \revtwo{$26.2$\,GHz, 384 elements, sliding-window beam training} \\
\bottomrule
\end{tabularx}
\end{table*}

\textit{Lessons learned:} Prototypes confirm that PCB-based metasurfaces can reproduce the predictions of communication-theoretic models, provided that the models include discrete states, coupled amplitude and phase, mutual coupling and control latency. Most RHS platforms, however, remain point-to-point or small multi-user setups. Large-scale field trials of RHS-based BSs and user terminals, with standardized measurement methods, are an important next step.

\section{Applications of RHS in 6G Networks}\label{sec:applications}

Because an RHS is a low-cost, thin, multi-beam antenna, it suits use cases in which conventional arrays are too expensive, too heavy or too energy-intensive. \figref{fig:applications} summarizes these use cases. Where RHS-specific work is scarce, we cite the RIS literature that defines the problem.

\begin{figure*}[!t]
\centering
\resizebox{\textwidth}{!}{\input{figures/fig_applications}}
\caption{Application landscape of RHS-enabled networks. A legend below the drawing explains the numbered tags and points to the related subsections of \secref{sec:applications}.}
\label{fig:applications}
\end{figure*}

\subsection{Holographic ISAC and Localization}\label{sec:app_isac}
ISAC is a core usage scenario of the IMT-2030 framework for 6G~\cite{itu2023framework}. It requires narrow, agile beams for both radar and data, which an RHS can provide at low cost. The works in~\cite{zhang2022holographic,zhang2023holographic} introduced and prototyped holographic ISAC, in which an RHS jointly forms radar and communication beams by optimizing a holographic pattern that trades off the radar beam pattern against the communication rate. \revtwo{A recent tutorial unifies the architectures, optimization methods and experiments of holographic ISAC~\cite{zhang2026holographic}.} Holographic radar for target detection followed~\cite{zhang2023holographicb}. The RHOSI framework in~\cite{jalali2026rhosi,jalali2026reconfigurable} mounted an RHS on a UAV and designed holographic beams that keep sensing and communication reliable against jamming.

Large apertures resolve angle and, in the near field, distance, which makes them natural positioning devices~\cite{hu2018positioning}. Unlike a passive RIS, an RHS can itself transmit and receive positioning signals. HoloFed, a multi-band RHS positioning system trained with federated learning, was proposed in~\cite{hu2023holofed}. The authors of~\cite{zhang2023reconfigurable} used RHSs for collaborative wireless simultaneous localization and mapping.

\subsection{Satellite, Aerial and Vehicular Platforms}\label{sec:app_ntn}
LEO constellations need low-cost user terminals that track fast-moving satellites without mechanical steering. RHS-aided holographic MIMO~\cite{deng2022holographic} and holographic beamforming~\cite{hu2023holographic} were studied for LEO satellite communications, and RHS-based near-field links for non-terrestrial networks were examined in~\cite{jamshed2025reconfigurable}. \revtwo{The downlink coverage probability of RHS-aided LEO networks was derived in~\cite{peng2026coverage}, and it improves with the number of RHS elements with diminishing returns.} As thin, light and low-power antennas, RHSs suit both ground terminals and the satellites themselves (\figref{fig:mounting_rhs}(c) and (e)).

UAVs have tight weight and power budgets and cannot carry large phased arrays, whereas an RHS can turn the body of a UAV into a large aperture (\figref{fig:mounting_rhs}(d)). The authors of~\cite{sheemar2025joint} jointly optimized holographic beamforming and three-dimensional UAV placement. The work in~\cite{song2026miniature} studied RHS-equipped mini-UAVs for THz NOMA with energy harvesting and extended the earlier THz UAV relay design of~\cite{jalali2024energy}.

Vehicular links combine high mobility, frequent blockage and short channel coherence times. Here, the main advantage of the RHS is a thin antenna that fits into the roof or body of a vehicle (\figref{fig:mounting_rhs}(c)). Conformal RHSs (\secref{sec:conformal}) could follow the curvature of the vehicle, whereas shape-adaptive RHSs (\secref{sec:shape}) could select their effective aperture electronically~\cite{jalali2025shape,jalali2026shape}. Mobility also increases the beam-training overhead, which makes learning-based beam prediction~\cite{jalali2024fast} particularly relevant. Beam tracking with few RF chains, Doppler compensation and near-field effects at short vehicle-to-vehicle distances remain open problems.

\subsection{Wireless Power Transfer, IoT and Industrial Networks}\label{sec:app_iot}
In wireless power transfer (WPT), narrow holographic beams can concentrate energy on IoT sensors, and the low power consumption of the RHS itself improves the energy balance. SWIPT designs that consider nonlinear energy harvesting, NOMA and multiple services~\cite{jalali2020optimal,jalali2020resource,jalali2023power} provide background on powering such devices. RHS-specific work includes energy harvesting from UAV-mounted RHSs~\cite{song2026miniature} and RHS-assisted SWIPT~\cite{guo2026reconfigurable}. Practical sensor networks, such as a sub-GHz network for activity monitoring at an intersection~\cite{jalali2021activity}, illustrate the low-power, low-cost constraints that an RHS-based access point must respect.

Short packets and URLLC requirements are typical of IoT traffic~\cite{jalali2022power,jalali2023irs,jalali2023toward}. Factories, mines, tunnels and disaster areas contain numerous metallic obstacles, and many of their control links carry such traffic. The studies in~\cite{jalali2022power,jalali2023toward} quantified the reliability--energy trade-off that any surface-assisted industrial network must account for. In these settings, environment-side RISs route signals around metallic obstacles, whereas RHS-based access points serve many machines with many beams from few RF chains. RIS-assisted MEC for IoT devices~\cite{jalali2023joint} is another setting in which RHS-based access points can reduce latency and energy consumption.

\subsection{Physical-Layer Security and Multiple Access}
Narrow holographic beams and nulls can suppress leakage to eavesdroppers. Secrecy-rate maximization for RHS-assisted systems was studied in~\cite{sheemar2025secrecy}. Beyond security, holographic patterns open a new dimension for multiple access. Holographic-pattern division multiple access~\cite{deng2022hdma} and RHS-enabled cell-free networks in the near field~\cite{li2024performance} show how RHSs can serve many users with few RF chains.

\subsection{High-Frequency Links and Extended Reality}
At mmWave and THz frequencies, phased arrays are expensive and energy-intensive, and apertures must be large to overcome path loss~\cite{rappaport2019wireless}. Early examples include holographic RISs for THz massive MIMO~\cite{wan2021terahertz} and near-field wideband holographic extremely large-scale MIMO~\cite{xu2024near}. At optical frequencies, IRSs in cell-free optical wireless networks~\cite{jalali2025placement} point toward holographic optical surfaces.

Immersive extended reality (XR) and telepresence need multi-gigabit rates, low latency and beams that follow the head movements of users. Accordingly, the authors of~\cite{jalali2024location} optimized RIS placement and resource allocation for multi-user mmWave virtual reality. Location-based real-time configuration of surfaces for multi-user mmWave sensing and communication was studied in~\cite{lemic2024location,amat2023real}. An RHS-based access point is a natural next step, because it can form several narrow beams with few RF chains and, in small rooms, focus energy on each headset in the near field (\figref{fig:mounting_rhs}(b)). The term \emph{holographic communication} is ambiguous. It denotes both an application (transmitting three-dimensional holographic content) and antenna technologies, such as holographic MIMO and RHS, that synthesize wavefronts holographically~\cite{song2024will}.

\textit{Lessons learned:} The RHS complements rather than replaces the RIS. An RIS suits links that must bypass obstacles, whereas an RHS suits transmitters or receivers that need a large, low-cost aperture. The most promising RHS applications combine many beams, low power and tight size or weight constraints, as in holographic ISAC, energy-aware IoT access, XR access points and terminals on satellites, UAVs or vehicles. Many RHS application studies still rely on single-cell, idealized models, which leaves considerable room for system-level research.

\section{Standardization and Industrial Progress}\label{sec:standards}

A technology reaches operational networks through standards and commercial products.

\subsection{Standardization Activities}
ETSI established an Industry Specification Group to study RIS ahead of formal standardization. The group's first three reports, published in 2023, address use cases and requirements~\cite{etsi2023ris001}, architecture and standardization impact~\cite{etsi2023ris002} and channel models with an evaluation methodology~\cite{etsi2023ris003}. These reports identify channel estimation, control signaling, inter-operator coexistence and EM-field exposure as key issues. \revtwo{The ISG was launched in September 2021, and its deployment scenarios, hardware architectures, operating modes and roadmap are overviewed in~\cite{liu2025sustainable}. Four further reports cover implementation and practical considerations, including prototypes, field trials and cost~\cite{etsi2025ris004}, diversity and multiplexing~\cite{etsi2025ris005}, multi-functional surfaces that combine transmission, reflection and sensing~\cite{etsi2025ris006} and near-field channel modeling~\cite{etsi2026ris007}. The first group specification defines test methods together with the parameters that characterize the performance of an RIS~\cite{etsi2026ris008}.}

The 3rd Generation Partnership Project (3GPP) has not yet standardized RIS, but Release 18 introduced network-controlled repeaters (NCRs), active amplify-and-forward devices with BS-controlled beamforming~\cite{carvalho2024network}. NCRs share control-plane concepts with RIS and are regarded as a stepping stone toward surface-based solutions in 5G-Advanced and 6G~\cite{carvalho2024network}. The IMT-2030 framework, adopted by the International Telecommunication Union Radiocommunication Sector in 2023, lists ISAC and ubiquitous connectivity among its usage scenarios~\cite{itu2023framework}. These are the two areas in which holographic apertures are most promising.

Because an RHS is an antenna implementation rather than a new network node, it can be deployed largely without air-interface changes. Standardization remains relevant in three areas. First, holographic codebooks, near-field beam training and beam reporting must be compatible with 3GPP beam management. Second, the hybrid digital--holographic structure observes the channel through only a few RF chains, which affects channel sounding and CSI feedback. Third, sub-wavelength elements and strong near-field focusing raise new questions for radiated conformance testing and EM-field exposure assessment. The ETSI evaluation methodology~\cite{etsi2023ris003} is a natural starting point. \revtwo{The near-field channel models of~\cite{etsi2026ris007} and the test methods of~\cite{etsi2026ris008} are equally relevant to holographic apertures.}

\subsection{Industrial Products and Outlook}
Commercial flat-panel satellite terminals with liquid-crystal-tuned metamaterial elements~\cite{kymeta2019metamaterial} and holographic beamformers for mmWave fixed wireless access~\cite{pivotal2019holographic} show that holographic metasurface antennas can be manufactured at scale. {Because they require no air-interface changes, these antennas reached the market without dedicated standardization.} Ultimately, the IMT-2030 requirements~\cite{itu2023framework} will determine how much of the surface technology reviewed here enters the first 6G specifications.

\textit{Lessons learned:} Surface-related standardization has progressed from group reports to repeater specifications, and surfaces are expected to follow. \revtwo{ETSI has also issued a first group specification, on RIS testing.} For RHS, the relevant work concerns beam management, CSI acquisition and testing rather than new protocols. Commercially available holographic antennas reduce manufacturing risk. Interoperable evaluation methodologies will be decisive for comparing RHS with phased arrays in 6G trials.

\section{Open Challenges and Future Research Directions}\label{sec:future}

\begin{figure*}[!t]
\centering
\resizebox{\textwidth}{!}{\ifusetikzsources\input{figures/fig_roadmap}\else\includegraphics{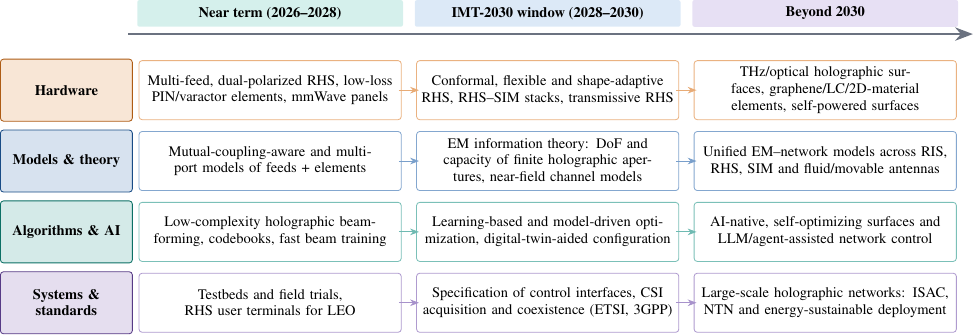}\fi}
\caption{Research roadmap for RHSs along four lanes: hardware, models and theory, algorithms and AI, as well as systems and standards. Each lane spans the near term (2026--2028), the IMT-2030 window (2028--2030) and the period beyond 2030.}
\label{fig:roadmap}
\end{figure*}

The RHS is a nascent technology. \figref{fig:roadmap} arranges along four lanes the open problems that, in our view, will shape its development over the next decade.

\subsection{Electromagnetically Consistent Models and Measurements}
As noted in \secref{sec:rhs_design}, most RHS models neglect mutual coupling among elements and feeds as well as reference-wave depletion and perturbation. Multiport network theory, already successful for RIS, BD-RIS {and SIM}~\cite{gradoni2021end,shen2022modeling,direnzo2022communication,pettanice2026modeling}, should be combined with waveguide-fed metasurface models~\cite{smith2017analysis} into tractable yet accurate RHS models. Such models must also connect to EM information theory~\cite{pizzo2022nyquist} to determine how closely an amplitude-only holographic aperture approaches the DoF and capacity of an ideal continuous aperture.

Measured channels of large holographic apertures are scarce, especially in the radiating near field, and the campaigns that validated RIS path-loss models~\cite{tang2021wireless} have no RHS counterpart. Common evaluation methodologies (\secref{sec:standards}), open datasets and open-source simulators would allow fair comparisons among RHS designs and with phased arrays.

\begin{figure}[!t]
\centering
\resizebox{\columnwidth}{!}{\ifusetikzsources\input{figures/fig_shape_adaptive}\else\includegraphics{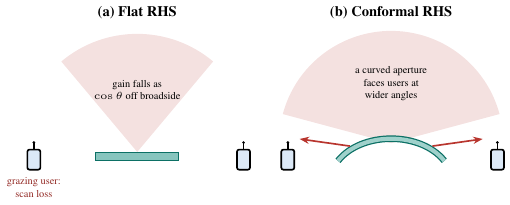}\fi}
\caption{Physical shape adaptation. (a) A flat RHS loses gain toward users at grazing angles. (b) A conformal (curved) RHS faces users over a wider range of angles. This complements the electronic shape adaptation of \secref{sec:shape}, which changes the active region of a planar panel (\figref{fig:shape_concept}).}
\label{fig:shape_adaptive}
\end{figure}

\subsection{Shape-Adaptive, Conformal and User-Side RHS}
\emph{Electronic} shape adaptation keeps the panel planar and switches which elements radiate. Selecting the activation shape jointly with the beamformers improves the multi-user rate~\cite{jalali2025shape,jalali2026shape}, and AI can make this selection at a fraction of the cost of an exhaustive search (\secref{sec:shape_ai}). By contrast, \emph{physical} reshaping with conformal substrates (\figref{fig:shape_adaptive}) lets the aperture follow a curved platform and face users over a wider angular range (\secref{sec:conformal}). Modeling the reference wave on curved substrates and validating shape-dependent radiation patterns by measurement remain open problems. No user-side RHS has yet been demonstrated in handsets, laptops or wearables, where small and often curved form factors, tight power budgets, body effects on the reference wave and short-range exposure limits constrain the design.

\subsection{Hybrid Architectures, Wave-Domain Computing and Higher Frequencies}
SIMs process waves through cascaded layers~\cite{an2023stackeda} and BD-RISs interconnect their elements~\cite{li2024reconfigurable}, whereas RHSs synthesize waves from a guided reference wave. Combining these architectures, for example by placing transmissive SIM layers above an RHS, could provide both phase and amplitude control without phase shifters. Holographic metasurfaces may also compute in the wave domain~\cite{omam2025holographic}. For instance, an RHS that extracts features of the received field before digitization could reduce the burden on its few RF chains.

Higher frequencies offer more bandwidth, but PIN diodes become lossy above a few tens of gigahertz. THz RHSs therefore require liquid crystals~\cite{che2020reconfigurable}, phase-change materials, graphene or other two-dimensional materials. Beam squint, near-field effects and fabrication tolerances become more critical~\cite{di2021reconfigurable,xu2024near}. At optical frequencies, IRSs for cell-free optical wireless networks~\cite{jalali2025placement} provide a starting point for holographic transceivers.

\subsection{AI-Native Holographic Surfaces}
An RHS has a large configuration space and observes its channel through only a few RF chains, which makes learning-based control attractive. Deep learning for beam prediction~\cite{jalali2024fast}, learned CSI compression~\cite{song2024variable} and federated learning for holographic positioning~\cite{hu2023holofed} constitute initial steps. Large generative and language models for telecommunications~\cite{bariah2024large} could help configure surfaces from high-level intents or act as agents that coordinate many surfaces. Open questions concern model generalization across sites and surface shapes, training-data cost and interpretability.

\subsection{Network Integration, Sustainability and Security}
Network-level questions include the placement of RHS-based BSs and terminals, coexistence with RISs and NCRs of other operators, cell-free operation~\cite{li2024performance} and CSI acquisition overhead at scale. Non-terrestrial networks add Doppler shifts, long delays and rapidly changing geometry~\cite{deng2022holographic}. Every reconfigurable surface needs a control link, and its latency, reliability, and overhead limit how fast the surface can react. In a BS-integrated RHS, this link is internal, but the holographic patterns must still be computed and updated at the pace of beam management. Planning such deployments requires system-level simulators and digital twins with realistic models.

Low power consumption is a principal advantage of RHSs, but the static power of thousands of diodes and their control circuitry must be accounted for~\cite{wang2023static}. Element activation, amplitude quantization, sleep modes and energy harvesting can reduce the net power consumption. The system-level study in~\cite{parker2026toward} placed such strategies in the broader context of sustainable future wireless networks. Life-cycle assessments that compare RHSs with phased arrays are still missing.

Narrow beams and nulls can improve security, but an RHS can also be jammed or spoofed, and its configuration link can be attacked. Robust anti-jamming designs~\cite{jalali2026rhosi,jalali2026reconfigurable} and secrecy optimization~\cite{sheemar2025secrecy} are early contributions. Because near-field focusing concentrates energy, the design must also respect EM-field exposure constraints.

\section{Conclusion}\label{sec:conclusion}

This paper traced the evolution of programmable wireless metasurfaces, from the optical hologram and the reflectarray, through {RIS research}, to the RHS. {The RIS demonstrated that the propagation environment can be optimized, and subsequent research generalized its early concepts through refined path-loss models, full-space coverage, richer wave transformations and efficient channel acquisition. These research directions led to} new surface forms, from STAR-RISs and IOSs to active RISs, BD-RISs and SIMs. The RHS {extends} this progression by moving the metasurface into the transceiver. By guiding a reference wave{, typically from embedded feeds,} and programming the radiation amplitudes of its elements according to the holographic rule, it realizes large apertures with few RF chains, low cost and low power consumption. {The RHS complements rather than replaces the RIS.}

We detailed the fundamentals, from the meta-atom and scattering orders to path-loss regimes, mounting, feeding and curvature. After describing the RHS, its leaky-wave radiation and comparing it with RISs, phased arrays and DMAs, we reviewed its modeling, beamforming, channel acquisition and near-field operation. In our multi-user design example, an RHS with 4 RF chains and 1-bit elements recovers most of the sum rate of a fully digital array. We also showed that the electronically selected aperture shape should follow the user geometry and that a small AI model with physics-informed features selects shapes that achieve nearly the exhaustive-search rate. Finally, we surveyed prototypes, applications and standardization. Open research directions include EM-consistent models, shape-adaptive and conformal surfaces, hybrid multi-layer architectures, AI-native control, THz systems, sustainability and network-level deployment. We hope this survey will help researchers and engineers enter the field.

\bibliographystyle{IEEEtran}
\bibliography{IEEEabrv,short_v04}

\end{document}

%% file: figures/styles.tex
\definecolor{risblue}{HTML}{1F5FA8}
\definecolor{rhsteal}{HTML}{0F8C7E}
\definecolor{metaorange}{HTML}{D9731A}
\definecolor{warmred}{HTML}{B8352E}
\definecolor{softgray}{HTML}{6B7280}
\definecolor{lightgray}{HTML}{E5E7EB}
\definecolor{paleblue}{HTML}{DCE9F7}
\definecolor{paleteal}{HTML}{D5F0EC}
\definecolor{paleorange}{HTML}{FBE6D2}
\definecolor{palered}{HTML}{F6DAD8}
\definecolor{purple5}{HTML}{6D4AA8}
\definecolor{palepurple}{HTML}{E7E0F4}
\tikzset{
  box/.style={draw=#1!80!black, fill=#1!12, rounded corners=2pt, align=center, inner sep=3pt, font=\footnotesize},
  box/.default=risblue,
  arr/.style={-{Stealth[length=2.2mm]}, thick, color=#1},
  arr/.default=softgray,
  dasharr/.style={-{Stealth[length=2mm]}, thick, dashed, color=#1},
  dasharr/.default=softgray,
  lbl/.style={font=\scriptsize, align=center},
  wave/.style={decorate, decoration={snake, amplitude=0.6mm, segment length=2mm, post length=2mm}, -{Stealth[length=2mm]}, thick, color=#1},
  wave/.default=warmred,
  bs/.pic={
    \draw[thick, fill=lightgray] (-0.12,0) -- (0,0.9) -- (0.12,0) -- cycle;
    \draw[thick] (-0.25,0.9) -- (0.25,0.9);
    \foreach \x in {-0.25,-0.083,0.083,0.25} \draw[thick, fill=softgray] (\x,0.9) rectangle ++(0.04,0.18);
  },
  user/.pic={
    \draw[thick, fill=paleblue, rounded corners=1pt] (-0.11,0) rectangle (0.11,0.34);
    \draw[thick] (0,0.34) -- (0,0.46);
    \fill (0,0.46) circle (0.025);
  },
}

%% file: figures/fig_evolution.tex
\begin{tikzpicture}[x=1cm,y=1cm,
  ttl/.style={font=\footnotesize\bfseries, align=center},
  capt/.style={font=\scriptsize, align=center, text width=3.2cm},
  rf/.style={draw=metaorange!80!black, fill=paleorange, minimum width=0.42cm, minimum height=0.22cm, inner sep=0pt, font=\tiny},
  cell/.style={draw=#1!80!black, fill=#1!25, minimum size=0.17cm, inner sep=0pt},
  cell/.default=risblue]
  \begin{scope}[shift={(0,0)}]
    \node[ttl] at (1.6,3.25) {(a) Massive MIMO};
    \foreach \i in {0,...,5}{
      \node[rf] (rf\i) at (0.35,0.55+0.38*\i) {RF};
      \draw[thick] (rf\i.east) -- ++(0.25,0);
      \draw[thick, fill=softgray] ($(rf\i.east)+(0.25,-0.07)$) -- ++(0.12,0.07) -- ++(-0.12,0.07) -- cycle;
    }
    \draw[wave=warmred] (1.15,1.5) -- (2.6,2.3);
    \draw[wave=warmred] (1.15,1.5) -- (2.6,0.8);
    \pic at (2.85,2.15) {user}; \pic at (2.85,0.62) {user};
    \node[capt] at (1.6,-0.35) {One RF chain per antenna: high cost \& power};
  \end{scope}
  \begin{scope}[shift={(3.55,0)}]
    \node[ttl] at (1.6,3.25) {(b) RIS / IRS};
    \pic at (0.2,0.3) {bs};
    \foreach \i in {0,...,8} \node[cell] at (2.0+0.17*\i,2.75) {};
    \draw[thick, softgray] (1.95,2.86) -- (3.55,2.86);
    \draw[wave=warmred] (0.35,1.25) -- (2.4,2.6);
    \draw[wave=warmred] (2.8,2.6) -- (3.0,0.85);
    \pic at (3.05,0.35) {user};
    \draw[dashed, softgray] (0.2,1.0) -- (3.0,0.45) node[pos=0.55, font=\tiny, sloped, above, black] {blocked};
    \node[capt] at (1.6,-0.35) {Passive reflection steers the wave around blockage};
  \end{scope}
  \begin{scope}[shift={(7.1,0)}]
    \node[ttl] at (1.6,3.25) {(c) STAR-RIS / IOS};
    \foreach \i in {0,...,8} \node[cell=purple5] at (1.6,0.55+0.2*\i) {};
    \pic at (0.15,0.15) {bs};
    \draw[wave=warmred] (0.3,1.1) -- (1.5,1.4);
    \draw[wave=warmred] (1.5,1.6) -- (0.55,2.5);
    \draw[wave=rhsteal] (1.7,1.4) -- (2.8,2.2);
    \pic at (0.4,2.55) {user}; \pic at (3.0,2.2) {user};
    \node[font=\tiny, purple5] at (1.05,2.35) {reflect};
    \node[font=\tiny, rhsteal!80!black] at (2.55,1.55) {refract};
    \node[capt] at (1.6,-0.35) {Serves users on both sides: full-space coverage};
  \end{scope}
  \begin{scope}[shift={(10.65,0)}]
    \node[ttl] at (1.6,3.25) {(d) Stacked metasurfaces};
    \node[rf] at (0.3,1.4) {RF};
    \draw[thick] (0.51,1.4) -- (0.75,1.4);
    \foreach \l in {0,1,2,3}{
      \foreach \i in {0,...,8} \node[cell=metaorange] at (0.95+0.42*\l,0.55+0.2*\i) {};
    }
    \foreach \l in {0,1,2}{\draw[softgray, densely dotted] (1.03+0.42*\l,0.7) -- (1.29+0.42*\l,2.1);\draw[softgray, densely dotted] (1.03+0.42*\l,2.1) -- (1.29+0.42*\l,0.7);}
    \draw[wave=warmred] (2.4,1.6) -- (3.2,2.4);
    \draw[wave=warmred] (2.4,1.2) -- (3.2,0.5);
    \node[capt] at (1.6,-0.35) {Wave-domain processing through cascaded layers};
  \end{scope}
  \begin{scope}[shift={(14.2,0)}]
    \node[ttl] at (1.6,3.25) {(e) RHS};
    \fill[paleteal] (0.4,0.95) rectangle (2.8,1.25);
    \draw[thick, rhsteal!80!black] (0.4,0.95) rectangle (2.8,1.25);
    \node[rf] (feed) at (0.12,1.1) {};
    \node[font=\tiny, left] at (-0.08,1.1) {feed};
    \foreach \i in {0,...,10}{ \pgfmathsetmacro{\a}{25+60*(0.5+0.5*cos(\i*70))} \node[cell=rhsteal, fill=rhsteal!\a] at (0.55+0.21*\i,1.37) {}; }
    \draw[-{Stealth}, metaorange, thick, decorate, decoration={snake, amplitude=0.4mm, segment length=1.6mm, post length=1.5mm}] (0.5,1.1) -- (2.7,1.1);
    \node[font=\tiny, metaorange!80!black] at (1.6,0.78) {reference wave};
    \draw[wave=warmred] (1.3,1.55) -- (2.5,2.75);
    \draw[wave=warmred] (1.9,1.55) -- (3.1,2.75);
    \node[font=\tiny, rhsteal!80!black, align=center] at (0.75,2.25) {object\\wave};
    \node[capt] at (1.6,-0.35) {Antenna with feeds on board: holographic beams with few RF chains};
  \end{scope}
  \draw[-{Stealth[length=3mm]}, line width=1.2pt, softgray] (0.1,-1.0) -- (17.7,-1.0);
  \node[font=\scriptsize\itshape, fill=white, text=softgray!60!black] at (8.9,-1.0) {fewer RF chains, more control of the wave by the surface itself};
\end{tikzpicture}

%% file: figures/fig_metaatom.tex
\begin{tikzpicture}[x=1cm,y=1cm,
  ttl/.style={font=\scriptsize\bfseries},
  sl/.style={font=\scriptsize, inner sep=1pt},
  ground/.style={pattern=north east lines, pattern color=softgray},
  out/.style={-{Stealth[length=2.2mm]}, thick, color=#1},
  out/.default=risblue]
  \begin{scope}[shift={(0.1,0)}]
    \node[ttl] at (1.6,2.8) {(a) Reconfigurable meta-atom};
    \fill[lightgray] (0.45,0.35) rectangle (2.75,2.45);
    \draw[thick, softgray] (0.45,0.35) rectangle (2.75,2.45);
    \fill[metaorange!70] (0.75,0.72) rectangle (1.45,2.15);
    \fill[metaorange!70] (1.75,0.72) rectangle (2.45,2.15);
    \draw[thick] (1.45,1.45) -- (1.53,1.45); \draw[thick] (1.67,1.45) -- (1.75,1.45);
    \draw[fill=black] (1.53,1.37) -- (1.53,1.53) -- (1.66,1.45) -- cycle; \draw[thick] (1.67,1.37) -- (1.67,1.53);
    \draw[-{Stealth[length=1.3mm]}, thin] (1.6,0.64) -- (1.6,1.33);
    \node[sl] at (1.6,0.52) {PIN diode / varactor};
    \draw[semithick, black!70] (0.75,1.9) -- (0.28,1.9);
    \filldraw[fill=white, draw=black!75, semithick] (2.0,1.9) circle (0.05);
    \node[sl, anchor=west] at (2.06,1.9) {via};
    \node[sl, rotate=90, anchor=east] at (0.1,1.98) {bias line};
    \draw[{Stealth[length=1.2mm]}-{Stealth[length=1.2mm]}, thin, softgray] (0.45,0.17) -- (2.75,0.17);
    \node[sl, fill=white] at (1.6,0.17) {cell $\lesssim\lambda/2$};
    \node[sl] at (1.6,-0.13) {metal patches on a substrate};
  \end{scope}
  \begin{scope}[shift={(3.75,0)}]
    \node[ttl] at (2.2,2.8) {(b) Tuning technologies};
    \foreach \t/\d/\c [count=\k] in {PIN diode/{1-bit, ns, low cost}/risblue, Varactor/{continuous phase}/rhsteal, Liquid crystal/{mmWave/THz, slow}/purple5, MEMS/{low loss, low power}/metaorange, {Graphene, VO$_2$}/{THz, tunable $\sigma$}/warmred}{
      \node[draw=\c!80!black, fill=\c!12, rounded corners=1pt, font=\scriptsize\bfseries, text width=1.8cm, align=center, minimum height=0.34cm, inner sep=1.5pt] at (1.0,2.6-0.44*\k) {\t};
      \node[sl, anchor=west] at (2.05,2.6-0.44*\k) {\d};
    }
  \end{scope}
  \begin{scope}[shift={(0,-3.6)}]
    \node[ttl] at (4.3,3.02) {(c) Phase gradient $\Rightarrow$ anomalous reflection};
    \foreach \i in {0,...,11}{
      \pgfmathtruncatemacro{\ph}{mod(\i*45,360)}
      \pgfmathtruncatemacro{\sh}{12+\ph/360*72}
      \fill[risblue!\sh] (0.7+0.55*\i,0.75) rectangle ++(0.5,0.25);
      \draw[risblue!80!black] (0.7+0.55*\i,0.75) rectangle ++(0.5,0.25);
    }
    \node[sl, anchor=west, align=left] at (7.32,0.875) {$\Phi(x)$\\[-1pt]$\mathrm{mod}\;2\pi$};
    \draw[decorate, decoration={brace, mirror, amplitude=3pt}, thin] (0.7,0.68) -- (5.05,0.68)
      node[midway, below=2.5pt, sl] {one $2\pi$ cycle, $\Lambda=2\lambda$};
    \node[sl] at (6.3,0.5) {darker = larger $\Phi$};
    \coordinate (P) at (4.0,1.05);
    \draw[dashed, softgray] (P) -- ++(0,1.5) node[above, sl] {normal};
    \draw[arr=warmred] ($(P)+(110:1.55)$) node[left, sl, text=warmred] {incident} -- ($(P)+(110:0.05)$);
    \draw[dasharr=softgray] ($(P)+(70:0.05)$) -- ($(P)+(70:1.35)$) node[right, sl, text=softgray] {specular};
    \draw[arr=risblue] ($(P)+(32.65:0.05)$) -- ($(P)+(32.65:1.6)$) node[right, sl, text=risblue] {anomalous};
    \draw[thin, warmred] ($(P)+(90:0.7)$) arc[start angle=90, end angle=110, radius=0.7];
    \node[sl, text=warmred] at ($(P)+(100.5:1.0)$) {$\theta_i$};
    \draw[thin, risblue] ($(P)+(90:0.95)$) arc[start angle=90, end angle=32.65, radius=0.95];
    \node[sl, text=risblue] at ($(P)+(55:1.16)$) {$\theta_r$};
    \node[font=\scriptsize, fill=white, draw=softgray, rounded corners=1pt] at (1.85,1.9) {$\sin\theta_r-\sin\theta_i=\dfrac{\lambda}{2\pi}\dfrac{d\Phi}{dx}$};
  \end{scope}
  \begin{scope}[shift={(0,-5.55)}]
    \node[ttl] at (4.3,1.87) {(d) The stack-up sets the operating mode};
    \def\sub#1{\fill[lightgray] (#1-0.7,0) rectangle (#1+0.7,0.3); \draw[softgray, thin] (#1-0.7,0) rectangle (#1+0.7,0.3);}
    \def\gnd#1{\fill[ground] (#1-0.7,-0.11) rectangle (#1+0.7,0); \draw[very thick, softgray!60!black] (#1-0.7,0) -- (#1+0.7,0);}
    \def\topm#1#2{\foreach \e in {-0.47,0,0.47}{\fill[metaorange] (#1+\e-0.17,#2) rectangle (#1+\e+0.17,#2+0.055);}}
    \foreach \xc/\a/\b in {0.85/Reflect/(RIS), 2.55/Transmit/{(lens, SIM)}, 4.25/Split/{(STAR, IOS)}, 5.95/Absorb/(matched), 7.65/Radiate/{(RHS, DMA)}}{
      \node[ttl] at (\xc,1.42) {\a};
      \node[sl] at (\xc,1.17) {\b};
    }
    \sub{0.85}\gnd{0.85}\topm{0.85}{0.3}
    \draw[arr=warmred] (0.85-0.394,0.97) -- (0.85-0.05,0.42);
    \draw[out] (0.85+0.05,0.42) -- (0.85+0.394,0.97);
    \sub{2.55}\topm{2.55}{0.3}\topm{2.55}{0.123}\topm{2.55}{-0.055}
    \draw[arr=warmred] (2.55-0.394,0.97) -- (2.55-0.05,0.42);
    \draw[out] (2.55+0.02,-0.12) -- (2.55+0.364,-0.67);
    \sub{4.25}\topm{4.25}{0.3}
    \draw[very thick, softgray!60!black, dash pattern=on 2.2pt off 1.6pt] (4.25-0.7,0) -- (4.25+0.7,0);
    \draw[arr=warmred] (4.25-0.394,0.97) -- (4.25-0.05,0.42);
    \draw[out] (4.25+0.05,0.42) -- (4.25+0.294,0.81);
    \draw[out] (4.25+0.02,-0.08) -- (4.25+0.264,-0.47);
    \fill[white] (5.95-0.7,0) rectangle (5.95+0.7,0.3); \draw[softgray, thin] (5.95-0.7,0) rectangle (5.95+0.7,0.3);
    \gnd{5.95}
    \fill[black!65] (5.95-0.7,0.3) rectangle (5.95+0.7,0.35);
    \draw[{Stealth[length=1mm]}-{Stealth[length=1mm]}, very thin] (5.95+0.6,0.02) -- (5.95+0.6,0.28);
    \node[sl] at (5.95+0.3,0.15) {$\lambda/4$};
    \node[sl, anchor=south] at (5.95+0.25,0.37) {$R_s=Z_0$};
    \draw[arr=warmred] (5.95-0.42,0.97) -- (5.95-0.42,0.42);
    \fill[lightgray] (7.65-0.55,0) rectangle (7.65+0.7,0.3); \draw[softgray, thin] (7.65-0.55,0) rectangle (7.65+0.7,0.3);
    \fill[ground] (7.65-0.7,-0.11) rectangle (7.65+0.7,0); \draw[very thick, softgray!60!black] (7.65-0.7,0) -- (7.65+0.7,0);
    \draw[metaorange!80!black, fill=paleorange] (7.65-0.7,0.02) rectangle (7.65-0.56,0.28);
    \node[sl, text=metaorange!80!black, anchor=north west] at (6.92,-0.13) {feed};
    \draw[metaorange, semithick, -{Stealth[length=1.6mm]}, domain=0:1.17, samples=90, smooth]
      plot ({7.13+\x},{0.15+0.05*exp(-0.7*\x)*sin(540*\x)});
    \foreach \n/\m in {0/1.0, 1/0.61, 2/0.05, 3/0.18, 4/0.80, 5/0.96}{
      \fill[metaorange, opacity=0.25+0.75*\m] (7.23+0.2*\n-0.06,0.3) rectangle (7.23+0.2*\n+0.06,0.355);
    }
    \foreach \n/\m in {0/1.0, 1/0.61, 4/0.80, 5/0.96}{
      \draw[out=rhsteal] (7.23+0.2*\n,0.4) -- ++(60:0.7*\m);
    }
    \foreach \xc/\a/\b in {0.85/{$\Gamma=\beta e^{j\theta}$}/{$T=0$}, 2.55/{$T=\beta e^{j\theta}$}/{$\Gamma\approx0$}, 4.37/{$|\Gamma|^2+|T|^2=1$}/{(lossless)}, 5.95/{$\Gamma=0$}/{$T=0$}, 7.65/{$k_s>k_0$}/{$m_n\in[0,1]$}}{
      \node[sl] at (\xc,-0.95) {\a};
      \node[sl] at (\xc,-1.21) {\b};
    }
    \draw[dashed, softgray, thin] (6.8,-1.32) -- (6.8,1.57);
    \draw[decorate, decoration={brace, mirror, amplitude=3pt}, thin, risblue] (0.15,-1.37) -- (6.65,-1.37)
      node[midway, below=2.5pt, sl, text=risblue] {fed from free space};
    \draw[decorate, decoration={brace, mirror, amplitude=3pt}, thin, rhsteal] (6.95,-1.37) -- (8.35,-1.37)
      node[midway, below=2.5pt, sl, text=rhsteal] {fed through a guide};
  \end{scope}
\end{tikzpicture}

%% file: figures/fig_metaatom_response.tex
\begin{tikzpicture}[x=1cm, y=1cm, font=\scriptsize,
    mattl/.style={font=\footnotesize\bfseries, anchor=south west, inner sep=0pt},
    malbl/.style={font=\scriptsize, inner sep=1pt},
    mabg/.style={fill=white, inner sep=0.8pt}]
\pgfplotsset{
  mapanel/.style={scale only axis, axis line style={softgray!80!black, thin}, tick style={softgray!80!black, thin},
    tick label style={font=\scriptsize}, label style={font=\scriptsize}, every tick/.style={thin},
    xlabel shift=-3pt, ylabel shift=-4pt, clip mode=individual},
}
\begin{axis}[mapanel, name=pb, at={(0.75cm,4.8cm)}, anchor=south west, width=2.95cm, height=2.1cm,
    xmin=4, xmax=8, ymin=-180, ymax=180, xtick={4,5,6,7,8}, ytick={-180,-90,0,90,180},
    xlabel={$f$ [GHz]}, ylabel={$\angle\Gamma$ [deg]}]
  \draw[softgray!60, thin] (axis cs:4,0) -- (axis cs:8,0);
  \draw[black, densely dotted, thin] (axis cs:5.8,-180) -- (axis cs:5.8,180);
  \addplot[risblue!35, semithick] table[x=f, y=c025] {figures/data/metaatom_phase.dat};
  \addplot[risblue!60, semithick] table[x=f, y=c035] {figures/data/metaatom_phase.dat};
  \addplot[risblue!85, semithick] table[x=f, y=c045] {figures/data/metaatom_phase.dat};
  \addplot[risblue!70!black, semithick] table[x=f, y=c060] {figures/data/metaatom_phase.dat};
  \fill[risblue!35] (axis cs:7.332,0) circle (1.1pt);
  \fill[risblue!60] (axis cs:6.196,0) circle (1.1pt);
  \fill[risblue!85] (axis cs:5.465,0) circle (1.1pt);
  \fill[risblue!70!black] (axis cs:4.733,0) circle (1.1pt);
  \node[malbl, anchor=south west] at (axis cs:7.36,4) {7.3};
  \node[malbl, anchor=south west] at (axis cs:6.23,4) {6.2};
  \node[malbl, anchor=north east] at (axis cs:5.43,-4) {5.5};
  \node[malbl, anchor=north east] at (axis cs:4.70,-4) {4.7};
  \node[malbl, anchor=north west] at (axis cs:5.82,-5) {$f_c$};
  \draw[-{Stealth[length=1.2mm]}, softgray!80!black] (axis cs:7.85,150) -- (axis cs:6.65,150)
    node[malbl, pos=0.45, below] {$C\uparrow$};
\end{axis}
\node[mattl] at ($(pb.north west)+(-0.7,0.17)$) {(b) Resonance tuned by $C$};
\begin{axis}[mapanel, name=pc, at={(4.95cm,4.8cm)}, anchor=south west, width=2.95cm, height=2.1cm,
    xmin=-180, xmax=180, ymin=0.2, ymax=1.05, xtick={-180,-90,0,90,180}, ytick={0.4,0.6,0.8,1},
    xlabel={$\angle\Gamma$ [deg]}, ylabel={$|\Gamma|$}]
  \addplot[risblue!35, semithick] table[x=ph1k, y=a1k] {figures/data/metaatom_ampphase.dat};
  \addplot[risblue!65, semithick] table[x=ph2k, y=a2k] {figures/data/metaatom_ampphase.dat};
  \addplot[risblue!70!black, semithick] table[x=ph5k, y=a5k] {figures/data/metaatom_ampphase.dat};
  \node[malbl, anchor=south] at (axis cs:0,0.453) {0.45};
  \node[malbl, anchor=south] at (axis cs:0,0.683) {0.68};
  \node[malbl, anchor=south] at (axis cs:0,0.860) {0.86};
  \draw[-{Stealth[length=1.2mm]}, softgray!80!black] (axis cs:-80,0.47) -- (axis cs:-80,0.97);
  \node[malbl, anchor=north] at (axis cs:-80,0.47) {$R\uparrow$};
  \draw[{Stealth[length=1.1mm]}-{Stealth[length=1.1mm]}, softgray!80!black] (axis cs:-166.2,0.29) -- (axis cs:140.0,0.29)
    node[malbl, pos=0.7, above=-0.5pt] {span $306^\circ$};
\end{axis}
\node[mattl] at ($(pc.north west)+(-0.7,0.17)$) {(c) Amplitude dip at $f_c$};
\begin{axis}[mapanel, name=pd, at={(0.75cm,0.65cm)}, anchor=south west, width=3.15cm, height=2.85cm,
    xmin=-1.45, xmax=1.6, ymin=-1.38, ymax=1.38, axis equal image,
    xtick={-1,0,1}, ytick={-1,0,1}, xlabel={$\mathrm{Re}\,\Gamma$}, ylabel={$\mathrm{Im}\,\Gamma$}]
  \draw[softgray!50, thin] (axis cs:-1.45,0) -- (axis cs:1.6,0);
  \draw[softgray!50, thin] (axis cs:0,-1.38) -- (axis cs:0,1.38);
  \draw[softgray, densely dashed, thin] (axis cs:0,0) circle[radius=1];
  \addplot[softgray, semithick, densely dotted] table[x=re_rz0, y=im_rz0] {figures/data/metaatom_circle_neg.dat};
  \addplot[risblue, semithick, densely dotted] table[x=re_r2k, y=im_r2k] {figures/data/metaatom_circle_neg.dat};
  \addplot[purple5, semithick, densely dotted] table[x=re_rm2k, y=im_rm2k] {figures/data/metaatom_circle_neg.dat};
  \addplot[softgray, very thick] table[x=re_rz0, y=im_rz0] {figures/data/metaatom_circle.dat};
  \addplot[risblue, very thick] table[x=re_r2k, y=im_r2k] {figures/data/metaatom_circle.dat};
  \addplot[purple5, very thick] table[x=re_rm2k, y=im_rm2k] {figures/data/metaatom_circle.dat};
  \fill (axis cs:-1,0) circle (1.3pt);
  \fill[softgray] (axis cs:0,0) circle (1.3pt);
  \fill[risblue] (axis cs:0.683,0) circle (1.3pt);
  \fill[purple5] (axis cs:1.464,0) circle (1.3pt);
  \addplot[only marks, mark=*, mark size=1.6pt, metaorange] table[x=re, y=im] {figures/data/metaatom_pin.dat};
  \node[malbl, mabg, text=risblue] at (axis cs:0.43,-0.59) {$2\,\mathrm{k}\Omega$};
  \node[malbl, text=softgray!80!black] at (axis cs:-0.5,0.2) {$R{=}Z_0$};
  \node[malbl, mabg, text=purple5] at (axis cs:1.10,-0.87) {$-2\,\mathrm{k}\Omega$};
  \node[malbl, anchor=east] at (axis cs:-1.03,0.13) {$-1$};
  \node[malbl, mabg, anchor=west, text=metaorange!85!black] at (axis cs:0.07,0.86) {1-bit};
  \node[malbl, anchor=north east, text=purple5] at (axis cs:1.58,1.36) {active};
  \node[malbl, mabg, anchor=south west, text=softgray!80!black] at (axis cs:-1.43,-1.36) {absorber};
  \draw[softgray!80!black, thin, -{Stealth[length=1mm]}] (axis cs:-0.85,-1.1) -- (axis cs:-0.045,-0.06);
\end{axis}
\node[mattl] at ($(pd.north west)+(-0.7,0.17)$) {(d) Free-space excitation};
\begin{axis}[mapanel, name=pe, at={(5.12cm,0.65cm)}, anchor=south west, width=2.78cm, height=2.85cm,
    xmin=-0.22, xmax=1.324, ymin=-0.79, ymax=0.79, axis equal image,
    xtick={0,0.5,1}, ytick={-0.5,0,0.5}, xlabel={$\mathrm{Re}\,q$}, ylabel={$\mathrm{Im}\,q$}]
  \draw[softgray!50, thin] (axis cs:-0.22,0) -- (axis cs:1.324,0);
  \draw[softgray!50, thin] (axis cs:0,-0.79) -- (axis cs:0,0.79);
  \draw[metaorange, line width=2.4pt, opacity=0.5] (axis cs:0,0) -- (axis cs:1,0);
  \addplot[rhsteal, very thick] table[x=re, y=im] {figures/data/metaatom_lorentz.dat};
  \draw[softgray!80!black, densely dashed, thin] (axis cs:0,0) -- (axis cs:0.25,0.4330);
  \draw[softgray!80!black, thin] (axis cs:0.16,0) arc[start angle=0, end angle=60, radius=0.16];
  \node[malbl] at (axis cs:0.27,0.12) {$60^\circ$};
  \fill[rhsteal] (axis cs:1,0) circle (1.6pt);
  \fill[rhsteal] (axis cs:0.03846,-0.19231) circle (1.6pt);
  \draw[rhsteal, fill=white, thick] (axis cs:0.25,0.4330) circle (1.6pt);
  \node[malbl, anchor=south west] at (axis cs:1.0,0.03) {ON};
  \node[malbl, anchor=west] at (axis cs:0.07,-0.23) {OFF};
  \node[malbl, anchor=south west] at (axis cs:0.31,0.5) {$|q|=0.5$};
  \node[malbl, text=metaorange!85!black] at (axis cs:0.55,-0.09) {$m_n$};
  \node[malbl] at (axis cs:0.5,-0.665) {$|q|=\cos\angle q$};
\end{axis}
\node[mattl] at ($(pe.north west)+(-0.7,0.17)$) {(e) Guided-wave excitation};
\begin{scope}[shift={(0,7.65)}]
  \node[mattl] at (0.05,2.05) {(a) Meta-atom and its equivalent circuit};
  \fill[pattern=north east lines, pattern color=softgray] (0.2,0.27) rectangle (3.5,0.42);
  \draw[thick] (0.2,0.42) -- (3.5,0.42);
  \fill[lightgray] (0.2,0.42) rectangle (3.5,0.95);
  \draw[softgray] (0.2,0.42) rectangle (3.5,0.95);
  \fill[metaorange] (0.3,0.95) rectangle (1.7,1.02);
  \fill[metaorange] (2.0,0.95) rectangle (3.4,1.02);
  \draw[thin] (1.7,1.02) -- (1.7,1.16) -- (1.78,1.16); \draw[thin] (1.95,1.16) -- (2.0,1.16) -- (2.0,1.02);
  \fill (1.78,1.08) -- (1.78,1.24) -- (1.89,1.16) -- cycle;
  \draw[semithick] (1.895,1.08) -- (1.895,1.24); \draw[semithick] (1.94,1.08) -- (1.94,1.24);
  \node[malbl] at (1.85,0.685) {substrate, $\varepsilon_r$};
  \node[malbl] at (1.95,1.42) {gap + varactor};
  \node[malbl, anchor=south] at (1.05,1.02) {patch};
  \draw[{Stealth[length=1mm]}-{Stealth[length=1mm]}, thin] (3.62,0.42) -- (3.62,0.95) node[malbl, midway, right] {$h$};
  \node[malbl, anchor=north] at (1.85,0.27) {ground plane};
  \draw[wave=warmred] (0.42,1.98) -- (0.42,1.08);
  \node[malbl, anchor=west, text=warmred] at (0.5,1.82) {incident};
  \draw[wave=risblue] (3.05,1.08) -- (3.05,1.98);
  \node[malbl, anchor=east, text=risblue] at (2.97,1.82) {$\Gamma$};
  \fill[paleblue] (4.35,0.75) rectangle (6.0,1.55);
  \draw[semithick] (4.35,1.55) -- (7.8,1.55);
  \draw[semithick] (4.35,0.75) -- (7.8,0.75);
  \node[malbl, align=center] at (5.17,1.15) {free space\\$Z_0=377\,\Omega$};
  \draw[densely dashed, softgray!80!black] (6.0,0.68) -- (6.0,1.68) node[malbl, above] {$Z_s$};
  \draw[-{Stealth[length=1.2mm]}, warmred] (4.5,1.78) -- (5.4,1.78);
  \draw[-{Stealth[length=1.2mm]}, risblue] (5.4,1.66) -- (4.5,1.66);
  \draw[semithick] (6.5,1.55) -- (6.5,1.4);
  \draw[semithick, decorate, decoration={zigzag, segment length=1.3mm, amplitude=0.7mm}] (6.5,1.4) -- (6.5,0.9);
  \draw[semithick] (6.5,0.9) -- (6.5,0.75);
  \node[malbl, anchor=west] at (6.6,1.15) {$R$};
  \draw[semithick] (7.15,1.55) -- (7.15,1.42);
  \draw[semithick, decorate, decoration={coil, aspect=0.5, segment length=1.25mm, amplitude=0.75mm}] (7.15,1.42) -- (7.15,0.88);
  \draw[semithick] (7.15,0.88) -- (7.15,0.75);
  \node[malbl, anchor=west] at (7.25,1.15) {$L$};
  \draw[semithick] (7.8,1.55) -- (7.8,1.2); \draw[semithick] (7.8,1.1) -- (7.8,0.75);
  \draw[thick] (7.65,1.2) -- (7.95,1.2); \draw[thick] (7.65,1.1) -- (7.95,1.1);
  \draw[-{Stealth[length=0.9mm]}, thin] (7.62,0.95) -- (8.0,1.36);
  \node[malbl, anchor=west] at (7.98,1.03) {$C$};
  \node[malbl, anchor=north west, align=left] at (4.3,0.66)
    {$L=\mu_0h=1.885$\,nH (substrate)\\$C=C_{\mathrm{gap}}+C_v$ (gap, varactor)\\$R$: metal, dielectric, diode losses};
\end{scope}
\end{tikzpicture}

%% file: figures/fig_scattering_orders.tex
\begin{tikzpicture}[x=1cm, y=1cm, ttl/.style={font=\scriptsize\bfseries, anchor=north west, inner sep=0pt},
  sl/.style={font=\scriptsize, inner sep=1pt}]
\pgfplotsset{sopanel/.style={scale only axis, label style={font=\scriptsize}, tick label style={font=\scriptsize},
  grid=major, grid style={line width=.1pt, draw=gray!25}, axis line style={line width=0.4pt},
  xlabel shift=-2pt, ylabel shift=-3pt}}
\begin{scope}[shift={(0,4.75)}]
  \node[ttl] at (0,3.95) {(a) Floquet orders of a supercell};
  \foreach \xa in {0.45,1.85}
    \shade[left color=risblue!15, right color=risblue!85] (\xa,0.6) rectangle ++(1.4,0.25);
  \shade[top color=white, bottom color=purple5!55] (0.45,0.85) rectangle (3.25,1.05);
  \node[sl, anchor=west, align=left, text=purple5] at (3.3,0.88) {$|m|\geq2$:\\evanescent};
  \draw[risblue!80!black, line width=0.8pt] (0.45,0.6) rectangle (3.25,0.85);
  \draw[risblue!80!black, line width=0.8pt] (1.85,0.6) -- (1.85,0.85);
  \draw[decorate, decoration={brace, mirror, amplitude=2.5pt}] (0.45,0.55) -- node[below=2pt, sl] {period $\Lambda$} (1.85,0.55);
  \node[sl, anchor=north, align=center] at (2.55,0.55) {$\Phi$: $0\to2\pi$};
  \coordinate (O) at (1.85,0.88);
  \draw[arr=warmred] (1.71,2.8) -- (1.71,0.92);
  \node[sl, anchor=north east, text=warmred, align=right] at (1.66,2.85) {incident\\$\theta_i=0$};
  \draw[dasharr=softgray] (O) -- ++(0,1.74);
  \node[sl, anchor=north west, align=left, text=softgray] at (1.92,2.7) {specular\\$m=0$, $6\,\%$};
  \draw[-{Stealth[length=2.2mm]}, risblue, very thick] (O) -- ++(20:1.55) coordinate (ep);
  \node[sl, anchor=south east, align=right, text=risblue!85!black] at ($(ep)+(0.68,0.08)$) {desired\\$m=+1$, $76\,\%$};
  \draw[-{Stealth[length=1.8mm]}, metaorange, semithick] (O) -- ++(160:1.55) coordinate (em);
  \node[sl, anchor=south, align=center, text=metaorange!85!black] at ($(em)+(0.05,0.05)$) {$m=-1$\\$18\,\%$};
  \draw[risblue, thin] (O) ++(90:0.55) arc[start angle=90, end angle=20, radius=0.55];
  \node[sl, text=risblue] at ($(O)+(50:0.72)$) {$\theta_r$};
  \node[sl, anchor=north east, align=right] at (4.3,3.68) {$\sin\theta_m=\sin\theta_i+m\lambda/\Lambda$\\[1pt]
    $\theta_r=70^\circ$: $\Lambda=1.064\lambda$};
\end{scope}
\node[ttl] at (4.6,8.7) {(b) Power split of a local design};
\begin{axis}[sopanel, at={(5.35cm,5.35cm)}, anchor=south west, width=3.0cm, height=2.8cm, clip=false,
  xmin=0, xmax=90, ymin=0, ymax=1.2, xtick={0,30,60,90}, ytick={0,0.5,1}, yticklabels={0,0.5,1},
  xlabel={Steering angle $\theta_r$ [deg]}, ylabel={Power fraction}, axis on top]
  \addplot[fill=lightgray, draw=none] table[x=thr, y=one] {figures/data/scattering_orders_eff.dat} \closedcycle;
  \addplot[fill=paleorange, draw=none] table[x=thr, y=cum] {figures/data/scattering_orders_eff.dat} \closedcycle;
  \addplot[fill=paleblue, draw=none] table[x=thr, y=eta_p1] {figures/data/scattering_orders_eff.dat} \closedcycle;
  \addplot[metaorange, line width=0.4pt] table[x=thr, y=cum] {figures/data/scattering_orders_eff.dat};
  \addplot[risblue, thick] table[x=thr, y=eta_p1] {figures/data/scattering_orders_eff.dat};
  \addplot[rhsteal, thick, dashed] coordinates {(0,1) (90,1)};
  \node[sl, anchor=south west, text=rhsteal!85!black] at (axis cs:0,1.025) {non-local};
  \addplot[only marks, mark=*, mark size=1pt, risblue] coordinates {(45,0.9706) (60,0.8889) (70,0.7596) (80,0.5043)};
  \node[sl, anchor=north east] at (axis cs:45,0.96) {0.97};
  \node[sl, anchor=north east] at (axis cs:60,0.88) {0.89};
  \node[sl, anchor=north east] at (axis cs:70,0.75) {0.76};
  \node[sl, anchor=north east] at (axis cs:80,0.50) {0.50};
  \node[sl, text=risblue!85!black] at (axis cs:65,0.2) {$m{=}{+1}$};
  \node[sl, text=metaorange!85!black, anchor=south] (lm1) at (axis cs:53,1.025) {$m{=}{-1}$};
  \draw[metaorange!85!black, line width=0.3pt] (lm1.south east) -- (axis cs:73,0.86);
  \node[sl, text=softgray, anchor=south] (lm0) at (axis cs:80,1.025) {$m{=}0$};
  \draw[softgray, line width=0.3pt] (lm0.south) -- (axis cs:87,0.8);
\end{axis}
\begin{scope}[shift={(5.47,5.47)}]
  \fill[white, opacity=0.9, rounded corners=1pt] (0,0) rectangle (1.42,1.02);
  \draw[softgray, line width=0.3pt, rounded corners=1pt] (0,0) rectangle (1.42,1.02);
  \fill[risblue!45] (0.1,0.25) rectangle (0.62,0.31);
  \draw[warmred, line width=0.4pt] (0.1,0.72) -- (0.1,0.31) (0.62,0.72) -- (0.62,0.31);
  \draw[-{Stealth[length=0.9mm]}, warmred, line width=0.4pt] (0.36,0.72) -- (0.36,0.45);
  \draw[risblue, line width=0.4pt] (0.1,0.31) -- ++(20:1.2) (0.62,0.31) -- ++(20:0.65) coordinate (rb);
  \draw[decorate, decoration={brace, mirror, amplitude=1.2pt}, line width=0.3pt] (0.1,0.22) -- node[below=0.5pt, sl] {$w$} (0.62,0.22);
  \draw[{Stealth[length=0.7mm]}-{Stealth[length=0.7mm]}, line width=0.3pt] (rb) -- ++(110:0.178);
  \node[sl, anchor=south east] at (1.42,0.72) {$w\cos\theta_r$};
\end{scope}
\node[ttl] at (0,4.5) {(c) Coding: quantized phases};
\begin{scope}[shift={(0.95,3.72)}]
  \node[sl, anchor=south] at (1.2,0.23) {codeword $c_n$};
  \node[sl, anchor=south] at (2.95,0.23) {loss};
  \node[sl, anchor=east, text=metaorange!85!black] at (-0.03,0.11) {1 bit};
  \node[sl, anchor=east, text=risblue] at (-0.03,-0.13) {2 bits};
  \node[sl, anchor=east, text=risblue!55] at (-0.03,-0.37) {3 bits};
  \node[sl, anchor=east, text=softgray] at (-0.03,-0.61) {cont.};
  \foreach \row/\b/\word in {0/1/{0,1,1,0,1,1,0,0,1,0,0,1}, 1/2/{0,1,3,0,1,2,0,1,2,0,1,2}, 2/3/{0,3,5,0,2,5,7,2,5,7,2,4}}{
    \foreach \q [count=\i from 0] in \word {
      \pgfmathtruncatemacro{\sh}{15+70*\q/2^\b}
      \fill[risblue!\sh] (0.2*\i,-0.24*\row) rectangle ++(0.2,0.22);
      \node[font=\scriptsize, inner sep=0pt] at (0.2*\i+0.1,-0.24*\row+0.11) {\ifnum\sh>50\color{white}\fi\q};
    }
  }
  \foreach \sh [count=\i from 0] in {15,37,60,82,35,57,80,32,55,77,30,52}
    \fill[risblue!\sh] (0.2*\i,-0.72) rectangle ++(0.2,0.22);
  \foreach \y in {0,-0.24,-0.48,-0.72}
    \draw[risblue!80!black, line width=0.25pt, xstep=0.2, ystep=0.22, shift={(0,\y)}] (0,0) grid (2.4,0.22);
  \node[sl, anchor=center, text=metaorange!85!black] at (2.95,0.11) {$3.9$\,dB};
  \node[sl, anchor=center, text=risblue] at (2.95,-0.13) {$0.9$\,dB};
  \node[sl, anchor=center, text=risblue!55] at (2.95,-0.37) {$0.2$\,dB};
  \node[sl, anchor=center, text=softgray] at (2.95,-0.61) {$0$\,dB};
\end{scope}
\begin{axis}[sopanel, at={(1.05cm,0.62cm)}, anchor=south west, width=3.2cm, height=2.26cm,
  xmin=-90, xmax=90, ymin=-30, ymax=3, xtick={-90,-40,0,40,90}, ytick={-30,-20,-10,0},
  xlabel={Angle $\theta$ [deg]}, ylabel={Norm. $|\mathrm{AF}|^2$ [dB]}, clip=true]
  \addplot[softgray, line width=0.4pt] table[x=theta, y=cont] {figures/data/scattering_orders_af.dat};
  \addplot[risblue!45, line width=0.4pt] table[x=theta, y=b3] {figures/data/scattering_orders_af.dat};
  \addplot[risblue, line width=0.5pt] table[x=theta, y=b2] {figures/data/scattering_orders_af.dat};
  \addplot[metaorange, line width=0.6pt] table[x=theta, y=b1] {figures/data/scattering_orders_af.dat};
  \node[sl, text=metaorange!85!black, anchor=east] (tw) at (axis cs:-56,-1.5) {twin};
  \draw[-{Stealth[length=1.2mm]}, metaorange!85!black, line width=0.4pt] (tw.east) -- (axis cs:-43,-3.6);
  \node[sl, anchor=south, align=center] (ql) at (axis cs:-2,-6.8) {quantization\\[-1pt]lobes};
  \draw[-{Stealth[length=1.2mm]}, softgray, line width=0.4pt] (ql.south) -- (axis cs:3.6,-9.6);
\end{axis}
\node[ttl] at (4.6,4.5) {(d) Space-time coding};
\begin{scope}[shift={(6.5,0)}]
  \def\ew{0.24}
  \foreach \n in {0,...,7}{
    \foreach \s in {0,...,7}{
      \pgfmathtruncatemacro{\st}{mod(\s-\n+16,8)>=4 ? 1 : 0}
      \pgfmathtruncatemacro{\sh}{15+70*\st/2}
      \fill[risblue!\sh] (-0.96+\ew*\n,1.6-0.15*\s) rectangle ++(\ew,-0.15);
    }
  }
  \draw[risblue!80!black, line width=0.2pt, xstep=\ew, ystep=0.15, shift={(-0.96,0.4)}] (0,0) grid (1.92,1.2);
  \draw[risblue!80!black, line width=0.6pt] (-0.96,0.4) rectangle (0.96,1.6);
  \fill[lightgray] (-0.96,1.75) rectangle (0.96,1.95);
  \foreach \n in {0,...,7} \draw[softgray, line width=0.3pt] (-0.96+\ew*\n,1.75) rectangle ++(\ew,0.2);
  \node[sl, anchor=east] at (-1.0,1.85) {surface};
  \draw[-{Stealth[length=1.2mm]}, softgray] (-1.12,1.6) -- node[sl, left, align=right] {time\\$T_0$} (-1.12,0.4);
  \draw[-{Stealth[length=1.2mm]}, softgray] (-0.96,0.3) -- node[sl, below] {element $n$, delay $n\Delta t$} (0.96,0.3);
  \begin{scope}[shift={(1.62,0.62)}]
    \draw[softgray, line width=0.3pt] (-0.55,0) -- (0.55,0);
    \foreach \m/\h/\c in {-3/0.09/rhsteal, -1/0.81/rhsteal, 1/0.81/risblue, 3/0.09/risblue}
      \draw[\c, line width=1.2pt] (0.15*\m,0) -- (0.15*\m,\h);
    \node[font=\tiny, text=warmred, inner sep=0pt] at (0,0.05) {$\times$};
    \node[sl, anchor=north] at (0,-0.02) {$f_c$};
    \node[sl, anchor=south] at (0,0.85) {$|a_m|^2$};
  \end{scope}
  \coordinate (O) at (0,1.97);
  \draw[-{Stealth[length=1.8mm]}, thick, warmred] (0,3.55) -- (0,2.3);
  \node[sl, text=warmred, anchor=south] at (0,3.55) {$f_c$};
  \draw[-{Stealth[length=1.8mm]}, risblue, thick] (O) -- ++(75.5:1.45) node[sl, anchor=south west, align=left, text=risblue!85!black] {$f_c+f_0$\\$40.5\,\%$};
  \draw[-{Stealth[length=1.8mm]}, rhsteal, thick] (O) -- ++(104.5:1.45) node[sl, anchor=south east, align=right, text=rhsteal!85!black] {$f_c-f_0$\\$40.5\,\%$};
  \draw[-{Stealth[length=1.5mm]}, risblue!55, semithick] (O) -- ++(41.4:0.95) node[sl, anchor=west, align=left, text=risblue!85!black] {$f_c+3f_0$\\$4.5\,\%$};
  \draw[-{Stealth[length=1.5mm]}, rhsteal!55, semithick] (O) -- ++(138.6:0.95) node[sl, anchor=east, align=right, text=rhsteal!85!black] {$f_c-3f_0$\\$4.5\,\%$};
  \node[sl, anchor=north, align=center] at (0,0.08) {$\sin\theta_m=m\,(\lambda/d)(\Delta t/T_0)$};
\end{scope}
\end{tikzpicture}

%% file: figures/fig_holography.tex
\begin{tikzpicture}[x=1cm,y=1cm, ttl/.style={font=\footnotesize\bfseries, align=center}]
  \tikzset{plate/.pic={
     \fill[lightgray] (-0.08,-1.1) rectangle (0.08,1.1);
     \foreach \k in {0,...,21}{\pgfmathtruncatemacro{\g}{50+45*cos(\k*55)} \fill[black!\g] (-0.08,-1.1+0.1*\k) rectangle (0.08,-1.0+0.1*\k);}
     \draw[thick] (-0.08,-1.1) rectangle (0.08,1.1);}}
  \begin{scope}
    \node[ttl] at (2.6,2.0) {(a) Optical recording};
    \foreach \y in {-0.8,-0.4,0,0.4,0.8} \draw[metaorange, thick, -{Stealth[length=1.5mm]}] (0.3,\y) -- (3.6,\y);
    \node[font=\scriptsize, metaorange!80!black] at (1.3,-1.25) {reference wave $R$};
    \fill[rhsteal!25, draw=rhsteal] (0.6,1.35) circle (0.22); \node[font=\tiny] at (0.6,1.35) {obj};
    \foreach \r in {0.9,1.6,2.3,3.0} \draw[rhsteal, thick] ([shift={(0.6,1.35)}]-35:\r) arc (-35:-10:\r);
    \node[font=\scriptsize, rhsteal!80!black] at (2.2,1.55) {object wave $O$};
    \pic at (3.8,0) {plate};
    \node[font=\scriptsize, align=center] at (4.55,-1.4) {records $|R+O|^2$};
  \end{scope}
  \begin{scope}[shift={(5.6,0)}]
    \node[ttl] at (2.6,2.0) {(b) Optical reconstruction};
    \foreach \y in {-0.8,-0.4,0,0.4,0.8} \draw[metaorange, thick, -{Stealth[length=1.5mm]}] (0.3,\y) -- (1.75,\y);
    \pic at (2.0,0) {plate};
    \foreach \y in {-0.6,0,0.6} \draw[rhsteal, very thick, -{Stealth[length=2mm]}] (2.15,\y) -- ++(2.0,0.9);
    \node[font=\scriptsize, rhsteal!80!black, align=center] at (3.8,-0.6) {reproduced\\object wave};
    \node[font=\scriptsize, metaorange!80!black] at (1.0,-1.25) {same $R$};
  \end{scope}
  \begin{scope}[shift={(11.0,0)}]
    \node[ttl] at (3.3,2.0) {(c) RF holography in an RHS};
    \fill[paleteal] (0.4,-0.55) rectangle (6.4,-0.15); \draw[thick, rhsteal!80!black] (0.4,-0.55) rectangle (6.4,-0.15);
    \node[draw=metaorange!80!black, fill=paleorange, font=\tiny, minimum width=0.5cm, minimum height=0.4cm] at (0.1,-0.35) {feed};
    \draw[metaorange, thick, -{Stealth[length=1.6mm]}, decorate, decoration={snake, amplitude=0.45mm, segment length=2mm, post length=1.5mm}] (0.5,-0.35) -- (6.3,-0.35);
    \node[font=\tiny, metaorange!80!black] at (3.4,-0.75) {reference wave: surface wave $\Psi_{\mathrm{ref}}(\mathbf r_n)$ launched by the feed};
    \foreach \i in {0,...,19}{
      \pgfmathsetmacro{\m}{0.5+0.5*cos(\i*62)}
      \pgfmathtruncatemacro{\s}{8+84*\m}
      \fill[rhsteal!\s] (0.5+0.29*\i,-0.12) rectangle ++(0.25,0.22);
      \draw[rhsteal!80!black, very thin] (0.5+0.29*\i,-0.12) rectangle ++(0.25,0.22);
    }
    \node[font=\tiny, align=center, fill=white, draw=softgray, rounded corners=1pt, text width=6.3cm] at (3.4,-1.35) {holographic pattern of element $n$:\\ $m_n=\tfrac12\bigl[1+\cos(\angle\Psi_{\mathrm{obj}}(\mathbf r_n)-\angle\Psi_{\mathrm{ref}}(\mathbf r_n))\bigr]$\\ (used as its radiation amplitude)};
    \foreach \x in {1.2,2.4,3.6,4.8} \draw[warmred, very thick, -{Stealth[length=2mm]}] (\x,0.15) -- ++(0.9,1.3);
    \node[font=\scriptsize, warmred!80!black, align=center] at (6.6,0.9) {object wave:\\beam to $(\theta_0,\phi_0)$};
  \end{scope}
\end{tikzpicture}

%% file: figures/fig_ris_system.tex
\begin{tikzpicture}[x=1cm,y=1cm]
  \pic[scale=1.3] at (0.4,0) {bs};
  \node[font=\scriptsize] at (0.4,-0.25) {BS ($M$ antennas)};
  \fill[pattern=north east lines, pattern color=softgray] (3.0,3.0) rectangle (5.6,3.2);
  \foreach \i in {0,...,7}{\foreach \j in {0,1}{\pgfmathtruncatemacro{\sh}{20+mod(\i*37+\j*53,60)}\fill[risblue!\sh] (3.1+0.3*\i,2.42+0.28*\j) rectangle ++(0.26,0.24);
     \draw[risblue!80!black, very thin] (3.1+0.3*\i,2.42+0.28*\j) rectangle ++(0.26,0.24);}}
  \node[font=\scriptsize, risblue!80!black] at (4.3,3.4) {RIS ($N$ elements, phases $\theta_1,\dots,\theta_N$)};
  \node[draw=softgray, fill=lightgray, font=\tiny, rounded corners=1pt, align=center] (ctrl) at (6.5,2.65) {RIS\\controller\\(FPGA)};
  \draw[thick, softgray] (ctrl.west) -- (5.55,2.65);
  \draw[dashed, -{Stealth[length=1.5mm]}, softgray] (0.4,1.45) -- (0.4,3.8) node[pos=0.6, left, font=\tiny, black, rotate=90, anchor=south] {control link} -| (ctrl.north);
  \pic at (6.2,0.2) {user}; \node[font=\scriptsize] at (6.2,-0.05) {UE $k$};
  \fill[softgray!50] (3.4,0.0) rectangle (3.75,1.3); \node[font=\tiny, rotate=90] at (3.575,0.65) {blockage};
  \draw[arr=warmred] (0.75,1.15) -- node[above, sloped, font=\scriptsize] {$\mathbf G$} (3.15,2.4);
  \draw[arr=warmred] (5.05,2.4) -- node[above, sloped, font=\scriptsize] {$\mathbf h_{r,k}$} (6.2,0.75);
  \draw[dasharr=softgray] (0.75,0.9) -- node[below, font=\scriptsize, pos=0.3] {$\mathbf h_{d,k}$} (6.0,0.45);
  \node[font=\scriptsize, fill=white, draw=softgray, rounded corners=1pt, align=center] at (3.3,-0.9) {$y_k=\bigl(\mathbf h_{d,k}^{H}+\mathbf h_{r,k}^{H}\boldsymbol\Theta\mathbf G\bigr)\mathbf x+n_k$, $\boldsymbol\Theta=\mathrm{diag}(\beta_1e^{j\theta_1},\dots,\beta_Ne^{j\theta_N})$};
\end{tikzpicture}

%% file: figures/fig_ris_pathloss.tex
\begin{tikzpicture}[x=1cm,y=1cm]
\begin{axis}[name=pg, at={(0,0)}, anchor=south west, scale only axis, width=7.2cm, height=4.3cm,
  xmode=log, xmin=0.1, xmax=1000, ymin=-170, ymax=0,
  xtick={0.1,1,10,100,1000}, xticklabels={$0.1$,$1$,$10$,$100$,$1000$},
  ytick={-160,-140,-120,-100,-80,-60,-40,-20,0},
  xlabel={Distance $d=d_1=d_2$ [m]}, ylabel={Path gain [dB]},
  label style={font=\footnotesize}, tick label style={font=\scriptsize},
  xlabel style={yshift=0.6ex}, ylabel style={yshift=-0.6ex},
  grid=major, grid style={line width=.1pt, draw=gray!25},
  legend style={font=\scriptsize, at={(0.99,0.985)}, anchor=north east, draw=gray!50, fill=white, fill opacity=0.92, text opacity=1, inner sep=1.5pt, row sep=-1pt},
  legend cell align=left, clip mode=individual]
  \addlegendimage{risblue, line width=1.1pt}
  \addlegendentry{$D=0.5$\,m, focusing}
  \addlegendimage{risblue, line width=0.8pt, dash pattern=on 2.5pt off 1.2pt}
  \addlegendentry{$D=0.5$\,m, uniform}
  \addlegendimage{metaorange, line width=1.1pt}
  \addlegendentry{$D=0.25$\,m, focusing}
  \addlegendimage{metaorange, line width=0.8pt, dash pattern=on 2.5pt off 1.2pt}
  \addlegendentry{$D=0.25$\,m, uniform}
  \addlegendimage{softgray, line width=0.5pt}
  \addlegendentry{asymptotes}
  \addplot[softgray, line width=0.5pt, forget plot] table[x=d, y=mirror] {figures/data/ris_pathloss.dat};
  \addplot[softgray, line width=0.5pt, forget plot] table[x=d, y=ff05] {figures/data/ris_pathloss.dat};
  \addplot[softgray, line width=0.5pt, forget plot] table[x=d, y=ff025] {figures/data/ris_pathloss.dat};
  \draw[softgray, densely dotted, thick] (axis cs:10.11,-170) -- (axis cs:10.11,-87.4);
  \draw[softgray, densely dotted, thick] (axis cs:40.44,-170) -- (axis cs:40.44,-99.5);
  \addplot[risblue, line width=1.1pt, forget plot] table[x=d, y=foc05] {figures/data/ris_pathloss.dat};
  \addplot[metaorange, line width=1.1pt, forget plot] table[x=d, y=foc025] {figures/data/ris_pathloss.dat};
  \addplot[metaorange, line width=0.8pt, dash pattern=on 2.5pt off 1.2pt, forget plot] table[x=d, y=uni025] {figures/data/ris_pathloss.dat};
  \addplot[risblue, line width=0.8pt, dash pattern=on 2.5pt off 1.2pt, forget plot] table[x=d, y=uni05] {figures/data/ris_pathloss.dat};
  \node[font=\scriptsize, softgray!70!black, rotate=-15.7, anchor=north] at (axis cs:0.7,-71.5) {mirror, $20$\,dB/decade};
  \node[font=\scriptsize, risblue!70!black, rotate=-29.3, anchor=center] at (axis cs:2.5,-44.5) {product law, $40$\,dB/decade};
  \node[font=\scriptsize, anchor=east] at (axis cs:9.6,-149.5) {crossover};
  \node[font=\scriptsize, anchor=east] at (axis cs:9.6,-161) {$2D^2\cos\theta_i/\lambda$};
  \node[font=\scriptsize, anchor=west] at (axis cs:10.6,-161) {$10$\,m};
  \node[font=\scriptsize, anchor=west] at (axis cs:42,-161) {$40$\,m};
  \draw[{Stealth[length=1.6mm]}-{Stealth[length=1.6mm]}, risblue!80!black] (axis cs:1,-66.4) -- (axis cs:1,-36.3);
  \node[font=\scriptsize, risblue!80!black, anchor=east, inner sep=1.5pt] at (axis cs:0.97,-52.5) {$31$\,dB};
\end{axis}
\begin{axis}[at={(0cm,4.43cm)}, anchor=south west, scale only axis, width=7.2cm, height=0.38cm,
  xmode=log, xmin=0.1, xmax=1000, ymin=0, ymax=1, axis lines=none, clip=false]
  \fill[paleorange] (axis cs:0.1,0) rectangle (axis cs:93.4,1);
  \fill[paleblue] (axis cs:93.4,0) rectangle (axis cs:1000,1);
  \draw[softgray] (axis cs:0.1,0) rectangle (axis cs:1000,1);
  \draw[softgray] (axis cs:93.4,0) -- (axis cs:93.4,1.25);
  \node[font=\scriptsize, text height=1.45ex, text depth=0.25ex] at (axis cs:3.06,0.5) {radiating near field};
  \node[font=\scriptsize, text height=1.45ex, text depth=0.25ex] at (axis cs:306,0.5) {far field};
  \node[font=\scriptsize, anchor=south] at (axis cs:93.4,1.2) {$2D_{\max}^2/\lambda=93$\,m};
  \node[font=\scriptsize, anchor=east] at (axis cs:0.1,0.5) {$D{=}0.5$\,m};
\end{axis}
\node[font=\scriptsize\bfseries, anchor=south west] at (-1.15,5.2) {(b) Path gain versus distance};
\begin{scope}[shift={(-1.1,5.9)}]
  \node[font=\scriptsize\bfseries, anchor=west] at (0,2.5) {(a) Near field, uniform phases: mirror};
  \fill[paleblue] (0,0.95) rectangle (3.7,1.07);
  \foreach \i in {0,...,36} \draw[risblue, line width=0.2pt] (0.1*\i+0.05,0.95) -- ++(0,0.12);
  \draw[risblue, thick] (0,0.95) rectangle (3.7,1.07);
  \coordinate (S) at (1.85,1.07);
  \coordinate (T) at ($(S)+(125:1.15)$);
  \coordinate (R) at ($(S)+(55:1.15)$);
  \coordinate (I) at ($(S)+(-125:1.15)$);
  \foreach \r in {1.45,1.68,1.91} \draw[warmred!70, line width=0.4pt] ($(I)+(51:\r)$) arc (51:60:\r);
  \draw[warmred, thick, -{Stealth[length=1.6mm]}] (T) -- (S);
  \draw[warmred, thick, -{Stealth[length=1.6mm]}] (S) -- (R);
  \draw[softgray, densely dashed] (I) -- (S);
  \fill (T) circle (0.05); \fill (R) circle (0.05);
  \draw[thick, fill=white] (I) circle (0.05);
  \node[font=\scriptsize, anchor=south] at (T) {Tx};
  \node[font=\scriptsize, anchor=south] at (R) {Rx};
  \node[font=\scriptsize, anchor=east] at (I) {image of Tx};
  \node[font=\scriptsize, anchor=east] at ($(S)!0.5!(T)$) {$d_1$};
  \node[font=\scriptsize, anchor=west, xshift=5pt] at ($(S)!0.5!(R)$) {$d_2$};
  \node[font=\scriptsize, softgray!70!black, anchor=west] at ($(S)!0.45!(I)$) {$d_1$};
  \node[font=\scriptsize, anchor=west, align=left] at (2.0,0.42) {$\mathrm{PG}\approx\Bigl[\dfrac{\lambda}{4\pi(d_1+d_2)}\Bigr]^2$};
\end{scope}
\begin{scope}[shift={(3.35,5.9)}]
  \node[font=\scriptsize\bfseries, anchor=west] at (0.2,2.5) {Far field: point scatterer};
  \coordinate (S) at (2.05,1.07);
  \fill[paleblue] (1.85,0.95) rectangle (2.25,1.07);
  \draw[risblue, thick] (1.85,0.95) rectangle (2.25,1.07);
  \coordinate (T) at (0.15,2.05);
  \coordinate (R) at (3.95,2.05);
  \draw[softgray, densely dashed] (S) -- ++(0,0.62);
  \draw[softgray!70!black, line width=0.4pt] ($(S)+(90:0.34)$) arc (90:152.7:0.34);
  \node[font=\scriptsize] at ($(S)+(121:0.5)$) {$\theta_i$};
  \draw[warmred, thick, -{Stealth[length=1.6mm]}] (T) -- (S);
  \draw[warmred, thick, -{Stealth[length=1.6mm]}] (S) -- (R);
  \foreach \r in {0.33,0.52,0.71} \draw[warmred!70, line width=0.4pt] ($(S)+(2:\r)$) arc (2:52:\r);
  \foreach \c in {T,R} {
    \path ($(S)!0.64!(\c)$) coordinate (B);
    \draw[white, line width=2.4pt] ($(B)!0.055cm!(\c)$) -- ($(B)!-0.055cm!(\c)$);
    \foreach \s in {0.055cm,-0.055cm} {
      \path ($(B)!\s!(\c)$) coordinate (G);
      \draw[warmred, line width=0.5pt] ($(G)!0.11cm!90:(\c)$) -- ($(G)!0.11cm!-90:(\c)$);
    }
  }
  \fill (T) circle (0.05); \fill (R) circle (0.05);
  \node[font=\scriptsize, anchor=south] at (T) {Tx};
  \node[font=\scriptsize, anchor=south] at (R) {Rx};
  \node[font=\scriptsize, anchor=north east] at ($(S)!0.42!(T)$) {$d_1$};
  \node[font=\scriptsize, anchor=north west] at ($(S)!0.42!(R)$) {$d_2$};
  \node[font=\scriptsize, anchor=north] at (2.05,0.94) {area $A$};
  \node[font=\scriptsize, align=center] at (2.05,0.22) {$\mathrm{PG}\approx\Bigl[\dfrac{A\cos\theta_i}{4\pi d_1d_2}\Bigr]^2$};
\end{scope}
\end{tikzpicture}

%% file: figures/fig_mounting_ris.tex
\begin{tikzpicture}[x=1cm,y=1cm,
   ttl/.style={font=\footnotesize\bfseries, align=center, anchor=north},
   s/.style={font=\scriptsize, align=center, inner sep=1pt},
   sl/.style={font=\scriptsize, align=left, inner sep=1pt, text height=1.5ex, text depth=0.25ex},
   frame/.style={draw=softgray!45, line width=0.4pt, rounded corners=2pt},
   nrm/.style={-{Stealth[length=1.5mm]}, dashed, semithick, black},
   rer/.style={-{Stealth[length=1.8mm]}, thick, risblue},
   rerd/.style={-{Stealth[length=1.8mm]}, thick, risblue, densely dashed},
   ctl/.style={dash dot, semithick, softgray},
   cbox/.style={draw=softgray, fill=white, rounded corners=1pt, font=\scriptsize, inner sep=1.2pt, align=center},
   blkp/.style={dashed, softgray, thin},
   xm/.style={draw=warmred, cross out, thick, minimum size=1.6mm, inner sep=0pt},
   bld/.style={fill=lightgray, draw=softgray!80, line width=0.4pt},
   cov/.style={fill=paleblue, fill opacity=0.75, draw=none},
   gnd/.style={softgray, thick},
   vr/.pic={
     \draw[line width=0.5pt] (-0.05,0.48) -- (-0.07,0) (0.05,0.48) -- (0.07,0);
     \draw[fill=paleblue, line width=0.5pt, rounded corners=1.2pt] (-0.11,0.46) rectangle (0.11,1.0);
     \draw[fill=white, line width=0.5pt] (0,1.15) circle (0.11);
     \fill[black] (0.0,1.13) rectangle (0.14,1.2);},
]
\newcommand{\edgepanel}[5]{%
  \begin{scope}[shift={#1}, rotate=#2]
    \fill[#5!30] (-0.09,-#3/2) rectangle (0,#3/2);
    \foreach \k in {1,...,#4}{\draw[#5!85!black, line width=0.3pt] (-0.09,{-#3/2+\k*#3/#4}) -- (0,{-#3/2+\k*#3/#4});}
    \draw[#5!85!black, line width=0.5pt] (-0.09,-#3/2) rectangle (0,#3/2);
  \end{scope}}
\begin{scope}[shift={(0,4.25)}]
  \draw[frame] (0,0) rectangle (4.4,3.75);
  \node[ttl] at (2.2,3.7) {(a) Facade (side view)};
  \draw[gnd] (0.05,0.2) -- (4.35,0.2);
  \draw[bld] (0.08,0.2) rectangle (0.85,2.55);
  \draw[bld] (3.2,0.2) rectangle (4.32,2.7);
  \pic[scale=0.5] at (0.45,2.55) {bs};
  \node[s] at (0.46,2.3) {BS};
  \draw[fill=white, draw=softgray, line width=0.5pt] (1.62,0.3) rectangle (2.18,1.25);
  \draw[fill=white, draw=softgray, line width=0.5pt] (1.36,0.3) -- (1.36,0.72) -- (1.45,0.86) -- (1.62,0.86) -- (1.62,0.3) -- cycle;
  \foreach \x in {1.5,1.8,2.05} \fill[softgray] (\x,0.29) circle (0.07);
  \node[s, softgray] at (1.9,0.8) {truck};
  \pic at (2.5,0.2) {user};
  \draw[blkp] (0.58,3.0) -- (2.5,0.64);
  \node[xm] at (2.0,1.25) {};
  \edgepanel{(3.0,1.6)}{196.2}{0.9}{4}{risblue}
  \draw[softgray, line width=0.6pt] (2.96,2.03) -- (3.2,2.03) (3.18,1.17) -- (3.2,1.17);
  \node[s, risblue!80!black] at (2.95,2.28) {RIS};
  \draw[wave=warmred] (0.62,2.98) -- (2.92,1.65);
  \draw[rer] (2.96,1.52) -- (2.52,0.72);
  \draw[nrm] (3.0,1.6) -- ++(196.2:0.72) node[left, s, inner sep=0.5pt] {$\hat{\mathbf n}$};
  \draw[line width=0.4pt] (3.0,1.6) ++(150.0:0.42) arc (150.0:196.2:0.42);
  \draw[line width=0.4pt] (3.0,1.6) ++(196.2:0.36) arc (196.2:242.5:0.36);
  \node[s] at ($(3.0,1.6)+(173:0.58)$) {$\theta_i$};
  \node[s] at ($(3.0,1.6)+(222:0.52)$) {$\theta_r$};
  \node[s] at (2.25,3.0) {$\hat{\mathbf n}$ on the bisector:\\gain $\propto\cos\theta_i\cos\theta_r$};
  \node[cbox] (ca) at (3.78,1.05) {ctrl+DC\\(wired)};
  \draw[ctl] (3.09,1.63) -- (3.78,1.63) -- (ca.north);
\end{scope}
\begin{scope}[shift={(4.52,4.25)}]
  \draw[frame] (0,0) rectangle (4.4,3.75);
  \node[ttl] at (2.2,3.7) {(b) Street corner (top view)};
  \draw[bld] (0.05,0.45) rectangle (1.5,1.5);      
  \draw[bld] (2.15,0.05) rectangle (4.35,1.5);     
  \draw[bld] (0.05,2.05) rectangle (1.5,3.3);      
  \draw[bld] (2.15,2.05) rectangle (4.35,3.3);     
  \fill[cov] (1.25,1.59) ++(0:0.42) arc (0:180:0.42) -- cycle;
  \fill[cov] (1.59,0.93) ++(-90:0.42) arc (-90:90:0.42) -- cycle;
  \edgepanel{(1.25,1.59)}{90}{0.42}{3}{risblue}
  \edgepanel{(1.59,0.93)}{0}{0.42}{3}{risblue}
  \edgepanel{(2.06,0.3)}{180}{0.42}{3}{risblue}
  \node[s] at (1.34,1.14) {$N_1$};
  \node[s] at (2.37,0.3) {$N_2$};
  \draw[nrm] (1.12,1.59) -- ++(90:0.36);
  \draw[nrm] (1.59,0.93) -- ++(0:0.38);
  \pic[scale=0.38] at (2.32,1.62) {bs};
  \node[s, anchor=west] at (2.44,1.72) {BS};
  \pic[scale=0.6] at (1.95,2.4) {user};
  \pic[scale=0.6] at (0.32,0.1) {user};
  \draw[blkp] (2.33,1.98) -- (1.97,2.64);
  \node[xm] at (2.2,2.22) {};
  \draw[wave=warmred] (2.24,1.86) -- (1.42,1.66);
  \draw[rer] (1.3,1.66) -- (1.87,2.38);
  \draw[wave=warmred] (2.28,1.8) -- (1.67,1.04);
  \draw[rer] (1.66,0.83) -- (1.99,0.4);
  \draw[rer] (1.98,0.27) -- (0.47,0.25);
  \node[s] at (2.32,1.3) {$d_1$};
  \node[s] at (1.66,0.55) {$d_2$};
  \node[s] at (1.15,0.13) {$d_3$};
  \node[s] at (3.3,0.68) {double reflection:\\[1pt]$P\propto\dfrac{N_1^2N_2^2}{(d_1d_2d_3)^2}$};
  \begin{scope}[shift={(2.44,2.14)}]
    \draw[softgray, line width=0.4pt, fill=white, rounded corners=1pt] (0,0) rectangle (1.86,1.06);
    \draw[bld] (0.07,0.07) -- (0.52,0.07) -- (0.52,0.33) arc (0:90:0.22) -- (0.07,0.55) -- cycle;
    \fill[risblue!30] (0.52,0.33) arc (0:90:0.22) -- (0.3,0.62) arc (90:0:0.29) -- cycle;
    \foreach \a in {30,60} \draw[risblue!85!black, line width=0.3pt] (0.3,0.33) ++(\a:0.22) -- ++(\a:0.07);
    \draw[risblue!85!black, line width=0.5pt] (0.52,0.33) arc (0:90:0.22) -- (0.3,0.62) arc (90:0:0.29) -- cycle;
    \foreach \a in {0,45,90} \draw[nrm] ($(0.3,0.33)+(\a:0.31)$) -- ++(\a:0.24);
    \node[s, anchor=west] at (0.8,0.62) {or quarter\\cylinder};
  \end{scope}
  \node[cbox] (cb) at (0.5,0.66) {ctrl+DC};
  \draw[ctl] (1.15,1.5) -- (1.15,0.66) -- (cb.east);
  \draw[ctl] (1.5,0.93) -- (1.15,0.93);
\end{scope}
\begin{scope}[shift={(9.04,4.25)}]
  \draw[frame] (0,0) rectangle (4.4,3.75);
  \node[ttl] at (2.2,3.7) {(c) Window (cross-section)};
  \fill[cov] (2.07,1.85) ++(90:0.72) arc (90:270:0.72) -- cycle;
  \fill[palepurple, fill opacity=0.8] (2.25,1.85) ++(-90:0.72) arc (-90:90:0.72) -- cycle;
  \draw[gnd] (0.05,0.2) -- (4.35,0.2);
  \draw[bld] (2.05,0.2) rectangle (2.3,1.15);
  \draw[bld] (2.05,2.55) rectangle (2.3,3.25);
  \draw[softgray, thick] (2.3,3.25) -- (4.35,3.25);
  \fill[paleblue] (2.12,1.15) rectangle (2.25,2.55);
  \draw[risblue!50, line width=0.3pt] (2.12,1.15) rectangle (2.25,2.55);
  \fill[purple5] (2.07,1.15) rectangle (2.12,2.55);
  \foreach \y in {1.25,1.4,...,2.5} \draw[white, line width=0.3pt] (2.07,\y) -- (2.12,\y);
  \pic[scale=1.1] at (0.35,0.2) {bs};
  \node[s, anchor=west] at (0.6,1.02) {BS};
  \pic at (1.2,0.2) {user};
  \pic at (3.55,0.2) {user};
  \draw[wave=warmred] (0.62,1.35) -- (2.0,1.82);
  \draw[rer] (2.02,1.72) -- (1.26,0.75);
  \draw[rer] (2.28,1.75) -- (3.48,0.75);
  \draw[nrm] (2.07,2.3) -- (1.42,2.3) node[left, s, inner sep=0.5pt] {$\hat{\mathbf n}$};
  \node[s] at (0.55,1.95) {outdoor};
  \node[s] at (3.75,2.3) {indoor};
  \node[s] at (3.33,2.85) {STAR/IOS on glass\\(mesh or ITO)};
  \node[s] at (3.62,1.85) {$\beta^{r}+\beta^{t}=1$};
  \node[s, purple5!80!black] at (3.7,1.42) {outdoor-to-\\indoor};
  \draw[softgray, line width=0.5pt] (1.95,3.0) -- (2.05,3.0);
  \draw[fill=softgray!70, draw=softgray!70!black, line width=0.4pt] (1.48,2.86) -- (1.95,3.04) -- (1.95,3.12) -- (1.48,2.94) -- cycle;
  \draw[white, line width=0.4pt] (1.64,2.92) -- (1.64,3.0) (1.8,2.98) -- (1.8,3.06);
  \draw[ctl] (1.99,2.98) -- (1.99,2.58);
  \node[cbox, anchor=east] at (1.42,2.95) {wireless\\ctrl, PV};
\end{scope}
\begin{scope}[shift={(13.56,4.25)}]
  \draw[frame] (0,0) rectangle (4.4,3.75);
  \node[ttl] at (2.2,3.7) {(d) Indoor ceiling and wall};
  \draw[softgray, line width=1pt] (0.12,2.95) -- (0.12,0.2) -- (2.85,0.2) -- (2.85,2.95);
  \draw[softgray, line width=1pt] (0.05,2.95) -- (2.92,2.95);
  \draw[draw=metaorange!80!black, fill=paleorange] (0.12,2.3) rectangle (0.42,2.5);
  \node[s] at (0.36,2.12) {AP};
  \draw[bld] (1.6,0.2) rectangle (1.85,1.95);
  \node[s, rotate=90, softgray!60!black] at (1.725,1.05) {blocker};
  \pic[scale=0.9] at (0.8,0.2) {vr};
  \pic[scale=0.9] at (2.35,0.2) {vr};
  \edgepanel{(1.8,2.86)}{-90}{0.9}{4}{risblue}
  \edgepanel{(2.76,1.9)}{180}{0.7}{3}{risblue}
  \draw[nrm] (1.47,2.84) -- ++(-90:0.55) node[below, s, inner sep=0.5pt] {$\hat{\mathbf n}$};
  \draw[nrm] (2.75,1.9) -- ++(180:0.4);
  \draw[blkp] (0.42,2.38) -- (2.38,1.25);
  \node[xm] at (1.62,1.69) {};
  \draw[wave=warmred] (0.46,2.48) -- (1.55,2.8);
  \draw[rer] (1.98,2.8) -- (2.37,1.48);
  \draw[ctl] (2.2,2.95) -- (2.2,3.08) -- (2.95,3.08) -- (2.95,0.62);
  \draw[ctl] (2.85,1.9) -- (2.95,1.9);
  \node[cbox, anchor=west] (cd) at (3.05,0.62) {ctrl+DC\\(wired)};
  \draw[ctl] (2.95,0.62) -- (cd.west);
  \draw[softgray, line width=0.4pt, fill=white] (3.17,1.05) rectangle (4.34,3.32);
  \node[s] at (3.755,3.15) {optical IRS};
  \draw[softgray, line width=0.6pt] (3.22,2.0) -- (4.0,2.0);
  \foreach \x in {3.3,3.6,3.9}{
    \draw[softgray, line width=0.4pt] (\x,2.0) -- (\x,2.25);
    \draw[line width=1.3pt, risblue!85!black] (\x,2.25) ++(-25:-0.09) -- ++(-25:0.18);}
  \fill[metaorange] (3.556,2.742) circle (0.06);
  \node[s, anchor=west] at (3.625,2.79) {LED};
  \draw[-{Stealth[length=1.4mm]}, warmred, semithick] (3.59,2.692) -- (3.875,2.285);
  \draw[-{Stealth[length=1.4mm]}, risblue, semithick] (3.93,2.253) -- (4.13,2.27);
  \fill[black] (4.15,2.18) rectangle (4.23,2.36);
  \node[s] at (4.19,2.54) {PD};
  \draw[softgray, densely dotted, line width=0.4pt] (3.3,2.25) -- (3.3,2.68);
  \draw[densely dashed, line width=0.4pt] (3.3,2.25) -- ++(65:0.44);
  \draw[line width=0.4pt] (3.3,2.25) ++(90:0.23) arc (90:65:0.23);
  \node[s, inner sep=0.5pt] at ($(3.3,2.25)+(80:0.37)$) {$\gamma$};
  \node[s, anchor=north] at (3.755,1.84) {tilt $\gamma$ set\\by reflection};
\end{scope}
\begin{scope}[shift={(0,0.42)}]
  \draw[frame] (0,0) rectangle (4.4,3.75);
  \node[ttl] at (2.2,3.7) {(e) Lamp post or pillar};
  \draw[gnd] (0.05,0.2) -- (1.85,0.2);
  \draw[bld] (0.83,0.2) rectangle (0.95,3.12);
  \draw[softgray, line width=1.2pt] (0.89,3.12) .. controls (0.85,3.3) and (0.6,3.3) .. (0.42,3.22);
  \fill[paleorange, draw=metaorange!80!black, line width=0.4pt] (0.28,3.12) -- (0.56,3.12) -- (0.5,3.24) -- (0.34,3.24) -- cycle;
  \draw[rer] (0.97,1.88) -- (0.33,0.75);
  \fill[risblue!30] (0.7,1.3) rectangle (1.08,2.2);
  \foreach \p in {-60,-30,0,30,60} \draw[risblue!85!black, line width=0.3pt] ({0.89+0.19*sin(\p)},1.3) -- ({0.89+0.19*sin(\p)},2.2);
  \draw[risblue!85!black, line width=0.3pt] (0.7,1.75) -- (1.08,1.75);
  \draw[risblue!85!black, line width=0.5pt] (0.7,1.3) rectangle (1.08,2.2);
  \node[s] at (0.36,2.5) {RIS\\sleeve};
  \draw[wave=warmred] (1.8,2.4) -- (1.13,2.02);
  \pic at (0.25,0.2) {user};
  \draw[nrm] (1.08,1.45) -- ++(0:0.42) node[right, s, inner sep=0.5pt] {$\hat{\mathbf n}$};
  \node[s] at (1.38,1.22) {radial};
  \draw[ctl] (0.89,1.3) -- (0.89,0.55) -- (1.05,0.55);
  \node[cbox, anchor=west] at (1.05,0.55) {ctrl+DC\\(mains)};
  \begin{scope}[shift={(2.95,1.62)}]
    \fill[lightgray] (0,0) circle (0.28);
    \fill[paleorange] (-90:0.29) arc (-90:30:0.29) -- (30:0.42) arc (30:-90:0.42) -- cycle;
    \fill[purple5!60] (30:0.29) arc (30:90:0.29) -- (90:0.42) arc (90:30:0.42) -- cycle;
    \fill[paleblue] (90:0.29) arc (90:210:0.29) -- (210:0.42) arc (210:90:0.42) -- cycle;
    \fill[lightgray!70!softgray] (210:0.29) arc (210:270:0.29) -- (270:0.42) arc (270:210:0.42) -- cycle;
    \draw[softgray, line width=0.4pt] (0,0) circle (0.29) (0,0) circle (0.42);
    \foreach \a in {0,45,...,315} \draw[-{Stealth[length=1mm]}, dashed, line width=0.4pt] (\a:0.44) -- (\a:0.66);
    \draw[wave=warmred] (1.32,0.3) -- (0.74,0.3);
    \draw[wave=warmred] (1.32,-0.3) -- (0.74,-0.3);
    \node[s, anchor=north] at (0.95,-0.4) {BS\\$\phi_t=0$};
    \pic[scale=0.6] at (120:1.12) {user};
    \node[s, anchor=east] at ($(120:1.12)+(-0.1,0.15)$) {$\phi_r$};
    \draw[rer] (60:0.47) -- ++(120:0.5);
    \draw[line width=0.3pt] (45:0.36) -- (0.5,1.07);
    \node[s, anchor=south] at (0.45,1.06) {contributing\\arc $\pi-|\Delta|$};
    \node[s] at (-67:0.62) {lit};
    \node[s] at (162:0.86) {visible};
    \node[s] at (0,-1.3) {top view, any $\phi_t$};
  \end{scope}
\end{scope}
\begin{scope}[shift={(4.52,0.42)}]
  \draw[frame] (0,0) rectangle (4.4,3.75);
  \node[ttl] at (2.2,3.7) {(f) Multi-sector $360^\circ$ (top view)};
  \coordinate (C) at (2.25,1.85);
  \foreach \t in {0,60,...,300}
    \fill[paleblue, draw=risblue!35, line width=0.3pt] ($(C)+(\t:0.43)$) .. controls ($(C)+(\t-50:2.0)$) and ($(C)+(\t+50:2.0)$) .. ($(C)+(\t:0.43)$);
  \fill[white] (C) circle (0.5);
  \foreach \k in {0,...,5} \draw[risblue!85!black, line width=1.6pt] ($(C)+(30+60*\k:0.5)$) -- ($(C)+(90+60*\k:0.5)$);
  \foreach \i in {0,...,5}{\foreach \j in {0,...,5}{\ifnum\i<\j
     \draw[purple5, line width=0.35pt] ($(C)+(60*\i:0.39)$) -- ($(C)+(60*\j:0.39)$);\fi}}
  \foreach \i in {0,...,5} \fill[purple5] ($(C)+(60*\i:0.39)$) circle (0.04);
  \pic[scale=0.5] at (0.3,1.12) {bs};
  \node[s] at (0.3,0.95) {BS};
  \draw[wave=warmred] (0.5,1.64) -- (1.68,1.82);
  \pic[scale=0.6] at ($(C)+(60:1.33)$) {user};
  \pic[scale=0.6] at ($(C)+(0:1.55)+(0,-0.12)$) {user};
  \draw[rer] ($(C)+(60:0.48)$) -- ($(C)+(60:1.15)$);
  \draw[rer] ($(C)+(0:0.48)$) -- ($(C)+(0:1.3)$);
  \draw[nrm] ($(C)+(-120:0.45)$) -- ($(C)+(-120:1.02)$) node[left, s, inner sep=0.5pt] {$\hat{\mathbf n}_\ell$};
  \node[s, anchor=north east] at (4.33,3.36) {BD-RIS\\multi-sector\\cell};
  \node[s, anchor=south] at (2.2,0.03) {$L=6$ sectors of $360^\circ/L$\\$L(L+1)/2=21$ impedances per cell};
  \draw[ctl] ($(C)+(150:0.5)$) -- ($(C)+(150:1.45)$);
  \node[cbox, anchor=south east] at ($(C)+(150:1.45)$) {ctrl+DC\\(pole)};
\end{scope}
\begin{scope}[shift={(9.04,0.42)}]
  \draw[frame] (0,0) rectangle (4.4,3.75);
  \node[ttl] at (2.2,3.7) {(g) Aerial RIS (side view)};
  \coordinate (A) at (2.55,2.78);
  \fill[paleblue, fill opacity=0.85] (A) -- (1.32,0.4) -- (3.78,0.4) -- cycle;
  \fill[risblue!45] (A) -- (1.72,0.4) -- (1.92,0.4) -- cycle;
  \node[s] (fa) at (0.98,1.08) {full\\aperture};
  \draw[line width=0.3pt] (fa.east) -- (1.99,1.08);
  \draw[gnd] (0.05,0.4) -- (4.35,0.4);
  \fill[paleblue!70!risblue] (2.55,0.4) ellipse (1.25 and 0.1);
  \draw[line width=0.6pt] (2.1,3.08) -- (3.0,3.08);
  \draw[fill=lightgray, draw=softgray, line width=0.5pt] (2.32,2.86) rectangle (2.78,3.04);
  \foreach \x in {2.1,3.0}{\draw[line width=0.5pt] (\x,3.08) -- (\x,3.13); \draw[fill=white, line width=0.4pt] (\x,3.15) ellipse (0.17 and 0.03);}
  \edgepanel{(2.55,2.77)}{-90}{0.7}{4}{risblue}
  \draw[nrm] (2.55,2.74) -- (2.55,1.95) node[left, s, inner sep=0.5pt] {$\hat{\mathbf n}$};
  \pic[scale=1.0] at (0.35,0.4) {bs};
  \node[s] at (0.36,0.22) {BS};
  \draw[wave=warmred] (0.55,1.48) -- (2.22,2.72);
  \foreach \x in {1.82,2.75,3.65} \pic[scale=0.6] at (\x,0.4) {user};
  \draw[softgray, line width=0.4pt] (A) -- (3.8,0.42);
  \draw[line width=0.4pt] (A) ++(-90:0.62) arc (-90:-62.1:0.62);
  \node[s] at ($(A)+(-74:0.84)$) {$\theta$};
  \draw[{Stealth[length=1.3mm]}-{Stealth[length=1.3mm]}, line width=0.4pt] (4.15,0.42) -- (4.15,2.77) node[midway, left, s] {$H$};
  \draw[{Stealth[length=1.3mm]}-{Stealth[length=1.3mm]}, line width=0.4pt] (2.55,0.19) -- (3.8,0.19) node[midway, below, s, inner sep=0.5pt] {$\rho$};
  \node[s] at (0.95,2.95) {$\cos\theta=$\\$H/\sqrt{H^2+\rho^2}$};
  \node[s] at (2.8,1.22) {sub-arrays:\\3D beam\\flattening};
  \node[cbox, anchor=west] (cg) at (3.22,2.84) {battery,\\wireless\\ctrl};
  \draw[ctl] (2.78,2.95) -- (3.22,2.95);
\end{scope}
\begin{scope}[shift={(13.56,0.42)}]
  \draw[frame] (0,0) rectangle (4.4,3.75);
  \node[ttl] at (2.2,3.7) {(h) Satellite and vehicle};
  \draw[fill=lightgray, draw=softgray, line width=0.5pt] (1.15,2.72) rectangle (1.45,3.02);
  \node[s] at (1.3,3.17) {LEO};
  \foreach \xa/\xb in {0.25/1.15, 1.45/2.35}{
    \fill[softgray!70] (\xa,2.86) rectangle (\xb,2.92);
    \fill[risblue!30] (\xa,2.8) rectangle (\xb,2.86);
    \foreach \k in {0,...,5} \draw[risblue!85!black, line width=0.3pt] ({\xa+\k*0.18},2.8) -- ({\xa+\k*0.18},2.86);
    \draw[risblue!85!black, line width=0.5pt] (\xa,2.8) rectangle (\xb,2.86);}
  \draw[line width=0.5pt] (1.3,2.72) -- (1.3,2.5);
  \fill[metaorange] (1.24,2.43) -- (1.36,2.43) -- (1.4,2.53) -- (1.2,2.53) -- cycle;
  \draw[wave=warmred] (1.38,2.5) -- (1.85,2.75);
  \node[s] at (1.55,2.33) {$d_1$};
  \draw[nrm] (2.2,2.79) -- ++(-90:0.42);
  \node[s, anchor=west] at (2.35,2.95) {RIS on the back\\of the solar wing};
  \draw[rer] (1.98,2.76) -- (2.5,0.92);
  \node[s, anchor=west] at (2.25,1.75) {$d_2$};
  \node[s, anchor=west] at (2.75,1.85) {$d_1,d_3\ll d_2$:\\one RIS at\\each end};
  \draw[gnd] (0.05,0.25) -- (4.35,0.25);
  \draw[fill=white, draw=softgray!90!black, line width=0.6pt] (1.75,0.33) -- (1.75,0.55) -- (2.05,0.6) -- (2.25,0.78) -- (2.85,0.78) -- (3.05,0.6) -- (3.25,0.55) -- (3.25,0.33) -- cycle;
  \foreach \x in {2.02,2.98} \draw[fill=softgray, draw=softgray] (\x,0.32) circle (0.08);
  \edgepanel{(2.55,0.87)}{90}{0.52}{4}{risblue}
  \draw[nrm] (2.33,0.89) -- ++(90:0.32);
  \draw[line width=0.6pt] (3.1,0.59) -- (3.1,0.98);
  \fill[metaorange] (3.1,1.0) circle (0.05);
  \draw[rer] (2.72,0.92) -- (3.03,0.99);
  \node[s] at (2.9,1.13) {$d_3$};
  \node[s, anchor=east] at (1.72,1.03) {RIS on\\the car roof};
  \node[cbox] (cs) at (0.55,2.3) {ctrl+DC\\(bus)};
  \draw[ctl] (1.16,2.72) -- (1.16,2.3) -- (cs.east);
  \node[cbox] (cv) at (0.5,0.42) {ctrl+DC\\(12 V)};
  \draw[ctl] (2.3,0.83) -- (2.15,0.45) -- (cv.east);
\end{scope}
\begin{scope}[shift={(0,0.16)}]
  \edgepanel{(0.36,0.045)}{90}{0.42}{3}{risblue}
  \node[sl, anchor=west] at (0.64,0) {RIS};
  \fill[purple5] (1.5,-0.03) rectangle (1.92,0.03);
  \node[sl, anchor=west] at (1.99,0) {STAR/IOS};
  \draw[wave=warmred] (3.52,0) -- (4.12,0);
  \node[sl, anchor=west] at (4.19,0) {incident wave};
  \draw[rer] (6.02,0) -- (6.57,0);
  \node[sl, anchor=west] at (6.64,0) {re-radiated wave};
  \draw[nrm] (8.76,0) -- (9.21,0);
  \node[sl, anchor=west] at (9.28,0) {surface normal $\hat{\mathbf n}$};
  \fill[cov] (11.44,-0.08) rectangle (11.615,0.08);
  \fill[palepurple, fill opacity=0.8] (11.615,-0.08) rectangle (11.79,0.08);
  \node[sl, anchor=west] at (11.86,0) {coverage};
  \draw[blkp] (12.96,0) -- (13.46,0);
  \node[xm] at (13.21,0) {};
  \node[sl, anchor=west] at (13.53,0) {blocked path};
  \draw[ctl] (15.26,0) -- (15.66,0);
  \draw[softgray, fill=white, rounded corners=1pt] (15.66,-0.08) rectangle (15.96,0.08);
  \node[sl, anchor=west] at (16.03,0) {control and power};
\end{scope}
\end{tikzpicture}

%% file: figures/fig_variants.tex
\begin{tikzpicture}[x=1cm,y=1cm, ttl/.style={font=\footnotesize\bfseries, align=center},
   el/.style={draw=#1!80!black, fill=#1!20, minimum width=0.42cm, minimum height=0.42cm, inner sep=0pt, font=\tiny},
   imp/.style={draw=black!70, fill=white, minimum width=0.22cm, minimum height=0.12cm, inner sep=0pt},
   capt/.style={font=\scriptsize, align=center, text width=4.1cm},
   sub/.style={font=\scriptsize, align=center, text=black!75},
   /pgfplots/physax/.style={scale only axis, height=2.8cm, axis line style={black!70}, tick align=outside,
     tick label style={font=\scriptsize}, label style={font=\scriptsize}, grid=major, grid style={gray!20},
     every axis plot/.append style={line width=0.9pt}, clip mode=individual,
     ylabel shift=-3pt, xlabel shift=-2pt}]
  \begin{scope}
    \node[ttl] at (2.0,3.0) {(a) STAR-RIS / IOS};
    \foreach \i in {0,...,4} \node[el=purple5] at (2.0,0.6+0.48*\i) {};
    \draw[arr=warmred] (0.2,2.4) -- (1.75,1.6);
    \draw[arr=purple5] (1.75,1.55) -- (0.3,0.7) node[below, font=\scriptsize, inner sep=1pt] {$\sqrt{\beta^{r}}e^{j\theta^{r}}$};
    \draw[arr=rhsteal] (2.25,1.6) -- (3.7,2.4) node[above, font=\scriptsize, inner sep=1pt] {$\sqrt{\beta^{t}}e^{j\theta^{t}}$};
    \node[font=\scriptsize, align=left, anchor=west, inner sep=1pt] at (2.35,0.95) {ES: $\beta^r+\beta^t=1$\\MS: $\beta^r,\beta^t\in\{0,1\}$\\TS: modes in time slots};
    \node[capt] at (2.0,-0.36) {Each element splits energy between reflection and transmission};
  \end{scope}
  \begin{scope}[shift={(4.5,0)}]
    \node[ttl] at (2.0,3.0) {(b) Active RIS};
    \foreach \i in {0,...,4}{
      \node[el=metaorange] (a\i) at (1.2,0.6+0.48*\i) {};
      \draw[fill=paleorange, draw=metaorange!80!black] (1.55,0.45+0.48*\i) -- (1.55,0.75+0.48*\i) -- (1.85,0.6+0.48*\i) -- cycle;
      \draw (a\i.east) -- (1.55,0.6+0.48*\i);
    }
    \node[font=\scriptsize, metaorange!80!black, align=center, inner sep=1pt] at (3.05,2.5) {reflection-type\\amplifier ($|\beta_n|>1$)};
    \draw[arr=warmred] (3.6,1.9) -- (2.0,1.6);
    \draw[arr=warmred, line width=1.6pt] (2.0,1.3) -- (3.6,0.7);
    \node[font=\scriptsize, align=center, inner sep=1pt] at (3.05,0.33) {amplified echo\\+ amplifier noise};
    \node[capt] at (2.0,-0.36) {Power gain per element mitigates multiplicative path loss};
  \end{scope}
  \begin{scope}[shift={(9.0,0)}]
    \node[ttl] at (2.2,3.0) {(c) Beyond-diagonal RIS};
    \foreach \x/\lab in {0/single, 1.6/group, 3.2/fully}{
      \foreach \i in {0,...,3} \node[el=risblue, minimum width=0.3cm, minimum height=0.3cm] (b\lab\i) at (\x+0.35*\i,2.2) {};
      \node[font=\scriptsize, inner sep=1pt] at (\x+0.525,2.55) {\lab};
    }
    \foreach \i in {0,...,3}{\draw (bsingle\i.south) -- ++(0,-0.3) node[imp, anchor=north] {};}
    \foreach \i/\j in {0/1,2/3}{\draw (bgroup\i.south) -- ++(0,-0.25) -| (bgroup\j.south); \node[imp] at ($(bgroup\i.south)!0.5!(bgroup\j.south)+(0,-0.25)$) {};}
    \foreach \i in {0,...,3}{\draw (bgroup\i.south) -- ++(0,-0.6) node[imp, anchor=north] {};}
    \foreach \i in {0,...,3}{\foreach \j in {0,...,3}{\ifnum\i<\j \draw[very thin] (bfully\i.south) .. controls +(0,-0.35-0.12*\j+0.12*\i) and +(0,-0.35-0.12*\j+0.12*\i) .. (bfully\j.south);\fi}}
    \foreach \i in {0,...,3}{\draw (bfully\i.south) -- ++(0,-0.9) node[imp, anchor=north] {};}
    \node[font=\scriptsize, align=center, inner sep=1pt] at (2.2,0.58) {$\boldsymbol\Theta$: diagonal $\rightarrow$ block-diagonal $\rightarrow$ full\\(lossless reciprocal: $\boldsymbol\Theta^H\boldsymbol\Theta=\mathbf I$, $\boldsymbol\Theta=\boldsymbol\Theta^T$)};
    \node[capt, text width=4.4cm] at (2.2,-0.36) {Tunable impedances interconnect elements, trading circuit complexity for flexibility};
  \end{scope}
  \begin{scope}[shift={(13.9,0)}]
    \node[ttl] at (1.9,3.0) {(d) Stacked metasurface (SIM)};
    \foreach \l in {0,...,3}{\foreach \i in {0,...,4} \node[el=rhsteal, minimum width=0.18cm, minimum height=0.36cm] (s\l\i) at (0.9+0.75*\l,0.6+0.45*\i) {};}
    \foreach \l [evaluate=\l as \m using int(\l+1)] in {0,1,2}{\foreach \i in {0,...,4}{\foreach \j in {0,...,4}{\draw[rhsteal!40, very thin] (s\l\i.east) -- (s\m\j.west);}}}
    \node[draw=metaorange!80!black, fill=paleorange, font=\scriptsize, inner sep=1.5pt] (rf) at (0.15,1.5) {RF};
    \draw (rf.east) -- (0.81,1.5);
    \draw[arr=warmred] (3.25,1.8) -- (3.95,2.5);
    \draw[arr=warmred] (3.25,1.2) -- (3.95,0.5);
    \node[font=\scriptsize, align=center, inner sep=0.5pt] at (2.03,0.2) {layer $\boldsymbol\Phi_\ell$, diffraction $\mathbf W_\ell$};
    \node[capt] at (1.9,-0.36) {$\mathbf G=\boldsymbol\Phi_L\mathbf W_L\cdots\boldsymbol\Phi_2\mathbf W_2\boldsymbol\Phi_1$: precoding at the speed of light};
  \end{scope}
  \draw[softgray, thin] (-0.25,-0.95) -- (17.9,-0.95);
  \node[font=\scriptsize\itshape, text=softgray, fill=white, inner xsep=4pt] at (8.8,-0.95) {physics};
  \node[ttl] at (2.0,-1.3) {(e) Lossless sheet: $T$ and $R$};
  \node[sub] at (2.0,-1.68) {$\angle R-\angle T=\pm 90^\circ$ for any $b_{\mathrm e}$, $x_{\mathrm m}$};
  \begin{axis}[physax, at={(0.75cm,-4.95cm)}, anchor=south west, width=2.95cm, height=2.95cm,
      xmin=-1.3, xmax=1.3, ymin=-1.3, ymax=1.3, xtick={-1,0,1}, ytick={-1,0,1},
      xlabel={$\mathrm{Re}$}, ylabel={$\mathrm{Im}$}]
    \addplot[rhsteal, line width=1.1pt] table[x=ReTh, y=ImTh] {figures/data/star_loci.dat};
    \addplot[purple5] table[x=ReTe, y=ImTe] {figures/data/star_loci.dat};
    \addplot[purple5, densely dashed] table[x=ReRe, y=ImRe] {figures/data/star_loci.dat};
    \draw[black!80, thin] (axis cs:0.1261,-0.1552) -- (axis cs:-0.0291,-0.2813) -- (axis cs:-0.1552,-0.1261);
    \draw[-{Stealth[length=1.6mm]}, black!85, thick] (axis cs:0,0) -- (axis cs:0.581176,-0.715294) node[pos=0.88, below left, font=\scriptsize, inner sep=0.5pt] {$T$};
    \draw[-{Stealth[length=1.6mm]}, black!85, thick] (axis cs:0,0) -- (axis cs:-0.301176,-0.244706) node[left, font=\scriptsize, inner sep=1pt] {$R$};
    \fill (axis cs:0,0) circle (0.9pt);
    \node[font=\scriptsize, rhsteal, anchor=north west, inner sep=1pt] at (axis cs:-1.28,1.28) {Huygens};
    \node[font=\scriptsize, purple5, anchor=north east, inner sep=1pt] at (axis cs:1.28,1.28) {electric only};
    \node[font=\scriptsize, purple5, anchor=south, inner sep=1pt] at (axis cs:0.5,0.5) {$T$};
    \node[font=\scriptsize, purple5, anchor=south, inner sep=1pt] at (axis cs:-0.5,0.5) {$R$};
  \end{axis}
  \node[ttl] at (6.5,-1.3) {(f) Active versus passive RIS};
  \node[sub] at (6.5,-1.68) {same total power $P=20$\,dBm};
  \begin{axis}[physax, at={(5.0cm,-4.95cm)}, anchor=south west, width=3.2cm, height=3.0cm,
      xmode=log, xmin=10, xmax=1e5, ymin=-10, ymax=100, ytick={0,20,...,100}, xtick={10,100,1000,10000,100000},
      xlabel={Number of elements $N$}, ylabel={SNR [dB]}]
    \addplot[risblue] table[x=N, y=passive] {figures/data/active_ris.dat};
    \addplot[metaorange!90!black, densely dotted, line width=1.0pt] table[x=N, y=activecap] {figures/data/active_ris.dat};
    \addplot[metaorange!90!black] table[x=N, y=active] {figures/data/active_ris.dat};
    \addplot[metaorange!90!black, densely dashed] table[x=N, y=activedc] {figures/data/active_ris_dc.dat};
    \node[font=\scriptsize, risblue, rotate=34.3, anchor=north, inner sep=1.5pt] at (axis cs:1e4,52.0) {passive, $\propto N^2$};
    \node[font=\scriptsize, metaorange!90!black, rotate=18.8, anchor=south, inner sep=1.5pt] at (axis cs:80,56.03) {active, $\propto N$};
    \node[font=\scriptsize, metaorange!90!black, rotate=34.3, inner sep=0pt] at (axis cs:3162,50.45) {gain $\le 20$\,dB};
    \fill[metaorange!90!black] (axis cs:10,46.98) circle (1.1pt) (axis cs:1e4,76.98) circle (1.1pt);
    \node[font=\scriptsize, metaorange!90!black, align=left, anchor=north west, inner sep=1pt] at (axis cs:11,45) {gain\\$61$\,dB};
    \node[font=\scriptsize, metaorange!90!black, rotate=18.8, anchor=south, inner sep=2pt] at (axis cs:1e4,76.98) {gain $31$\,dB};
    \node[font=\scriptsize, metaorange!90!black, align=left, anchor=north west, inner sep=1pt] at (axis cs:190,12) {$P_{\mathrm{DC}}=-5$\,dBm\\per amplifier};
  \end{axis}
  \node[ttl] at (11.2,-1.3) {(g) BD-RIS gain};
  \node[sub] at (11.2,-1.68) {over single-connected, Rayleigh fading};
  \begin{axis}[physax, at={(9.75cm,-4.95cm)}, anchor=south west, width=3.2cm, height=3.0cm,
      xmode=log, log basis x=2, xmin=4, xmax=256, ymin=0, ymax=2.5, xtick={4,16,64,256},
      xticklabels={4,16,64,256}, ytick={0,0.5,...,2.5}, yticklabel style={/pgf/number format/fixed},
      xlabel={Number of elements $N$}, ylabel={Gain [dB]},
      legend style={font=\scriptsize, at={(0.97,0.04)}, anchor=south east, draw=gray!50, fill=white,
        inner sep=1pt, row sep=-2pt, column sep=2pt}, legend columns=2, legend cell align=left,
      legend image code/.code={\draw[mark repeat=2, mark phase=2] plot coordinates {(0cm,0cm) (0.2cm,0cm) (0.4cm,0cm)};},
      every axis plot/.append style={mark size=1.2pt}]
    \addplot[softgray, densely dashed, line width=0.6pt, forget plot, domain=4:256, samples=2] {2.0982};
    \addplot[warmred, mark=*] table[x=N, y=G2] {figures/data/bdris_gain.dat}; \addlegendentry{$G=2$}
    \addplot[rhsteal, mark=square*] table[x=N, y=G4] {figures/data/bdris_gain.dat}; \addlegendentry{$G=4$}
    \addplot[purple5, mark=triangle*] table[x=N, y=G8, unbounded coords=discard] {figures/data/bdris_gain.dat}; \addlegendentry{$G=8$}
    \addplot[risblue, mark=diamond*] table[x=N, y=full] {figures/data/bdris_gain.dat}; \addlegendentry{fully}
    \node[font=\scriptsize, softgray, anchor=south west, inner sep=1pt] at (axis cs:4.3,2.12) {$(4/\pi)^2=2.1$\,dB};
  \end{axis}
  \node[ttl] at (16.0,-1.3) {(h) SIM inter-layer coupling};
  \node[sub] at (15.9,-1.68) {Rayleigh--Sommerfeld $|w|^2$, spacing $s$};
  \begin{axis}[physax, at={(14.6cm,-4.95cm)}, anchor=south west, width=3.2cm, height=3.0cm,
      xmin=0, xmax=5, ymin=-30, ymax=0, ytick={-30,-20,-10,0}, xtick={0,1,...,5},
      xlabel={Lateral offset $\Delta x/\lambda$}, ylabel={Coupling [dB]}]
    \addplot[rhsteal] table[x=dx, y=s05] {figures/data/sim_coupling.dat};
    \addplot[risblue] table[x=dx, y=s1] {figures/data/sim_coupling.dat};
    \addplot[metaorange] table[x=dx, y=s5] {figures/data/sim_coupling.dat};
    \node[font=\scriptsize, rhsteal, anchor=west, inner sep=1pt] at (axis cs:0.55,-1.8) {$s=\lambda/2$: local};
    \node[font=\scriptsize, risblue, anchor=west, inner sep=1pt] at (axis cs:1.2,-9.5) {$s=\lambda$};
    \node[font=\scriptsize, metaorange, anchor=south east, inner sep=1pt] at (axis cs:4.95,-17.3) {$s=5\lambda$: wide, spill};
  \end{axis}
\end{tikzpicture}

%% file: figures/fig_feeding.tex
\begin{tikzpicture}[x=1cm,y=1cm,
   ttl/.style={font=\scriptsize\bfseries, align=center},
   sl/.style={font=\scriptsize, align=center, inner sep=1pt}]
  \begin{scope}
    \node[ttl] at (1.9,3.05) {(a) Space-fed (RIS-based Tx)};
    \fill[paleorange] (2.1,2.32) -- (0.9,0.4) -- (3.3,0.4) -- cycle;
    \fill[palered] (2.1,2.32) -- (0.9,0.4) -- (0.371,0.4) -- cycle;
    \fill[palered] (2.1,2.32) -- (3.3,0.4) -- (3.829,0.4) -- cycle;
    \foreach \s in {-1,1}
      \draw[warmred, densely dashed, -{Stealth[length=1.3mm]}] (2.1,2.32) -- ++({\s*1.86},-2.22);
    \foreach \s in {-1,1} \draw[metaorange, thin] (2.1,2.32) -- ++({\s*1.2},-1.92);
    \fill[softgray] (0.9,0.20) rectangle (3.3,0.24);
    \fill[lightgray] (0.9,0.24) rectangle (3.3,0.40);
    \foreach \i in {0,...,11} \fill[risblue] (0.96+0.2*\i,0.40) rectangle ++(0.12,0.05);
    \draw[softgray, densely dotted] (2.1,2.32) -- (2.1,0.45);
    \node[sl, anchor=east] at (2.08,0.95) {$F$};
    \draw[thin] (2.1,1.82) arc (-90:-58:0.5);
    \node[sl] at ({2.1+0.72*cos(-74)},{2.32+0.72*sin(-74)}) {$\theta_e$};
    \draw[thick, fill=paleorange] (1.88,2.32) -- (2.32,2.32) -- (2.18,2.62) -- (2.02,2.62) -- cycle;
    \draw[thick, fill=lightgray] (2.04,2.62) rectangle (2.16,2.82);
    \node[sl, anchor=west] at (2.36,2.55) {feed horn};
    \foreach \x in {1.3,2.1,2.9} \draw[warmred, very thick, -{Stealth[length=1.6mm]}] (\x,0.47) -- ++(0.62,1.07);
    \node[sl, warmred!85!black, anchor=south] at (3.72,1.55) {beam};
    \node[sl, warmred!85!black] at (0.62,1.55) {spillover};
    \draw[decorate, decoration={brace, amplitude=1.5mm}] (0.05,0.2) -- (0.05,2.32);
    \node[sl, rotate=90] at (-0.28,1.26) {depth $\approx F$};
    \draw[decorate, decoration={brace, mirror, amplitude=1.2mm}] (0.9,-0.2) -- (3.3,-0.2);
    \node[sl] at (2.1,-0.44) {$D$};
  \end{scope}
  \begin{scope}[shift={(4.1,0)}]
    \node[ttl] at (2.0,3.05) {(b) Guided (DMA, RHS)};
    \fill[softgray] (0.55,0.20) rectangle (2.95,0.24);
    \fill[paleteal] (0.55,0.24) rectangle (2.95,0.40);
    \foreach \i in {0,...,11} \fill[rhsteal] (0.61+0.2*\i,0.40) rectangle ++(0.12,0.05);
    \node[draw=metaorange!80!black, fill=paleorange, minimum width=0.26cm, minimum height=0.3cm, inner sep=0pt] at (0.42,0.32) {};
    \node[sl, metaorange!80!black, anchor=south] at (0.42,0.5) {feed};
    \node[draw=softgray, fill=lightgray, minimum width=0.2cm, minimum height=0.3cm, inner sep=0pt] at (3.05,0.32) {};
    \draw[metaorange, thick, domain=0:2.4, samples=160, smooth] plot ({0.55+\x},{0.32+0.05*exp(-\x/2.4)*sin(\x*520)});
    \foreach \u in {0.2,0.6,1.0,1.4,1.8,2.2}
      \draw[warmred, very thick, -{Stealth[length=1.3mm]}] ({0.55+\u},0.47) -- ++(0,{1.6*exp(-2*\u/2.4)});
    \draw[rhsteal!80!black, densely dashed, domain=0.05:2.4, samples=60, smooth] plot ({0.55+\x},{0.47+1.6*exp(-2*\x/2.4)});
    \node[sl, rhsteal!70!black, anchor=west] at (0.95,1.72) {$P(x)=P_0\,e^{-2\alpha x}$};
    \node[sl, metaorange!80!black, anchor=north west] at (0.28,0.17) {guided wave};
    \node[sl, softgray!60!black, anchor=north east] at (3.4,0.17) {load $P_0e^{-2\alpha D}$};
    \node[sl, rhsteal!80!black] at (1.75,2.35) {no spillover, no focal distance};
    \draw[decorate, decoration={brace, mirror, amplitude=0.7mm}] (3.25,0.2) -- (3.25,0.45);
    \draw[thin] (3.37,0.33) -- (3.45,0.95);
    \node[sl, anchor=south east] at (3.55,0.95) {depth $\approx$\\substrate};
    \draw[decorate, decoration={brace, mirror, amplitude=1.2mm}] (0.55,-0.2) -- (2.95,-0.2);
    \node[sl] at (1.75,-0.44) {$D$};
  \end{scope}
  \begin{axis}[at={(0.2cm,-4.45cm)}, anchor=south west, scale only axis, width=7.6cm, height=3.4cm,
    xmin=0.2, xmax=2.0, ymin=0, ymax=1.0, xtick={0.2,0.4,...,2.0}, ytick={0,0.2,...,1.0},
    xticklabel style={/pgf/number format/.cd, fixed, precision=1, zerofill},
    yticklabel style={/pgf/number format/.cd, fixed, precision=1, zerofill},
    tick label style={font=\scriptsize}, label style={font=\scriptsize},
    xlabel={Feed distance over aperture size $F/D$}, ylabel={Efficiency},
    xlabel style={yshift=0.5ex}, ylabel style={yshift=-0.8ex},
    grid=major, grid style={line width=.1pt, draw=gray!25},
    legend style={font=\scriptsize, draw=none, fill=none, at={(1,1.02)}, anchor=south east, legend columns=3,
      /tikz/every even column/.append style={column sep=2.5mm}, inner sep=0pt},
    legend cell align=left]
    \addplot[fill=paleteal, draw=none, forget plot] table[x=FD, y=band] {figures/data/feed_eff_guided.dat} -- cycle;
    \addplot[rhsteal, thick, forget plot] table[x=FD, y=tap] {figures/data/feed_eff_guided.dat};
    \addplot[rhsteal, thin, forget plot] table[x=FD, y=uni] {figures/data/feed_eff_guided.dat};
    \addplot[risblue!50, thick, dashed, forget plot] table[x=FD, y=s2] {figures/data/feed_eff.dat};
    \addplot[risblue!70, thick, dashed, forget plot] table[x=FD, y=s6] {figures/data/feed_eff.dat};
    \addplot[risblue!80!black, thick, dashed, forget plot] table[x=FD, y=s10] {figures/data/feed_eff.dat};
    \addplot[risblue!50, thick, forget plot] table[x=FD, y=a2] {figures/data/feed_eff.dat};
    \addplot[risblue!70, thick, forget plot] table[x=FD, y=a6] {figures/data/feed_eff.dat};
    \addplot[risblue!80!black, thick, forget plot] table[x=FD, y=a10] {figures/data/feed_eff.dat};
    \addplot[only marks, mark=*, mark size=1.3pt, black, forget plot] table[x=FD, y=eta_ap] {figures/data/feed_eff_peaks.dat};
    \addlegendimage{black, thick, dashed}\addlegendentry{spillover $\eta_s$}
    \addlegendimage{black, thick}\addlegendentry{aperture $\eta_s\eta_t$}
    \addlegendimage{area legend, fill=paleteal, draw=rhsteal}\addlegendentry{guided feed}
    \node[sl, risblue!50, anchor=south] at (axis cs:1.88,0.18) {$q=2$};
    \node[sl, risblue!70, anchor=south] at (axis cs:1.88,0.405) {$q=6$};
    \node[sl, risblue!80!black, anchor=south] at (axis cs:1.88,0.57) {$q=10$};
    \node[sl, rhsteal!80!black, anchor=south east] at (axis cs:1.99,0.90) {tapered leakage ($90\%$ radiated)};
    \node[sl, rhsteal!80!black, anchor=north east] at (axis cs:1.99,0.81) {best uniform leakage};
    \node[sl, align=left, anchor=south west] at (axis cs:0.75,0.03) {peaks ($\bullet$, $q=2,6,10$): $0.74$, $0.78$, $0.80$\\at $F/D=0.45$, $0.77$, $0.99$};
  \end{axis}
  \node[ttl, anchor=south west] at (-0.3,-1.05) {(c)};
\end{tikzpicture}

%% file: figures/fig_conformal.tex
\begin{tikzpicture}[ttl/.style={font=\footnotesize\bfseries}, lab/.style={font=\scriptsize, align=center, inner sep=1pt}]
\begin{axis}[at={(4.85cm,7.35cm)}, anchor=origin, x=0.5cm, y=0.5cm, hide axis, clip=false,
  xmin=-9.3, xmax=5.6, ymin=-3.6, ymax=4.45,
  colormap={phasebar}{color=(risblue!15) color=(risblue!85)}, point meta min=0, point meta max=6.2832]
  \fill[lightgray] (0,0) circle[radius=1.93];
  \fill[paleorange] (0,0) -- plot[domain=-90:0, samples=30] ({1.93*cos(\x)},{1.93*sin(\x)}) -- cycle;
  \fill[paleblue] (0,0) -- plot[domain=90:180, samples=30] ({1.93*cos(\x)},{1.93*sin(\x)}) -- cycle;
  \fill[purple5!28] (0,0) -- plot[domain=0:90, samples=30] ({1.93*cos(\x)},{1.93*sin(\x)}) -- cycle;
  \draw[softgray] (0,0) circle[radius=2];
  \node[lab, metaorange!80!black] at (0.95,-0.95) {lit};
  \node[lab, risblue] at (-0.95,0.95) {visible};
  \node[lab, purple5!80!black] at (0.93,0.93) {both};
  \node[lab, softgray] at (-0.95,-0.95) {idle};
  \pgfplotsinvokeforeach{0,...,24}{
    \draw[softgray, thin] ({2.17*cos(45+14.4*#1)},{2.17*sin(45+14.4*#1)}) -- ({2.55*cos(45+14.4*#1)},{2.55*sin(45+14.4*#1)});
  }
  \node[lab, softgray, anchor=south east] at (-1.9,2.1) {radial\\normals $\hat{\mathbf n}_n$};
  \draw[purple5, thin] (2.68,3.3) -- (1.065,1.389);
  \pgfplotsinvokeforeach{-1.5,-0.6,0.3}{
    \draw[warmred, thick, -{Stealth[length=1.8mm]}] (5.6,#1) -- ({sqrt(4-(#1)^2)+0.75},#1);
  }
  \draw[warmred, thick, -{Stealth[length=1.8mm]}] (5.6,1.018) -- (1.86,1.018);
  \node[lab, warmred] at (4.4,-1.05) {from Tx, $\phi_t=0^\circ$};
  \pgfplotsinvokeforeach{0.35,1.0}{
    \draw[risblue, thick, -{Stealth[length=1.8mm]}] (#1,{sqrt(4-(#1)^2)+0.75}) -- (#1,4.0);
  }
  \draw[risblue, thick, -{Stealth[length=1.8mm]}] (1.721,1.16) -- (1.721,4.0);
  \node[lab, risblue, anchor=south] at (1.0,4.02) {to Rx, $\phi_r=90^\circ$};
  \draw[densely dashed, softgray] (1.721,1.018) -- (3.36,1.987);
  \draw[softgray] (2.721,1.018) arc[start angle=0, end angle=30.6, radius=1.0];
  \draw[softgray] (1.721,1.718) arc[start angle=90, end angle=30.6, radius=0.7];
  \node[lab, anchor=west] at (2.78,1.36) {$\theta_{i,n}$};
  \node[lab, anchor=south west, inner sep=0pt] at (2.03,1.8) {$\theta_{r,n}$};
  \draw[softgray, {Latex[length=1.3mm]}-{Latex[length=1.3mm]}] (-2,-2.95) -- (2,-2.95) node[midway, below, lab, text=black] {$2R=4\lambda$};
  \draw[softgray, very thin] (-2,0) -- (-2,-3.05) (2,0) -- (2,-3.05);
  \draw[lightgray, thick] (-4.25,-3.5) -- (-4.25,1.8);
  \fill[softgray] (-8.519,1.121) -- (-5.479,-1.919) -- (-5.606,-2.047) -- (-8.647,0.994) -- cycle;
  \draw[dashed, softgray] (-6.9,-0.3) -- (-5.84,0.76) node[above right, lab, text=softgray, inner sep=0pt] {$\hat{\mathbf n}$};
  \draw[warmred, thick, -{Stealth[length=1.8mm]}] (-4.5,-0.3) -- (-6.68,-0.3);
  \draw[risblue, thick, -{Stealth[length=1.8mm]}] (-6.9,-0.08) -- (-6.9,2.7);
  \draw[softgray, {Latex[length=1.3mm]}-{Latex[length=1.3mm]}] (-8.845,0.584) -- (-6.016,-2.245) node[midway, below left, lab, text=black, inner sep=0pt] {$W=2R$};
  \node[lab, anchor=south] at (-6.4,2.75) {flat RIS on the bisector\\(specular, uniform $\theta_n$)};
  \addplot[only marks, mark=*, mark size=1.8pt, draw=softgray, fill=white, x filter/.expression={\thisrow{active}<0.5 ? x : nan}, unbounded coords=discard]
    table[x=x, y=y] {figures/data/conformal_phase.dat};
  \addplot[scatter, only marks, mark=*, mark size=2.0pt, scatter src=explicit, scatter/use mapped color={draw=risblue!70!black, fill=mapped color},
    x filter/.expression={\thisrow{active}>0.5 ? x : nan}, unbounded coords=discard]
    table[x=x, y=y, meta=phase] {figures/data/conformal_phase.dat};
  \node[lab, purple5!80!black, anchor=south west] at (2.7,2.38) {contributing arc\\(lit and visible)\\spans $\pi-|\Delta|$};
  \shade[left color=risblue!15, right color=risblue!85] (2.8,-3.05) rectangle (5.5,-2.7);
  \draw[softgray] (2.8,-3.05) rectangle (5.5,-2.7);
  \node[lab, anchor=north, text height=1.5ex, text depth=0.25ex] at (2.8,-3.05) {$0$};
  \node[lab, anchor=north, text height=1.5ex, text depth=0.25ex] at (4.15,-3.05) {$\pi$};
  \node[lab, anchor=north, text height=1.5ex, text depth=0.25ex] at (5.5,-3.05) {$2\pi$};
  \node[lab, anchor=south] at (4.15,-2.7) {phase $\theta_n$ mod $2\pi$};
\end{axis}
\node[ttl] at (4.0,9.95) {(a) Cylindrical versus flat RIS: geometry and required phase};
\begin{scope}[shift={(10.0,1.45)}]
  \def\rx{0.95}\def\ry{0.27}\def\hh{2.05}
  \draw[softgray, thin, densely dashed] (\rx,0) arc[start angle=0, end angle=180, x radius=\rx, y radius=\ry];
  \fill[lightgray] (-\rx,0) arc[start angle=180, end angle=360, x radius=\rx, y radius=\ry] -- (\rx,\hh)
     arc[start angle=360, end angle=180, x radius=\rx, y radius=\ry] -- cycle;
  \fill[paleteal] ({\rx*cos(210)},{\ry*sin(210)}) arc[start angle=210, end angle=360, x radius=\rx, y radius=\ry] -- (\rx,\hh)
     arc[start angle=360, end angle=210, x radius=\rx, y radius=\ry] -- cycle;
  \draw[rhsteal, densely dashed, thin] ({\rx*cos(210)},{\ry*sin(210)}) -- ({\rx*cos(210)},{\ry*sin(210)+\hh});
  \draw[softgray] (-\rx,0) -- (-\rx,\hh) (\rx,0) -- (\rx,\hh);
  \draw[softgray] (-\rx,0) arc[start angle=180, end angle=360, x radius=\rx, y radius=\ry];
  \draw[softgray, fill=white] (0,\hh) ellipse[x radius=\rx, y radius=\ry];
  \node[lab, text=rhsteal!80!black] at ({\rx*cos(300)-0.1},{\hh-0.95}) {window};
  \foreach \p in {180,240,360}{
    \draw[metaorange!80!black, thin, fill=white] ({\rx*cos(\p)},{\ry*sin(\p)}) ++(-0.07,-0.06) -- ++(0.14,0) -- ++(-0.07,0.13) -- cycle;
  }
  \draw[metaorange!80!black, thin, fill=metaorange] ({\rx*cos(300)},{\ry*sin(300)}) ++(-0.07,-0.06) -- ++(0.14,0) -- ++(-0.07,0.13) -- cycle;
  \draw[rhsteal, very thick, -{Stealth[length=2mm]}] ({\rx*cos(300)},{\ry*sin(300)+0.75}) -- ++(-10:0.95) node[above, lab, text=rhsteal] {beam\\to $\phi_0$};
  \draw[softgray, -{Latex[length=1.2mm]}] ({-\rx-0.15},0) -- ({-\rx-0.15},\hh) node[left, lab, text=black] {$z$};
  \draw[softgray, -{Latex[length=1.2mm]}] ({1.0*\rx*cos(205)},{1.9*\ry*sin(205)-0.08}) arc[start angle=205, end angle=262, x radius=\rx, y radius=1.9*\ry];
  \node[lab, anchor=north east] at (-0.38,-0.5) {$s=R\phi$};
  \draw[rhsteal, thick, -{Stealth[length=1.6mm]}] ({1.2*\rx*cos(235)},{\hh+1.6*\ry*sin(235)}) arc[start angle=235, end angle=315, x radius=1.2*\rx, y radius=1.6*\ry];
  \node[lab, anchor=south] at (0.1,{\hh+0.3}) {window and active feed\\rotate electronically\\while the panel stays fixed};
\end{scope}
\begin{axis}[at={(12.55cm,2.95cm)}, anchor=south west, scale only axis, width=5.1cm, height=1.623cm,
  xmin=-6.2832, xmax=6.2832, ymin=0, ymax=4, enlargelimits=false, axis on top, clip=false,
  xtick={-6.2832,-3.1416,0,3.1416,6.2832}, xticklabels={}, ytick={0,2,4},
  tick label style={font=\scriptsize}, label style={font=\scriptsize}, ylabel={$z/\lambda$}, ylabel shift=-4pt]
  \addplot graphics[xmin=-6.2832, xmax=6.2832, ymin=0, ymax=4] {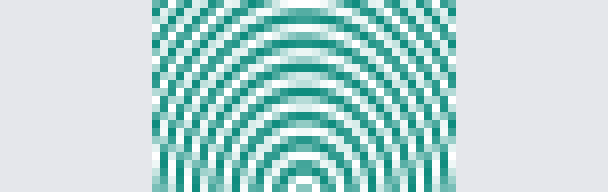};
  \addplot[only marks, mark=triangle*, mark size=2.1pt, mark options={fill=white, draw=metaorange!80!black}]
    coordinates {(-6.2832,0.27) (-4.1888,0.27) (-2.0944,0.27) (2.0944,0.27) (4.1888,0.27) (6.2832,0.27)};
  \addplot[only marks, mark=triangle*, mark size=2.1pt, mark options={fill=metaorange, draw=metaorange!80!black}] coordinates {(0,0.27)};
  \node[lab, fill=lightgray, anchor=north west] at (axis cs:-6.1,3.85) {beam to\\$\phi_0=0^\circ$};
\end{axis}
\begin{axis}[at={(12.55cm,1.0cm)}, anchor=south west, scale only axis, width=5.1cm, height=1.623cm,
  xmin=-6.2832, xmax=6.2832, ymin=0, ymax=4, enlargelimits=false, axis on top, clip=false,
  xtick={-6.2832,-3.1416,0,3.1416,6.2832}, xticklabels={$-180$,$-90$,$0$,$90$,$180$}, ytick={0,2,4},
  tick label style={font=\scriptsize}, label style={font=\scriptsize}, ylabel={$z/\lambda$}, ylabel shift=-4pt,
  xlabel={unrolled azimuth $\phi$ (deg)}, xlabel shift=-3pt]
  \addplot graphics[xmin=-6.2832, xmax=6.2832, ymin=0, ymax=4] {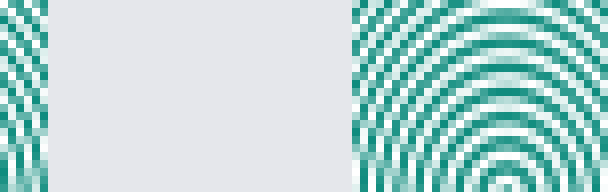};
  \addplot[only marks, mark=triangle*, mark size=2.1pt, mark options={fill=white, draw=metaorange!80!black}]
    coordinates {(-6.2832,0.27) (-4.1888,0.27) (-2.0944,0.27) (0,0.27) (2.0944,0.27) (6.2832,0.27)};
  \addplot[only marks, mark=triangle*, mark size=2.1pt, mark options={fill=metaorange, draw=metaorange!80!black}] coordinates {(4.1888,0.27)};
  \node[lab, fill=lightgray, anchor=north west] at (axis cs:-4.6,3.85) {beam to\\$\phi_0=120^\circ$};
\end{axis}
\begin{scope}[shift={(8.45,0.32)}]
  \node[lab, anchor=east] at (0.2,0.1) {$m_n$};
  \shade[left color=white, right color=rhsteal] (0.45,0) rectangle (1.45,0.2);
  \draw[softgray] (0.45,0) rectangle (1.45,0.2);
  \node[lab, anchor=east] at (0.45,0.1) {$0$};
  \node[lab, anchor=west] at (1.45,0.1) {$1$};
  \fill[lightgray] (1.85,0) rectangle (2.15,0.2); \draw[softgray] (1.85,0) rectangle (2.15,0.2);
  \node[lab, anchor=west] at (2.15,0.1) {off};
  \draw[metaorange!80!black, thin, fill=metaorange] (2.75,0.04) -- ++(0.14,0) -- ++(-0.07,0.13) -- cycle;
  \node[lab, anchor=west] at (2.9,0.1) {active feed};
\end{scope}
\node[ttl] at (13.3,5.15) {(d) RHS wrapped on a cylinder, holograms unrolled};
\begin{axis}[at={(9.45cm,6.2cm)}, anchor=south west, scale only axis, width=4.85cm, height=3.15cm,
  xmin=0, xmax=180, ymin=-30, ymax=1, xtick={0,30,...,180}, ytick={-30,-20,-10,0},
  tick label style={font=\scriptsize}, label style={font=\scriptsize}, xlabel={$\Delta=\phi_r-\phi_t$ (deg)}, ylabel={gain (dB)},
  ylabel shift=-3pt, xlabel shift=-3pt, unbounded coords=jump, grid=major, grid style={lightgray},
  legend style={font=\scriptsize, draw=none, fill=none, at={(1.03,1.0)}, anchor=north west, row sep=1pt, inner sep=0pt},
  legend cell align=left]
  \addplot[risblue, thick] table[x=Delta, y=flat_bis] {figures/data/conformal_bistatic.dat};
  \addlegendentry{flat, on bisector}
  \addplot[risblue, thick, dashed] table[x=Delta, y=flat_tx] {figures/data/conformal_bistatic.dat};
  \addlegendentry{flat, facing Tx}
  \addplot[purple5, line width=1.3pt] table[x=Delta, y=cyl] {figures/data/conformal_bistatic.dat};
  \addlegendentry{cylinder, $2R=W$}
  \addplot[purple5, thick, densely dotted] table[x=Delta, y=cyl_eqN] {figures/data/conformal_bistatic.dat};
  \addlegendentry{cylinder, same $N$}
  \addplot[forget plot, only marks, mark=*, mark size=1.3pt, risblue, x filter/.expression={(x>1 && x<179 && abs(x/30-round(x/30))<0.001) ? x : nan}, unbounded coords=discard]
    table[x=Delta, y=flat_bis] {figures/data/conformal_bistatic.dat};
  \addplot[forget plot, only marks, mark=*, mark size=1.4pt, purple5, x filter/.expression={(x>1 && x<179 && abs(x/30-round(x/30))<0.001) ? x : nan}, unbounded coords=discard]
    table[x=Delta, y=cyl] {figures/data/conformal_bistatic.dat};
  \node[lab, anchor=north east, text=softgray] at (axis cs:178,-1.2) {no forward\\reflection};
\end{axis}
\node[lab, anchor=north west, align=left] at (14.45,7.62) {0\,dB: flat panel at normal\\incidence and departure\\$2R=W$ gives $N_{\mathrm{cyl}}=\pi N$};
\node[ttl] at (13.0,9.95) {(b) Reflected link: gain versus bistatic angle};
\begin{axis}[at={(0.95cm,1.3cm)}, anchor=south west, scale only axis, width=4.25cm, height=3.2cm,
  xmin=-180, xmax=180, ymin=-8, ymax=1, xtick={-180,-120,...,180}, ytick={-8,-6,-4,-2,0},
  tick label style={font=\scriptsize}, label style={font=\scriptsize}, xlabel={user azimuth $\phi$ (deg)}, ylabel={gain (dB)},
  ylabel shift=-3pt, xlabel shift=-3pt, unbounded coords=jump, grid=major, grid style={lightgray},
  legend style={font=\scriptsize, draw=none, fill=none, at={(1.03,1.0)}, anchor=north west, row sep=1pt, inner sep=0pt},
  legend cell align=left]
  \fill[lightgray!70] (axis cs:135,-8) rectangle (axis cs:180,1);
  \fill[lightgray!70] (axis cs:-180,-8) rectangle (axis cs:-135,1);
  \node[lab, rotate=90, text=softgray, inner sep=0pt] at (axis cs:157.5,-5.5) {building\\(corner pair)};
  \node[lab, rotate=90, text=softgray, inner sep=0pt] at (axis cs:-157.5,-5.5) {building\\(corner pair)};
  \addplot[softgray!55, line width=2.2pt] table[x=phi, y=flat] {figures/data/conformal_azimuth.dat};
  \addlegendentry{one flat panel, $8\lambda$}
  \addplot[metaorange, thick] table[x=phi, y=corner] {figures/data/conformal_azimuth.dat};
  \addlegendentry{corner pair, $2{\times}8\lambda$}
  \addplot[risblue, thick] table[x=phi, y=sector3] {figures/data/conformal_azimuth.dat};
  \addlegendentry{3 sectors, $3{\times}8\lambda$}
  \addplot[rhsteal, line width=1.3pt] table[x=phi, y=cyl] {figures/data/conformal_azimuth.dat};
  \addlegendentry{cylinder, $24\lambda$ around}
  \addplot[purple5, densely dashed, line width=0.8pt] table[x=phi, y=joint3] {figures/data/conformal_azimuth.dat};
  \addlegendentry{3 faces, coherent}
\end{axis}
\node[lab, anchor=north west, align=left] at (5.42,2.42) {gain $\propto$ projected area\\0\,dB: one $8\lambda$ panel, broadside\\cylinder: $-0.2$\,dB at every $\phi$};
\node[ttl] at (4.0,5.15) {(c) Transceiver side: gain versus user azimuth};
\end{tikzpicture}

%% file: figures/fig_rhs_structure.tex
\begin{tikzpicture}[x=1cm,y=1cm, ttl/.style={font=\footnotesize\bfseries, align=center},
   blk/.style={draw=#1!80!black, fill=#1!15, rounded corners=1.5pt, font=\tiny, align=center, minimum height=0.55cm, inner sep=2pt}]
  \begin{scope}
    \node[ttl] at (2.4,4.1) {(a) Top view};
    \fill[paleteal] (0.3,0.3) rectangle (4.5,3.7); \draw[thick, rhsteal!80!black] (0.3,0.3) rectangle (4.5,3.7);
    \begin{axis}[at={(0.375cm,0.36cm)}, anchor=south west, scale only axis, width=4.05cm, height=3.24cm,
        xmin=0, xmax=30, ymin=0, ymax=24, hide axis, clip=false,
        colormap={holo}{color(0)=(rhsteal!10) color(1)=(rhsteal!90)}, point meta min=0, point meta max=1]
      \addplot[scatter, only marks, mark=square*, mark size=1.35pt, scatter src=explicit,
        scatter/use mapped color={draw=mapped color, fill=mapped color}, mark options={line width=0pt}]
        table[x expr=\thisrow{ix}+0.5, y expr=\thisrow{iy}+0.5, meta=m] {figures/data/holo_three.dat};
    \end{axis}
    \foreach \y/\k in {0.85/1,2.0/2,3.15/3}{
      \node[draw=metaorange!80!black, fill=paleorange, font=\tiny, minimum width=0.35cm, minimum height=0.3cm, inner sep=0pt] at (0.1,\y) {$\k$};
      \foreach \r in {0.25,0.45} \draw[metaorange!70, thin] ([shift={(0.3,\y)}]-50:\r) arc (-50:50:\r);
    }
    \node[font=\tiny, rotate=90, metaorange!80!black] at (-0.35,2.0) {feeds (one per RF chain)};
    \draw[{Stealth[length=1.3mm]}-, thin] (4.06,3.36) -- (5.0,3.95) node[right, font=\tiny, align=left] {element with\\PIN diode};
    \node[font=\tiny, align=center, rhsteal!70!black] at (2.4,0.05) {shading = radiation amplitude $m_n\in[0,1]$};
  \end{scope}
  \begin{scope}[shift={(6.1,0.6)}]
    \node[ttl] at (2.4,3.5) {(b) Cross section};
    \fill[lightgray] (0,0) rectangle (4.8,0.12); \node[font=\tiny, anchor=west] at (4.9,0.06) {ground};
    \fill[paleteal] (0,0.12) rectangle (4.8,0.9); \node[font=\tiny, anchor=west, align=left] at (4.9,0.5) {substrate =\\parallel-plate\\waveguide};
    \foreach \i in {0,...,10} \fill[metaorange!80] (0.2+0.42*\i,0.9) rectangle ++(0.3,0.08);
    \node[font=\tiny, anchor=west] at (4.9,1.0) {elements};
    \node[draw=metaorange!80!black, fill=paleorange, font=\tiny, minimum width=0.3cm, minimum height=0.5cm, inner sep=0pt] at (-0.2,0.5) {};
    \draw[metaorange, thick, -{Stealth[length=1.6mm]}, decorate, decoration={snake, amplitude=0.4mm, segment length=2mm, post length=1.5mm}] (0.1,0.5) -- (4.6,0.5);
    \node[font=\tiny, metaorange!80!black] at (2.4,0.32) {surface (reference) wave};
    \foreach \i/\a in {1/0.9,3/0.35,4/0.15,6/0.95,8/0.4,9/0.2} {\draw[-{Stealth[length=1.4mm]}, warmred, line width={0.3+1.2*\a pt}] (0.35+0.42*\i,1.02) -- ++(0.35,{0.6+0.8*\a});}
    \node[font=\tiny, warmred!80!black, align=center] at (2.4,2.85) {each element leaks a fraction $m_n$ of the\\guided wave, and the leaks sum to the object wave};
    \draw[softgray, thin] (0.2,-0.15) -- ++(0,-0.25) -- ++(4.4,0) node[pos=0.5, below, font=\tiny] {DC bias lines to controller (FPGA)} -- ++(0,0.25);
  \end{scope}
  \begin{scope}[shift={(12.6,0)}]
    \node[ttl] at (2.6,4.1) {(c) Hybrid digital--holographic Tx};
    \node[blk=risblue, minimum height=2.6cm, text width=0.95cm] (bb) at (0.5,2.0) {digital\\precoder\\$\mathbf V_D$\\($K\!\times\!K$)};
    \foreach \k/\y in {1/3.0,2/2.0,3/1.0}{
      \node[blk=metaorange] (rf\k) at (1.75,\y) {RF $\k$};
      \draw[-{Stealth[length=1.3mm]}] (bb.east |- rf\k) -- (rf\k.west);
      \draw[-{Stealth[length=1.3mm]}] (rf\k.east) -- (2.75,\y);
    }
    \node[blk=rhsteal, minimum height=2.6cm, text width=1.15cm] (rhs) at (3.35,2.0) {RHS\\holographic\\pattern\\$\mathbf M$\\($N\!\gg\!K$)};
    \draw[warmred, very thick, -{Stealth[length=2mm]}] (rhs.east) ++(0,0.5) -- ++(0.75,0.5);
    \draw[warmred, very thick, -{Stealth[length=2mm]}] (rhs.east) ++(0,-0.5) -- ++(0.75,-0.5);
    \node[blk=softgray, text width=3.6cm] (ctl) at (2.3,0.0) {controller: computes $\mathbf V_D$ and $\mathbf M$ jointly};
    \draw[dashed, softgray] (ctl.north -| bb.south) -- (bb.south); \draw[dashed, softgray] (ctl.north -| rhs.south) -- (rhs.south);
    \node[font=\tiny, align=center] at (2.3,3.75) {$\mathbf x=\mathbf M\,\mathbf Q\,\mathbf V_D\,\mathbf s$\quad($\mathbf Q$: feed-to-element propagation)};
  \end{scope}
\end{tikzpicture}

%% file: figures/fig_leaky_wave.tex
\begin{tikzpicture}[x=1cm, y=1cm,
   ttl/.style={font=\footnotesize\bfseries, align=center},
   lw/.style={font=\scriptsize, align=center, inner sep=1pt},
   lwbox/.style={font=\scriptsize, align=center, inner sep=1.2pt, fill=white, fill opacity=0.85, text opacity=1, rounded corners=1pt},
   beam/.style={-{Stealth[length=2.2mm, width=1.8mm]}, line width=1.1pt, black},
   halo/.style={line width=3pt, white, opacity=0.9},
   stem/.style={line width=1.4pt}]
\def\lwW{4.5}\def\lwH{2.0}
\def\lwframe#1{%
  \node[anchor=south west, inner sep=0] at (0,0) {\includegraphics[width=5.175cm, height=2.3cm]{figures/data/#1}};
  \draw[softgray!50, line width=0.3pt] (0,0) rectangle (\lwW,\lwH);}
\def\lwground{%
  \fill[pattern=north east lines, pattern color=softgray] (-0.28,-0.40) rectangle (\lwW,-0.33);
  \draw[softgray, line width=1.2pt] (-0.28,-0.33) -- (\lwW,-0.33);}
\def\lwfeed{\draw[draw=metaorange!80!black, fill=paleorange, line width=0.4pt] (-0.28,-0.33) rectangle (0,0);}
\def\lwys{-1.95}
\def\lwstrip#1{%
  \fill[paleblue] (0.3,\lwys) rectangle (2.3,\lwys+0.62);
  \draw[-{Stealth[length=1.4mm]}, softgray!80!black, line width=0.5pt] (0,\lwys) -- (\lwW+0.1,\lwys) node[right, lw, black] {$k_x$};
  \foreach \k/\t in {0.3/{-k_0}, 1.3/{0}, 2.3/{k_0}} {\draw[softgray!80!black, line width=0.4pt] (\k,\lwys) -- ++(0,-0.06) node[below, lw, black] {$\t$};}
  \node[lw, anchor=north west, risblue!80!black] at (0.3,\lwys+0.62) {#1};}

\begin{scope}[shift={(0.35cm,0)}, x=1.15cm, y=1.15cm]
  \node[ttl] at (\lwW/2,2.32) {(a) Bound (slow) wave};
  \lwframe{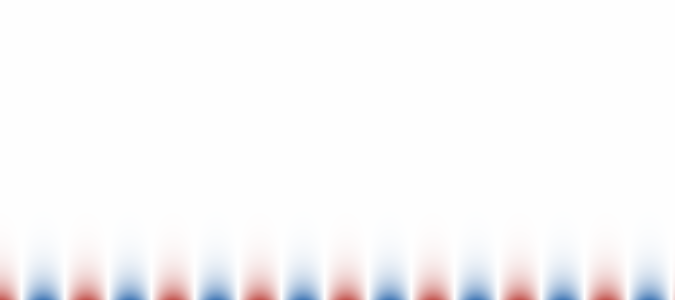}
  \fill[lightgray] (0,-0.33) rectangle (\lwW,0);
  \lwground\lwfeed
  \foreach \n in {0,...,26} \fill[rhsteal!45] ({(\n+0.5)/6-0.055},0) rectangle ++(0.11,0.09);
  \draw[metaorange!90!black, thick, -{Stealth[length=1.6mm]}] plot[domain=0.03:4.38, samples=220, smooth] (\x,{-0.165+0.085*cos(360*1.7320508*\x)});
  \draw[softgray, line width=0.3pt] (0.15,0.06) -- (0.15,0.95);
  \draw[black, line width=0.7pt] plot[domain=0:0.9, samples=60, smooth] ({0.15+0.55*exp(-8.8858*\x)},\x);
  \draw[softgray!80!black, line width=0.3pt, densely dashed] (0.15,0.1125) -- (0.95,0.1125);
  \draw[softgray!80!black, line width=0.3pt] (0.95,0.1125) -- (1.12,0.27);
  \node[lw, anchor=west] at (1.10,0.33) {$1/\alpha_z=0.11\lambda$};
  \node[lw, anchor=west] at (0.22,0.86) {$|E|\propto e^{-\alpha_z z}$\\[1pt]$\alpha_z=k_0\sqrt{\varepsilon_r-1}$};
  \node[lw, anchor=north] at (\lwW/2,1.93) {$k_s>k_0$: no plane wave in the air\\matches the phase and nothing radiates};
  \draw[softgray!80!black, line width=0.5pt, |-|] (3.2,0.72) -- node[above, lw, black] {$\lambda$} (4.2,0.72);
  \node[lw, anchor=north] at (\lwW/2,-0.42) {reference wave $k_s=\sqrt{\varepsilon_r}\,k_0$ on a\\uniform (unmodulated) surface};
  \lwstrip{visible $|k_x|<k_0$}
  \draw[stem, metaorange] (3.032,\lwys) -- (3.032,\lwys+0.5);
  \fill[metaorange] (3.032,\lwys+0.5) circle (0.05);
  \draw[softgray!80!black, line width=0.4pt] (3.032,\lwys) -- ++(0,-0.06) node[below, lw, black] {$k_s$};
  \node[lw, anchor=west] at (3.1,\lwys+0.36) {outside:\\bound};
\end{scope}

\begin{scope}[shift={(6.35cm,0)}, x=1.15cm, y=1.15cm]
  \node[ttl] at (\lwW/2,2.32) {(b) Uniform leaky (fast) wave};
  \lwframe{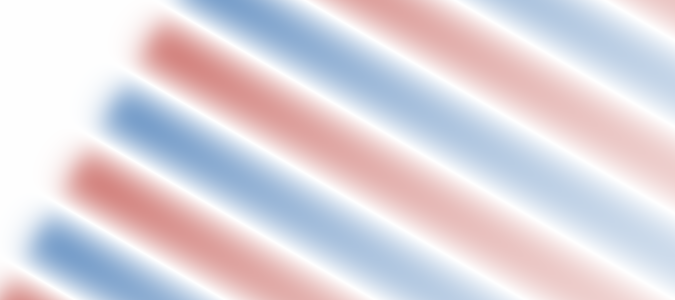}
  \fill[white] (0,-0.33) rectangle (\lwW,0);
  \lwground
  \draw[softgray, line width=1.2pt, dash pattern=on 3pt off 2pt] (0,0) -- (\lwW,0);
  \lwfeed
  \draw[draw=softgray!80!black, fill=lightgray, line width=0.4pt] (\lwW,-0.33) rectangle (\lwW+0.28,0);
  \draw[softgray, densely dashed, line width=0.4pt] plot[domain=0:4.45, samples=40] (\x,{-0.165+0.11*exp(-0.2513*\x)});
  \draw[softgray, densely dashed, line width=0.4pt] plot[domain=0:4.45, samples=40] (\x,{-0.165-0.11*exp(-0.2513*\x)});
  \draw[metaorange!90!black, thick, -{Stealth[length=1.6mm]}] plot[domain=0.03:4.4, samples=120, smooth] (\x,{-0.165+0.11*exp(-0.2513*\x)*cos(360*0.5*\x)});
  \coordinate (B) at (1.6,0.25);
  \draw[softgray!80!black, densely dashed, line width=0.5pt] (B) -- ++(0,1.25);
  \draw[halo] (B) -- ++(60:1.45);
  \draw[beam] (B) -- ++(60:1.45);
  \draw[black, line width=0.5pt] ($(B)+(90:0.75)$) arc (90:60:0.75);
  \node[lwbox] at ($(B)+(75:0.95)$) {$\theta$};
  \node[lw, anchor=north west] at (0.04,1.97) {$k_x=\beta-j\alpha$\\[1pt]$\sin\theta=\beta/k_0$};
  \node[lwbox, anchor=north east] at (\lwW-0.05,1.95) {$\eta_{\mathrm{rad}}=1-e^{-2\alpha L}$};
  \node[lw, anchor=north] at (\lwW/2-0.2,-0.42) {fast guide ($\beta<k_0$) with a long slot,\\amplitude decays as $e^{-\alpha x}$};
  \node[lw, anchor=north] at (\lwW+0.14,-0.42) {load};
  \lwstrip{visible}
  \draw[warmred, line width=0.8pt, fill=palered] plot[domain=-1.0:2.2, samples=200] (\x+1.3,{\lwys+0.5/sqrt(1+((\x-0.5)/0.04)^2)}) -- cycle;
  \draw[softgray!80!black, line width=0.4pt] (1.8,\lwys) -- ++(0,-0.06) node[below, lw, black] {$\beta$};
  \node[lw, anchor=west] at (2.45,\lwys+0.36) {inside:\\leaks at $\theta$};
\end{scope}

\begin{scope}[shift={(12.35cm,0)}, x=1.15cm, y=1.15cm]
  \node[ttl] at (\lwW/2,2.32) {(c) Holographic leaky wave (RHS)};
  \lwframe{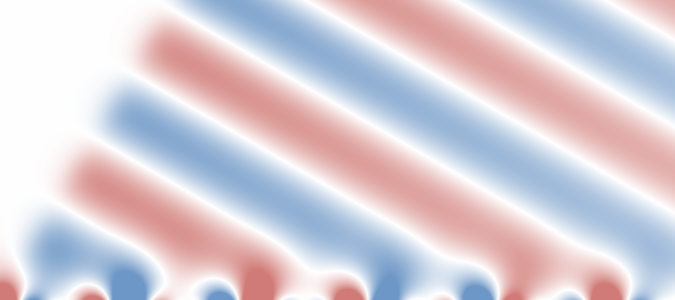}
  \fill[lightgray] (0,-0.33) rectangle (\lwW,0);
  \lwground\lwfeed
  \foreach \n in {0,...,26} {
    \pgfmathsetmacro{\xn}{(\n+0.5)/6}
    \pgfmathtruncatemacro{\sh}{8+92*0.5*(1+cos(360*1.2320508*\xn))}
    \fill[rhsteal!\sh] (\xn-0.055,0) rectangle ++(0.11,0.09);}
  \draw[metaorange!90!black, thick, -{Stealth[length=1.6mm]}] plot[domain=0.03:4.38, samples=220, smooth] (\x,{-0.165+0.085*exp(-0.09*\x)*cos(360*1.7320508*\x)});
  \coordinate (B) at (1.6,0.3);
  \draw[softgray!80!black, densely dashed, line width=0.5pt] (B) -- ++(0,1.2);
  \draw[halo] (B) -- ++(60:1.4);
  \draw[beam] (B) -- ++(60:1.4);
  \draw[black, line width=0.5pt] ($(B)+(90:0.75)$) arc (90:60:0.75);
  \node[lwbox] at ($(B)+(75:0.95)$) {$\theta_0$};
  \node[lw, anchor=north west] at (0.04,1.97) {beam at\\$\theta_0=30^\circ$};
  \node[lwbox, anchor=north east] at (\lwW-0.05,1.95) {element shade $=m_n$};
  \draw[decorate, decoration={brace, amplitude=2.5pt, mirror}, line width=0.5pt] (0,-0.46) -- node[below=1.5pt, lw] {$p$} (0.8117,-0.46);
  \node[lw, anchor=north west, align=left] at (0.9,-0.40) {$p=\lambda/(\sqrt{\varepsilon_r}-\sin\theta_0)=0.81\lambda$\\($0.58\lambda$ at $0^\circ$, $1.15\lambda$ at $60^\circ$)};
  \lwstrip{visible}
  \draw[stem, metaorange] (3.032,\lwys) -- (3.032,\lwys+0.5); \fill[metaorange] (3.032,\lwys+0.5) circle (0.05);
  \draw[stem, warmred] (1.8,\lwys) -- (1.8,\lwys+0.25); \fill[warmred] (1.8,\lwys+0.25) circle (0.05);
  \draw[stem, softgray] (4.264,\lwys) -- (4.264,\lwys+0.25); \fill[softgray] (4.264,\lwys+0.25) circle (0.05);
  \draw[-{Stealth[length=1.5mm]}, warmred, line width=0.6pt] (2.97,\lwys+0.53) to[out=165, in=70] node[above, lw, pos=0.4] {$-2\pi/p$} (1.83,\lwys+0.33);
  \node[lw, anchor=east, warmred] at (1.74,\lwys+0.16) {$n\!=\!-1$};
  \node[lw, anchor=west, metaorange!90!black] at (3.07,\lwys+0.3) {$n\!=\!0$};
  \node[lw, anchor=south, softgray!90!black] at (4.264,\lwys+0.3) {$n\!=\!+1$};
  \draw[softgray!80!black, line width=0.4pt] (3.032,\lwys) -- ++(0,-0.06) node[below, lw, black] {$k_s$};
  \draw[softgray!80!black, line width=0.4pt] (1.8,\lwys) -- ++(0,-0.06);
  \draw[softgray!80!black, line width=0.3pt, densely dotted] (1.8,\lwys-0.07) -- (1.8,\lwys-0.40);
  \node[lw, anchor=north, warmred] at (1.8,\lwys-0.38) {$k_0\sin\theta_0$};
\end{scope}

\pgfplotsset{lwax/.style={scale only axis, width=4.15cm, height=3.0cm,
   label style={font=\scriptsize}, tick label style={font=\scriptsize},
   xlabel style={yshift=2pt}, ylabel style={yshift=-3pt},
   title style={font=\footnotesize\bfseries, yshift=-2pt},
   grid=major, grid style={line width=.1pt, draw=gray!25},
   legend style={font=\scriptsize, draw=gray!50, at={(0.5,-0.30)}, anchor=north, inner sep=1.5pt, row sep=-1pt,
     /tikz/every even column/.append style={column sep=3pt}},
   legend image code/.code={\draw[mark repeat=2, mark phase=2, ##1] plot coordinates {(0cm,0cm) (0.2cm,0cm) (0.4cm,0cm)};},
   legend cell align=left}}
\def\lwrow{-6.75cm}
\begin{axis}[lwax, at={(1.2cm,\lwrow)}, xmin=-3, xmax=4.5, ymin=0, ymax=2,
   xtick={-3,-2,-1,0,1,2,3,4}, ytick={0,0.5,1,1.5,2},
   xlabel={$k_{x,n}/k_0(f_0)$}, ylabel={$f/f_0$}, title={(d) Space harmonics versus frequency},
   legend columns=2]
  \fill[paleblue] (axis cs:0,0) -- (axis cs:-2,2) -- (axis cs:2,2) -- cycle;
  \draw[black, line width=0.4pt] (axis cs:0,0) -- (axis cs:2,2) (axis cs:0,0) -- (axis cs:-2,2);
  \addplot[metaorange, line width=1pt] table[x=n0, y=f] {figures/data/leaky_brillouin.dat};
  \addlegendentry{$n\!=\!0$ (zero order)}
  \addplot[warmred, line width=0.6pt] table[x=nm1, y=f] {figures/data/leaky_brillouin.dat};
  \addlegendentry{$n\!=\!-1$ (object)}
  \addplot[softgray, line width=0.9pt] table[x=np1, y=f] {figures/data/leaky_brillouin.dat};
  \addlegendentry{$n\!=\!+1$ (twin)}
  \addplot[softgray, densely dotted, line width=0.9pt] table[x=nm3, y=f] {figures/data/leaky_brillouin.dat};
  \addlegendentry{$n\!=\!-3$ (quantized)}
  \draw[warmred, line width=1.8pt] (axis cs:-0.4510,0.4510) -- (axis cs:1.6830,1.6830);
  \fill[warmred] (axis cs:-0.4510,0.4510) circle (1.4pt) (axis cs:1.6830,1.6830) circle (1.4pt);
  \fill[softgray!80!black] (axis cs:-1.3529,1.3529) circle (1.2pt);
  \draw[black, fill=white, line width=0.6pt] (axis cs:0.5,1) circle (1.7pt);
  \node[lw] at (axis cs:-0.05,1.40) {fast\\(radiating)};
  \node[lw, anchor=south east] at (axis cs:4.45,0.03) {slow (bound)};
  \node[lw, anchor=north west] at (axis cs:-2.95,1.97) {slow};
  \node[lw, anchor=east] at (axis cs:0.38,1.0) {$30^\circ$};
  \draw[warmred, line width=0.4pt] (axis cs:-0.55,0.40) -- (axis cs:-1.02,0.30);
  \node[lw, anchor=east, warmred] at (axis cs:-1.0,0.30) {backfire\\$0.45f_0$};
  \node[lw, anchor=east, warmred] at (axis cs:1.40,1.80) {endfire\\$1.68f_0$};
  \node[lw, anchor=east, softgray!90!black] at (axis cs:-1.45,1.36) {$1.35f_0$};
\end{axis}
\begin{axis}[lwax, at={(7.2cm,\lwrow)}, xmin=0.95, xmax=1.05, ymin=-9, ymax=40,
   xtick={0.95,0.975,1,1.025,1.05}, xticklabels={$0.95$,,$1$,,$1.05$}, ytick={0,10,20,30},
   xlabel={$f/f_0$}, ylabel={Beam angle [deg]}, title={(e) Beam squint, $16\lambda$ aperture},
   legend columns=2]
  \fill[paleteal] (axis cs:0.95,-1.585) rectangle (axis cs:1.05,1.585);
  \fill[paleteal] (axis cs:0.95,28.17) rectangle (axis cs:1.05,31.83);
  \addplot[rhsteal, line width=1.1pt] table[x=f, y=rhs0] {figures/data/leaky_squint.dat};
  \addlegendentry{RHS}
  \addplot[risblue, dashed, line width=0.9pt] table[x=f, y=ps0] {figures/data/leaky_squint.dat};
  \addlegendentry{phase shifters}
  \addplot[black, densely dotted, line width=0.9pt] table[x=f, y=ttd0] {figures/data/leaky_squint.dat};
  \addlegendentry{true-time delay}
  \addplot[risblue, dashed, line width=0.9pt, forget plot] table[x=f, y=ps30] {figures/data/leaky_squint.dat};
  \addplot[black, densely dotted, line width=0.9pt, forget plot] table[x=f, y=ttd30] {figures/data/leaky_squint.dat};
  \addplot[rhsteal, line width=1.1pt, forget plot] table[x=f, y=rhs30] {figures/data/leaky_squint.dat};
  \draw[rhsteal!70!black, line width=0.4pt] (axis cs:0.9843,-1.585) -- (axis cs:0.9843,-4.6) (axis cs:1.0162,1.585) -- (axis cs:1.0162,-4.6);
  \draw[rhsteal!70!black, {Stealth[length=1.2mm]}-{Stealth[length=1.2mm]}, line width=0.4pt] (axis cs:0.9843,-3.8) -- (axis cs:1.0162,-3.8);
  \node[lwbox, anchor=north, text=rhsteal!70!black] at (axis cs:1.0,-4.05) {$\pm1.6\%$};
  \node[lw, anchor=south, rhsteal!70!black, rotate=8] at (axis cs:1.037,3.6) {$1.0^\circ/\%$};
  \node[lw, anchor=south, rhsteal!70!black] at (axis cs:1.036,34.0) {$0.82^\circ/\%$};
  \node[lw, anchor=south west, risblue] at (axis cs:0.951,32.6) {$-0.33^\circ/\%$};
  \node[lw, anchor=north] at (axis cs:1.0,23.5) {RHS beam leaves the shaded\\half-power band after $\pm1.6\%$\\at $0^\circ$ and $\pm2.2\%$ at $30^\circ$};
\end{axis}
\begin{axis}[lwax, at={(13.2cm,\lwrow)}, xmin=0, xmax=16, ymin=0, ymax=1.02,
   xtick={0,4,8,12,16}, ytick={0,0.25,0.5,0.75,1},
   xlabel={Distance from the feed $x/\lambda$}, ylabel={Guided power $P(x)/P_0$}, title={(f) Reference-wave depletion},
   legend columns=2]
  \addplot[const plot, rhsteal!40, line width=1.1pt] table[x=x, y=P001] {figures/data/leaky_decay.dat};
  \addlegendentry{$\kappa\!=\!0.01$: $30\%$, $3.6^\circ$}
  \addplot[const plot, rhsteal!75, line width=1.1pt] table[x=x, y=P008] {figures/data/leaky_decay.dat};
  \addlegendentry{$\kappa\!=\!0.08$: $95\%$, $3.9^\circ$}
  \addplot[const plot, rhsteal!60!black, line width=1.1pt] table[x=x, y=P02] {figures/data/leaky_decay.dat};
  \addlegendentry{$\kappa\!=\!0.2$: $100\%$, $5.5^\circ$}
  \addplot[const plot, warmred, line width=1.1pt] table[x=x, y=Ptaper] {figures/data/leaky_decay.dat};
  \addlegendentry{taper: $90\%$, $3.6^\circ$}
  \draw[-{Stealth[length=1.3mm]}, softgray!80!black, line width=0.5pt] (axis cs:13.4,0.6) -- (axis cs:15.85,0.68);
  \node[lw, anchor=east] at (axis cs:13.3,0.615) {$70\%$ to load};
\end{axis}
\end{tikzpicture}

%% file: figures/fig_mounting_rhs.tex
\begin{tikzpicture}[x=1cm,y=1cm,
   ttl/.style={font=\footnotesize\bfseries, align=center},
   s/.style={font=\scriptsize, align=center, inner sep=1pt},
   sl/.style={font=\scriptsize, align=left, inner sep=1pt},
   panel/.style={fill=rhsteal, draw=rhsteal!70!black, line width=0.3pt},
   rfb/.style={draw=metaorange!80!black, fill=paleorange, rounded corners=1pt, font=\scriptsize, align=center, inner sep=1.5pt},
   fpga/.style={draw=purple5!80!black, fill=palepurple, rounded corners=1pt, font=\scriptsize, inner sep=1.2pt},
   bias/.style={purple5, dash dot, line width=0.5pt},
   coax/.style={black, line width=0.45pt},
   beam/.style={-{Stealth[length=1.8mm]}, rhsteal, line width=0.9pt},
   cone/.style={fill=rhsteal, fill opacity=0.18, draw=rhsteal, draw opacity=0.7, line width=0.3pt},
   feedtri/.style={fill=metaorange, draw=metaorange!60!black, line width=0.3pt},
   ground/.style={fill=lightgray, draw=softgray, line width=0.3pt},
   sub/.style={fill=paleteal, draw=none},
   pt/.style={-{Stealth[length=1.1mm]}, softgray, line width=0.35pt},
]
\newcommand{\feedtri}[3]{\fill[feedtri] ($(#1,#2)+(#3+90:0.08)$) -- ($(#1,#2)+(#3:0.15)$) -- ($(#1,#2)+(#3-90:0.08)$) -- cycle;}
\begin{scope}[shift={(0,5.55)}]
  \node[ttl] at (1.75,3.85) {(a) Sector mast};
  \draw[softgray, line width=0.4pt] (0.05,0.12) -- (3.45,0.12);
  \fill[softgray] (1.71,0.12) rectangle (1.79,3.45);                                  
  \draw[rhsteal, dashed, line width=0.4pt] (1.6,2.25) rectangle (1.9,3.25);            
  \draw[coax] (1.31,2.2) -- (1.31,1.72) -- (1.66,1.6) -- (1.66,0.74);
  \draw[coax] (2.19,2.2) -- (2.19,1.72) -- (1.84,1.6) -- (1.84,0.74);
  \draw[softgray, line width=0.6pt] (1.75,3.05) -- (1.19,3.05) (1.75,2.45) -- (1.31,2.45) (1.75,3.05) -- (2.31,3.05) (1.75,2.45) -- (2.19,2.45);
  \fill[panel, rotate around={12:(1.2,2.75)}] (1.15,2.25) rectangle (1.25,3.25);
  \fill[panel, rotate around={-12:(2.3,2.75)}] (2.25,2.25) rectangle (2.35,3.25);
  \fill[metaorange, rotate around={12:(1.2,2.75)}] (1.12,2.19) rectangle (1.28,2.27);   
  \fill[metaorange, rotate around={-12:(2.3,2.75)}] (2.22,2.19) rectangle (2.38,2.27);
  \node[fpga] (fp) at (1.75,1.95) {FPGA};
  \draw[bias] ($(fp.north)+(-0.2,0)$) -- (1.28,2.61); \draw[bias] ($(fp.north)+(0.2,0)$) -- (2.22,2.61);
  \draw[beam] (2.38,2.75) -- ++(-12:1.02);
  \draw[beam] (1.12,2.75) -- ++(192:1.02);
  \draw[softgray, densely dotted, line width=0.4pt] (2.38,2.75) -- ++(1.07,0);
  \draw[softgray, line width=0.5pt] (2.38,2.75) ++(0:0.66) arc (0:-12:0.66);
  \node[s, anchor=south] at (3.08,2.78) {tilt};
  \node[rfb, minimum width=1.95cm, minimum height=0.58cm] at (1.05,0.43) {3 RF chains\\+ baseband};
  \node[s, anchor=east] (lf) at (0.75,1.55) {edge\\line\\feed};
  \draw[pt] (lf.north) ++(0.05,0) -- (1.25,2.15);
  \begin{scope}[shift={(2.9,1.45)}]
    \foreach \a in {30,150,270} \draw[softgray, dashed, line width=0.35pt] (0,0) -- (\a:0.4);
    \foreach \a in {90,210,330} \draw[rhsteal, line width=1.6pt] (\a:0.2) ++(\a+90:0.15) -- ++(\a-90:0.3);
    \node[s] at (0,0.6) {top view};
    \node[s, anchor=north] at (0,-0.45) {$-3$\,dB at\\sector\\edges};
  \end{scope}
\end{scope}
\begin{scope}[shift={(3.62,5.55)}]
  \node[ttl] at (1.75,3.85) {(b) Ceiling access point};
  \draw[softgray, line width=0.4pt] (0.05,0.15) -- (3.45,0.15);                       
  \fill[lightgray] (0.05,3.0) rectangle (3.45,3.1);                                   
  \draw[softgray, dashed, line width=0.3pt] (0.05,3.62) -- (3.45,3.62);
  \node[s, softgray, anchor=west] at (0.05,3.37) {ceiling void};
  \node[rfb, minimum width=0.66cm] (rf) at (1.8,3.36) {4 RF};          
  \node[fpga] (fpb) at (2.95,3.36) {FPGA};
  \begin{scope}[shift={(0.2,0)}]
  \fill[panel] (1.3,2.92) rectangle (1.9,3.0);
  \draw[coax] (1.3,2.92) -- (1.3,0 |- rf.south);
  \draw[coax] (1.9,2.92) -- (1.9,0 |- rf.south);
  \draw[bias] (fpb.south) -- (fpb.south |- 0,3.1) -- (1.75,3.1) -- (1.75,3.0);
  \coordinate (h1) at (2.31,1.69); \coordinate (h2) at (2.65,1.11);
  \fill[cone] (1.3,2.9) -- (h2) -- (1.9,2.9) -- cycle;
  \fill[cone] (1.3,2.9) -- (h1) -- (1.9,2.9) -- cycle;
  \feedtri{1.3}{2.88}{0} \feedtri{1.9}{2.88}{180}
  \draw[softgray, densely dotted, line width=0.4pt] (1.6,2.9) -- (2.95,0.56);
  \draw[black, line width=0.6pt] (2.33,1.6) -- (2.33,0.95) (2.33,0.95) -- (2.25,0.15) (2.33,0.95) -- (2.41,0.15) (2.33,1.45) -- (2.26,1.08) (2.33,1.45) -- (2.4,1.08);
  \fill[white, draw=black, line width=0.5pt] (2.33,1.72) circle (0.085);
  \fill[black] (2.24,1.70) rectangle (2.31,1.76);
  \draw[black, line width=0.6pt] (2.67,1.02) -- (2.7,0.6) -- (2.95,0.6) -- (2.97,0.15) (2.67,0.85) -- (2.85,0.75);
  \draw[softgray, line width=0.6pt] (2.6,0.55) -- (3.05,0.55) (3.0,0.55) -- (3.0,0.15) (2.65,0.55) -- (2.65,0.15) (2.62,0.55) -- (2.62,0.9);
  \fill[white, draw=black, line width=0.5pt] (2.67,1.14) circle (0.085);
  \fill[black] (2.58,1.12) rectangle (2.65,1.18);
  \fill[rhsteal, opacity=0.5, rotate around={-60:(h1)}] (h1) ellipse (0.17 and 0.05);
  \fill[rhsteal, opacity=0.5, rotate around={-60:(h2)}] ($(h2)+(0.04,-0.066)$) ellipse (0.39 and 0.06);
  \node[s, anchor=west] at (2.6,1.82) {1.5 m};
  \node[s, anchor=west] at (2.82,1.3) {2.2 m};
  \end{scope}
  \node[sl, anchor=north west] (tl) at (0.05,2.82) {RHS tile with\\4 edge feeds};
  \draw[pt] (tl.north east) ++(-0.05,-0.05) -- (1.52,2.88);
  \node[sl, anchor=south west] at (0.05,0.2) {$D=0.6$ m, 28 GHz:\\$d_{\mathrm R}\,{=}\,2D^2\!/\lambda\,{=}\,67$ m\\two depths, one ray:\\cross-talk $-18$ dB};
\end{scope}
\begin{scope}[shift={(7.24,5.55)}]
  \node[ttl] at (1.75,3.85) {(c) Vehicle roof terminal};
  \draw[softgray, line width=0.4pt] (0.05,0.15) -- (3.45,0.15);
  \fill[lightgray, draw=softgray, line width=0.5pt, rounded corners=2pt] (0.2,0.35) -- (0.2,0.88) -- (0.75,0.98) -- (1.05,1.4) -- (2.2,1.4) -- (2.62,0.98) -- (3.25,0.86) -- (3.3,0.35) -- cycle;
  \fill[white, draw=softgray, line width=0.3pt] (0.85,1.0) -- (1.12,1.32) -- (1.6,1.32) -- (1.6,1.0) -- cycle;
  \fill[white, draw=softgray, line width=0.3pt] (1.7,1.0) -- (1.7,1.32) -- (2.15,1.32) -- (2.45,1.0) -- cycle;
  \foreach \x in {0.82,2.72} {\fill[black!75] (\x,0.35) circle (0.2); \fill[lightgray] (\x,0.35) circle (0.08);}
  \draw[rhsteal, line width=1.6pt] (2.22,1.36) -- (2.6,0.98);
  \draw[rhsteal, line width=1.6pt] (3.28,0.45) -- (3.26,0.8);
  \node[s, anchor=west] (cv) at (2.63,1.2) {conformal\\V2X};
  \draw[pt] (cv.west) -- (2.47,1.13); \draw[pt] (cv.south) -- (3.24,0.82);
  \fill[white, draw=softgray, line width=0.4pt] (1.3,1.4) arc (180:0:0.35 and 0.2) -- cycle;
  \fill[panel] (1.38,1.47) rectangle (1.92,1.52);
  \fill[feedtri] (1.65,1.47) -- (1.6,1.41) -- (1.7,1.41) -- cycle;
  \draw[coax] (1.65,1.41) -- (1.65,1.2);
  \node[rfb, inner sep=1pt] at (1.65,1.12) {\phantom{x}};
  \node[sl, anchor=west] (cf) at (0.25,2.08) {flat circular RHS,\\center feed,\\1 RF chain};
  \draw[pt] (cf.south east) ++(-0.2,0.05) -- (1.45,1.56);
  \draw[beam] (1.75,1.6) -- ++(25:1.3);
  \draw[softgray, densely dotted, line width=0.4pt] (1.75,1.6) -- ++(1.2,0);
  \draw[softgray, line width=0.4pt] (1.75,1.6) ++(0:0.7) arc (0:25:0.7);
  \node[s] at ($(1.75,1.6)+(10:0.95)$) {$25^\circ$};
  \begin{scope}[shift={($(1.75,1.6)+(25:1.42)$)}, rotate=25]
    \fill[lightgray, draw=softgray, line width=0.4pt] (-0.09,-0.07) rectangle (0.09,0.07);
    \fill[paleblue, draw=risblue!70, line width=0.3pt] (-0.09,0.1) rectangle (0.09,0.32) (-0.09,-0.1) rectangle (0.09,-0.32);
  \end{scope}
  \node[sl, anchor=north west] at (0.05,3.6) {LEO at 550 km, elevation $25^\circ$:\\slant range 1123 km ($-6.2$ dB)\\scan loss $\cos65^\circ$ ($-3.7$ dB)};
\end{scope}
\begin{scope}[shift={(10.86,5.55)}]
  \node[ttl] at (1.75,3.85) {(d) UAV belly};
  \draw[softgray, line width=0.4pt] (0.05,0.15) -- (3.45,0.15);
  \begin{scope}[shift={(0,-0.1)}]
  \foreach \x in {0.45,3.05} {\draw[softgray, line width=0.8pt] (1.75,3.0) -- (\x,3.2); \fill[softgray] (\x-0.04,3.2) rectangle (\x+0.04,3.28);
    \fill[lightgray, draw=softgray, line width=0.3pt] (\x,3.31) ellipse (0.36 and 0.04);}
  \fill[lightgray, draw=softgray, line width=0.5pt, rounded corners=3pt] (0.85,2.55) rectangle (2.65,3.12);
  \node[rfb, inner sep=1pt] (rfd) at (1.17,2.83) {RF};
  \node[fpga] (fpd) at (1.75,2.83) {FPGA};
  \draw[black, line width=0.4pt, fill=white] (2.18,2.75) rectangle (2.44,2.91); \fill[black] (2.44,2.79) rectangle (2.48,2.87);
  \fill[rhsteal!60] (2.2,2.77) rectangle (2.36,2.89);
  \fill[panel] (0.9,2.47) rectangle (2.6,2.55);
  \fill[metaorange!55] (0.9,2.47) rectangle (1.08,2.55); \fill[metaorange!55] (2.42,2.47) rectangle (2.6,2.55);
  \feedtri{1.1}{2.51}{0}
  \draw[coax] (rfd.south) -- (1.17,2.55);
  \draw[bias] (fpd.south) -- (1.75,2.55);
  \end{scope}
  \draw[beam] (1.45,2.35) -- (0.42,0.72);
  \draw[beam] (1.6,2.35) -- (1.12,0.72);
  \draw[beam] (1.9,2.35) -- (2.12,0.5);
  \draw[-{Stealth[length=1.4mm]}, rhsteal, densely dashed, line width=0.6pt] (2.3,0.52) -- (2.08,2.33);
  \node[s, anchor=west] at (2.19,1.62) {echo};
  \pic at (0.4,0.15) {user}; \pic at (1.1,0.15) {user};
  \fill[softgray] (1.9,0.2) rectangle (2.5,0.42); \fill[black!70] (2.0,0.2) circle (0.05) (2.4,0.2) circle (0.05);
  \node[s, anchor=north west] at (2.5,0.47) {target};
  \draw[warmred, densely dotted, line width=0.6pt] (2.5,2.35) -- (3.02,1.38);
  \node[warmred, font=\footnotesize\bfseries] at (2.71,1.96) {$\times$};
  \draw[warmred, line width=0.6pt] (3.15,0.15) -- (3.15,0.95) (3.0,1.0) -- (3.15,0.95) -- (3.3,1.0);
  \fill[warmred] (3.15,1.02) circle (0.04);
  \node[s, warmred!80!black, anchor=south] at (3.15,1.07) {jammer};
  \node[sl, anchor=south east] (eh) at (1.0,1.8) {energy\\harvesting};
  \draw[pt] (eh.north) ++(0.05,0) -- (0.98,2.35);
  \node[sl, anchor=north east] at (3.45,3.62) {attitude: $\mathbf u_{\mathrm b}=\mathbf R^{\mathsf T}\mathbf u$};
\end{scope}
\begin{scope}[shift={(14.48,5.55)}]
  \node[ttl] at (1.75,3.85) {(e) Satellite payload};
  \begin{scope}
    \clip (0,0) rectangle (3.5,1.0);
    \fill[paleblue] (1.75,-9.0) circle (9.5);
  \end{scope}
  \fill[lightgray, draw=softgray, line width=0.5pt] (1.45,2.85) rectangle (2.05,3.3);
  \fill[paleblue, draw=risblue!70, line width=0.3pt] (0.25,2.98) rectangle (1.3,3.17) (2.2,2.98) rectangle (3.25,3.17);
  \foreach \x in {0.46,0.67,0.88,1.09,2.41,2.62,2.83,3.04} \draw[risblue!50, line width=0.3pt] (\x,2.98) -- (\x,3.17);
  \draw[softgray, line width=0.6pt] (1.3,3.075) -- (1.45,3.075) (2.05,3.075) -- (2.2,3.075);
  \fill[panel] (1.4,2.77) rectangle (2.1,2.85);
  \feedtri{1.4}{2.73}{0} \feedtri{2.1}{2.73}{180}
  \foreach \cx/\cy in {0.7/0.442,1.75/0.5,2.8/0.442} {
    \fill[cone] (1.66,2.75) -- (\cx-0.25,\cy) -- (\cx+0.25,\cy) -- (1.84,2.75) -- cycle;
    \fill[rhsteal!55] (\cx,\cy) ellipse (0.25 and 0.07);}
  \node[sl, anchor=north west] (k1) at (0.02,2.8) {$K$ edge\\feeds, one\\per spot\\beam};
  \draw[pt] (k1.north east) ++(-0.05,-0.1) -- (1.38,2.71);
  \node[sl, anchor=north east] at (3.48,2.66) {squint\\${\approx}1^\circ$ per\\1\% of\\bandwidth};
  \node[s, anchor=south] at (1.75,0.08) {ground cells};
\end{scope}
\pgfplotsset{holoax/.style={scale only axis, width=3cm, height=3cm, xmin=0, xmax=10, ymin=0, ymax=10,
   axis on top, xtick={0,5,10}, ytick={0,5,10}, tick label style={font=\scriptsize}, tick align=outside,
   major tick length=0.8mm, xticklabel shift=-0.5mm, yticklabel shift=-0.5mm, clip=false, anchor=south west,
   axis line style={softgray, line width=0.3pt}, every tick/.style={softgray, line width=0.3pt},
   colormap={holo}{rgb255=(255,255,255) rgb255=(15,140,126)}, point meta min=0, point meta max=1}}
\newcommand{\stack}{%
   \fill[sub] (0,0.08) rectangle (1.7,0.3);
   \fill[ground] (0,0.0) rectangle (1.7,0.08);
   \foreach \i in {0,...,9} \fill[rhsteal] (0.07+0.165*\i,0.3) rectangle ++(0.11,0.045);}
\newcommand{\probe}[1]{%
   \draw[coax] (#1-0.08,-0.2) -- (#1-0.08,0.0); \draw[coax] (#1+0.08,-0.2) -- (#1+0.08,0.0);
   \draw[metaorange!70!black, line width=0.9pt] (#1,-0.2) -- (#1,0.26);}
\newcommand{\gw}[2]{\draw[-{Stealth[length=1.1mm]}, metaorange!80!black, line width=0.5pt] (#1,0.19) -- (#2,0.19);}
\begin{scope}[shift={(0,0)}]
  \node[ttl] at (2.05,5.2) {(f) Edge line feed};
  \begin{axis}[holoax, at={(0.55cm,1.75cm)}]
    \addplot graphics[xmin=0,xmax=10,ymin=0,ymax=10] {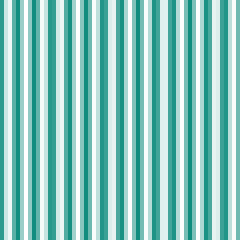};
  \end{axis}
  \fill[metaorange, draw=metaorange!60!black, line width=0.3pt] (0.47,1.75) rectangle (0.55,4.75);
  \foreach \y in {2.05,2.65,3.25,3.85,4.45} \draw[-{Stealth[length=1.2mm]}, metaorange!80!black, line width=0.5pt] (0.58,\y) -- (0.95,\y);
  \node[s, softgray, anchor=west] at (3.8,1.55) {$x/\lambda$};
  \node[s, softgray, anchor=south] at (0.3,4.8) {$y/\lambda$};
  \node[s, rhsteal!70!black, anchor=south east] at (3.58,4.77) {used in (a)};
  \node[s, anchor=north] at (2.05,1.36) {straight fringes, period\\$\lambda/(\sqrt{\varepsilon_r}-\sin\theta_0)=0.72\lambda$};
  \begin{scope}[shift={(0.2,0.2)}]
    \stack
    \draw[coax, fill=paleorange] (-0.14,0.12) rectangle (0.0,0.26);
    \fill[metaorange] (0.0,0.08) -- (0.0,0.3) -- (0.32,0.3) -- (0.32,0.08) -- cycle;
    \gw{0.38}{1.0}
  \end{scope}
  \node[sl, anchor=west] at (1.98,0.33) {edge launcher (SIW\\horn), plane wave};
\end{scope}
\begin{scope}[shift={(4.2,0)}]
  \node[ttl] at (2.05,5.2) {(g) Point feed at the rim};
  \begin{axis}[holoax, at={(0.55cm,1.75cm)}]
    \addplot graphics[xmin=0,xmax=10,ymin=0,ymax=10] {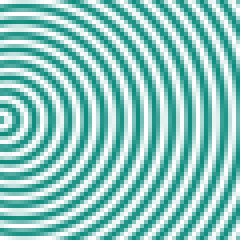};
  \end{axis}
  \feedtri{0.55}{3.25}{0}
  \node[s, rhsteal!70!black, anchor=south east] at (3.58,4.77) {used in (d), (e)};
  \node[s, anchor=north] at (2.05,1.36) {nested ellipses, one focus at the feed\\$e=\sin\theta_0/\sqrt{\varepsilon_r}=0.20$};
  \begin{scope}[shift={(0.2,0.2)}]
    \stack \probe{0.3} \gw{0.42}{1.05}
  \end{scope}
  \node[sl, anchor=west] at (1.98,0.33) {coax probe through\\the ground plane};
\end{scope}
\begin{scope}[shift={(8.4,0)}]
  \node[ttl] at (2.05,5.2) {(h) Center feed};
  \begin{axis}[holoax, at={(0.55cm,1.75cm)}]
    \addplot graphics[xmin=0,xmax=10,ymin=0,ymax=10] {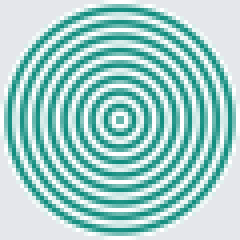};
  \end{axis}
  \fill[feedtri] (2.05,3.25) circle (0.07);
  \node[s, rhsteal!70!black, anchor=south east] at (3.58,4.77) {used in (c)};
  \node[s, anchor=north] at (2.05,1.36) {rings of period $\lambda/\sqrt{\varepsilon_r}=0.58\lambda$\\at $\theta_0=0$, elliptical when scanned};
  \begin{scope}[shift={(0.2,0.2)}]
    \stack \probe{0.85} \gw{0.97}{1.6} \gw{0.73}{0.1}
  \end{scope}
  \node[sl, anchor=west] at (1.98,0.33) {central probe into\\a radial line};
\end{scope}
\begin{scope}[shift={(12.6,0)}]
  \node[ttl] at (2.05,5.2) {(i) Four edge feeds};
  \begin{axis}[holoax, at={(0.55cm,1.75cm)}, colorbar, colorbar style={width=0.18cm, height=3cm, at={(1.1,0)}, anchor=south west,
      ytick={0,0.5,1}, yticklabel style={font=\scriptsize}, axis line style={softgray}}]
    \addplot graphics[xmin=0,xmax=10,ymin=0,ymax=10] {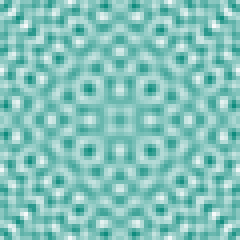};
  \end{axis}
  \node[s] at (3.94,5.0) {$m_n$};
  \feedtri{0.55}{3.25}{0} \feedtri{3.55}{3.25}{180} \feedtri{2.05}{1.75}{90} \feedtri{2.05}{4.75}{-90}
  \node[s, rhsteal!70!black, anchor=south west] at (0.52,4.77) {used in (b), tutorial};
  \node[s, anchor=north] at (2.05,1.36) {four beams at $\theta=30^\circ$,\\sum scaled to $\max m_n=1$};
  \begin{scope}[shift={(0.2,0.2)}]
    \stack \probe{0.2} \probe{1.5} \gw{0.32}{0.8} \gw{1.38}{0.9}
  \end{scope}
  \node[sl, anchor=west] at (1.98,0.33) {four probes,\\two in this cut};
\end{scope}
\end{tikzpicture}

%% file: figures/fig_twin.tex
\begin{tikzpicture}
\pgfplotsset{twinpanel/.style={label style={font=\footnotesize}, tick label style={font=\scriptsize},
  grid=major, grid style={line width=.1pt, draw=gray!25},
  title style={font=\footnotesize\bfseries, at={(0,1)}, anchor=south west, yshift=-0.6ex}}}
\begin{axis}[name=pa, twinpanel, title={(a)}, width=8.6cm, height=4.6cm, xmin=-90, xmax=90, ymin=-40, ymax=3, xtick={-90,-60,-30,0,30,60,90},
  xlabel={Angle $\theta$ [deg]}, ylabel={Normalized gain [dB]},
  legend columns=2, legend style={font=\scriptsize, at={(1,1)}, anchor=south east, yshift=1pt, /tikz/every even column/.append style={column sep=0.3cm}, draw=none, fill=none, inner sep=1pt}, legend cell align=left]
  \addplot[risblue, thick, densely dashed] table[x=theta, y=gain] {figures/data/twin_d4.dat};
  \addlegendentry{spacing $\lambda/4$}
  \addplot[rhsteal, thick] table[x=theta, y=gain] {figures/data/twin_d6.dat};
  \addlegendentry{spacing $\lambda/6$}
  \draw[-{Stealth[length=1.6mm]}, softgray] (axis cs:28,-8) node[right, font=\scriptsize, text=black, align=left]{desired\\beam} -- (axis cs:12,-1);
  \node[anchor=west, font=\scriptsize, text=warmred, align=left, inner sep=1pt] (tw) at (axis cs:-88,-9) {aliased\\twin image};
  \draw[-{Stealth[length=1.6mm]}, warmred] (tw.east) -- (axis cs:-47,-1.5);
\end{axis}
\pgfplotsset{specstrip/.style={twinpanel, scale only axis, width=3.75cm, height=1.25cm, clip=true,
  xmin=-6, xmax=6, ymin=0, ymax=1.38, xtick={-6,-4,-2,0,2,4,6}, ytick={0,0.5,1}, yticklabels={0,,1},
  every axis plot/.append style={line join=round}}}
\begin{axis}[name=pb, specstrip, title={(b)}, at={($(pa.south west)+(0,-1.5cm)$)}, anchor=north west, xticklabels={}]
  \fill[paleblue] (axis cs:-1,0) rectangle (axis cs:1,1.38);
  \addplot[risblue, semithick] table[x=kx, y expr=10^(\thisrow{S}/20)] {figures/data/twin_spec_d4.dat};
  \node[font=\scriptsize, anchor=south, inner sep=1pt] at (axis cs:0.174,0.5) {obj.};
  \node[font=\scriptsize, anchor=west, inner sep=1pt] at (axis cs:1.85,1.0) {zero order};
  \node[font=\scriptsize, anchor=south, inner sep=1pt] at (axis cs:3.290,0.5) {twin};
  \node[font=\scriptsize, text=warmred, anchor=south, inner sep=1pt] (tc) at (axis cs:-0.71,0.96) {twin copy};
  \draw[-{Stealth[length=1.2mm]}, warmred] (tc.south) -- (axis cs:-0.71,0.56);
  \node[font=\scriptsize, anchor=north west, inner sep=1.5pt] at (axis cs:-6,1.38) {$\lambda/4$};
\end{axis}
\begin{axis}[name=pb2, specstrip, at={($(pb.south west)+(0,-0.12cm)$)}, anchor=north west,
  xlabel={Spatial frequency $k_x/k_0$}]
  \fill[paleblue] (axis cs:-1,0) rectangle (axis cs:1,1.38);
  \addplot[rhsteal, semithick] table[x=kx, y expr=10^(\thisrow{S}/20)] {figures/data/twin_spec_d6.dat};
  \node[font=\scriptsize, anchor=north west, inner sep=1.5pt] at (axis cs:-6,1.38) {$\lambda/6$};
  \node[font=\scriptsize, text=risblue!70!black, anchor=north, inner sep=1.5pt] at (axis cs:0,1.38) {visible};
  \draw[-{Stealth[length=1.2mm]}, softgray] (axis cs:3.29,0.62) -- node[above, font=\scriptsize, text=black, inner sep=1pt, pos=0.86]{$-\lambda/d$} (axis cs:-2.71,0.62);
  \node[font=\scriptsize, anchor=south, inner sep=1pt] at (axis cs:3.29,0.64) {twin};
\end{axis}
\node[rotate=90, font=\footnotesize, anchor=south] at ($(pb.south west)+(-0.42cm,-0.06cm)$) {Normalized $|S(k_x)|$};
\begin{semilogyaxis}[name=pc, twinpanel, title={(c)}, scale only axis, width=2.3cm, height=2.62cm,
  at={($(pb.north east)+(1.2cm,0)$)}, anchor=north west,
  xmin=0, xmax=100, ymin=1e-6, ymax=8, xtick={0,32,64,96}, ytick={1e-6,1e-4,1e-2,1},
  xlabel={Index $i$}, ylabel={$\mu_i/\mu_1$}, ylabel shift=-4pt,
  legend style={font=\scriptsize, at={(0.98,0.97)}, anchor=north east, draw=none, fill=none, inner sep=0pt, row sep=-3pt}, legend cell align=left]
  \addlegendimage{softgray, line width=2.2pt}\addlegendentry{$\lambda/2$}
  \addlegendimage{risblue, semithick, densely dashed}\addlegendentry{$\lambda/4$}
  \addlegendimage{rhsteal, thick}\addlegendentry{$\lambda/6$}
  \addplot[forget plot, softgray, line width=2.2pt, unbounded coords=jump] table[x=i, y=d2] {figures/data/twin_dof_eigs.dat};
  \addplot[forget plot, rhsteal, thick, unbounded coords=jump] table[x=i, y=d6] {figures/data/twin_dof_eigs.dat};
  \addplot[forget plot, risblue, semithick, densely dashed, unbounded coords=jump] table[x=i, y=d4] {figures/data/twin_dof_eigs.dat};
  \draw[densely dashed, black] (axis cs:32,1e-6) -- (axis cs:32,8);
  \node[font=\scriptsize, anchor=east, inner sep=1pt] at (axis cs:31,1e-4) {$2L/\lambda$};
  \node[font=\scriptsize, align=left, anchor=south west, inner sep=1pt] at (axis cs:44,1.5e-6) {$3\times$ more\\elements,\\same DoF};
\end{semilogyaxis}
\end{tikzpicture}

%% file: figures/fig_sumrate.tex
\begin{tikzpicture}
\begin{axis}[width=8.6cm, height=6.2cm, xmin=2, xmax=16, ymin=0, ymax=22,
  xlabel={Aperture side length $L/\lambda$}, ylabel={Sum rate [bit/s/Hz]},
  label style={font=\footnotesize}, tick label style={font=\scriptsize},
  grid=both, grid style={line width=.1pt, draw=gray!20}, major grid style={line width=.2pt,draw=gray!40},
  legend style={font=\scriptsize, at={(0.02,0.98)}, anchor=north west, draw=gray!50, fill=white, fill opacity=0.9, text opacity=1, inner sep=1.5pt, row sep=-1pt}, legend cell align=left]
  \addplot[very thick, softgray, mark=square*, mark size=1.4pt] table[x=L, y=digital] {figures/data/sumrate.dat};
  \addlegendentry{Digital or hybrid ZF, $\lambda/2$, $4L^2$ el.}
  \addplot[very thick, rhsteal, mark=*, mark size=1.4pt] table[x=L, y=rhs] {figures/data/sumrate.dat};
  \addlegendentry{RHS, $\lambda/6$, continuous $m_n$}
  \addplot[thick, metaorange, densely dashed, mark=diamond*, mark size=1.6pt] table[x=L, y=rhs1] {figures/data/sumrate.dat};
  \addlegendentry{RHS, $\lambda/6$, 1-bit $m_n$}
  \addplot[thick, risblue, dashdotted, mark=triangle*, mark size=1.6pt] table[x=L, y=rhs4] {figures/data/sumrate.dat};
  \addlegendentry{RHS, $\lambda/4$ (twin lobes alias)}
  \addplot[thick, purple5, densely dotted, mark=pentagon*, mark size=1.5pt] table[x=L, y=part] {figures/data/sumrate.dat};
  \addlegendentry{RHS, $\lambda/6$, partitioned aperture}
\end{axis}
\end{tikzpicture}

%% file: figures/fig_shape_concept.tex
\begin{tikzpicture}[x=1cm, y=1cm, ttl/.style={font=\footnotesize\bfseries, align=center},
   tlbl/.style={font=\tiny, align=center}, tlbll/.style={font=\tiny, align=left, anchor=west}]
\begin{scope}
  \node[ttl] at (2.35,4.35) {(a) Three-layer architecture};
  \begin{scope}[cm={1,0,0.55,0.36,(0,2.85)}]
    \foreach \i in {0,...,7}{\foreach \j in {0,...,7}{
      \pgfmathtruncatemacro{\on}{or(\j<2, and(\i<2,\j<6))}
      \ifnum\on=1 \fill[rhsteal] (0.03+0.275*\i,0.03+0.275*\j) rectangle ++(0.215,0.215);
      \else \fill[lightgray!90!black] (0.03+0.275*\i,0.03+0.275*\j) rectangle ++(0.215,0.215); \fi }}
    \draw[softgray] (0,0) rectangle (2.2,2.2);
  \end{scope}
  \begin{scope}[cm={1,0,0.55,0.36,(0,1.75)}]
    \fill[paleorange] (0,0) rectangle (2.2,2.2); \draw[metaorange!80!black] (0,0) rectangle (2.2,2.2);
    \foreach \y in {0.6,1.6}{
      \fill[metaorange] (0.18,\y) circle (0.09);
      \foreach \r in {0.3,0.55,0.8,1.05,1.3} \draw[metaorange!70, thin] ([shift={(0.18,\y)}]-55:\r) arc (-55:55:\r);
    }
  \end{scope}
  \node[draw=softgray!80!black, fill=lightgray!60, rounded corners=1.5pt, font=\tiny, align=center, minimum width=2.9cm, minimum height=0.62cm] (ctl) at (1.6,0.45)
    {shape controller (FPGA/MCU)\\maps CSI, user positions to\\mask $\mathbf a$ and coefficients $m_n$};
  \foreach \u/\v in {0/0,2.2/0}{ \draw[softgray, densely dotted] (\u+0.55*\v,1.75+0.36*\v) -- (\u+0.55*\v,2.85+0.36*\v); }
  \draw[softgray, densely dotted] (1.21,2.54) -- (1.21,2.85+0.79);
  \draw[-{Stealth[length=1.3mm]}, softgray, thin] (ctl.north) ++(0.75,0) -- (2.35+0.4,2.85) node[pos=0.22, right, tlbl] {switch states};
  \draw[-{Stealth[length=1.3mm]}, metaorange!80!black, thin] (ctl.north) ++(-0.95,0) -- (0.65,1.83) node[pos=0.4, left, tlbl, metaorange!80!black] {RF\\feeds};
  \node[tlbll] at (3.45,3.45) {meta-element layer};
  \node[tlbll, rhsteal!80!black] at (3.45,3.17) {active (radiating)};
  \node[tlbll, softgray] at (3.45,2.93) {inactive};
  \node[tlbll] at (3.42,2.32) {feeding network};
  \node[tlbll, metaorange!80!black] at (3.42,2.08) {(SIW / microstrip)};
  \node[tlbl, rhsteal!70!black] at (1.75,4.0) {PIN, varactor or MEMS switch per element};
\end{scope}
\begin{scope}[shift={(5.25,0)}]
  \node[ttl] at (2.0,4.35) {(b) Shape codebook};
  \newcommand{\minishape}[4]{%
    \begin{scope}[shift={(#1,#2)}]
      \foreach \i in {0,...,7}{\foreach \j in {0,...,7}{
        \pgfmathtruncatemacro{\on}{#3}
        \ifnum\on=1 \fill[rhsteal] (0.012+0.09*\i,0.012+0.09*\j) rectangle ++(0.068,0.068);
        \else \fill[lightgray!90!black] (0.012+0.09*\i,0.012+0.09*\j) rectangle ++(0.068,0.068); \fi }}
      \node[tlbl, anchor=north] at (0.36,-0.02) {#4};
    \end{scope}}
  \minishape{0.00}{2.75}{1}{Full}
  \minishape{0.82}{2.75}{and(and(\i>1,\i<6),and(\j>1,\j<6))}{Rect.}
  \minishape{1.64}{2.75}{and(\j>2,\j<5)}{H-strip}
  \minishape{2.46}{2.75}{and(\i>2,\i<5)}{V-strip}
  \minishape{3.28}{2.75}{or(\j<2, and(\i<2,\j<6))}{L}
  \minishape{0.00}{1.45}{or(\j<2, and(or(\i<2,\i>5),\j<6))}{U}
  \minishape{0.82}{1.45}{abs(\i-\j)<2}{Diagonal}
  \minishape{1.64}{1.45}{and(veclen(\i-3.5,\j-3.5)>2.0, veclen(\i-3.5,\j-3.5)<3.7)}{Ring}
  \minishape{2.46}{1.45}{mod(\i,3)==0}{Col. stripes}
  \minishape{3.28}{1.45}{mod(\i*5+\j*3+\i*\j,4)==0}{Random}
  \node[font=\tiny, align=left, anchor=north west, text width=3.95cm] at (0.0,1.05)
    {$\bullet$ the panel stays planar and only the set\\\phantom{$\bullet$ }of radiating elements changes\\
     $\bullet$ a short codebook replaces an exhaustive\\\phantom{$\bullet$ }search over all on/off states\\
     $\bullet$ shape is re-selected on a slow timescale,\\\phantom{$\bullet$ }while coefficients follow the fast channel};
\end{scope}
\begin{scope}[shift={(9.6,0)}]
  \node[ttl] at (1.95,4.35) {(c) Reusing inactive elements};
  \begin{scope}[shift={(0.95,1.3)}]
    \foreach \i in {0,...,9}{\foreach \j in {0,...,9}{
      \pgfmathtruncatemacro{\reg}{ifthenelse(and(and(\i>2,\i<7),and(\j>2,\j<8)),1, ifthenelse(\i<3,2, ifthenelse(\i>6,3,4)))}
      \ifcase\reg \or \def\cc{rhsteal}\or \def\cc{purple5!75}\or \def\cc{metaorange!85}\or \def\cc{softgray!55}\fi
      \fill[\cc] (0.015+0.21*\i,0.015+0.21*\j) rectangle ++(0.18,0.18); }}
    \draw[softgray] (0,0) rectangle (2.1,2.1);
  \end{scope}
  \draw[wave=warmred] (2.0,2.45) -- (3.35,3.95);
  \draw[purple5, thick, dashed, -{Stealth[length=1.6mm]}] (0.1,3.65) -- (1.2,2.95);
  \node[tlbl, purple5, anchor=south] at (0.1,3.68) {echo};
  \draw[metaorange, thick, decorate, decoration={zigzag, amplitude=0.5mm, segment length=1.6mm, post length=1.4mm}, -{Stealth[length=1.6mm]}] (3.95,1.45) -- (2.85,1.8);
  \node[tlbl, metaorange!80!black, anchor=north] at (3.85,1.4) {RF power};
  \draw[warmred!70, thick, -{Stealth[length=1.6mm]}] (0.3,1.0) -- (1.85,1.5);
  \node[warmred!80!black, font=\scriptsize] at (0.3,1.0) {$\times$};
  \node[tlbl, warmred!80!black, anchor=north] at (0.3,0.92) {jammer};
  \foreach \x/\y/\c/\t in {0.55/0.42/rhsteal/{radiating: beam\\to users}, 2.35/0.42/purple5!75/{sensing\\(echoes, CSI)},
                         0.55/-0.05/metaorange!85/{energy\\harvesting}, 2.35/-0.05/softgray!55/{interference\\suppression}}{
    \fill[\c] (\x,\y-0.08) rectangle ++(0.16,0.16);
    \node[font=\tiny, align=left, anchor=west] at (\x+0.2,\y) {\t};
  }
\end{scope}
\begin{scope}[shift={(13.75,0)}]
  \node[ttl] at (2.1,4.35) {(d) Multi-RHS network};
  \pic at (0.3,2.2) {bs}; \node[tlbl] at (0.3,1.95) {BS};
  \fill[lightgray!80!black] (1.55,1.15) rectangle (2.05,2.45); \node[tlbl, rotate=90] at (1.8,1.8) {blockage};
  \newcommand{\rhspanel}[4]{%
    \begin{scope}[shift={(#1,#2)}]
      \foreach \i in {0,...,5}{\foreach \j in {0,...,3}{
        \pgfmathtruncatemacro{\on}{#3}
        \ifnum\on=1 \fill[rhsteal] (0.01+0.11*\i,0.01+0.11*\j) rectangle ++(0.09,0.09);
        \else \fill[lightgray!90!black] (0.01+0.11*\i,0.01+0.11*\j) rectangle ++(0.09,0.09); \fi }}
      \node[tlbl, anchor=south] at (0.33,0.44) {#4};
    \end{scope}}
  \rhspanel{1.95}{3.3}{and(and(\i>0,\i<5),and(\j>0,\j<3))}{RHS 1 (rect.)}
  \rhspanel{2.55}{0.05}{mod(\i,2)==0}{}
  \node[tlbl] at (2.88,-0.1) {RHS 2 (stripes)};
  \draw[metaorange!80!black, thin] (0.45,3.0) .. controls (1.0,3.5) .. (1.95,3.5) node[pos=0.45, above, tlbl, metaorange!80!black] {feed + control};
  \draw[metaorange!80!black, thin] (0.45,2.25) .. controls (0.9,0.4) .. (2.55,0.25);
  \pic at (3.75,2.45) {user}; \pic at (4.15,2.0) {user}; \pic at (3.7,1.2) {user}; \pic at (4.2,0.85) {user};
  \draw[wave=warmred] (2.4,3.25) -- (3.65,2.6);
  \draw[wave=warmred] (2.6,3.25) -- (4.05,2.2);
  \draw[wave=warmred] (3.2,0.55) -- (3.62,1.15);
  \draw[wave=warmred] (3.3,0.5) -- (4.1,0.85);
  \draw[softgray, densely dashed] (0.45,2.6) -- (1.55,2.0);
  \node[tlbl] at (2.1,0.95) {direct link\\blocked};
\end{scope}
\end{tikzpicture}

%% file: figures/fig_shape_patterns.tex
\begin{tikzpicture}
\begin{groupplot}[group style={group size=6 by 2, horizontal sep=0.42cm, vertical sep=1.05cm},
  width=3.75cm, height=3.75cm, scale only axis=false, enlargelimits=false, axis on top,
  tick label style={font=\tiny}, label style={font=\scriptsize}, title style={font=\scriptsize, yshift=-0.6ex, align=center}]
\nextgroupplot[xmin=0,xmax=10,ymin=0,ymax=10, xtick={0,5,10}, ytick={0,5,10}, ylabel={$y/\lambda$}, title={(a) Full aperture\\3600 active}]
  \addplot graphics[xmin=0,xmax=10,ymin=0,ymax=10] {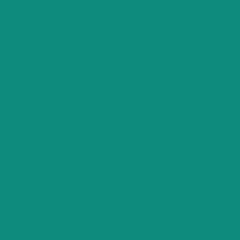};
  \draw[fill=warmred, draw=white] (axis cs:0,5) -- ++(0.45,0.28) -- ++(0,-0.56) -- cycle;
\nextgroupplot[xmin=0,xmax=10,ymin=0,ymax=10, xtick={0,5,10}, yticklabels={}, title={(b) Rectangle\\900 active}]
  \addplot graphics[xmin=0,xmax=10,ymin=0,ymax=10] {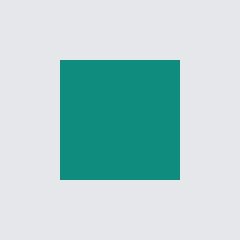};
  \draw[fill=warmred, draw=white] (axis cs:0,5) -- ++(0.45,0.28) -- ++(0,-0.56) -- cycle;
\nextgroupplot[xmin=0,xmax=10,ymin=0,ymax=10, xtick={0,5,10}, yticklabels={}, title={(c) L-shape\\900 active}]
  \addplot graphics[xmin=0,xmax=10,ymin=0,ymax=10] {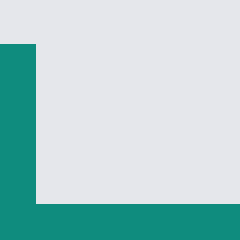};
  \draw[fill=warmred, draw=white] (axis cs:0,5) -- ++(0.45,0.28) -- ++(0,-0.56) -- cycle;
\nextgroupplot[xmin=0,xmax=10,ymin=0,ymax=10, xtick={0,5,10}, yticklabels={}, title={(d) U-shape\\900 active}]
  \addplot graphics[xmin=0,xmax=10,ymin=0,ymax=10] {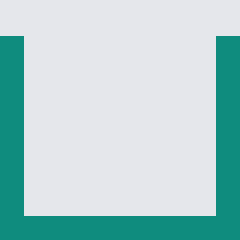};
  \draw[fill=warmred, draw=white] (axis cs:0,5) -- ++(0.45,0.28) -- ++(0,-0.56) -- cycle;
\nextgroupplot[xmin=0,xmax=10,ymin=0,ymax=10, xtick={0,5,10}, yticklabels={}, title={(e) Diagonal\\900 active}]
  \addplot graphics[xmin=0,xmax=10,ymin=0,ymax=10] {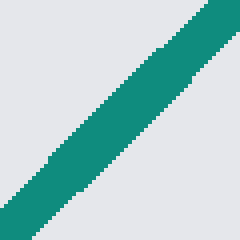};
  \draw[fill=warmred, draw=white] (axis cs:0,5) -- ++(0.45,0.28) -- ++(0,-0.56) -- cycle;
\nextgroupplot[xmin=0,xmax=10,ymin=0,ymax=10, xtick={0,5,10}, yticklabels={}, title={(f) Column stripes\\900 active}]
  \addplot graphics[xmin=0,xmax=10,ymin=0,ymax=10] {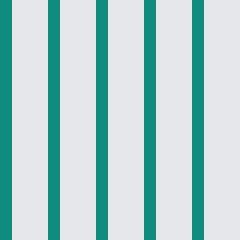};
  \draw[fill=warmred, draw=white] (axis cs:0,5) -- ++(0.45,0.28) -- ++(0,-0.56) -- cycle;
\nextgroupplot[xmin=-1,xmax=1,ymin=-1,ymax=1, xtick={-1,0,1}, ytick={-1,0,1}, xlabel={$u$}, ylabel={$v$}, title={peak $0$\,dB}]
  \addplot graphics[xmin=-1,xmax=1,ymin=-1,ymax=1] {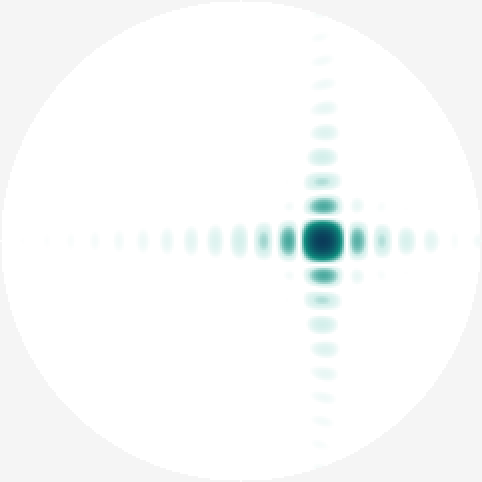};
\nextgroupplot[xmin=-1,xmax=1,ymin=-1,ymax=1, xtick={-1,0,1}, yticklabels={}, xlabel={$u$}, title={peak $-6.2$\,dB}]
  \addplot graphics[xmin=-1,xmax=1,ymin=-1,ymax=1] {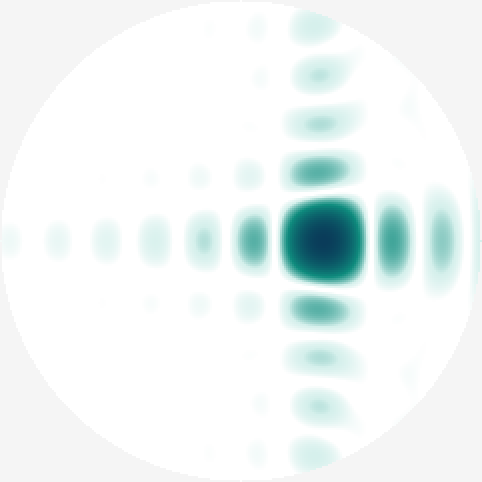};
\nextgroupplot[xmin=-1,xmax=1,ymin=-1,ymax=1, xtick={-1,0,1}, yticklabels={}, xlabel={$u$}, title={peak $-6.2$\,dB}]
  \addplot graphics[xmin=-1,xmax=1,ymin=-1,ymax=1] {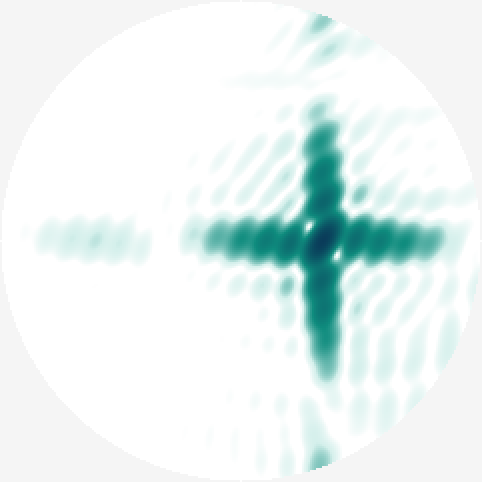};
\nextgroupplot[xmin=-1,xmax=1,ymin=-1,ymax=1, xtick={-1,0,1}, yticklabels={}, xlabel={$u$}, title={peak $-6.6$\,dB}]
  \addplot graphics[xmin=-1,xmax=1,ymin=-1,ymax=1] {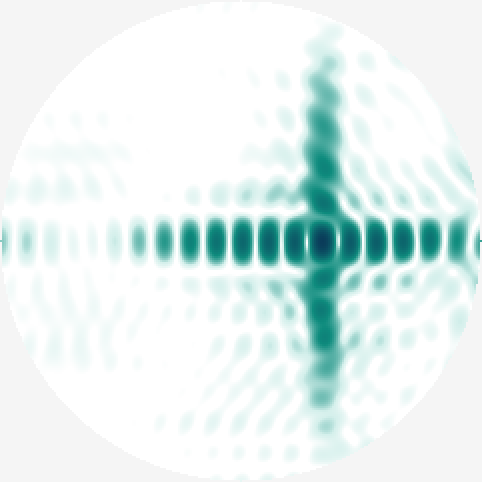};
\nextgroupplot[xmin=-1,xmax=1,ymin=-1,ymax=1, xtick={-1,0,1}, yticklabels={}, xlabel={$u$}, title={peak $-6.3$\,dB}]
  \addplot graphics[xmin=-1,xmax=1,ymin=-1,ymax=1] {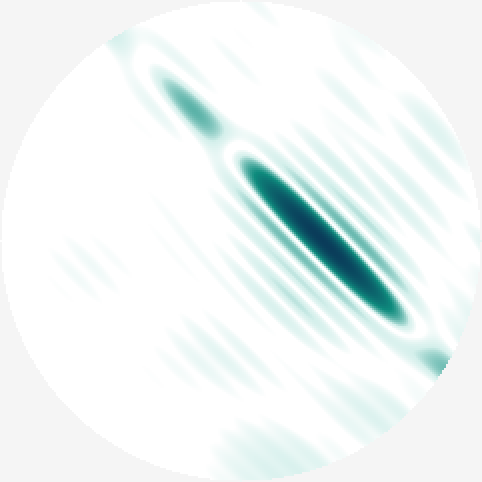};
\nextgroupplot[xmin=-1,xmax=1,ymin=-1,ymax=1, xtick={-1,0,1}, yticklabels={}, xlabel={$u$}, title={peak $-8.2$\,dB},
  colormap={rhs}{rgb255=(255,255,255) rgb255=(213,240,236) rgb255=(15,140,126) rgb255=(10,60,90)}, point meta min=-30, point meta max=0,
  colorbar, colorbar style={width=0.14cm, ytick={-30,-20,-10,0}, yticklabel style={font=\tiny}, ylabel={dB}, ylabel style={font=\scriptsize}}]
  \addplot graphics[xmin=-1,xmax=1,ymin=-1,ymax=1] {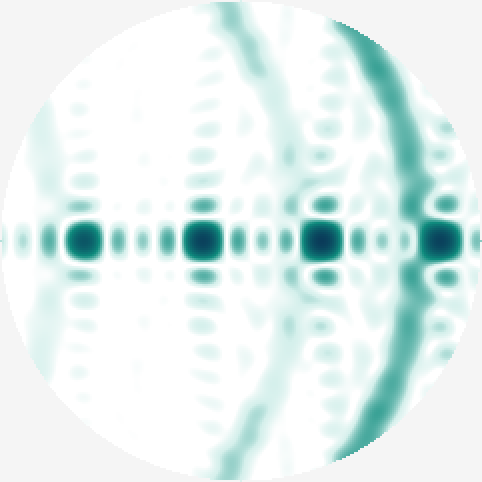};
\end{groupplot}
\end{tikzpicture}

%% file: figures/fig_shape_ai.tex
\begin{tikzpicture}[x=1cm, y=1cm,
   bx/.style={draw=#1!80!black, fill=#1!12, rounded corners=1.5pt, align=center, font=\scriptsize, inner sep=2pt},
   bx/.default=risblue,
   chip/.style={draw=#1!80!black, fill=white, rounded corners=1pt, align=center, font=\scriptsize, inner sep=1.5pt, minimum width=2.35cm, minimum height=0.55cm},
   hd/.style={font=\scriptsize\bfseries, align=center},
   ar/.style={-{Stealth[length=1.6mm]}, semithick, softgray!90!black}]
  \node[hd] at (1.25,4.45) {Inputs};
  \node[bx=softgray, minimum width=2.4cm, minimum height=0.62cm] (in1) at (1.25,3.65) {user positions\\(GNSS, sensing)};
  \node[bx=softgray, minimum width=2.4cm, minimum height=0.62cm] (in2) at (1.25,2.75) {channel statistics\\(long-term CSI)};
  \node[bx=softgray, minimum width=2.4cm, minimum height=0.62cm] (in3) at (1.25,1.85) {blockage map,\\traffic, history};
  \node[hd] at (4.25,4.45) {Features};
  \node[bx=metaorange, minimum width=2.75cm, minimum height=0.95cm] (f1) at (4.25,3.4) {\textbf{geometry}\\positions, spread,\\pairwise separations};
  \node[bx=metaorange, minimum width=2.75cm, minimum height=0.95cm] (f2) at (4.25,2.05) {\textbf{physics-informed}\\per-shape user\\correlation of $\mathbf A_s$};
  \draw[softgray!90!black, semithick] (2.45,1.85) -- (2.62,1.85) (2.45,3.65) -- (2.62,3.65) (2.45,2.75) -- (2.62,2.75);
  \draw[softgray!90!black, semithick] (2.62,1.85) -- (2.62,3.65);
  \draw[ar] (2.62,3.4) -- (f1.west); \draw[ar] (2.62,2.05) -- (f2.west);
  \node[hd] at (7.4,4.45) {AI shape predictor};
  \node[bx=rhsteal, minimum width=2.75cm, minimum height=2.75cm] (ai) at (7.4,2.72) {};
  \node[font=\scriptsize, align=center, anchor=north] at (7.4,4.05) {score $\hat R_s$ for every\\shape $s$ of the codebook};
  \node[chip=rhsteal] at (7.4,2.95) {MLP: one surface};
  \node[chip=rhsteal] at (7.4,2.25) {GNN: many surfaces};
  \node[chip=rhsteal] at (7.4,1.6) {DRL: mobility};
  \draw[ar] (f1.east) -- (f1.east -| ai.west); \draw[ar] (f2.east) -- (f2.east -| ai.west);
  \node[hd] at (10.45,4.45) {Top-$k$ pruning};
  \begin{scope}[shift={(9.15,2.0)}]
    \draw[softgray, thin] (0,0) -- (2.6,0);
    \foreach \h [count=\c] in {1.2,0.7,1.42,0.55,1.1,0.36,0.8,1.32,0.5,0.62,0.94}{
      \pgfmathsetmacro{\xx}{0.235*(\c-1)+0.03}
      \pgfmathtruncatemacro{\keep}{\h>1.18}
      \ifnum\keep=1 \fill[rhsteal] (\xx,0) rectangle ++(0.17,\h); \else \fill[lightgray!90!black] (\xx,0) rectangle ++(0.17,\h); \fi }
    \draw[warmred, densely dashed, thin] (0,1.17) -- (2.6,1.17);
    \node[font=\scriptsize, anchor=north, align=center] at (1.3,-0.03) {predicted score of the\\$S$ shapes, top $k\ll S$ kept};
  \end{scope}
  \draw[ar] (ai.east) -- (9.1,2.72);
  \node[hd] at (13.45,4.45) {Exact design};
  \node[bx=risblue, minimum width=2.75cm, minimum height=2.75cm] (opt) at (13.45,2.72)
    {for the $k$ candidates only:\\[3pt] ZF/WMMSE beamforming\\and holographic\\coefficients (AO)\\[3pt] keep the shape with\\the highest exact rate};
  \draw[ar] (11.8,2.72) -- (opt.west);
  \node[hd] at (16.5,4.45) {RHS};
  \begin{scope}[shift={(15.85,2.75)}]
    \foreach \i in {0,...,9}{\foreach \j in {0,...,9}{
      \pgfmathtruncatemacro{\on}{or(\j<3, and(\i<3,\j<8))}
      \ifnum\on=1 \fill[rhsteal] (0.01+0.13*\i,0.01+0.13*\j) rectangle ++(0.11,0.11);
      \else \fill[lightgray!90!black] (0.01+0.13*\i,0.01+0.13*\j) rectangle ++(0.11,0.11); \fi }}
  \end{scope}
  \node[font=\scriptsize, align=center] at (16.5,2.3) {mask $\mathbf a$ and\\coefficients $m_n$};
  \draw[ar] (opt.east) -- (15.8,3.4);
  \node[font=\scriptsize, align=center, rhsteal!70!black] at (16.5,1.35) {fast loop:\\$m_n$ and beamforming\\track the channel};
  \node[bx=purple5, minimum width=7.6cm, minimum height=0.7cm] (tr) at (10.4,0.2)
    {\textbf{training:} offline labels from a simulator or digital twin, online refinement\\from measured rates (reward for DRL), and federated updates across surfaces};
  \draw[ar, dashed] (opt.south) -- (opt.south |- tr.north) node[pos=0.45, right, font=\scriptsize] {labels};
  \draw[ar, dashed] (tr.north -| ai.south) -- (ai.south) node[pos=0.55, left, font=\scriptsize] {model};
  \draw[ar, dashed] (16.5,0.75) |- (tr.east) node[pos=0.75, above, font=\scriptsize] {measured rate};
  \draw[decorate, decoration={brace, amplitude=3pt}, softgray] (2.85,4.72) -- (14.85,4.72);
  \node[font=\scriptsize, softgray!80!black, anchor=south] at (8.85,4.82) {slow loop: shape selection, once per frame or when the user geometry changes};
\end{tikzpicture}

%% file: figures/fig_shape_results.tex
\begin{tikzpicture}
\begin{groupplot}[group style={group size=1 by 2, vertical sep=1.2cm},
  width=8.6cm, label style={font=\footnotesize}, tick label style={font=\scriptsize},
  grid=major, grid style={line width=.1pt, draw=gray!25}, title style={font=\footnotesize\bfseries, at={(0,1)}, anchor=south west, yshift=-0.6ex}]
\nextgroupplot[height=5.6cm, xmin=-20, xmax=10, ymin=0, ymax=27, xlabel={Reference SNR $\rho$ [dB]}, ylabel={Sum rate [bit/s/Hz]}, title={(a)},
  legend style={font=\scriptsize, at={(0.02,0.98)}, anchor=north west, draw=gray!50, fill=white, fill opacity=0.9, text opacity=1, row sep=-1pt}, legend cell align=left]
  \addplot[thick, softgray, dashed, mark=square, mark size=1.3pt, mark options={solid}] table[x=rho, y=full] {figures/data/shape_rate.dat}; \addlegendentry{Full aperture (4$\times$ active elements)}
  \addplot[very thick, black, mark=*, mark size=1.2pt] table[x=rho, y=oracle] {figures/data/shape_rate.dat}; \addlegendentry{Best shape, exhaustive search (11 evaluations)}
  \addplot[thick, rhsteal, mark=diamond*, mark size=1.6pt] table[x=rho, y=aip1] {figures/data/shape_rate.dat}; \addlegendentry{AI, physics-informed, top-1 (1 evaluation)}
  \addplot[thick, metaorange, densely dashed, mark=triangle*, mark size=1.5pt, mark options={solid}] table[x=rho, y=ai1] {figures/data/shape_rate.dat}; \addlegendentry{AI, geometry only, top-1 (1 evaluation)}
  \addplot[thick, risblue, dashdotted, mark=pentagon*, mark size=1.4pt, mark options={solid}] table[x=rho, y=fixed] {figures/data/shape_rate.dat}; \addlegendentry{Best fixed shape}
  \addplot[thick, warmred, densely dotted, mark=x, mark size=1.8pt] table[x=rho, y=random] {figures/data/shape_rate.dat}; \addlegendentry{Random shape}
\nextgroupplot[height=4.0cm, xmin=1, xmax=11, ymin=92, ymax=100.5, xtick={1,2,3,4,5,6,7,8,9,10,11}, xlabel={Shapes evaluated exactly (top-$k$ AI candidates)}, ylabel={\% of best-shape rate}, title={(b)},
  legend style={font=\scriptsize, at={(0.98,0.04)}, anchor=south east, draw=gray!50}, legend cell align=left]
  \addplot[thick, rhsteal, mark=diamond*, mark size=1.6pt] table[x=k, y=pct_phys] {figures/data/shape_ai.dat}; \addlegendentry{AI, physics-informed}
  \addplot[thick, metaorange, densely dashed, mark=triangle*, mark size=1.5pt, mark options={solid}] table[x=k, y=pct_geo] {figures/data/shape_ai.dat}; \addlegendentry{AI, geometry only}
\end{groupplot}
\end{tikzpicture}

%% file: figures/fig_applications.tex
\begin{tikzpicture}[x=1cm,y=1cm,
  rhsp/.style={fill=rhsteal!45, draw=rhsteal!80!black},
  tag/.style={circle, fill=black!75, text=white, font=\tiny\bfseries, inner sep=1pt, minimum size=0.33cm},
  note/.style={font=\tiny, align=center}]
  \fill[lightgray!60] (-0.3,-0.25) rectangle (18.0,0);
  \begin{scope}[shift={(2.0,3.9)}]
    \fill[paleblue, draw=risblue!80!black] (-0.25,-0.18) rectangle (0.25,0.18);
    \fill[risblue!40, draw=risblue!80!black] (-1.0,-0.1) rectangle (-0.3,0.1);
    \fill[risblue!40, draw=risblue!80!black] (0.3,-0.1) rectangle (1.0,0.1);
    \node[note] at (0,0.42) {LEO satellite};
  \end{scope}
  \fill[softgray!60] (1.3,0) rectangle (2.7,0.45); \fill[softgray!60] (1.55,0.45) rectangle (2.45,0.75);
  \fill[black] (1.6,0) circle (0.12); \fill[black] (2.4,0) circle (0.12);
  \fill[rhsp] (1.65,0.75) rectangle (2.35,0.83);
  \draw[warmred, thick, {Stealth[length=1.6mm]}-{Stealth[length=1.6mm]}] (2.0,0.95) -- (2.0,3.65);
  \node[note, anchor=west] at (2.1,2.0) {flat RHS terminal\\tracks the satellite\\without moving parts};
  \node[tag] at (1.25,1.3) {1};
  \begin{scope}[shift={(5.4,3.2)}]
    \draw[thick] (-0.5,0) -- (0.5,0); \foreach \x in {-0.5,0.5} \draw[thick] (\x-0.2,0.1) -- (\x+0.2,0.1);
    \fill[rhsp] (-0.25,-0.15) rectangle (0.25,-0.05);
    \node[note] at (0,0.42) {UAV-mounted RHS\\(relay, ISAC, energy)};
  \end{scope}
  \draw[warmred, thick, -{Stealth[length=1.6mm]}] (5.3,3.0) -- (4.6,1.0);
  \draw[warmred, thick, -{Stealth[length=1.6mm]}] (5.5,3.0) -- (6.2,1.0);
  \pic at (4.55,0.3) {user}; \pic at (6.25,0.3) {user};
  \node[tag] at (6.1,3.4) {2};
  \draw[thick, fill=lightgray] (9.0,0) -- (9.15,3.0) -- (9.3,0) -- cycle;
  \fill[rhsp] (9.3,2.3) rectangle (9.42,3.3); \foreach \j in {0,...,4} \draw[rhsteal!80!black, very thin] (9.3,2.3+0.2*\j) -- (9.42,2.3+0.2*\j);
  \node[note] at (9.15,3.55) {BS with RHS};
  \draw[warmred, thick, -{Stealth[length=1.6mm]}] (9.45,2.9) -- (11.4,2.0) node[pos=0.55, above, sloped, note] {data};
  \pic at (11.5,1.6) {user};
  \fill[softgray!70] (10.4,0) rectangle (11.2,0.35); \fill[softgray!70] (10.55,0.35) rectangle (11.0,0.55);
  \draw[metaorange, thick, -{Stealth[length=1.6mm]}] (9.45,2.6) -- (10.7,0.65);
  \draw[metaorange, thick, dashed, -{Stealth[length=1.6mm]}] (10.55,0.7) -- (9.45,2.45) node[pos=0.3, left, note] {echo};
  \node[note] at (10.8,-0.5) {sensing target};
  \node[tag] at (8.6,2.8) {3};
  \foreach \x in {12.7,13.3,13.9}{\fill[paleorange, draw=metaorange!80!black] (\x,0) rectangle ++(0.3,0.25);}
  \draw[metaorange, thick, -{Stealth[length=1.6mm]}, decorate, decoration={snake, amplitude=0.4mm, segment length=2mm, post length=1.5mm}] (9.45,2.35) -- (13.2,0.4);
  \node[note] at (13.3,-0.5) {low-power IoT};
  \node[tag] at (12.3,0.9) {4};
  \draw[thick, softgray] (14.8,0) -- (14.8,3.6) -- (17.9,3.6) -- (17.9,0);
  \fill[rhsp] (15.9,3.45) rectangle (16.8,3.55); \node[note] at (16.35,3.8) {RHS access point};
  \fill[risblue!40, draw=risblue!80!black] (17.75,1.2) rectangle (17.85,2.6); \node[note, rotate=90] at (17.6,1.9) {RIS};
  \draw[warmred, thick, -{Stealth[length=1.6mm]}] (16.35,3.4) -- (17.7,2.2);
  \draw[warmred, thick, -{Stealth[length=1.6mm]}] (17.7,1.9) -- (16.6,0.7);
  \pic at (16.5,0.15) {user};
  \pic at (15.3,0.15) {user}; \node[note, warmred!80!black] at (15.3,-0.45) {eavesdropper};
  \draw[softgray, thick, dashed] (16.1,3.4) -- (15.4,0.75); \node[note] at (15.4,2.0) {null};
  \node[tag] at (15.0,3.2) {5};
  \draw[purple5, very thick, -{Stealth[length=1.6mm]}] (9.4,3.2) to[bend left=12] node[pos=0.5, above, note, purple5] {THz holographic backhaul} (15.9,3.9);
  \node[tag] at (10.6,3.75) {6};
  \node[note, anchor=north west, align=left, text width=17cm] at (-0.2,-0.85) {\textbf{1}: LEO satellite links (\secref{sec:app_ntn}). \textbf{2}: UAV/aerial access. \textbf{3}: Holographic ISAC (\secref{sec:app_isac}). \textbf{4}: WPT, SWIPT, IoT and URLLC (\secref{sec:app_iot}). \textbf{5}: Indoor coverage, localization and physical-layer security. \textbf{6}: THz/mmWave backhaul and fronthaul.};
\end{tikzpicture}

%% file: figures/fig_roadmap.tex
\begin{tikzpicture}[x=1cm,y=1cm,
  lane/.style={font=\scriptsize\bfseries, align=center, text width=2.0cm, draw=#1!80!black, fill=#1!18, rounded corners=1.5pt, minimum height=1.05cm},
  item/.style={font=\scriptsize, align=center, text width=4.3cm, draw=#1!55, fill=white, rounded corners=1.5pt, minimum height=1.0cm, inner sep=2pt}]
  \foreach \x/\t/\c in {3.7/{Near term (2026--2028)}/paleteal, 8.4/{IMT-2030 window (2028--2030)}/paleblue, 13.1/{Beyond 2030}/palepurple}{
    \node[font=\scriptsize\bfseries, fill=\c, minimum width=4.5cm, minimum height=0.45cm, rounded corners=1pt] at (\x,0.55) {\t};
  }
  \draw[-{Stealth[length=3mm]}, very thick, softgray] (1.3,0.2) -- (15.6,0.2);
  \foreach \l/\name/\c [count=\r] in {
     hw/{Hardware}/metaorange,
     th/{Models \& theory}/risblue,
     al/{Algorithms \& AI}/rhsteal,
     sy/{Systems \& standards}/purple5}{
    \node[lane=\c] (\l) at (0.25,{-0.75-1.2*(\r-1)}) {\name};
  }
  \foreach \row/\c/\a/\b/\d in {
     1/metaorange/{Multi-feed, dual-polarized RHS, low-loss PIN/varactor elements, mmWave panels}/{Conformal, flexible and shape-adaptive RHS, RHS--SIM stacks, transmissive RHS}/{THz/optical holographic surfaces, graphene/LC/2D-material elements, self-powered surfaces},
     2/risblue/{Mutual-coupling-aware and multiport models of feeds + elements}/{EM information theory: DoF and capacity of finite holographic apertures, near-field channel models}/{Unified EM--network models across RIS, RHS, SIM and fluid/movable antennas},
     3/rhsteal/{Low-complexity holographic beamforming, codebooks, fast beam training}/{Learning-based and model-driven optimization, digital-twin-aided configuration}/{AI-native, self-optimizing surfaces and LLM/agent-assisted network control},
     4/purple5/{Testbeds and field trials, RHS user terminals for LEO}/{Specification of control interfaces, CSI acquisition and coexistence (ETSI, 3GPP)}/{Large-scale holographic networks: ISAC, NTN and energy-sustainable deployment}}{
    \node[item=\c] at (3.7,{-0.75-1.2*(\row-1)}) {\a};
    \node[item=\c] at (8.4,{-0.75-1.2*(\row-1)}) {\b};
    \node[item=\c] at (13.1,{-0.75-1.2*(\row-1)}) {\d};
    \draw[\c!60, -{Stealth[length=1.5mm]}] (5.88,{-0.75-1.2*(\row-1)}) -- (6.22,{-0.75-1.2*(\row-1)});
    \draw[\c!60, -{Stealth[length=1.5mm]}] (10.58,{-0.75-1.2*(\row-1)}) -- (10.92,{-0.75-1.2*(\row-1)});
  }
\end{tikzpicture}